\documentclass[a4paper,10pt,twoside]{article}
\usepackage[T1]{fontenc}
\usepackage[utf8]{inputenc}
\usepackage{textcomp}
\usepackage{mathptmx}
\usepackage{geometry}
\usepackage{amsmath,amssymb,mathrsfs,array,longtable,graphicx,caption,etoolbox}
\DeclareFontFamily{U}{rsfs}{\skewchar\font127}
\DeclareFontShape{U}{rsfs}{m}{n}{%
  <-6.5> rsfs5
  <6.5-8> rsfs7
  <8-> rsfs10
}{}

\newcommand{\reducedh}{\mathchar'26\mkern-9mu h}
\usepackage{fancyhdr}
\usepackage{microtype}
\usepackage{eso-pic}
\allowdisplaybreaks
\newcommand{\legacyacute}{\ifmmode\mathord{\mathrm{'}}\else\textquotesingle\fi}
\newcommand{\legacyoverdot}{\ifmmode\cdot\else\textperiodcentered\fi}
\newcommand{\legacycent}{\ifmmode\text{\textcent}\else\textcent\fi}
\newcommand{\legacyordmasc}{\ifmmode\text{\textordmasculine}\else\textordmasculine\fi}
\newcommand{\legacyguillemotright}{\ifmmode\text{\guillemotright}\else\guillemotright\fi}
\newcommand{\runningchapter}{}
\fancypagestyle{thesis}{%
  \fancyhf{}%
  \fancyhead[C]{\scriptsize\itshape\runningchapter}%
  \fancyfoot[C]{\scriptsize\thepage}%
  \renewcommand{\headrulewidth}{0pt}%
  \renewcommand{\footrulewidth}{0pt}%
}
\fancypagestyle{chapterone}{%
  \fancyhf{}%
  \fancyhead[LE,RO]{\fontsize{9.2}{11}\selectfont\bfseries\itshape\runningchapter}%
  \fancyfoot[C]{\fontsize{9}{11}\selectfont\bfseries\thepage}%
  \renewcommand{\headrulewidth}{0pt}%
  \renewcommand{\footrulewidth}{0pt}%
}
\fancypagestyle{latechapter}{%
  \fancyhf{}%
  \fancyhead[LE,RO]{\raisebox{-5pt}[0pt][0pt]{\fontsize{9.2}{11}\selectfont\bfseries\itshape\runningchapter}}%
  \fancyfoot[C]{\raisebox{-17pt}[0pt][0pt]{\fontsize{9}{11}\selectfont\bfseries\thepage}}%
  \renewcommand{\headrulewidth}{0pt}\renewcommand{\footrulewidth}{0pt}%
}
\fancypagestyle{latefront}{%
  \fancyhf{}\fancyfoot[C]{\raisebox{-17pt}[0pt][0pt]{\fontsize{9}{11}\selectfont\bfseries\thepage}}%
  \renewcommand{\headrulewidth}{0pt}\renewcommand{\footrulewidth}{0pt}%
}
\newcommand{\archivalpage}[1]{%
  \clearpage\thispagestyle{empty}%
  \AddToShipoutPictureBG*{\AtPageCenter{\makebox(0,0){%
    \includegraphics[width=\paperwidth,height=\paperheight,keepaspectratio]{figures/page_#1.png}%
  }}}%
  \null\clearpage%
}
\newcommand{\coverpage}[1]{%
  \clearpage\thispagestyle{empty}%
  \AddToShipoutPictureBG*{\AtPageCenter{\makebox(0,0){%
    \includegraphics[width=\paperwidth,height=\paperheight]{figures/cover_#1.jpg}%
  }}}%
  \null\clearpage%
}
\newcommand{\chapterdivider}[2]{%
  \clearpage\thispagestyle{empty}%
  \AddToShipoutPictureFG*{\AtPageLowerLeft{\put(0,78){%
    \makebox[\paperwidth][r]{\parbox[b]{.8\paperwidth}{%
       \raggedleft\rightskip=95pt%
       \fontsize{36}{42}\selectfont Chapter {\fontsize{80}{86}\selectfont #1}\par%
       \vspace{10pt}%
       \fontsize{33}{39}\selectfont\itshape #2\par%
    }}%
  }}}%
  \null\clearpage%
}

\newcommand{\scannedplate}[1]{%
  \clearpage\thispagestyle{latechapter}%
  \AddToShipoutPictureBG*{\AtPageLowerLeft{\raisebox{.10\paperheight}[0pt][0pt]{%
    \makebox[\paperwidth][c]{\includegraphics[width=\paperwidth,height=.81\paperheight,keepaspectratio]{figures/scan_page_#1.jpg}}}}}%
  \null\clearpage%
}
\makeatletter
\renewcommand\section{\@startsection{section}{1}{0pt}{11pt}{4pt}{\normalfont\bfseries}}
\renewcommand\subsection{\@startsection{subsection}{2}{0pt}{10pt}{4pt}{\normalfont\bfseries}}
\makeatother

\fancypagestyle{front}{\fancyhf{}\fancyfoot[C]{\raisebox{-12pt}[0pt][0pt]{\fontsize{9}{11}\selectfont\thepage}}\renewcommand{\headrulewidth}{0pt}\renewcommand{\footrulewidth}{0pt}}
\fancypagestyle{frontabstract}{\fancyhf{}\fancyhead[R]{\fontsize{9}{11}\selectfont\itshape Abstract}\fancyfoot[C]{\raisebox{-12pt}[0pt][0pt]{\fontsize{9}{11}\selectfont\thepage}}\renewcommand{\headrulewidth}{0pt}}
\newcommand{\tocrow}[2]{\noindent\hbox to \linewidth{#1\hfil #2}\par}
\newcommand{\noterow}[2]{#1 & #2\\}
\begin{document}
\coverpage{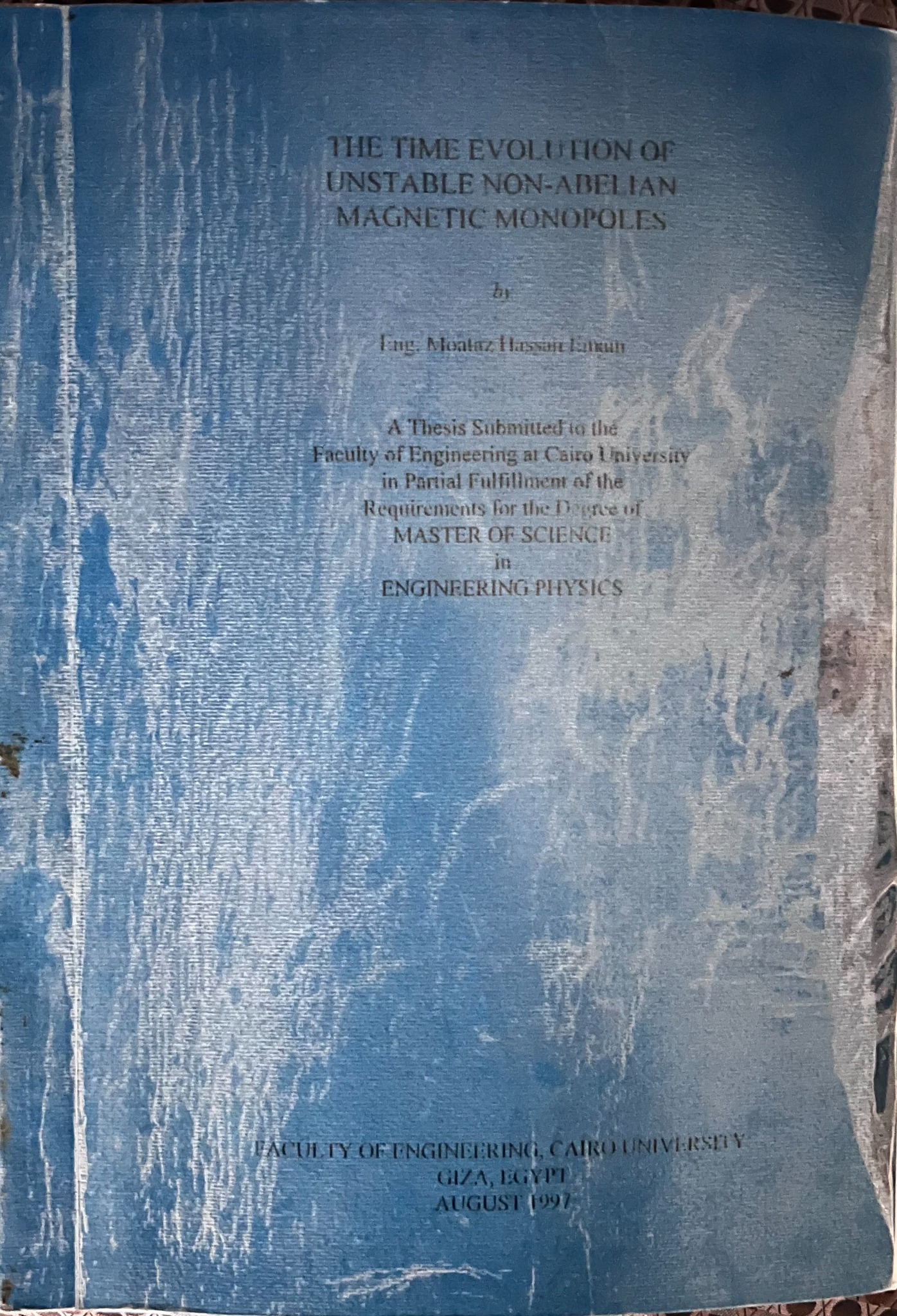}

\thispagestyle{empty}
\begingroup
\setlength{\parindent}{0pt}
\setlength{\parskip}{12pt}
\fontsize{12}{17}\selectfont
\vspace*{65pt}
{\centering\fontsize{17}{22}\selectfont\bfseries Note on the Digital Edition (2026)\par}
\vspace{24pt}
This document is a digital reconstruction of my Master's thesis submitted to the Faculty of Engineering, Cairo University, in August 1997.

The original manuscript, prepared using Microsoft Word, was previously available only in its printed form. In 2026, it was reconstructed in \LaTeX{} with the assistance of AI-based transcription and typesetting tools, using the original manuscript files and scanned pages as references.

Every effort has been made to preserve the original text, mathematical notation, figures, pagination, and general appearance. No scientific revisions have been intentionally introduced. The original errors and historical limitations have been retained.

This edition is made available for archival and historical purposes and should be read in the scientific context of its original date.

\vspace{18pt}
Moataz H. Emam\\
November 2026
\par
\endgroup
\clearpage

\archivalpage{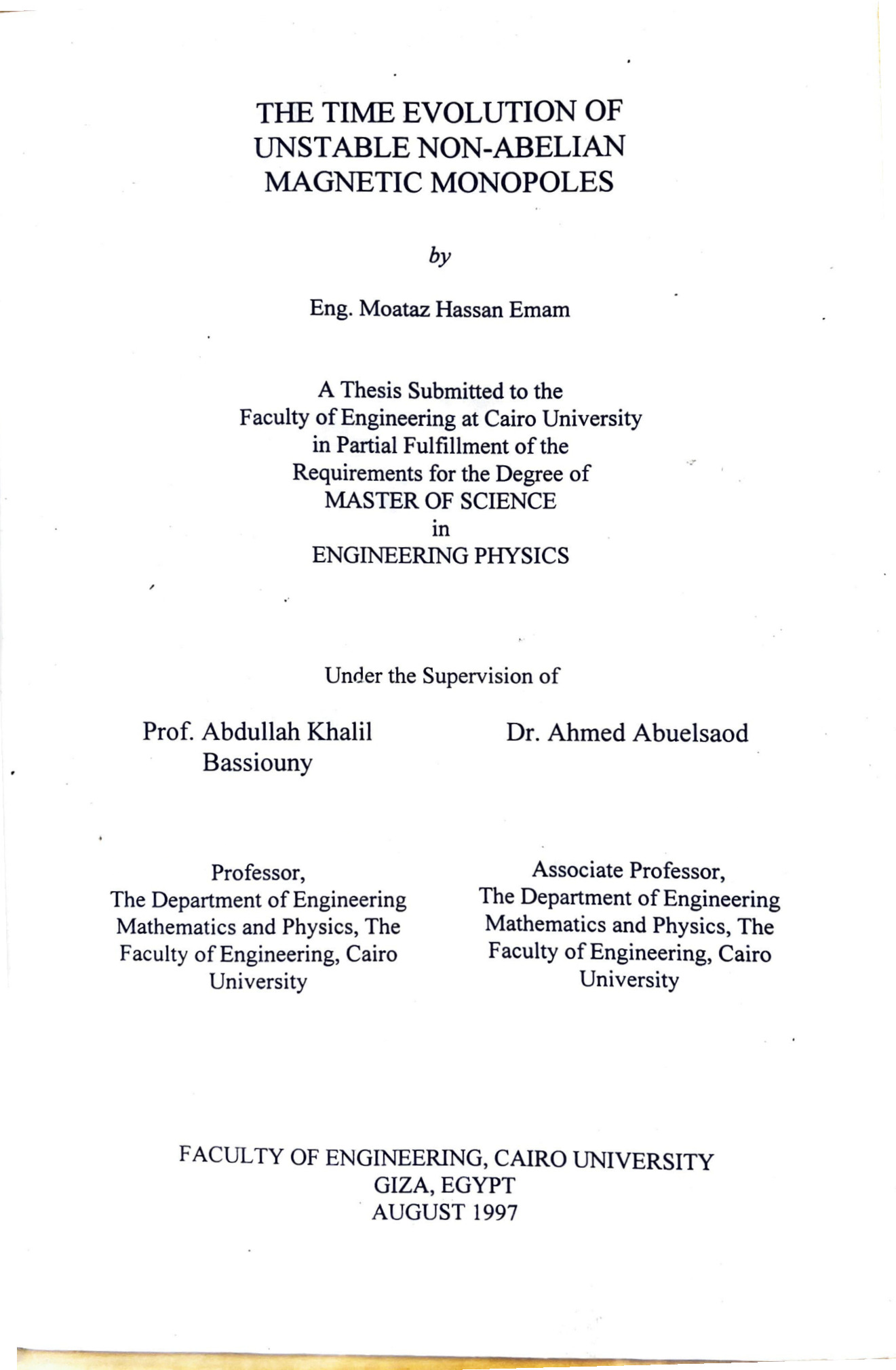}
\archivalpage{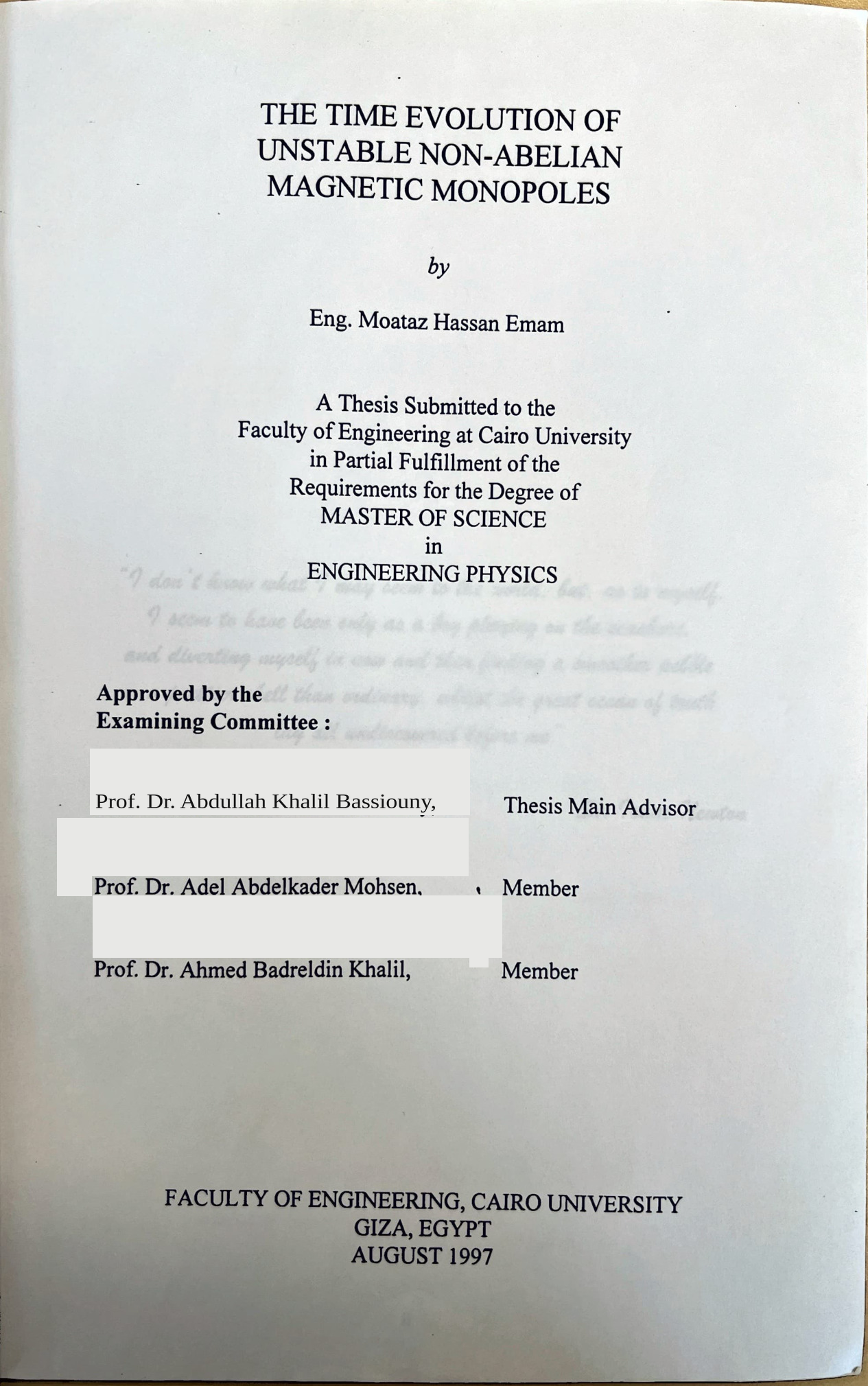}
\pagenumbering{roman}\setcounter{page}{2}\pagestyle{front}

\thispagestyle{front}
\vspace*{265pt}
{\centering\fontfamily{pzc}\fontseries{m}\fontshape{it}\fontsize{18}{23}\selectfont
``I don't know what I may seem to the world, but, as to myself,\\
I seem to have been only as a boy playing on the seashore,\\
and diverting myself in now and then finding a smoother pebble\\
or a prettier shell than ordinary, whilst the great ocean of truth\\
lay all undiscovered before me''\par}
\vspace{27pt}
{\raggedleft\fontfamily{pzc}\fontseries{m}\fontshape{it}\fontsize{17}{21}\selectfont Sir Isaac Newton\hspace{15mm}\par}
\clearpage

\thispagestyle{front}
\vspace*{164pt}
{\centering\sffamily\bfseries\itshape\fontsize{14}{18}\selectfont Dedication\par}
\vspace{54pt}
{\sffamily\bfseries\fontsize{12}{17}\selectfont
\hspace*{4mm}To my father\par\vspace{12pt}
\hspace*{34mm}Forever the Inspiration\par\vspace{22pt}
\hspace*{18mm}To my mother\par\vspace{12pt}
\hspace*{60mm}Forever the Love\par\vspace{22pt}
\hspace*{33mm}To my sister\par\vspace{12pt}
\hspace*{72mm}Forever Together\par\vspace{22pt}
\hspace*{45mm}To her\par\vspace{12pt}
\hspace*{87mm}Who is finally here \ldots\par}
\clearpage

\thispagestyle{front}
\vspace*{-5pt}
{\fontsize{14.7}{23.4}\selectfont\bfseries
\tocrow{\fontsize{21}{24}\selectfont Contents}{}
\vspace{8pt}
\tocrow{\fontsize{17}{20}\selectfont Notation}{\fontsize{17}{20}\selectfont vi}
\tocrow{\fontsize{17}{20}\selectfont Acknowledgment}{\fontsize{17}{20}\selectfont viii}
\tocrow{\fontsize{17}{20}\selectfont Abstract}{\fontsize{17}{20}\selectfont ix}
\vspace{5pt}
\tocrow{\fontsize{17}{20}\selectfont Chapter One}{\fontsize{17}{20}\selectfont 1}
\vspace{3pt}
\tocrow{\hspace*{19mm}\fontsize{17}{20}\selectfont\itshape The Story of Magnetic Monopoles}{}
\vspace{3pt}
\tocrow{\hspace*{9mm}1.1\quad Introduction}{3}
\tocrow{\hspace*{9mm}1.2\quad Dirac Monopoles}{4}
\tocrow{\hspace*{19mm}1.2.1\quad The Gauge Potential of Dirac Monopoles}{10}
\tocrow{\hspace*{19mm}1.2.2\quad An Electrically Charged Particle in a Monopole Field}{12}
\tocrow{\hspace*{9mm}1.3\quad 't Hooft-Polyakov Monopoles}{14}
\tocrow{\hspace*{9mm}1.4\quad The Bogomol'nyi-Prasad-Sommerfield Model}{17}
\tocrow{\hspace*{9mm}1.5\quad Classifying Magnetic Monopoles}{20}
\tocrow{\hspace*{19mm}1.5.1\quad The GNO Classification}{20}
\tocrow{\hspace*{19mm}1.5.2\quad The Lubkin Classification}{22}
\tocrow{\hspace*{9mm}1.6\quad Talking Topology}{24}
\tocrow{\hspace*{9mm}1.7\quad The Stability of Magnetic Monopoles}{28}
\tocrow{\hspace*{9mm}1.8\quad Recent Research}{32}
\tocrow{\hspace*{9mm}1.9\quad Magnetic Monopoles in Exotic Theories}{37}
\tocrow{\hspace*{9mm}1.10\quad Magnetic Monopoles in the Lab}{40}
\tocrow{\hspace*{9mm}1.11\quad Magnetic Monopoles in a Quantized Theory}{43}
\vspace{6pt}
\tocrow{\fontsize{17}{20}\selectfont Chapter Two}{\fontsize{17}{20}\selectfont 45}
\vspace{3pt}
\tocrow{\hspace*{19mm}\fontsize{17}{20}\selectfont\itshape The Spherical Ansatz}{}
\vspace{3pt}
\tocrow{\hspace*{9mm}2.1\quad Introduction}{47}
\tocrow{\hspace*{9mm}2.2\quad The Spherical Ansatz}{48}
\tocrow{\hspace*{9mm}2.3\quad Hamiltonian Formulation}{52}
\tocrow{\hspace*{9mm}2.4\quad Discretization of the System}{53}
}
\clearpage

\thispagestyle{front}\vspace*{-27pt}
{\fontsize{14.6}{25}\selectfont\bfseries
\tocrow{\fontsize{17}{20}\selectfont Chapter Three}{\fontsize{17}{20}\selectfont 57}
\vspace{3pt}
\tocrow{\hspace*{19mm}\fontsize{17}{20}\selectfont\itshape Formulation}{}
\vspace{3pt}
\tocrow{\hspace*{9mm}3.1\quad Introduction}{59}
\tocrow{\hspace*{9mm}3.2\quad The Importance of the Spherical Ansatz}{60}
\tocrow{\hspace*{9mm}3.3\quad The Monopole's Classical Stability}{60}
\tocrow{\hspace*{9mm}3.4\quad Talking Stability}{62}
\tocrow{\hspace*{9mm}3.5\quad The Lattice}{63}
\tocrow{\hspace*{9mm}3.6\quad The Initial State of the System}{66}
\tocrow{\hspace*{9mm}3.7\quad Adding a Perturbation}{68}
\vspace{8pt}
\tocrow{\fontsize{17}{20}\selectfont Chapter Four}{\fontsize{17}{20}\selectfont 71}
\vspace{3pt}
\tocrow{\hspace*{19mm}\fontsize{17}{20}\selectfont\itshape Time Evolution of the Monopole}{}
\vspace{3pt}
\tocrow{\hspace*{9mm}4.1\quad Introduction}{73}
\tocrow{\hspace*{9mm}4.2\quad The Parameters}{74}
\tocrow{\hspace*{9mm}4.3\quad The Plots}{75}
\tocrow{\hspace*{19mm}4.3.1\quad A Pure Magnetic Monopole}{75}
\tocrow{\hspace*{19mm}4.3.2\quad The Monopole under a Static Perturbation}{85}
\tocrow{\hspace*{19mm}4.3.3\quad The Monopole under a non-Static Perturbation}{95}
\tocrow{\hspace*{19mm}4.3.4\quad A Dyon}{105}
\tocrow{\hspace*{19mm}4.3.5\quad The Exact Euclidean Dyon}{129}
\tocrow{\hspace*{19mm}4.3.6\quad The Magnetic Monopole of Farhi \emph{et al} [214]}{139}
\vspace{8pt}
\tocrow{\fontsize{17}{20}\selectfont Conclusion}{\fontsize{17}{20}\selectfont 149}
\tocrow{\fontsize{17}{20}\selectfont References}{\fontsize{17}{20}\selectfont 153}
}
\clearpage

\thispagestyle{front}\vspace*{49pt}
{\bfseries\fontsize{19}{22}\selectfont Notation\par}\vspace{12pt}
{\bfseries\fontsize{14}{17}\selectfont\hspace*{10mm}Latin\par}\vspace{51pt}
{\fontsize{12.3}{14.5}\selectfont\bfseries
\hspace*{10mm}\begin{tabular}{@{}p{45mm}p{97mm}@{}}
\noterow{$\mathbf A$}{Gauge potential vector}
\noterow{$a$}{Terms in the spherical ansatz}
\noterow{$\mathbf B$}{Magnetic field vector}
\noterow{$c$}{The speed of light \emph{in vacuo}}
\noterow{$D$}{Covariant derivative}
\noterow{$\mathbf d$}{Position vector}
\noterow{$\mathbf E$}{Electric field vector}
\noterow{$E,\,\mathcal E$}{Energy}
\noterow{$e$}{The electron's electric charge}
\noterow{$F$}{Field strength}
\noterow{$f$}{$1+1$ field strength}
\noterow{$g$}{The monopole's magnetic charge}
\noterow{$H,\,\mathcal H$}{The Hamiltonian density}
\noterow{$h$}{Planck's constant}
\noterow{$i$}{Square root of $-1$}
\noterow{$j$}{Quantized orbital angular momentum}
\noterow{$\mathbf j$}{Electric current vector}
\noterow{$K$}{Generator of the special conformal transformations}
\noterow{$\mathcal L$}{Lagrangian density}
\noterow{$\ell$}{Quantized total angular momentum}
\noterow{$\mathbf M$}{Orbital angular momentum vector}
\noterow{$m$}{Mass}
\noterow{$n$}{Winding number, discretization integer}
\noterow{$\mathbf P$}{The Poynting vector}
\noterow{$p$}{Momentum}
\noterow{$r$}{Radial distance}
\noterow{$\mathbf r$}{Radial vector}
\noterow{$\mathbf S$}{Surface, Spin operator}
\noterow{$S$}{Action}
\noterow{$T$}{Time reversal operator}
\noterow{$t$}{Time}
\noterow{$U$}{Gauge function}
\noterow{$u$}{Topological charge}
\noterow{$x$}{Coordinate}
\noterow{$z$}{Hyperboloid surface coordinates}
\noterow{$Z$}{A radial function}
\end{tabular}\par}
\clearpage

\thispagestyle{front}\enlargethispage{45pt}\vspace*{10pt}
{\bfseries\fontsize{14}{17}\selectfont Greek\par}\vspace{29pt}
{\fontsize{12.2}{15.4}\selectfont\bfseries
\hspace*{0mm}\begin{tabular}{@{}p{43mm}p{91mm}@{}}
\noterow{$\alpha$}{Wave phase, Term in the spherical ansatz,\newline A lattice parameter}
\noterow{$\beta$}{Term in the spherical ansatz, A lattice parameter}
\noterow{$\chi$}{$1+1$ scalar field}
\noterow{$\Delta$}{A finite small change}
\noterow{$\delta$}{An infinitesimal change}
\noterow{$\epsilon$}{Levi-Civita symbol}
\noterow{$\Phi$}{Magnetic flux}
\noterow{$\varphi$}{Angle, Higgs field}
\noterow{$\Lambda$}{Eigenvalue of an operator}
\noterow{$\lambda$}{Approximation parameter of the lattice}
\noterow{$\mu,\nu$}{Covariant indices}
\noterow{$\theta$}{Angle}
\noterow{$\sigma$}{Pauli matrices}
\noterow{$\rho$}{Charge density, $1+1$ scalar field magnitude}
\noterow{$\omega$}{Isorotation function}
\noterow{$\psi$}{Wave function}
\end{tabular}\par}
\vspace{34pt}
{\bfseries\fontsize{14}{17}\selectfont Mathematical\par}\vspace{23pt}
{\fontsize{11.8}{16}\selectfont\bfseries
\hspace*{0mm}\begin{tabular}{@{}p{43mm}p{91mm}@{}}
\noterow{$\nabla$}{The nabla or del symbol}
\noterow{\emph{div}}{Divergence of a vector}
\noterow{\emph{curl}}{Curl or rotation of a vector}
\noterow{$\partial$}{Partial derivative}
\noterow{$\mathrm{tr}\,A$}{Trace of the matrix $A$}
\noterow{exp}{Exponential $\equiv e^x$}
\noterow{$\reducedh$}{Planck's constant divided by $2\pi$}
\noterow{$\rightarrow$}{Goes to}
\noterow{$\int,\oint$}{Integration, Contour integration}
\noterow{$\mathbf a\times\mathbf b$}{Vector cross multiplication $\equiv ab\cos(\theta)$}
\noterow{$\hat{\boldsymbol x}$}{The unit vector `hat' symbol}
\noterow{$|x|$}{Absolute value of $x$}
\noterow{$\propto$}{Directly proportional to}
\noterow{$\pm\;\mathrel{\ooalign{$\leq$\cr$\geq$\cr}}$}{Plus or minus, smaller than or equal, larger or equal}
\noterow{$|vac\rangle$}{Vacuum state}
\noterow{$\langle H\rangle$}{Expectation value of the operator $H$}
\noterow{$\mathrm{Re}(Z),\mathrm{Im}(Z)$}{Real and imaginary parts of the complex number $Z$}
\noterow{$\sum$}{Summation symbol}
\end{tabular}\par}
\clearpage

\thispagestyle{front}\vspace*{160pt}
{\centering\sffamily\bfseries\itshape\fontsize{17.28}{19}\selectfont Acknowledgment\par}
\vspace{36pt}
{\centering\sffamily\bfseries\fontsize{12.4}{17}\selectfont
I wish to sincerely acknowledge the invaluable assistance\\[6pt]
of my distinguished teachers:\\[6pt]
Professor Abdullah Khalil Bassiouny\\[6pt]
whose support and interest in my career\\[6pt]
has rendered me eternally in his debt,\\[6pt]
and notably,\\[6pt]
Doctor Ahmed Abuelsaood\\[6pt]
from whose vast knowledge I have freely amassed\\[6pt]
in endless hours of enjoyable discussion\par}
\vspace{35pt}
{\centering\sffamily\bfseries\itshape
Thank you for all the years yet to come \ldots\par}
\clearpage

\thispagestyle{front}\vspace*{68pt}
{\centering\bfseries\fontsize{20}{24}\selectfont Abstract\par}\vspace{46pt}
{\fontsize{13.6}{21.4}\selectfont\bfseries
\leftskip=-16pt\rightskip=16pt\setlength{\parindent}{12pt}
We discuss the time evolution of unstable magnetic monopoles and/or dyons arising in classical non-Abelian gauge theory. It is usually assumed in the literature that unstable monopole/dyon configurations decay via the emission of non-Abelian radiation (gluons). However, one feels a little uneasy about the idea that magnetic charge, which takes discrete values in the quantum theory, could be continuously radiated away. Another possibility is that the monopole/dyon might break down into consecutively more stable configurations. We propose, by way of non-perturbative numerical computation of the field equations, that neither mode is true. The unstable magnetic monopole and/or dyon evolves in time by expanding in volume. It starts in the form of a core having monopole/dyon properties in the far field region, then a bubble of vacuum forms inside and expands in volume in the radial direction indefinitely.

\vspace{20pt}
The monopole/dyon solution is formulated using the spherical ansatz for the Yang-Mills theory. Due to rotational invariance, the action is `reduced' from its original $3+1$ form into a $1+1$ analogue, from which we develop the Hamiltonian and deduce the canonical equations. These are discretized and used to develop the plots showing the time evolution of the monopole/dyon, hence proving our proposition. Several cases of initial states are considered under different conditions. A special case proposed by earlier research is included and investigated.\par}
\clearpage

\thispagestyle{frontabstract}\vspace*{54pt}
{\fontsize{12.2}{21.5}\selectfont\bfseries
\noindent The following is a brief summary of the chapters of this thesis:\par\vspace{15pt}
\begin{tabular}{@{}p{31mm}@{\hspace{4mm}:\hspace{5mm}}p{96mm}@{}}
Chapter One & Gives a review of the most important developments of monopole theory dating from the end of the nineteenth century to the present. \\[12pt]
Chapter Two & Introduces the spherical ansatz as proposed in earlier research. Different forms of the equations of motion are discussed. \\[12pt]
Chapter Three & Constitutes our work on the stability of the monopole solutions. The formulation of the numerical analysis is carried through. \\[12pt]
Chapter Four & The results are displayed and explained. \\[12pt]
Conclusion & The results are interpreted and a conclusion about the way the monopole/dyon evolves with time is reached.
\end{tabular}\par}
\clearpage

\chapterdivider{1}{The Story of Magnetic\\ Monopoles}

\pagenumbering{arabic}\setcounter{page}{3}
\fontsize{16}{19.4}\selectfont
\pagestyle{thesis}\thispagestyle{front}
\renewcommand{\runningchapter}{Chapter One : The Story of Magnetic Monopoles}
\vspace*{58pt}{\noindent\hspace*{-19pt}\fontsize{21}{25}\selectfont\mdseries Chapter 1\par}\vspace{28pt}
{\noindent\hspace*{-19pt}\fontsize{20}{24}\selectfont\mdseries\itshape The Story of Magnetic Monopoles\par}\vspace{46pt}

\section*{\hspace*{-19pt}1.1 Introduction}
\vspace{10pt}

{\fontsize{12.5}{21.5}\selectfont\bfseries\leftskip=-19pt\rightskip=19pt
In this chapter, I will present a general overview of the development of magnetic monopole theory. In doing a literature review of the subject, I have chosen to classify it in the form of topics, rather than according to strict chronological order. Thus, point-like monopoles, also known as Dirac monopoles, are discussed first, followed by monopoles arising in non-Abelian gauge theories. Topological considerations are given next, and the concept of the stability of monopoles is discussed, followed by a short discussion of monopoles in other theories. A section on recent research gives examples of conjectures that are still under debate. Next, a comment is given on the experimental search of magnetic monopoles. Finally, we discuss the place of monopoles in a quantized theory. This chapter should convince the reader of the importance that present day physicists attribute to magnetic monopoles.

\vspace{6pt}
Concerning notational convention in this chapter, let me note that I will be freely changing from ordinary vector analysis to four-dimensional analysis in Minkowski space. In the first, I will be using a three dimensional metric with the signature (\(\text{+++}\)). In the second, the four dimensional Minkowski space metric with the signature (\(\text{+---}\)) is employed. Latin indices from the beginning of the alphabet run from 1 to 3 and signify isospace co-ordinates. Latin indices from the middle of the alphabet also run from 1 to 3 and denote real space co-ordinates. Greek indices, as usual, run from 0 to 3 and represent four dimensional space-time. Other notational conventions will be established as they are needed.\par}
\clearpage
\begingroup
\pagestyle{chapterone}
\dimen0=\oddsidemargin\oddsidemargin=\evensidemargin\evensidemargin=\dimen0
\addtolength{\footskip}{20pt}
\makeatletter
\renewcommand\section{\@startsection{section}{1}{0pt}{11pt}{4pt}{\normalfont\bfseries\fontsize{15}{18}\selectfont}}
\renewcommand\subsection{\@startsection{subsection}{2}{0pt}{10pt}{4pt}{\normalfont\bfseries\fontsize{14}{17}\selectfont}}
\makeatother
\fontsize{12.5}{21.0}\selectfont\bfseries
\setlength{\parindent}{22pt}
\setlength{\parskip}{6pt}
\setlength{\abovedisplayskip}{11pt}
\setlength{\belowdisplayskip}{11pt}
\setlength{\abovedisplayshortskip}{7pt}
\setlength{\belowdisplayshortskip}{8pt}
\raggedbottom
\section*{1.2 Dirac Monopoles}

Once, when addressing a group of students, Dirac stressed the point that all physicists should occupy themselves with the \emph{beauty} of the equations as one of the criteria of their validity. Throughout his magnificent career, Dirac was known for his preoccupation with the abstract \emph{prettiness} of physical formulae. It was, perhaps, this obsession that led him to discuss the so-called \emph{asymmetry} problem of Maxwell's Electrodynamic field equations. Dirac must have felt that making the equations more symmetric would induce further beauty onto them. The asymmetry lay in the fact that the equations stated, quite bluntly, that `\emph{Thou shalt not speak of magnetic monopoles}~', which manifested itself as equation (a) of the Maxwell Equations\footnote{Using the Heaviside-Lorentz rationalized units.}:

\begin{equation}\tag{1.1}
\begin{array}{@{}ll@{\qquad}l@{}}
a)& \operatorname{\mathit{div}}\mathbf B=0 & b)\quad\operatorname{\mathit{curl}}\mathbf E+\dfrac{\partial\mathbf B}{\partial t}=0\\[6pt]
c)& \operatorname{\mathit{div}}\mathbf E=\rho & d)\quad\operatorname{\mathit{curl}}\mathbf B-\dfrac{\partial\mathbf E}{\partial t}=\mathbf j,
\end{array}
\end{equation}

\noindent while, of course, electric monopoles were there both in theory - equation (c) - and in nature; as electrons and other charged `point' particles. In investigating this property, Dirac ventured (as an abstract exercise in beauty, I imagine) to \emph{symmetrize} the equations by introducing magnetic monopoles such that they could be written as follows {[}1,2{]}:

\begin{equation}\tag{1.2}
\begin{array}{@{}ll@{\qquad}l@{}}
a)& \operatorname{\mathit{div}}\mathbf B=\rho_m & b)\quad\operatorname{\mathit{curl}}\mathbf E+\dfrac{\partial\mathbf B}{\partial t}=-\mathbf j_m\\[6pt]
c)& \operatorname{\mathit{div}}\mathbf E=\rho & d)\quad\operatorname{\mathit{curl}}\mathbf B-\dfrac{\partial\mathbf E}{\partial t}=\mathbf j,
\end{array}
\end{equation}

\noindent where, obviously, the suffix \emph{m} stands for `magnetic'. Thus the magnetic field is\linebreak{} treated symmetrically with the electric in the field equations, along with a complementary continuity equation. We see here the origin of the fact that magnetic charges are odd under parity, manifested in the difference in signs between equations (1.2-b) and (1.2-d). According to {[}3{]}, it was actually Heaviside who first published
\par\clearpage\noindent equations (1.2) as a convenient way of describing another subject entirely {[}4{]}. He did not really believe in magnetic charges, however, and called them `fictitious'. Following Heaviside, Poincar\'{e} discussed some mathematical aspects of equations (1.2) {[}5{]}, again without realizing the physical feasibility of magnetic monopoles. Dirac, on the other hand, was the first to actually propose monopoles as a real possibility, and introduced (1.2) as the basis of a new concept. Thus, the credit goes to Dirac for founding monopole theory.

The magnetic field configuration that results from (1.2) can be derived in the form of a Coulomb-like law that may be written {[}6{]}:

\begin{equation}\tag{1.3}
\mathbf B=\frac{g}{r^2}\hat{\mathbf r}=-g\boldsymbol\nabla\!\left(\frac{1}{r}\right),
\end{equation}

\noindent which is, obviously, radial and point-like, i.e with a singularity at \(r = 0\), and \(g\) is the magnetic charge. The magnetic flux resulting from this monopole is

\begin{equation}\tag{1.4}
\Phi=4\pi r^2B=4\pi g.
\end{equation}

Now consider an electrically charged particle in the field of this monopole. Its quantum mechanical wave function in the free state is

\begin{equation}\tag{1.5}
\psi=|\psi|\exp\!\left[\frac{i}{\reducedh}\left(\mathbf p\cdot\mathbf r-Et\right)\right].
\end{equation}

In the presence of an electromagnetic field, we make the familiar substitution \(\mathbf p\longrightarrow\mathbf p-\frac{e}{c}\mathbf A\), resulting, for a constant \(\mathbf A\), in

\begin{equation}\tag{1.6}
\psi\longrightarrow\psi\exp\!\left(-\frac{ie}{\reducedh c}\mathbf A\cdot\mathbf r\right).
\end{equation}

In other words, the wave's phase \emph{\ensuremath{\alpha}} changes by

\begin{equation}\tag{1.7}
\alpha\longrightarrow\alpha-\frac{e}{\reducedh c}\mathbf A\cdot\mathbf r.
\end{equation}

\clearpage

Now, if we consider a closed path at fixed \emph{r} and \(\theta\) around the monopole, with \(\varphi\) ranging from 0 to \(2\pi\), and assuming a variable \(\mathbf A\), the \emph{total} change of phase is

\begin{equation}\tag{1.8}
\begin{aligned}[b]
\Delta\alpha&=\frac{e}{\reducedh c}\oint\mathbf A\cdot d\mathbf l\\[15pt]
&=\frac{e}{\reducedh c}\int\operatorname{\mathit{curl}}\mathbf A\cdot d\mathbf S\\[15pt]
&=\frac{e}{\reducedh c}\int\mathbf B\cdot d\mathbf S\\[15pt]
&=\frac{e}{\reducedh c}\Phi(r,\theta),
\end{aligned}
\end{equation}

\noindent where \(\Phi(r,\theta)\) is the flux through the `cap' defined by particular values of \emph{r} and \(\theta\). Variation in \(\theta\) results in a change of flux. As \(\theta\rightarrow0\), the loop shrinks to a point and the flux approaches zero. As the loop is lowered over the sphere (\(\theta\rightarrow\pi\) ), the flux should approach the value (1.4). However, what happens is that the loop again shrinks to a point so that the requirement that \(\Phi\) is finite entails, from (1.8), that \textbf{A} is singular at \(\theta=\pi\). Since, by varying \emph{r}, this condition is valid for \emph{all} possible radii, it follows that \textbf{A} is singular along a \emph{line} starting at \emph{r} = 0, and reaching infinity. This line is known as the \emph{Dirac string}. It is clear that in the above argument, the string lies along the negative \emph{z} axis, but it may be chosen to coincide with any arbitrary direction, as we shall see, and it need not be straight, but must, however, be continuous.

Now, if we insist that \textbf{B} is derivable from \textbf{A} in the familiar fashion, then it follows that we can imagine that the Dirac monopole looks like a point, out of which (or into which, depending on whether it is a north- or a south-poled monopole) emanates lines of magnetic flux. Tracing those lines, we find that they are actually coming out of (or going into) the string. The string either goes on to infinity, or has an end that is attached to another monopole of \emph{opposite} polarity. It is like having a common household north-south magnet with its mid-section reduced to zero thickness. From this point of view, the Maxwell equations may be regarded as having not been really symmetrized after all.

\clearpage
The singularity in \textbf{A} gives rise to the so-called \emph{Dirac veto} - that the wave function (1.6) is required to vanish along the string. This can be explained by observing that the string has zero radius, but, with lines of magnetic flux passing through it, it would have an infinite amount of energy per unit length. Thus, Dirac had to proclaim the string unobservable and prohibit any charged particle from coming into contact with it, hence the veto. Note that the last sentence contains a contradiction; why would approach to a region of space (the string) be prohibited if that region is unobservable anyway? This is but one of the problems the string concept introduces.

Another problem that arose from the string singularity was that the theory lost explicit Poincar\'{e} invariance, because it featured a preferred direction, the direction of the string. Yet, the work of Brandt, Neri and Zwanziger {[}7,8{]} demonstrated that the gauge-invariant Green's functions in the theory are in fact Poincar\'{e} invariant, albeit not explicitly so.

By referring to (1.8), there is no necessity that as \(\theta\rightarrow\pi\), \(\Delta\alpha\rightarrow0\). We must, however, have \(\Delta\alpha=2\pi n\) in order for \(\psi\) to be single-valued. From (1.4) and (1.8) we then have\footnote{I will assume natural units from now on, i.e \(\reducedh=c=1\).}

\begin{equation}\tag{1.9}
eg=\frac{n}{2}\qquad\qquad n=1,2,\ldots.
\end{equation}

This is the \emph{Dirac quantization condition}. Its importance comes from the fact that it explains the \emph{apparent} quantization of electric charge. It is often mentioned in the literature that if at least one Dirac monopole existed in nature, then all electric charges should carry integer multiples of the same value \emph{e}, as is, of course, actually observed. The quantization condition can be traced from the requirement that the string must be unobservable. It has been shown {[}9,10{]} that the converse is also true; starting from the quantization condition, the conclusion is reached that an unobservable string must be introduced.

\clearpage

\fontsize{13}{21.6}\selectfont
\noindent\makebox[\linewidth][r]{\includegraphics[width=.79\linewidth]{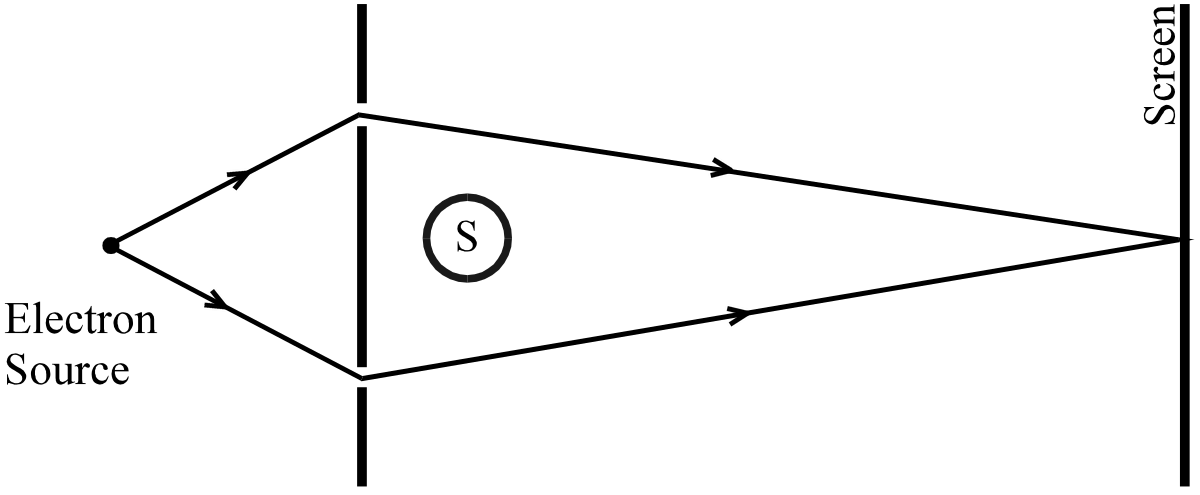}}\par\vspace{4pt}

\noindent\hspace{18pt}\textbf{Fig. 1.1}\quad\parbox[t]{.79\linewidth}{The Bohm-Aharonov Experiment. A solenoid (S) is placed next to a double slit. The passage of electron beams in the vicinity of the solenoid can be seen to change interference patterns.}\par\vspace{17pt}

An interesting way of physically explaining the above derivation of the Dirac condition, which I have found especially enlightening, can be demonstrated by considering the following \emph{gedanken} experiment {[}11{]}: Imagine that we wish to trick a gullible experimenter into believing that he has discovered a Dirac monopole. We get a \emph{very} long, \emph{extremely} thin solenoid and place one end of it in the experimenter's laboratory, and turn on a current at the other end. The experimenter observes a magnetic flux emanating from a point, and thinks he has discovered a Dirac monopole. The only way for the experimenter to realize that it is not a genuine monopole is to perform a Bohm-Aharonov experiment {[}12{]} on it. By placing the `monopole' next to a double slit and passing charged particles through (Fig. 1.1), he can observe a shift in the interference patterns of the diffracted beams that would enable him to show that the quantum mechanical probability density of the passage of the beam changes from \(\left|\psi_{1}+\psi_{2}\right|^{2}\) to \(\left|\psi_{1}+e^{ie\Phi}\psi_{2}\right|^{2}\); where the suffixes 1 and 2 refer to the two slits. He is thus able to detect the solenoid. That is, \emph{unless the value of} \(eg\) \emph{conforms with} (1.9). Indeed, the solenoid is totally \emph{indistinguishable} from a true monopole if and only if the relation between \emph{e} and \emph{g} is \emph{exactly} the Dirac Quantization Condition.

Much later (38 years later in fact), Schwinger, in developing a theory of a particle emanating both electric and magnetic fields which he called a \emph{dyon} {[}13{]}, derived the following relationship:

\par\clearpage 
\fontsize{12.5}{21.0}\selectfont\setlength{\parskip}{6pt}\setlength{\abovedisplayskip}{11pt}\setlength{\belowdisplayskip}{11pt}\setlength{\abovedisplayshortskip}{5pt}\setlength{\belowdisplayshortskip}{5pt}
\vspace*{-14pt}
\begin{equation}\tag{1.10}
e_1g_2-e_2g_1=n\qquad\qquad n=1,2,\ldots
\end{equation}

\noindent for a system of two dyons carrying the electric charges \(e_{1}\) and \(e_{2}\), and the magnetic charges \(g_{1}\), and \(g_{2}\) respectively. Equation (1.10) could be called \emph{Schwinger's quantization condition}, and it states that a point monopole would have \emph{twice} the magnetic charge that Dirac's condition leads to. For some time, Schwinger's condition lay in competition with Dirac's. Nowadays, however, physicists believe that Dirac's condition is the correct one. Schwinger himself admitted that he does not believe in his own condition anymore.

It may be worth noting at this point, for the sake of completeness, that Schwinger's theory was originally proposed as a model for quarks, but with the rise and success of quantum chromodynamics, Schwinger's formulation dwindled away, to be only remembered because of {[}the historical significance of{]} equation (1.10). Later, however, his ideas were reintroduced as a model for the possible constituent particles of \emph{both} quarks and leptons; dubbed \emph{preons} {[}14,15{]}.

Four years after Dirac published his monopole theory, Saha suggested another way of arriving at the quantization condition {[}16,17{]}. He described a system of two particles, one electrically charged and the other a magnetic monopole, separated by a vector distance \textbf{d}. By forming the Poynting vector;

\begin{equation}\tag{1.11}
\mathbf P=\frac{1}{4\pi}\,\mathbf E\times\mathbf B
\end{equation}

\noindent which carries electromagnetic momentum, this results in an angular momentum\linebreak{} along \textbf{d}, having the form

\begin{equation}\tag{1.12}
\mathbf L=\mathbf M+eg\,\hat{\mathbf d}=\mathbf r\times(\mathbf p-e\mathbf A)+n\hat{\mathbf d}.
\end{equation}

The integral of this angular momentum over all space has a magnitude independent of \textbf{d}. By quantizing the angular momentum in units of \(\reducedh/2\) one immediately gets the Dirac quantization condition. Quantizing it in values of \(\reducedh\) leads to Schwinger's. More about the angular momentum of such a system later.

\par\clearpage 
\fontsize{12.5}{21.0}\selectfont\setlength{\parskip}{6pt}\setlength{\abovedisplayskip}{11pt}\setlength{\belowdisplayskip}{11pt}\setlength{\abovedisplayshortskip}{5pt}\setlength{\belowdisplayshortskip}{5pt}
Now, let us discuss an interesting feature of equations (1.2) known as \emph{duality invariance} {[}18{]}. By inducing a duality rotation on both the fields and the sources;

\begin{equation}\tag{1.13}
\begin{aligned}
\mathbf E&\longrightarrow\mathbf E\cos\alpha+\mathbf B\sin\alpha,&
\mathbf B&\longrightarrow-\mathbf E\sin\alpha+\mathbf B\cos\alpha,\\[4pt]
\rho&\longrightarrow\rho\cos\alpha+\rho_m\sin\alpha,&
\rho_m&\longrightarrow-\rho\sin\alpha+\rho_m\cos\alpha,\\[4pt]
\mathbf j&\longrightarrow\mathbf j\cos\alpha+\mathbf j_m\sin\alpha,&
\mathbf j_m&\longrightarrow-\mathbf j_m\sin\alpha+\mathbf j_m\cos\alpha,
\end{aligned}
\end{equation}

\noindent and by simple substitution, it can be easily seen that the equations are invariant\linebreak{} under these rotations. In which case, it is conventional to use the term \emph{duality} \emph{vector} to\linebreak{} denote (\(\mathbf E,\mathbf B\)) and (\(\rho,\mathbf j\)). In fact, \(e\) and \(g\) also form a duality vector. The duality invariance\linebreak{} indicates that if all particles have the same ratio of electric to magnetic charge, then it\linebreak{} follows that we can always make a duality transformation such that \(\rho_{m} = 0\) and \(\mathbf j_{m} = 0\),\linebreak{} taking us back to the Maxwell Equations (1.1).

\subsection*{1.2.1 The Gauge Potential of Dirac Monopoles}

In equation (1.6) we introduced the variable \textbf{A} as the vector potential of the field created by a Dirac monopole, but what is the form of this potential, and how will the presence of the Dirac string affect its formulation? Dirac asserted that if we require the string to be along the negative \emph{z} axis, then \textbf{A} would have the form

\begin{equation}\tag{1.14}
\mathbf A=A_{\varphi}\,\hat{\boldsymbol\varphi}
\end{equation}

\noindent as

\begin{equation}\tag{1.15}
A_{\varphi}=\frac{g}{r}\frac{1-\cos\theta}{\sin\theta},
\end{equation}

\noindent with vanishing values for both the \emph{r} and \(\theta\) components. To have the string on the\linebreak{} positive z axis entails

\begin{equation}\tag{1.16}
A_{\varphi}=-\frac{g}{r}\frac{1+\cos\theta}{\sin\theta}.
\end{equation}

\par\clearpage 
\fontsize{12.5}{21.0}\selectfont\setlength{\parskip}{6pt}\setlength{\abovedisplayskip}{11pt}\setlength{\belowdisplayskip}{11pt}\setlength{\abovedisplayshortskip}{5pt}\setlength{\belowdisplayshortskip}{5pt}
The string singularity in \textbf{A} is clearly manifest in these equations, but, as can be inferred from the discussion in the last section, it is considered unphysical, since the only real singularity in \textbf{A} is the one actually at the origin. So, in order to avoid having to introduce the string, an approach known as the \emph{Two Patch} method was devised {[}19{]}. It divides the space around the monopole into two regions, one covering all of space except the negative \emph{z} axis, and the other covering all of space except the positive \emph{z} axis, with an overlapping zone somewhere in the middle. In each region, \textbf{A} is defined differently;

\begin{equation}\tag{1.17}
\hspace*{-18pt}A_r^S=A_\theta^S=0,\qquad A_\varphi^S=-\frac{g}{r}\frac{1+\cos\theta}{\sin\theta},\hspace*{18pt}
\end{equation}
\begin{equation}\tag{1.18}
\hspace*{-18pt}A_r^N=A_\theta^N=0,\qquad A_\varphi^N=\frac{g}{r}\frac{1-\cos\theta}{\sin\theta},\hspace*{18pt}
\end{equation}

\noindent where \emph{S} and \emph{N} stand for the southern and northern regions respectively. Obviously,\linebreak{} \(\mathbf A^{S}\) and \(\mathbf A^{N}\) are both finite \emph{within their respective domains}. In the overlap zone, they are not the same, but are connected by a gauge transformation;

\begin{equation}\tag{1.19}
\hspace*{-18pt}A_\varphi^S=A_\varphi^N-\frac{2g}{r\sin\theta}=A_\varphi^N-\frac{i}{e}S\nabla_\varphi S^{-1},\hspace*{18pt}
\end{equation}

\noindent with

\begin{equation}\tag{1.20}
\hspace*{-25pt}S=\exp(2ige\varphi).\hspace*{25pt}
\end{equation}

If we require that \emph{S} be single-valued, this leads directly to (Surprise!) Dirac's quantization condition. By calculating the total flux of the field over all space, it can be readily shown that (1.17) and (1.18) do indeed represent a magnetic monopole. No strings, no vetoes, no fuss.

In {[}20{]} it was proposed that the use of two distinct potentials would also avoid strings. In four-vector notation, one can write, for the original unsymmetric Maxwell equations:

\begin{equation}\tag{1.21}
\hspace*{-25pt}F_{\mu\nu}=\partial_\mu A_\nu-\partial_\nu A_\mu,\hspace*{25pt}
\end{equation}

\par\clearpage 
\fontsize{12.5}{21.0}\selectfont\setlength{\parskip}{6pt}\setlength{\abovedisplayskip}{11pt}\setlength{\belowdisplayskip}{11pt}\setlength{\abovedisplayshortskip}{5pt}\setlength{\belowdisplayshortskip}{5pt}
\noindent then by adding a new four-potential \(M_{\mu}\), the electromagnetic field tensor is redefined

\begin{equation}\tag{1.22}
F_{\mu\nu}=\partial_\mu A_\nu-\partial_\nu A_\mu+\varepsilon_{\mu\nu\alpha\beta}\partial^\alpha M^\beta,
\end{equation}

\noindent with \(\varepsilon_{\mu\nu\alpha\beta}\) being, obviously, the Levi-Civita totally antisymmetric tensor. It has been shown {[}21{]} that (1.22) is equivalent to

\begin{equation}\tag{1.23}
\mathbf E=-\vec\nabla A_0-\frac{\partial\mathbf A}{\partial t}-\vec\nabla\times\mathbf M,
\end{equation}

\noindent and \begin{equation}\tag{1.24}
\mathbf B=-\vec\nabla M_0-\frac{\partial\mathbf M}{\partial t}+\vec\nabla\times\mathbf A.
\end{equation}

The two potential approach has a disadvantage, however. It has been claimed {[}22,23,24{]} that, except under certain special conditions, there is no single Lagrangian from which one can derive equations (1.2). This problem also extends to the quantized field theory. In other words, the Dirac-Maxwell equations are not derivable from a Lagrangian {[}25{]}. Recently, however, much research was done on refuting this claim {[}26{]}. An effective Lagrangian of QED coupled to dyons was proposed {[}27{]}. The resulting generalization of the Euler-Heisenberg Lagrangian contains non-linear P and T noninvariant, but C invariant (see section 1.6), terms corresponding to virtual pair creation of dyons.

Also, the Leinard-Weichart potential has been generalized to include magnetic monopoles {[}28{]}, that is, a form of retarded potentials was proposed as a solution of the new Maxwell-Dirac equations (1.2).

\subsection*{1.2.2 An Electrically Charged Particle in a Monopole Field}

In considering the motion of a classical electric charge in the field of a monopole, the problem was found to be completely solvable {[}29{]}, and its solvability is linked to the symmetry groups under which the system turns out to be invariant {[}30{]}.

\par\clearpage 
\fontsize{12.5}{21.0}\selectfont\setlength{\parskip}{6pt}\setlength{\abovedisplayskip}{10pt}\setlength{\belowdisplayskip}{10pt}\setlength{\abovedisplayshortskip}{5pt}\setlength{\belowdisplayshortskip}{5pt}
Firstly, rotational invariance insures the conservation of the total angular momentum (1.12). Another conserved quantity is the Hamiltonian, that turns out to coincide with the kinetic energy;

\begin{equation}\tag{1.25}
H=\frac{(\mathbf p-e\mathbf A)^2}{2m}=\frac12m\dot{\mathbf r}^{\,2}.
\end{equation}

There also exists a conserved generator of time dilatations:

\begin{equation}\tag{1.26}
D=tH-\frac14m\bigl(\mathbf r\cdot\dot{\mathbf r}+\dot{\mathbf r}\cdot\mathbf r\bigr),
\end{equation}

\noindent and a conserved generator of the special conformal transformations:

\begin{equation}\tag{1.27}
K=-t^2H+2tD+\frac12mr^2.
\end{equation}

The quantum commutation relations of these operators are

\begin{equation}\tag{1.28}
\begin{aligned}
\relax[H,D]&=iH\\
[D,K]&=iK\\
[H,K]&=2iD.
\end{aligned}
\end{equation}

The use of the above properties in solving the problem of particles in the field of a monopole is explained in detail in {[}11,29{]}. Furthermore, calculations of the eigenfunctions of the total angular momentum of the problem were demonstrated in many sources {[}31{]}. The final conclusions may be summarized in the following:

\begin{quote}
1) The effects of the presence of a monopole are surprisingly simple. It merely slightly changes the centrifugal potential in the radial Schr\"{o}dinger equation. If we can solve the equation for a given central potential without a monopole, we can solve it with a monopole.

2) The total quantized angular momentum of the system is

\begin{equation}\tag{1.29}
\ell=|eg|,\quad |eg|+1,\quad |eg|+2,\quad\ldots
\end{equation}

\par\clearpage 
\fontsize{12.5}{21.0}\selectfont\setlength{\parskip}{6pt}\setlength{\abovedisplayskip}{11pt}\setlength{\belowdisplayskip}{11pt}\setlength{\abovedisplayshortskip}{5pt}\setlength{\belowdisplayshortskip}{5pt}
\noindent thus the centrifugal potential is always positive, and the monopole by itself does not bind charged spinless particles. And because \(eg\) is allowed to be a half integer, two spinless particles, one with an electric charge, and the other with a magnetic charge, can bind together to make a dyon with half-odd-integral angular momentum.

3) A dyon as the one described above obeys Bose-Einstein statistics if \(eg\) is integral and Fermi-Dirac statistics if \(eg\) is half-odd-integral {[}32{]}.
\end{quote}

Finally, the quantized form of the problem of a charged particle-magnetic monopole system was discussed in {[}33{]}, and it was reported that it leads to a certain scattering ambiguity: Either the charged particle must undergo a discontinuous spin-flop, or it must exchange charge with the monopole, making it a dyon. If the charged particle is replaced by a vorton, the ambiguity is resolved. A vorton is a soliton, smooth at short distances, which can carry all the quantum numbers of ordinary particles {[}34{]}. Generally, a vorton is a semi-classical configuration of generalized electromagnetic charge satisfying (1.2), i.e it is a kind of magnetic monopole. It is constructed to be invariant under the \emph{O}(4)~=~\emph{O}(3)~\ensuremath{\times}~\emph{O}(3) subgroup of the conformal group. \emph{O}(4) is the orthogonal group of rotations in four dimensions. The first \emph{O}(3) is the orthogonal group of rotations in three dimensions, whereas the second \emph{O}(3) describes toroidal rotations, akin to the \emph{vortex} rotations of a smoke ring, hence the name. Thus, the vorton carries two forms of angular momentum; the usual form, plus a toroidal angular momentum.

\section*{1.3 't Hooft-Polyakov Monopoles}

Magnetic monopoles derivable from non-Abelian gauge theories made their debut when G.~'t~Hooft and A. Polyakov independently researched the subject {[}35,36,37{]}. Magnetic monopole formulations were found to arise from non-Abelian gauge symmetries with spontaneous symmetry breaking. The theory gained instant fame, due to the fact that magnetic monopoles follow naturally from the equations, i.e they are not `artificially' superimposed on the theory as was the case with the Dirac formulation. It is sometimes said that Dirac introduced the \emph{possibility} of magnetic monopoles while 't~Hooft and Polyakov demonstrated the \emph{necessity} of their \par\clearpage 
\fontsize{12.5}{21.0}\selectfont\setlength{\parskip}{6pt}\setlength{\abovedisplayskip}{11pt}\setlength{\belowdisplayskip}{11pt}\setlength{\abovedisplayshortskip}{5pt}\setlength{\belowdisplayshortskip}{5pt}
\noindent existence. This fact has made most theorists insist that monopoles must exist in nature, working from the experience that whatever mathematics allowed has indeed been found.

Let us briefly review the 't Hooft-Polyakov formulation. Assume a theory with an \emph{O}(3) symmetry group and a Lagrangian density

\begin{equation}\tag{1.30}
\hspace*{-8pt}\mathcal L=-\frac14F_{\mu\nu}^aF^{\mu\nu a}+\frac12(D_\mu\varphi^a)(D^\mu\varphi^a)-\frac{m^2}{2}\varphi^a\varphi^a-\lambda(\varphi^a\varphi^a)^2,\hspace*{8pt}
\end{equation}

\noindent where, as usual,

\begin{equation}\tag{1.31}
\hspace*{-20pt}\begin{aligned}
F_{\mu\nu}^a&=\partial_\mu A_\nu^a-\partial_\nu A_\mu^a+e\varepsilon^{abc}A_\mu^bA_\nu^c\\
D_\mu\varphi^a&=\partial_\mu\varphi^a+e\varepsilon^{abc}A_\mu^b\varphi^c,
\end{aligned}\hspace*{20pt}
\end{equation}

\noindent \(D_\mu\) being the covariant derivative, and \(\varphi\) the Higgs field. The required solutions are\linebreak{} static solutions with the gauge potentials having the asymptotic form:

\begin{equation}\tag{1.32}
\hspace*{-23pt}A_i^a=-\varepsilon_{iab}\frac{r^b}{er^2}\qquad (r\longrightarrow\infty)\hspace*{23pt}
\end{equation}

\begin{equation}\tag{1.33}
\hspace*{-25pt}A_0^a=0,\hspace*{25pt}
\end{equation}

\noindent where \emph{i} is a spatial index ranging from 1 to 3. The scalar field (Higgs field) is:

\begin{equation}\tag{1.34}
\hspace*{-25pt}\varphi^a=\sqrt{-\frac{m^2}{4\lambda}}\,\frac{r^a}{r}\qquad (r\longrightarrow\infty).\hspace*{25pt}
\end{equation}

This solution has a distinct `radial' form, Polyakov calls it a `hedgehog' solution. It was shown that there are solutions to the equations of motion, derived from the Lagrangian (1.30) that fits (1.32, 33, 34) at infinite radial distances.

Now, defining

\begin{equation}\tag{1.35}
\hspace*{-25pt}A_\mu=\frac{1}{|\varphi|}\varphi^aA_\mu^a,\hspace*{25pt}
\end{equation}

\par\clearpage 
\fontsize{12.5}{19}\selectfont\setlength{\parskip}{3pt}\setlength{\abovedisplayskip}{6pt}\setlength{\belowdisplayskip}{6pt}\setlength{\abovedisplayshortskip}{5pt}\setlength{\belowdisplayshortskip}{5pt}
\noindent the field tensor becomes

\begin{equation}\tag{1.36}
F_{\mu\nu}=\partial_\mu A_\nu-\partial_\nu A_\mu-\frac{1}{e|\varphi|^3}\varepsilon_{abc}\varphi^a(\partial_\mu\varphi^b)(\partial_\nu\varphi^c).
\end{equation}

By inserting the asymptotic forms (1.32, 33, 34), the field tensor can be easily shown to have the components:

\begin{equation}\tag{1.37}
F_{0i}=0,\qquad F_{ij}=-\frac{1}{er^3}\varepsilon_{ijk}r^k,
\end{equation}

\noindent which correspond to a \emph{radial} magnetic field

\begin{equation}\tag{1.38}
B_k=\frac{r^k}{er^3},
\end{equation}

\noindent with a magnetic flux

\begin{equation}\tag{1.39}
\Phi\propto\frac{1}{e},
\end{equation}

\noindent which ultimately results in a quantization condition:

\begin{equation}\tag{1.40}
eg=n,\qquad n=\pm1,\pm2,\ldots,
\end{equation}

\noindent that is, \emph{twice} the Dirac unit. The conclusion is that the configuration (1.32-34) displays itself as an Abelian magnetic monopole at radial infinity. Polyakov calculated that it has finite energy with an estimated mass of 137 \(M_{W}\), where \(M_{W}\) is the mass of the \emph{W} boson. It has also been shown that 't~Hooft-Polyakov monopoles admit Fermi statistics in the case of \emph{SU}(2) which can be reached from \emph{SO}(3) by adding an isodoublet. An important feature of the 't Hooft-Polyakov solution is that it has finite energy due to the fact that there is no singularity at the origin. The energy is calculated in the next section.

Monopoles arising in non-Abelian gauge theories are the opposite of Dirac monopoles in the fact that they have an internal structure, i.e they are `unpoint-like', or `extended' objects. It has been verified that if their natural `extendedness' parameters tended to zero, Dirac monopoles are recovered, as can be expected {[}38{]}. It \par\clearpage 
\fontsize{12.5}{21.0}\selectfont\setlength{\parskip}{6pt}\setlength{\abovedisplayskip}{11pt}\setlength{\belowdisplayskip}{11pt}\setlength{\abovedisplayshortskip}{5pt}\setlength{\belowdisplayshortskip}{5pt}
\noindent was further claimed that they form linear multiplets under the reflection symmetry of the original gauge group {[}39{]}. This implied that as far as the gauge symmetry is kept unbroken, only the singlet combinations of the monopoles may be admitted in the physical sector. Calculations of the flux integrals of monopoles were carried out in {[}40{]}.

\section*{1.4 The Bogomol'nyi-Prasad-Sommerfield Model}

For estimates of magnetic monopole masses, it is possible to derive a rigorous lower bound. Although not necessary, the electric field may be excluded by assuming time-independence \emph{and} time-reversal invariance, where the time reversal operation is defined as follows:

\begin{equation}\tag{1.41}
\begin{aligned}
T:\quad A_0(\mathbf x,t)&\longrightarrow-A_0(\mathbf x,-t),\\[11pt]
\mathbf A(\mathbf x,t)&\longrightarrow\mathbf A(\mathbf x,-t).
\end{aligned}
\end{equation}

\noindent which means that

\begin{equation}\tag{1.42}
A_0=0,\qquad\text{and}\qquad\partial_0 A_i=0,
\end{equation}

\noindent resulting in \(F_{0i} = 0\) (i.e, \textbf{E} = 0). For the theory with the Lagrangian (1.30), the energy\linebreak{} may be written in the form:

\begin{equation}\tag{1.43}
\mathcal E=\int d^3x\left[\frac12 B_i^aB_i^a+\frac12(D_i\varphi^a)(D_i\varphi^a)+\frac18\lambda^2(\varphi^a\varphi^a-1)^2\right].
\end{equation}

Integration by parts results in

\begin{equation}\tag{1.44}
\mathcal E=\mp\int d^3x\,\partial_i(B_i^a\varphi^a)+\int d^3x\left[\frac12(B_i^a\pm D_i\varphi^a)^2+\frac18\lambda^2(\varphi^a\varphi^a-1)^2\right].
\end{equation}

The first term, which is actually a quantity known as the topological charge (see the next section), can be readily evaluated;

\par\clearpage 
\fontsize{12.5}{18.1}\selectfont\setlength{\parskip}{3pt}\setlength{\abovedisplayskip}{6pt}\setlength{\belowdisplayskip}{6pt}\setlength{\abovedisplayshortskip}{5pt}\setlength{\belowdisplayshortskip}{5pt}
\vspace*{-14pt}
\begin{equation}\tag{1.45}
\mathcal E=\mp4\pi g+\int\frac{d^3x}{4\pi}\left[\frac12(B_i^a\pm D_i\varphi^a)^2+\frac18\lambda^2(\varphi^a\varphi^a-1)^2\right],
\end{equation}

\noindent resulting in the inequality

\begin{equation}\tag{1.46}
\mathcal E\ge\left|4\pi g\right|
\end{equation}

\noindent which is the \emph{Bogomol'nyi bound} for energy {[}41{]}. It is possible to saturate the bound\linebreak{} in an appropriate limit, the \emph{Prasad-Sommerfield limit}. This can be done if we insist that \(\lambda \rightarrow 0\) to get rid of the last term, and that the second term also vanishes, in other words, if solutions can be found to {[}42{]}:

\begin{equation}\tag{1.47}
B_i^a\pm D_i\varphi^a=0,
\end{equation}

\noindent sometimes known as the \emph{Bogomol'nyi equation}. The sign in the equation depends\linebreak{} on the sign of \(g\) , i.e whether we are discussing monopoles or antimonopoles. It is a first order equation, and considerably easier to solve than the second order field equations. Indeed, the equation does have solutions: magnetic monopoles! Not only single-monopole solutions, but also many-monopole ones. Prasad himself found exact axially symmetric multi-monopole solutions of arbitrary topological charge of Yang-Mills-Higgs models using (1.47) {[}43{]}.

The Bogomol'nyi-Prasad-Sommerfield (BPS) model has stimulated wide interest and inspired much research. The dynamics of BPS monopoles in a weak, constant electromagnetic field were studied perturbatively, and a Lorentz force law for BPS dyons was proposed {[}44{]}. Interesting relations with Euclidean Yang-Mills theories have been found linking monopoles with instantons {[}45,46,47{]}. Let me discuss this last concept.

Recall that the main equation satisfying instanton solutions is:

\begin{equation}\tag{1.48}
F_{\mu\nu}\pm\frac12\varepsilon_{\mu\nu\alpha\beta}F^{\alpha\beta}=0,
\end{equation}

\noindent having a static counterpart that is \emph{exactly} equation (1.47). Hence it appears that BPS monopole solutions have a specific correspondence with the static solutions of the \par\clearpage 
\fontsize{12.5}{18}\selectfont\setlength{\parskip}{3pt}\setlength{\abovedisplayskip}{7pt}\setlength{\belowdisplayskip}{7pt}\setlength{\abovedisplayshortskip}{6pt}\setlength{\belowdisplayshortskip}{6pt}
\noindent free Yang-Mills Euclidean equations. In fact, if an infinite number of instantons are imagined to lie equally spaced on the time axis, in the so-called 't~Hooft ansatz {[}48,49{]}, we can write

\begin{equation}\tag{1.49}
\hspace*{-24pt}\varphi^a=-\partial_a\ln\rho\hspace*{24pt}
\end{equation}

\begin{equation}\tag{1.50}
\hspace*{-24pt}A_i^a=-\varepsilon_{iab}\partial_b\ln\rho+\delta_{ia}\partial_0\ln\rho\hspace*{24pt}
\end{equation}

\noindent where
\begin{equation}\tag{1.51}
\hspace*{-15pt}\rho(r,t)=\sum_{n=-\infty}^{\infty}\frac{1}{r^2+(t-t_n)^2},\qquad t_n=2\pi n.\hspace*{15pt}
\end{equation}

The summation (1.51) can be readily carried through;

\begin{equation}\tag{1.52}
\hspace*{-24pt}\rho(r,t)=\frac12\frac{\sinh r}{r}\frac{1}{\cosh r-\cos t}.\hspace*{24pt}
\end{equation}

The resulting gauge fields are periodic in time, but by performing an appropriate time-periodic gauge transformation {[}50{]};

\begin{equation}\tag{1.53}
\hspace*{-24pt}u=\exp\bigl(-i\boldsymbol\tau\cdot\hat{\mathbf r}\,\theta\bigr).\hspace*{24pt}
\end{equation}

\begin{equation}\tag{1.54}
\hspace*{-24pt}\theta=\tan^{-1}\!\left(\frac{\sin t\sinh r}{\cosh r\cos t-1}\right),\hspace*{24pt}
\end{equation}

\noindent \(\boldsymbol\tau\) being the isospin operator, we find that the gauge rotated fields are static;

\begin{equation}\tag{1.55}
\hspace*{-24pt}\varphi^{a\,\prime}=\hat x_a\left(\frac1r-\coth r\right)\hspace*{24pt}
\end{equation}

\begin{equation}\tag{1.56}
\hspace*{-24pt}A_i^{a\,\prime}=\varepsilon_{iab}\hat x_b\left(\frac1r-\frac{1}{\sinh r}\right).\hspace*{24pt}
\end{equation}

Equations (1.55, 56) are solutions of the Bogomol'nyi equation, as can be verified by direct substitution. It is as if a BPS monopole is a kind of `instanton string'. On the other hand, when non-Abelian theories are cast into Abelian ones with monopoles {[}51,52{]}, instantons are found to change into closed dyon loops {[}53{]}. So it seems that, surprisingly enough, monopoles and instantons are closely related. Later on, I shall return to these solutions with more to say.

\par\clearpage 
\fontsize{12.5}{18.4}\selectfont\setlength{\parskip}{3pt}\setlength{\abovedisplayskip}{6pt}\setlength{\belowdisplayskip}{6pt}\setlength{\abovedisplayshortskip}{5pt}\setlength{\belowdisplayshortskip}{5pt}
\section*{1.5 Classifying Magnetic Monopoles}

There are currently two methods of classifying magnetic monopoles. One is the dynamical GNO classification due to Goddard, Nuyts, and Olive, and the other is the topological classification due to Lubkin.

\subsection*{1.5.1 The GNO Classification}

Let me give a brief review of the way the GNO classification {[}54{]} gives a generalization of magnetic monopole solutions. In this section, we will assume that \textbf{A} is a matrix, the form of which is derivable from:

\begin{equation}\tag{1.57}
A_\mu=T^a A_\mu^a,
\end{equation}

\noindent where the \emph{T'}s are the set of anti-Hermitian matrices known as the infinitesimal\linebreak{} generators of the group of the theory. They obey the Jacobi identity:

\begin{equation}\tag{1.58}
\bigl[[T_i,T_j],T_k\bigr]+\bigl[[T_j,T_k],T_i\bigr]+\bigl[[T_k,T_i],T_j\bigr]=0,
\end{equation}

\noindent and the commutation relation:

\begin{equation}\tag{1.59}
[T_i,T_j]=\varepsilon_{ijk}T_k.
\end{equation}

The electric field may be excluded by looking for solutions that are time-independent and time-reversal invariant, as we did in section 1.4; equations (1.41,~42). Because of (1.42), we are given the freedom to construct gauge independent transformations, let us do so by setting

\begin{equation}\tag{1.60}
A_r=0.
\end{equation}

Now, we can assume a solution, for large values of \emph{r}, were \textbf{A} is an expansion in powers of \(1/r\) and ignore higher order terms, hence:

\begin{equation}\tag{1.61}
\mathbf A=\frac{\mathbf a(\theta,\varphi)}{r}+O\!\left(\frac{1}{r^2}\right),
\end{equation}

\par\clearpage 
\fontsize{12.5}{18}\selectfont\setlength{\parskip}{3pt}\setlength{\abovedisplayskip}{6pt}\setlength{\belowdisplayskip}{6pt}\setlength{\abovedisplayshortskip}{5pt}\setlength{\belowdisplayshortskip}{5pt}
\noindent which is the required general form of a magnetic monopole solution.

We may write that solution in its covariant components, and in polar form;

\begin{equation}\tag{1.62}
\mathbf A\cdot d\mathbf x=A_\theta(\theta,\varphi)\,d\theta+A_\varphi(\theta,\varphi)\,d\varphi.
\end{equation}

For the field to be nonsingular at the \(\theta=0^\circ\) and \(\theta=180^\circ\) points (north and south poles); \(A_\theta(0,\varphi)\) and \(A_\theta(\pi,\varphi)\) must both vanish. Then we induce one final gauge transformation;

\begin{equation}\tag{1.63}
A_\theta=0.
\end{equation}

Using all that together, the field equations take the form;

\begin{equation}\tag{1.64}
\partial_\theta\frac{1}{\sin\theta}\,\partial_\theta A_\varphi=0
\end{equation}

\noindent giving a solution

\begin{equation}\tag{1.65}
A=Q(1-\cos\theta),
\end{equation}

\noindent and

\begin{equation}\tag{1.66}
\partial_\varphi\sqrt{g}\,F^{\varphi\theta}+[A_\varphi,\sqrt{g}\,F^{\varphi\theta}]=-\partial_\varphi Q=0,
\end{equation}

\noindent which tells us that \emph{Q} is constant. For \emph{SU}(n) theories, Q was found to be

\begin{equation}\tag{1.67}
Q=-\frac{1}{2}\mathit{diag}(q_1,q_2,\ldots,q_n),
\end{equation}

\noindent with the condition that the sum of the \emph{q}'s is zero, i.e \emph{Q} is traceless. If n~=~2, i.e \emph{SU}(2) theory, then

\begin{equation}\tag{1.68}
Q=-\frac{1}{2}\mathit{diag}(q,-q)=-\frac{i}{2}\,q\sigma_3,
\end{equation}

The quantization condition in this case is

\par\clearpage 
\fontsize{12.5}{20.4}\selectfont\setlength{\parskip}{6pt}\setlength{\abovedisplayskip}{11pt}\setlength{\belowdisplayskip}{11pt}\setlength{\abovedisplayshortskip}{5pt}\setlength{\belowdisplayshortskip}{5pt}
\vspace*{-14pt}
\begin{equation}\tag{1.69}
e^{4\pi Q}=1.
\end{equation}

Fields having the above properties are generally known as GNO monopoles.

\subsection*{1.5.2 The Lubkin Classification}

The second method of classifying magnetic monopoles is topological {[}55{]}. The monopole is investigated at large distances from the origin. This is commonly known as the black box approach; the monopole is inside a black box, we cannot see it. It is employed in order to avoid complications at the limit \emph{r}~\ensuremath{\rightarrow}~0. Now, we are not going to assume solutions to the field equations, but rather the monopole is going to be studied from topological considerations, utterly unrelated to any particular theory or specific field equations.

Lubkin described a topological construction around the monopole that bears his name. Imagine a sphere surrounding the black box. A closed contour starts at the north pole, traces an \emph{arbitrary} path on the surface of the sphere, and ends back at the north pole. The contour may be any closed path on the sphere, provided that it starts and ends at the north pole. Associate each contour with a continuously changing variable \emph{\ensuremath{\tau}}, which starts at the trivial case \emph{\ensuremath{\tau}}~=~0, i.e when the contour is a point on the north pole, makes a full rotation on the sphere, and goes back to triviality at \emph{\ensuremath{\tau}~}=~1 (see Fig. 1.2).

\vspace{8pt}\noindent\makebox[\linewidth][c]{\includegraphics[width=.43\linewidth]{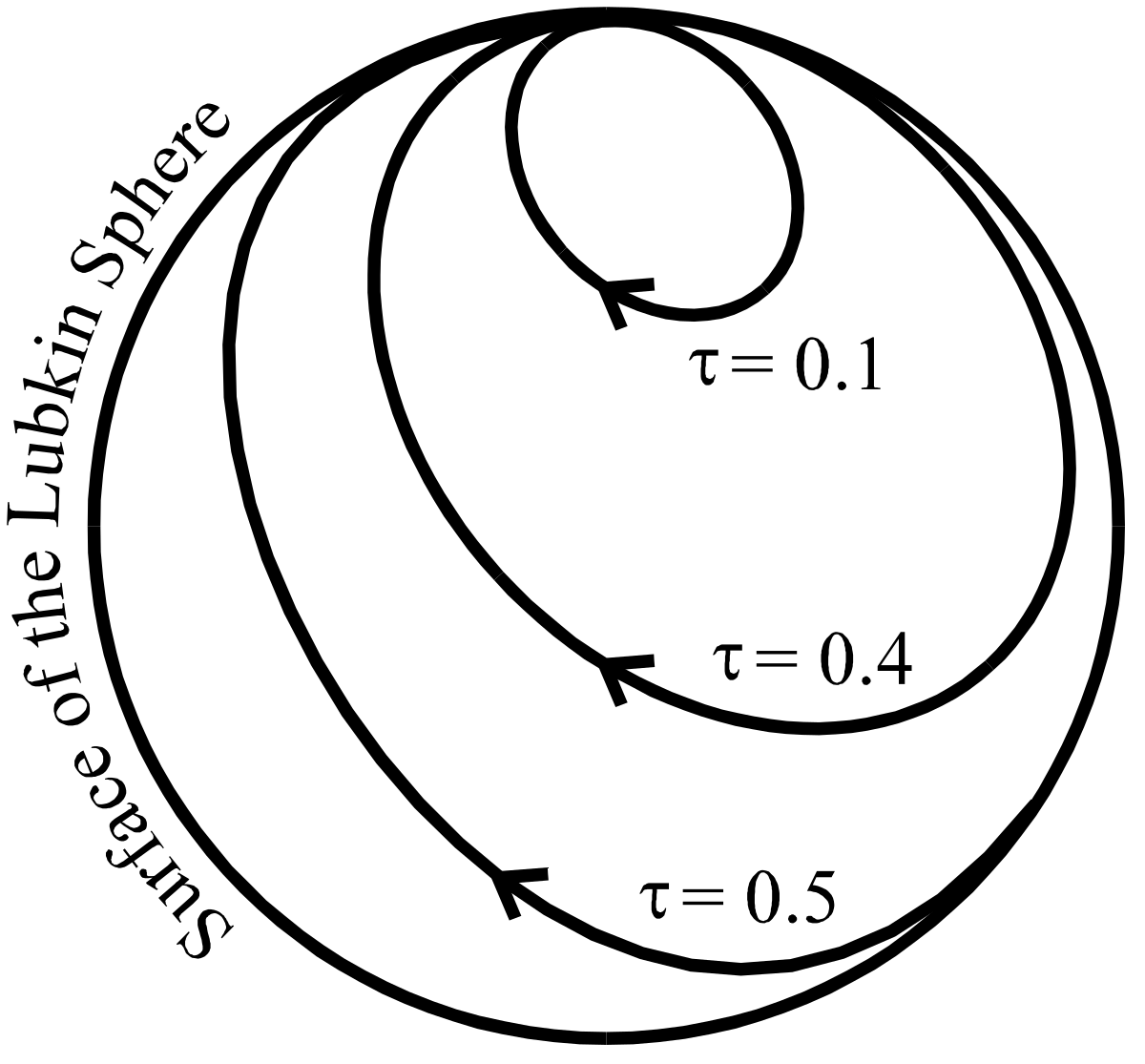}}\par
\noindent\hspace{18pt}\textbf{Fig. 1.2}\quad\parbox[t]{.79\linewidth}{The Lubkin Construction. A sphere is imagined to surround the black box containing a monopole. Shown are examples of possible values of the \(\tau\) contours.}\par

\par\clearpage 
\fontsize{12.5}{21.0}\selectfont\setlength{\parskip}{6pt}\setlength{\abovedisplayskip}{11pt}\setlength{\belowdisplayskip}{11pt}\setlength{\abovedisplayshortskip}{5pt}\setlength{\belowdisplayshortskip}{5pt}
Now, along each path the gauge field may be integrated to obtain the group element associated with the path. Thus we have a family of paths in group space found by:

\begin{equation}\tag{1.70}
u(\tau)=a\exp\!\left[-\int A_\mu\frac{dx^\mu}{ds}\,ds\right],
\end{equation}

\noindent where \emph{s} denotes the integration around the loop associated with each value of \(\tau\).\linebreak{} Equation (1.70) has the further imposed conditions \emph{u}(0)~=~\emph{u}(1)~=~1; the start and the finish. The topological connection comes from the observation that \emph{u} is actually a group element belonging to \emph{G}, the main group of the theory.

Now, let us make some gauge transformations that will enable us to evaluate the above formula. Analogously to the dynamical classification, the gauge transformations are specially constructed in order to render \(A_{\theta} = 0\). We are not worried, however, about \(A_{r}\) because it never enters the construction anyway (we are working on the surface of a sphere where the radial potential is the same everywhere). Thus the integral is reduced to

\begin{equation}\tag{1.71}
u(\tau)=a\exp\!\left[-\int_0^{2\pi}A_\varphi(\pi,\varphi)\,d\varphi\right].
\end{equation}

To evaluate the integral, a particular form of \(A_{\varphi}\) must be assumed. Explicit values of \(u(\tau)\) enables us to calculate the topological class into which a given monopole field falls. As an example, let us use one of the GNO solutions, equation (1.65), and assume \emph{G} to be \emph{U}(1), the group of ordinary electrodynamics. The result becomes:

\begin{equation}\tag{1.72}
u(\tau)=e^{i2\pi n\tau}.
\end{equation}

As \emph{\ensuremath{\tau}} goes from 0 to 1, \emph{u} winds \emph{n} times around \emph{U}(1). Thus, for each element of the first homotopy group of the topological space there is one and only one magnetic monopole (see the next section).

Examples of topological calculations can be found in {[}56{]} and {[}57{]}.

\par\clearpage 
\fontsize{12.5}{21.0}\selectfont\setlength{\parskip}{6pt}\setlength{\abovedisplayskip}{11pt}\setlength{\belowdisplayskip}{11pt}\setlength{\abovedisplayshortskip}{5pt}\setlength{\belowdisplayshortskip}{5pt}
\section*{1.6 Talking Topology}

`\emph{Topology is Power} ' {[}11{]}. Indeed it is. The ability to deduce deep conclusions about a wide variety of objects just by studying their topological properties, without the need to actually solve, or simulate, their field equations, is truly great power. The possibility, for instance, to deduce the number of magnetic monopoles in a certain theory, just by topological considerations, is indeed very useful. Let me briefly touch upon how this is done.

A path \emph{a} in a space \emph{X} is defined as a continuous spatial function \(a(s)\) of a real parameter \emph{s}, such that \(0 \leq s \leq 1\). The point \(a(0)\) corresponds to the beginning of the path and \(a(1)\) to its end. Thus, the sense of the path is important. In fact, \(a^{- 1}(s)\) is defined as the inverse of \(a(s)\); being the same path but in the reverse direction. If the beginning is identified with the end; \(a(0) = a(1)\), we get a closed path, or loop.

Now, consider two closed paths \(a(s)\) and \(b(s)\) and assume the existence of a continuous function \(L(t,s)\) such that:

\begin{equation}\tag{1.73}
\begin{array}{ll}
L(0,s)=a(s) & L(t,0)=a(0)=b(0)\\
L(1,s)=b(s) & L(t,1)=a(1)=b(1).
\end{array}
\end{equation}

The existence of \(L(t,s)\) signifies that \(a(s)\) and \(b(s)\) can continuously transform into each other. In other words, they are \emph{homotopic}. To illustrate this notion, consider Fig.~1.3. It is a schematic representation of loops in a two-dimensional space \emph{X}.

The shaded circle is a region that is cut out from the plane \emph{X}. That is, any point inside the circle is inaccessible to anything that lives in \emph{X}. I have drawn five closed paths that share one point amongst them; point \emph{P}. It is clear, from the definitions above, that the loops \(a(s)\) and \(b(s)\) are homotopic to each other and to \(c^{- 1}(s)\). They are also homotopic to the point \emph{P} (a point is formally defined as a \emph{null} path). In other words; they can continuously transform into each other and into \emph{P}. They are not, however, homotopic to \(d(s)\) and \(e(s)\). That is to say that in order for \(b(s)\) to transform into \(e(s)\) for instance, it has to cut through the shaded region, which is \par\clearpage 
\fontsize{13.2}{24}\selectfont\setlength{\parskip}{6pt}\setlength{\abovedisplayskip}{11pt}\setlength{\belowdisplayskip}{11pt}\setlength{\abovedisplayshortskip}{5pt}\setlength{\belowdisplayshortskip}{5pt}
\noindent inaccessible by definition. The loops \(d(s)\) and \(e(s)\), however, are homotopic to each other, but not to the point \emph{P}, or, for that matter, to any point at all. The shaded region prevents that. The space \emph{X} is said to be \emph{not simply connected}. All the closed paths in a simply connected space (i.e not containing inaccessible regions) are homotopic to each other.

\noindent\makebox[\linewidth][c]{\includegraphics[width=.95\linewidth]{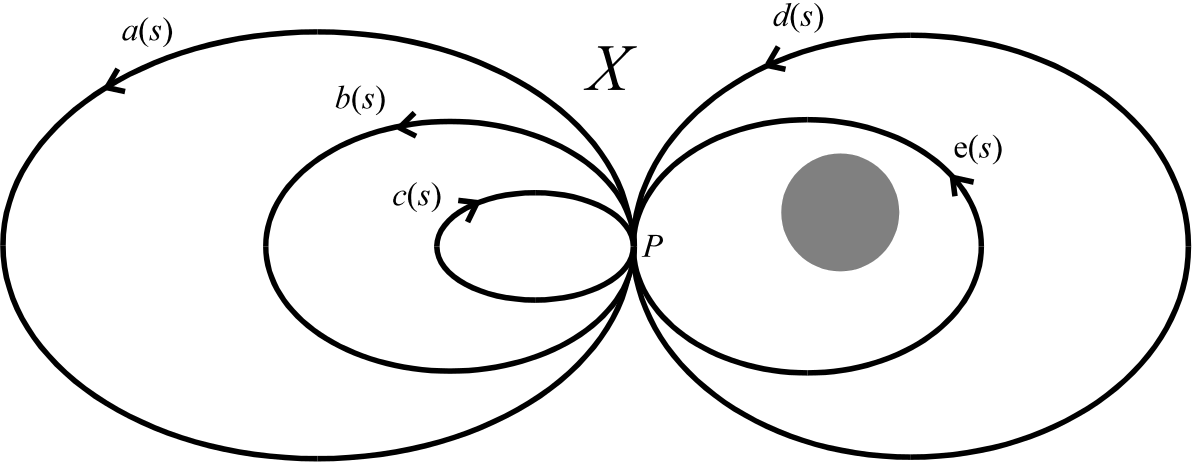}}

\textbf{Fig. 1.3} The two-dimensional space \emph{X} is not simply connected.

Now, if we define a family of homotopic loops, like \(a(s)\), \(b(s)\), and \(c(s)\), such that they all share the same starting point \emph{P}, then we can define a multiplication process between the loops. Visually, multiplying two loops together means moving on the first loop then on the second. Thus, having a common point \emph{P} is essential. It is clear that the set of all loops homotopic to \(a(s)\) form a group that contains the multiplication products and inverses of its components. This group is known as the \emph{fundamental group}, or the \emph{first homotopy group} of the space \emph{X}, denoted by \(\pi_{1}(X)\). This concept was introduced by Poincar\'{e} in 1895. Higher homotopy groups were discovered by Hurewicz in 1939. For a simply connected space, \(\pi_{1}(X)\) is trivial; \(\pi_{1}(X) = 1\). Another example is the case of the group of electrodynamics; \emph{U}(1), the space of which is the circle \(S^{1}\). The first homotopy group of it; \(\pi_{1}\left( U_{1} \right)\), is \emph{isomorphic} to, i.e has a one-to-one correspondence with, the group of integers \textbf{Z} under addition. That is \(\pi_{1}\left( U_{1} \right) = \pi_{1}\left( S^{1} \right) = \mathbf Z\). It is because of this that the Bohm-Aharonov effect, for example, is possible. The solenoid creates an inaccessible region in space {[}6{]}.

\par\clearpage 
\fontsize{13}{22}\selectfont\setlength{\parskip}{6pt}\setlength{\abovedisplayskip}{11pt}\setlength{\belowdisplayskip}{11pt}\setlength{\abovedisplayshortskip}{5pt}\setlength{\belowdisplayshortskip}{5pt}
Now, in field theory, it has been shown that the boundary conditions of solitons, magnetic monopoles and other topological objects fall into distinct classes, of which the vacuum belongs only to one. These boundary conditions are characterized by a particular correspondence (mapping) between the group space and co-ordinate space, and because these mappings fall into different homotopy classes that they are topologically distinct. These mappings are characterized by different values of the winding number \emph{n}, an example of which appears in equation (1.72), that labels the homotopy classes. Thus, the connection with Lubkin's construction is clarified.

Let me, at this point, describe an analogy in co-ordinate space that has been useful for my own understanding of topology. Imagine a strip of paper, narrow in width and very long. If we take both ends of the strip and glue them together to make a cylinder, the strip can be described as a two dimensional space inside which a `traveler' can make a full circle around his or her universe and return to the starting point without noticing anything unusual. Now, if the strip is twisted 180\ensuremath{^\circ} \emph{before} gluing its ends together, the shape that is formed is the so-called \emph{M\"{o}bius} \emph{Strip}. It is a two dimensional space with \emph{one} surface. Meaning that the traveler (perhaps an insect restricted on the surface on the strip and cannot fly) after rotating full circle around the `universe' would come back to the starting point as his or her own \emph{mirror image}. He or she has to rotate \emph{twice} in order to regain his or her original self. We can call the strip a topologically interesting space with winding number equal to~1 corresponding to the one twist we made in the strip before gluing the two ends together. The twist itself is called a \emph{kink} in the space, which could be identified as a \emph{soliton} in the field theoretic sense of the word. The simplest form of kinks is that which results by solving the so-called Klein-Gordon equation. Generally, any topological object is, basically, a kink, including monopoles and instantons {[}6{]}. It is noted that the stability of solitons comes from the topology of space. Indeed, the kink in the M\"{o}bius strip cannot decay or resolve itself without cutting the space in two and destroying its topology. Thus, \emph{the stability of topological objects is a direct result of topological stability}.

Classical vacuum configurations in four-space have a potential \(A_\mu\) with a gauge transformation that can be defined as

\par\clearpage 
\fontsize{12.5}{21.0}\selectfont\setlength{\parskip}{6pt}\setlength{\abovedisplayskip}{11pt}\setlength{\belowdisplayskip}{11pt}\setlength{\abovedisplayshortskip}{5pt}\setlength{\belowdisplayshortskip}{5pt}
\vspace*{-14pt}
\begin{equation}\tag{1.74}
A_\mu\longrightarrow U A_\mu U^*-i(\partial U)U^*,
\end{equation}

\noindent \(U(x^\mu)\) being the gauge function. In this case the winding number can be calculated\linebreak{} as follows:

\begin{equation}\tag{1.75}
n(U)=\frac{1}{24\pi^2}\int\epsilon^{ijk}\mathit{tr}\!\left[U^*(\partial_i U)U^*(\partial_j U)U^*(\partial_k U)\right]d^3\mathbf x.
\end{equation}

Assuming that \(U(\mathbf x)\xrightarrow{|\mathbf x|\to\infty}1\), \(U(\mathbf x)\) is actually a map from \(S^{3}\) into the gauge group, classified by the winding number \(n(U)\). The topological charge, also known as the topological index, or the Pontryagin index, can be calculated as follows:

\begin{equation}\tag{1.76}
u=\frac{1}{16\pi^2}\mathit{Tr}\int F_{\mu\nu}\widetilde{F}^{\mu\nu}\,d^4\mathbf x.
\end{equation}

This index has certain applications. In instanton theory, for example, it denotes the degree of the mapping of the group space \(S^{3}\) of \emph{SU}(2) and the co-ordinate space boundary \(S^{3}\) {[}6{]}. The winding number labels the homotopy classes onto which those mappings fall. It has also been shown {[}58,59,60{]} that the topological charge is a conserved quantity.

Now, it has been established that in a Yang-Mills quantum theory the vacuum is infinitely degenerate. It follows that the true ground state of Hilbert space may be written:

\begin{equation}\tag{1.77}
|\mathit{vac}\rangle_\theta=\sum_{n=-\infty}^{\infty}e^{in\theta}|\mathrm{vac}\rangle_n,
\end{equation}

\noindent characterized by a particular value of \(\theta\). Vacua of the type (1.77) are generally\linebreak{} known as \(\theta\)-\emph{vacua}, and they have several important consequences. If \(\theta\ne0\), the vacuum state is complex, and time reversal invariance is violated. From the CPT theorem, this results in the combined violation of charge conjugation and parity. This is known as the strong CP problem. Another way of putting it is to say that adding a \(\theta\) term to the Lagrangian of a theory such as \(i\theta F_{\mu\nu}F^{\mu\nu}\) results in CP-violating expectation values {[}61{]}. Although such a term is formally a total divergence, it has \par\clearpage 
\fontsize{12.7}{21.2}\selectfont\setlength{\parskip}{6pt}\setlength{\abovedisplayskip}{11pt}\setlength{\belowdisplayskip}{11pt}\setlength{\abovedisplayshortskip}{5pt}\setlength{\belowdisplayshortskip}{5pt}
\noindent been shown {[}62,63{]} that it cannot be neglected. This interaction contributes directly to the neutron electric dipole moment \(d_{n}\). The extremely good experimental limits on \(d_{n}\) requires \(\theta<10^{-5}\) {[}64{]}. A satisfactory explanation of why \(\theta\) is so small yet not zero is yet to be found. This problem results in the famous baryon number violation problem. Sometimes, magnetic monopoles are involved with this phenomena, see, for instance, the calculations of the S-matrix of the scattering of quarks and leptons from magnetic monopoles that has yielded statistical estimates of baryon number violating scattering cross sections {[}65{]}.

Now, the point is that the existence of magnetic monopoles has been argued to be a solution to the strong CP problem. Non-perturbative analysis' of the problem were performed {[}66,67,68{]}, and it was claimed that the gauge orbit space with gauge potentials and well-defined gauge transformations topologically restricted on the space boundary in non-Abelian theories with a \(\theta\) term has a monopole structure if and only if there is a magnetic monopole in ordinary space. Dirac's quantization condition was reported to ensure that \(\theta\) must be quantized as follows:

\begin{equation}\tag{1.78}
\theta=0,\ \frac{2\pi}{u}\qquad u=1,2,\ldots,
\end{equation}

\noindent \(u\) being the topological charge of the monopole field.

\section*{1.7 The Stability of Magnetic Monopoles}

Now, let us investigate what happens to a monopole under small perturbations {[}69{]}. These calculations, known as the Brandt-Neri stability analysis, give indications as to the stability of the monopole, which is going to be of interest to us later on. We discuss \emph{SO}(3) theory. Since \emph{SU}(2) monopoles are a subset of their \emph{SO}(3) counterparts, then the following also takes care of \emph{SU}(2) monopoles.

We work in the temporal gauge and write the gauge field as an \emph{SO}(3) monopole plus a small perturbation;

\begin{equation}\tag{1.79}
\mathbf A=-\frac{1}{2}iq\sigma_3\mathbf A_D+\delta\mathbf A,
\end{equation}

\par\clearpage 
\fontsize{12.5}{18.1}\selectfont\setlength{\parskip}{3pt}\setlength{\abovedisplayskip}{6pt}\setlength{\belowdisplayskip}{6pt}\setlength{\abovedisplayshortskip}{5pt}\setlength{\belowdisplayshortskip}{5pt}
\noindent where \(\mathbf A_D\) is the Dirac monopole potential defined by

\begin{equation}\tag{1.80}
\mathbf A_D\cdot d\mathbf x=(1-\cos\theta)\,d\varphi,
\end{equation}

\noindent and \(q=0,\tfrac12,\ldots\).

Let us write the perturbation in matrix form;

\begin{equation}\tag{1.81}
\delta\mathbf A=-\frac{i}{2}\begin{bmatrix}\boldsymbol\phi & \boldsymbol\psi\\ \boldsymbol\psi^* & -\boldsymbol\phi\end{bmatrix},
\end{equation}

\noindent where \(\boldsymbol\phi\) is a real vector and \(\boldsymbol\psi\) is a complex one. Linearizing the field equations in\linebreak{} the perturbation, they become

\begin{equation}\tag{1.82-a}
-\partial_0^2\boldsymbol\phi=\vec{\nabla}\times(\vec{\nabla}\times\boldsymbol\phi)
\end{equation}

\begin{equation}\tag{1.82-b}
-\partial_0^2\boldsymbol\psi=\mathbf D\times(\mathbf D\times\boldsymbol\psi)+\frac{iq\mathbf r}{r^3}\times\boldsymbol\psi=\hat H\boldsymbol\psi,
\end{equation}

\noindent where the covariant derivative \textbf{D} is, of course,

\begin{equation}\tag{1.83}
\mathbf D=\vec{\nabla}-iq\mathbf A_D,
\end{equation}

\noindent and \emph{q} here plays the role of a coupling constant.

The stability is determined by calculating the eigenvalue spectrum of the operator \(\hat H\). If it has any negative values at all, then the solution is unstable. \(\hat H\) has a set of eigenmodes with zero eigenvalues. This is a consequence of the invariance of the temporal-gauge equations of motion under time independent gauge transformations of the form:

\begin{equation}\tag{1.84}
\xi(\mathbf x)=1-\frac{i}{2}\begin{bmatrix}\gamma(\mathbf x)&\zeta(\mathbf x)\\\zeta^*(\mathbf x)&-\gamma(\mathbf x)\end{bmatrix}+\textit{higher order terms},
\end{equation}

\noindent under which,
\begin{equation}\tag{1.85}
\boldsymbol\psi\longrightarrow\boldsymbol\psi+\mathbf D\zeta\ldots
\end{equation}

\par\clearpage 
\fontsize{12.5}{17.9}\selectfont\setlength{\parskip}{3pt}\setlength{\abovedisplayskip}{10pt}\setlength{\belowdisplayskip}{10pt}\setlength{\abovedisplayshortskip}{8pt}\setlength{\belowdisplayshortskip}{9pt}
Since \(\boldsymbol\psi=0\) is a solution of (1.82-b), so must be its gauge transformation \(\mathbf D\zeta\). Thus for an arbitrary \(\zeta\):

\begin{equation}\tag{1.86}
\hat H(\mathbf D\zeta)=0,
\end{equation}

\noindent which are the trivial (zero eigenvalued) eigenmodes. The physical modes are the ones orthogonal to the gauge modes;

\begin{equation}\tag{1.87}
\int d\mathbf x\,(\boldsymbol\psi^*\cdot\mathbf D\zeta)=0,
\end{equation}

\noindent for any \(\zeta\). Equivalently

\begin{equation}\tag{1.88}
\mathbf D\cdot\boldsymbol\psi=0.
\end{equation}

In order to simplify the calculations, let us, as before, consider rotational invariance. \(\hat H\) commutes with the angular momentum

\begin{equation}\tag{1.89}
\mathbf J=\mathbf L+\mathbf S,
\end{equation}

\noindent where {[}11{]}

\begin{equation}\tag{1.90}
\mathbf L=-i\mathbf r\times\mathbf D-q\hat{\mathbf r},
\end{equation}

\noindent and \textbf{S} is the spin operator defined by

\begin{equation}\tag{1.91}
(\mathbf a\cdot\mathbf S)\mathbf b=i\mathbf a\times\mathbf b
\end{equation}

\noindent for any two vectors \textbf{a} and \textbf{b}. The orbital angular momentum takes the quantum\linebreak{} values:

\begin{equation}\tag{1.92}
\ell=q,\quad q+1,\quad q+2,\ldots,
\end{equation}

\noindent as before, and the total angular momentum takes the values

\[
j=q-1,\quad q,\quad q+1,\ldots \qquad q\geq1
\]
\clearpage 
\fontsize{12.5}{21.0}\selectfont\setlength{\parskip}{6pt}\setlength{\abovedisplayskip}{14pt}\setlength{\belowdisplayskip}{14pt}\setlength{\abovedisplayshortskip}{9pt}\setlength{\belowdisplayshortskip}{9pt}
\vspace*{-14pt}
\begin{equation}\tag{1.93}
\phantom{j}=q,\quad q+1,\ldots \qquad q=0,\ \text{or}\ \tfrac12.
\end{equation}

We can use (1.91) to reach

\begin{equation}\tag{1.94}
\hat H=-(\mathbf S\cdot\mathbf D)^2+q\frac{\mathbf S\cdot\mathbf r}{r^2}.
\end{equation}

The following form of \(\hat H\) can hence be found:

\begin{equation}\tag{1.95}
\hat H\boldsymbol\psi=\left[-\partial_r^2-\frac2r\partial_r+\frac{j(j+1)-q^2}{r^2}\right]\boldsymbol\psi+\mathbf X(\mathbf D\cdot\boldsymbol\psi)+\mathbf D(\mathbf Y\cdot\boldsymbol\psi),
\end{equation}

\noindent where the \textbf{X} and \textbf{Y} terms do not contribute to the matrix element of \(\hat H\) between\linebreak{} physical modes, so we are not interested in their explicit form. Now, for \emph{q}~\ensuremath{\geq}~1, \emph{j} can be \(q - 1\), and \(j(j+1)-q=-q\), which, again, signifies that the centrifugal force is \emph{attractive}. If we calculate the expectation value of a radial function such as

\begin{equation}\tag{1.96}
\begin{aligned}[b]
Z&=0, &&\qquad\text{for }r<R\\[12pt]
&=\frac1r\bigl(\sqrt r-\sqrt R\,e^{-r/a}\bigr) &&\qquad\text{for }r\geq R,
\end{aligned}
\end{equation}

\noindent where \emph{R} and \emph{a} are positive numbers, we get

\begin{equation}\tag{1.97}
\setlength{\jot}{9pt}\begin{aligned}[b]
\langle\hat H\rangle
&=\int_0^\infty r^2\,dr\left[-\partial_r^2-\frac2r\partial_r-\frac q{r^2}\right]Z\\
&=\int_0^\infty dr\left[r^2(\partial_r Z)^2-qZ^2\right]\\
&=\left(\frac14-q^2\right)\ln a+\cdots.
\end{aligned}
\end{equation}

For any fixed value of \emph{R}, \(\left\langle \hat{H} \right\rangle\) becomes \emph{negative} for large values of \emph{a}. The conclusion that may be reached from this sort of calculations is that \emph{all} GNO \par\clearpage 
\fontsize{13}{21.6}\selectfont\setlength{\parskip}{6pt}\setlength{\abovedisplayskip}{11pt}\setlength{\belowdisplayskip}{11pt}\setlength{\abovedisplayshortskip}{5pt}\setlength{\belowdisplayshortskip}{5pt}
\noindent monopoles with fields \emph{q} \ensuremath{\geq} 1 are unstable under arbitrarily small perturbations (see {[}70{]} for an example of applying the Brandt-Neri method). The way this instability is manifested is going to be our main issue in the following chapters. It is generally assumed in the literature that monopoles evolve in time in two possible ways. The first is by the emission of non-Abelian radiation. The second is that the monopoles break up into smaller monopoles with smaller charges, and this chain continues until stability is reached. Recently, semi-classical calculations of this last conjecture have argued that monopoles and dyons decay on curves of marginal stability in N~=~2 supersymmetric theories, but was reported to be absent in N~=~4 models {[}71{]}.

\section*{1.8 Recent Research}

Let me, in this section, give a brief overview of some of the research conducted in magnetic monopole theory that is still debatable. The reported results in this section differ from the rest of the chapter in the fact that they still lie within the shadowy region of controversy.

Lately, there has been a sudden interest in Dirac's quantization condition. It has been severely criticized {[}72{]} in the context of extending the theory to include quark-monopole interactions. On the other hand, some very recent research claimed rediscovery of Schwinger's condition. It was reported that a \emph{U}(1) Hamiltonian reduction of a four dimensional isotropic quantum oscillator resulted in a bound system of two spinless Schwinger dyons, with equation (1.10) representing the quantization condition {[}73,74{]}. Some interesting research {[}75,76{]} argued that Dirac magnetic monopoles must exist and are, in fact, quite common. The reason that they have not been found so far is that we have been using Dirac's theory, which, according to the researchers, may not be valid. Instead, a different theory was presented, and a new approach at designing experiments was suggested. The Japanese physicist Hirata, however, deduced the Dirac condition from a brand new approach. It resulted as a by-product of a Hamiltonian formulation of electrodynamics with monopoles that he discovered {[}77{]}. Hirata's formulation has the curious property that despite its use of Dirac strings, it is free of Dirac's veto. It describes the interactions between electrically charged particles, monopoles, and photons.

\par\clearpage 
\fontsize{13}{20.7}\selectfont\setlength{\parskip}{6pt}\setlength{\abovedisplayskip}{11pt}\setlength{\belowdisplayskip}{11pt}\setlength{\abovedisplayshortskip}{5pt}\setlength{\belowdisplayshortskip}{5pt}
The Dirac-Maxwell equations (1.2) have been the incentive for some controversies. Take as an example the debate started by the ansatz {[}78{]} that a satisfactory condition for the existence of solutions for transients in lossy media and the calculation of the signal velocities of which is the modification of Maxwell's equations to include magnetic monopoles, i.e equations (1.2). This claim was challenged by one researcher as unnecessary {[}79{]}, and commended by another as theoretically and practically appropriate {[}80{]}. The debate is still on. Another example is the argument that the presence of magnetic monopoles should induce the existence of a second type of photon in de~Broglie's light theory {[}81{]}.

Recently, a new model, which I have found particularly interesting, was published {[}82{]}. Magnetic monopole solutions within finite range electrodynamics, i.e with \emph{non}-zero photon mass, were constructed. Its interactions with a charged particle were discussed. Since gauge invariance is lost (because of the presence of massive photons), use of angular momentum algebra was attempted, and it was argued that the construction of such an algebra is impossible, hence a quantization condition is non-existent. This pointed to the conclusion that Dirac monopoles and massive photons cannot exist in the same theory. Another electrodynamical model of massless bosons and fermions incorporating magnetic monopoles was reported to contain an infrared logarithm {[}83{]}. So, when the number of massless matter in such a model is sufficiently large, monopoles are suppressed and in the weak-coupling limit charged particles are unconfined. This result provided a mechanism by which interlayer tunneling of excitations with one unit of the ordinary electric charge can be suppressed while that of a doubly charged object is allowed.

Much research was conducted on the properties of the charged particle-monopole system. For example, the scattering amplitude of the system at center of mass energies much larger than the masses of the particles was calculated {[}84{]}, and, in the limit of low-momentum transfer, was reported to be proportional to the monopole field's strength, assuming Dirac's condition. The spontaneous emission rate of the system was reported to display significant increase due to the monopole field {[}85{]}, the radiative corrections of which were discussed within the framework of the self-field QED and the Pauli approximation {[}86{]}. The system's energy spectrum as a bound state has been calculated in the general case of the charged particle being any \par\clearpage 
\fontsize{13}{21.6}\selectfont\setlength{\parskip}{6pt}\setlength{\abovedisplayskip}{11pt}\setlength{\belowdisplayskip}{11pt}\setlength{\abovedisplayshortskip}{5pt}\setlength{\belowdisplayshortskip}{5pt}
\noindent charged fermion and the monopole being a generalized Dirac dyon. Its spectrum is divided into many lines and displays a Zeeman effect {[}87{]}. Relativistic calculations of the system showed that classical considerations give the correct single-particle energy formula not including quantum corrections {[}88{]}.

A curious feature of monopoles in an electromagnetic field is that like-charges were found to be \emph{attracted} to each other {[}89{]}, as the slow decrease of the distance between two monopoles causes an increase in the field energy. Exact calculations of the energy spectrum for a relativistic Dirac electron in the presence of a Coulomb field, a \(1/r\) scalar potential, a Dirac monopole field, and a Bohm-Aharonov potential were carried out in {[}90,91{]}. Dyon-Fermion bound states were investigated in both the relativistic and the non-relativistic limits {[}92{]}, and it was reported that the fermion moves on a cone with its apex at the dyon and axis along its angular momentum. It was also claimed that exact solutions of the Dirac equation for the system are not possible due to the presence of terms vanishing more rapidly than \(1/r\) in the potential of the system.

Further treatments include the research done on monopoles in electric currents {[}93{]}, and the effect of monopole fields on the hyperfine structure of the atom {[}94{]}. Other investigations include the lattice calculations done by Crea {[}95{]} of quarks interacting with monopole condensates in \emph{SU}(2) gauge theory. He argued that the monopoles behave just as in lattice electrodynamics in the maximal Abelian gauge. It was also argued that the monopole condensate is a parameter in quark confinement {[}96,97{]}. Further analytical and numerical calculations of monopole fields in \emph{SU}(2) were carried out in {[}98{]}. Also in connection with Dirac monopoles in QCD, super-heavy bosons of masses 328~GeV and 11.3~TeV were predicted to exist {[}99{]}. Monte Carlo lattice calculations of this model were performed in {[}100{]}, and the monopole masses were calculated on the lattice in {[}101{]}.

It has long been realized that strongly coupled non-Abelian theories have to be treated non-perturbatively if they were to show their most interesting features, magnetic monopoles included. With the development of fast-running digital computers, and their subsequent availability to all researchers, it was natural for approximate lattice calculations on computing machines to take the lead. For \par\clearpage 
\fontsize{13.3}{21.6}\selectfont\setlength{\parskip}{6pt}\setlength{\abovedisplayskip}{11pt}\setlength{\belowdisplayskip}{11pt}\setlength{\abovedisplayshortskip}{5pt}\setlength{\belowdisplayshortskip}{5pt}
\noindent instance, generalized lattice calculations of the relationship between \emph{SO}(3) and \emph{SU}(2) monopoles were done in {[}102{]}. Further lattice calculations resulted in the formulation of both point and composite monopole configurations with consequences that showed the difference between the density of quenched monopoles from the high and low energy phases at the phase transition between \emph{O}(3) and \emph{O}(2) gauge theories {[}103{]}.

Morris, in {[}104{]}, proposed a solution of generalized Yang-Mills systems in the case of vanishing external sources. A radially symmetric solution was constructed, signaling the presence of a point magnetic monopole with unit magnetic charge. This solution solved the 't~Hooft-Polyakov ansatz for the spontaneously broken Georgi-Glashow model in the limit of a vanishing Higgs field. Modifications of the model in which 't~Hooft-Polyakov monopoles cease to exist were found {[}105{]}, with one shortcoming; the theory becomes non-renormalizable.

It was demonstrated that the Weinberg-Salam model {[}106,107{]} exhibited unstable field solutions that behaved like magnetic monopoles {[}108{]}. Spherically symmetric monopole-like and dyon-like configurations were reported to have been found within the model {[}109{]}, and were interpreted as a non-trivial hybrid between Abelian and non-Abelian monopoles. Further calculations of dyonic solutions in the electroweak model were carried out in {[}110{]}. Scattering amplitudes of nonrelativistic \emph{W}-bosons with 't~Hooft-Polyakov monopoles were calculated in {[}111{]}. Using perturbative methods, a series of bound modes interpreted as states of the gauge bosons were found within interacting fields of 't~Hooft-Polyakov monopoles, dyons and electric charges {[}112{]}.

The \emph{O}(5)~\ensuremath{\times}~\emph{U}(1) electroweak model with two particle generations of quarks and leptons has been shown to display \emph{SO}(3) 't~Hooft-Polyakov monopoles after the theory spontaneously breaks down to the \emph{O}(3) level {[}113{]}. The existence of monopoles triggers the so-called Cabibbo rotation of d and s quarks along with the \(\nu_{e}\) and \(\nu_{\mu}\) flavors which in turn result in neutrino oscillations.

Monopole solutions with spherical symmetry were reported for \emph{SU}(3) gauge theory as it breaks down to \emph{U}(2) and \emph{U}(1)~\ensuremath{\times}~\emph{U}(1) {[}114{]}. A new computational \par\clearpage 
\fontsize{13}{22.2}\selectfont\setlength{\parskip}{6pt}\setlength{\abovedisplayskip}{11pt}\setlength{\belowdisplayskip}{11pt}\setlength{\abovedisplayshortskip}{5pt}\setlength{\belowdisplayshortskip}{5pt}
\noindent method for determining the monopole currents in these theories was proposed in {[}115{]}.

New theories include the one developed in {[}116{]}. It is a theory of dyons in both the Abelian and non-Abelian limits with a gauge potential described in terms of two time-like forms. It was shown that for non-Abelian models exhibiting dyonic solutions a complete set of fermionic zero modes can be found {[}117{]}, due to which, chiral symmetry breaking occurs, \emph{only if} the QCD vacuum is represented as a gas of dyons. Further elaborations on this point were performed in {[}118{]} and its connection with topological considerations was reported in {[}119{]}. Discussions of non-Abelian quantization conditions can be found in many sources; see, for example, {[}120{]}.

Some researchers choose to treat monopole theory in a decidedly heavy mathematical form. Examples of this include the argument that the presence of monopoles in non-Abelian gauge theories is the source of the so-called confining terms in correlators when the most general form of non-Abelian Stokes theorem is calculated {[}121{]}. Discussions of the cohomology of magnetic monopoles may be found in {[}122{]}. In {[}123{]} variational methods of spontaneously broken theories with monopoles were proposed.

Topological methods were applied many times with different goals. In {[}124{]} a topological quantum field theory of magnetic monopoles in \emph{SU}(n) Yang-Mills-Higgs background was devised. It was obtained by gauge-fixing the topological action defining the monopole charge. The Bogomol'nyi equations were used as gauge conditions. Consequently, the geometrical equations were recovered as ghost equations of motion. In the limit n \ensuremath{\rightarrow} \ensuremath{\infty}, interesting phenomena arise: the functional integration is forced to cover only the moduli space and the role of the ghosts stemming from the gauge-fixing process provides a smooth semi-classical approximation. Other research proposed that an equivalence between topological quantum field theory of magnetic monopoles and the so-called stochastic partition function of a two dimensional BF-type topological field existed {[}125{]}.

Recently, a new type of magnetic monopoles has taken the theoretical scene by storm. It was found by Lee and Weinberg {[}126{]}. The solution showed the presence of \par\clearpage 
\fontsize{13.2}{21.6}\selectfont\setlength{\parskip}{6pt}\setlength{\abovedisplayskip}{11pt}\setlength{\belowdisplayskip}{11pt}\setlength{\abovedisplayshortskip}{5pt}\setlength{\belowdisplayshortskip}{5pt}
\noindent non-singular finite energy monopoles within a class of purely Abelian gauge theories containing charged vector mesons. It was reported to be a non-topological solution. However, it was lately reinterpreted as a topological solution of a non-Abelian gauged Higgs model {[}127{]}. Much research has been done on this newly discovered monopole. A Bogomol'nyi bound was found for it, and its fit in the BPS model was demonstrated {[}128{]}.

Calculations of electric charge at finite energies for monopoles in spontaneously broken gauge theories with a CP violating \(\theta\) term were recently attempted {[}129{]}. These calculations were later extended to include fermions coupled with 't~Hooft-Polyakov monopoles {[}130{]}.

The ground state structure and topological properties of CP prime fields with finite action and a fraction charge were considered in a 2+1 system of strongly correlated particles {[}131{]}. It was argued that at low energies there is an electrically charged Boson condensate, in the intermediate energy region there exists a Coulomb phase of topological charges and phases of oblique confinement of dyons.

\section*{1.9 Magnetic Monopoles in Exotic Theories}

By `exotic theories' I mean theories lying in an, as yet, unproven area, such as Grand Unified Theories (GUTs) and String theories, and theories in other closely related fields, such as astrophysics and cosmology. GUT monopoles are sometimes called GUMs, short for Grand Unified Monopoles. It was shown that, due to the confinement hypothesis of \emph{SU}(3), the non-Abelian magnetic field does not leave the surface of the monopole, but the ordinary \emph{U}(1) magnetic field does. Thus, such a monopole could be detected in experiments as an unpoint-like Dirac monopole; a Dirac monopole with a composite structure (the size of GUMs is usually of the order of the nucleon size, with masses in the \(10^{15}\) GeV region!).

One of the simplest GUTs is the so called Georgi-Glashow model based on the \emph{SU}(5) group, spontaneously breaking down to \emph{SU}(3)\ensuremath{\times}\emph{SU}(2)\ensuremath{\times}\emph{U}(1) {[}132{]}. Magnetic monopoles arise from this theory quite naturally, and are in fact complex particles and extremely heavy. A complete set of invariants for the bosonic sector of the model \par\clearpage 
\fontsize{13.2}{21.6}\selectfont\setlength{\parskip}{6pt}\setlength{\abovedisplayskip}{11pt}\setlength{\belowdisplayskip}{11pt}\setlength{\abovedisplayshortskip}{5pt}\setlength{\belowdisplayshortskip}{5pt}
\noindent was constructed in {[}133{]}. Among the invariants there are magnetic vortices which confine the monopoles already in the theory. Numerical investigations on the lattice of the vacuum sector of the model resulted in distributions and correlations of magnetic fluxes as well as correlations between the fluxes and other local observables {[}134{]}. The quantization of monopole fields in this model was discussed {[}135{]}, being based on the order-disorder duality existing between the monopole operator and the Lagrangian fields (see section 1.11). Studies of the chaotic behavior in monopole theories can be found in {[}136{]}.

Monopole solutions in heterotic string theory were discussed in toroidal compactifications to space-time {[}137{]}, and the existence of supersymmetric bound states between pure monopoles and dyons was investigated {[}138{]}. Monopole solutions were found in compact manifolds {[}139{]}. A conformal field theory representing a four dimensional classical solution of string theory has been reported to have dyonic properties in the \emph{U}(1) limit {[}140{]}. Recent Studies of the supersymmetric \emph{SO}(N\textsubscript{c}) gauge theories showed that they had monopole and dyon solutions {[}141{]}. Supersymmetric N~=~2 \emph{SU}(2) Yang-Mills models were shown to display an entire spectrum of dyonic solutions {[}142,143{]}. Another dyonic spectrum was found in the N~=~4 supersymmetric Yang-Mills model with a gauge group \emph{SU}(3) spontaneously breaking down to \emph{U}(1)~\ensuremath{\times}~\emph{U}(1) {[}144{]}. Extending monopoles to string theories may be able to resolve many problems that monopoles were found to create in conventional point-particle quantum field theories; like, for example, the violation of the Jacobi identity found in some theories as a direct consequence of the presence of magnetic charge, which was solved by considering the string theoretic form of the model {[}145{]}.

In cosmology, the use of magnetic monopole theory is heavily relied upon. Suffice to know that the masses of magnetic monopoles, which are very heavy as mentioned before, are thought to help in explaining the problem of the missing mass of the universe {[}146{]}, which will decide once and for all whether the universe is open or closed. Pessimistic estimates have indicated that monopoles must have been produced so copiously in the very early universe and annihilated so inefficiently subsequently that they would, at the current epoch, form the dominant contribution to the mass of the universe {[}147{]}.

\par\clearpage 
\fontsize{13}{22.0}\selectfont\setlength{\parskip}{6pt}\setlength{\abovedisplayskip}{11pt}\setlength{\belowdisplayskip}{11pt}\setlength{\abovedisplayshortskip}{5pt}\setlength{\belowdisplayshortskip}{5pt}
Calculations of the effects of the forces exerted on test particles outside a relativistically rotating massive body, such as galactic nuclei and quasars, with a high saturation of magnetic monopoles are a typical example of the involvement of monopoles in astrophysics {[}148,149{]}. Cosmological research has established the presence and effect of magnetic monopole solutions in a Yang-Mills-Higgs \emph{SO}(3) model against the background of gravitational fields in an expanding universe, admitting static and non-static BPS solutions {[}150{]}. In fact, one exact solution of the Einstein-Maxwell geometrodynamic equations has been reported to exhibit the properties of a rotating massive radiating dyon {[}151{]}. It was argued that using a duality transformation, any classical general relativity solution describing a massive charged object can be generalized to include both electric and magnetic charges simultaneously {[}152{]}. Einstein-Yang-Mills-Higgs models exhibit monopole solutions with static anti-gravitating properties that has been demonstrated to be equivalent to a class of string theoretic BPS monopole solutions discovered earlier by Harvey and Liu {[}153,154{]}.

An interesting result was found when monopole solutions of the Yang-Mills-Higgs theory were studied against the vacuum expectation value \(\eta\) of the Higgs field. It was numerically calculated that above a certain critical value of \(\eta\), of the order of the Planck mass, the monopole expands exponentially and creates a \emph{wormhole} structure in the space surrounding it {[}155{]}. If the expectation value was around the critical value, three types of solutions can occur: the monopole either expands as stated, collapses into a \emph{black hole}, or assumes a stable configuration. This magnetic monopole-general relativity connection is being currently exploited to the most, and many physicists feel that magnetic monopoles may play an important role in the final unified theory of \emph{all} interactions.

General relativistic fields (gravity) coupled to GUTs were considered in many papers. One of these with a bearing on our subject is {[}156{]}, where the GUT used was the \emph{SU}(5) model. An entire family of solutions interpreted as antisymmetric monopole and dyon black holes was proposed. They have a magnetic charge equal to \(\pm \frac{3}{2}e\) with a space-time metric taking the Kerr-Neuman form (i.e a rotating Schwarzchild singularity). Another closely related solution of the same model \par\clearpage 
\fontsize{13.7}{23}\selectfont\setlength{\parskip}{6pt}\setlength{\abovedisplayskip}{11pt}\setlength{\belowdisplayskip}{11pt}\setlength{\abovedisplayshortskip}{5pt}\setlength{\belowdisplayshortskip}{5pt}
\noindent exhibited the same value of magnetic charge with a different space-time metric; the so-called Reissner-Nordstrom metric {[}157{]}. This solution represents a black hole only over a certain limit. Other solutions of dyonic black holes were reported in {[}158{]}.

One of the most famous unification theories is the geometrical theory of Kaluza and Klein. It was proposed in the 1920's as a generalization of General Relativity to include the electromagnetic field. With the development of quantum field theory and the discovery of the other two major fields; the strong nuclear and the weak nuclear, the Kaluza-Klein model fell out of favor. Then, in the 1970's, it was revived as a possibly correct way of unifying the electromagnetic and the gravitational fields after quantization. The significance of this theory in our discussion is manifest in the fact that the Kaluza-Klein theory was shown to admit soliton solutions that could be interpreted as magnetic monopoles {[}159{]}. These monopoles have the curious property that they seem to \emph{violate the principle of equivalence} in the sense that their inertial mass is approximately the Planck mass, but their gravitational mass \emph{vanishes}. What consequences this incredible result will yield are yet to be seen.

\section*{1.10 Magnetic Monopoles in the Lab}

This work being of a theoretical nature, we will not linger much on the issue of the experimental search for monopoles. It is, however, essential for us to note that, so far, magnetic monopoles have not been positively identified in experiment. The reason for this is recognized to be that monopoles are extremely massive, in other words, in order to detect them in scattering experiments for instance, we need to go into an energy domain that is much higher than what is available in present day accelerators. In fact, it is doubtful that monopoles could be created in man-made experiments due to their great mass, the hope then rests on finding them ready-made in nature.

\par\clearpage 
\fontsize{13}{20.6}\selectfont\setlength{\parskip}{6pt}\setlength{\abovedisplayskip}{11pt}\setlength{\belowdisplayskip}{11pt}\setlength{\abovedisplayshortskip}{5pt}\setlength{\belowdisplayshortskip}{5pt}
The history of the search for monopoles, since the early 1930's to the late 60's is reviewed in {[}160{]}. In {[}3{]}, a beautiful review is given of some of the most common techniques used to detect magnetic monopoles. Further reviews may be found in {[}161{]}. These methods include induction techniques {[}162,163,164{]}, the higher order gradiometer method, the series-parallel gradiometer, the track-etch method {[}165{]}, ionization techniques, acoustic detection, detection by superconducting phase changes, optical pumping magnetometry and others. One of the most interesting methods of finding monopoles is the water tank method. It is based on the principle of Cherenkov radiation that results from nucleon decays catalyzed by magnetic monopoles. The method is described in many sources; for example, see {[}166{]}. Typical results of the water tank method may be found in {[}167{]}. Other instruments include the so-called MACRO detector described in {[}168{]}. The Japanese Tokamak operation based on monopole circuitry is described in {[}169{]}. Other methods include the use of a new plastic material that goes by the name CR-39 with a small amount of antioxidants added. Results of the appropriateness of this method were compared to the use of pure CR-39 {[}170{]}. More traditional methods include the use of ordinary scintillator chambers {[}171{]}.

An important advance in experimental monopole theory was reached when a finite element method for calculating complex magnetostatic fields excited by both axial and radial currents was formulated {[}172,173{]}. The method was called the Fictitious Magnetic Monopole Model (FMMM). In it, a single scalar potential is used to derive a precise solution of three dimensional anisotropic nonlinear rotational fields. FMMM was used to calculate the magnetostatic field of monopoles; essential in monopole search experiments {[}174{]}. Further properties and applications of FMMM were reported in {[}175{]}.

Monopole searches are generally conducted in two major domains; cosmic rays, and rock ores. The most famous monopole candidate was discovered by Professor Blas Cabrera of Stanford. He published data indicating that slow moving heavy monopoles may have been detected in cosmic rays {[}176{]}. He noted, however, that he could not rule out the possibility that it may have been some sort of background noise that he had failed to take into consideration; in other words, the statistical probability of the data representing a monopole was not high enough. Using this candidate event, \par\clearpage 
\fontsize{13.3}{21.6}\selectfont\setlength{\parskip}{6pt}\setlength{\abovedisplayskip}{11pt}\setlength{\belowdisplayskip}{11pt}\setlength{\abovedisplayshortskip}{5pt}\setlength{\belowdisplayshortskip}{5pt}
\noindent and assuming the data is actually noise, he managed to set an upper limit on the cosmic ray monopole flux of \(6.1\times10^{- 10}\) \emph{cm}\textsuperscript{-2}\emph{s}\textsuperscript{-1}\emph{sr}\textsuperscript{-1}. Even though this experiment is not considered as proof of monopole discovery, interest in magnetic monopoles, both theoretical and experimental, boomed after Cabrera's paper. In fact, the decade following it resulted in a revival of interest in monopole theory. Cabrera himself seems to have dedicated his life to the search for monopoles. In {[}177{]}, he reported 450 days of experiment time and 6600 hours of computer time on Stanford's eight-loop superconducting detector, also to no avail. Other experiments inspired by Cabrera's method were performed. One was reported in 1984 {[}178{]}, having lasted 310 days, again with negative results.

Slowly moving monopoles have also been sought in a two year water tank experiment resulting in an upper flux limit of \(5.6\times10^{- 15}\) \emph{cm}\textsuperscript{-2}\emph{s}\textsuperscript{-1}, for a velocity range \(10^{- 4} \leq \beta \leq 4\times10^{- 3}\), where, of course, \(\beta\) is the particle velocity divided by the speed of light {[}179{]}.

Another limit of monopole flux was set at \(10^{- 15}\) \emph{cm}\textsuperscript{-2}\emph{s}\textsuperscript{-1}\emph{sr}\textsuperscript{-1}, also from astrophysical considerations {[}180{]}. This last, known as the Parker Limit, is considered a standard figure in the literature today. More recent searches using a water tank include the three year experiment described in {[}181{]}, setting an upper flux limit of \(8.7\times10^{- 5}\)~\emph{cm}\textsuperscript{-2}\emph{s}\textsuperscript{-1}, for a velocity \(\beta > 2\times10^{- 3}\). LEP searches for Dirac monopoles conducted by Kinoshita resulted in the following charge data: \(0.2g_{D} < g < 3.6g_{D}\), where the theoretical Dirac magnetic charge unit is \(g_{D} = 58.5e\), as calculated from the quantization condition {[}182{]}. A mass upper limit of 44.9 GeV was also found. Other LEP limits of Dirac monopoles {[}183{]} are : \(0.9g_{D} < g < 3.6g_{D}\), with a mass \(m < 45\)~GeV.

Searches of 't~Hooft-Polyakov monopoles include the one reported in {[}184{]} resulting in values of the so-called suppression factor: \(F^{2}\sim 10^{- 30} - 10^{- 150}\), which, experimenters tell us, indicate that 't~Hooft-Polyakov monopoles are not likely to be produced in man-made accelerators, it must be discovered in natural phenomena. That is, not even the Superconducting Super Collider (SSC) would have yielded results in that respect, had it been built.

\par\clearpage 
\fontsize{13.3}{21.6}\selectfont\setlength{\parskip}{6pt}\setlength{\abovedisplayskip}{11pt}\setlength{\belowdisplayskip}{11pt}\setlength{\abovedisplayshortskip}{5pt}\setlength{\belowdisplayshortskip}{5pt}
Further searches include the one reported in {[}185{]}, which resulted in the following limits:

for \(\beta\sim 10^{- 3}\) Flux \(\sim 2.7\times10^{- 15}\) \emph{cm}\textsuperscript{-2}\emph{s}\textsuperscript{-1}\emph{sr}\textsuperscript{-1},

for \(\sigma\sim10^{-25}\) Flux \(<10^{- 15}\) \emph{cm}\textsuperscript{-2}\emph{s}\textsuperscript{-1}\emph{sr}\textsuperscript{-1}.

Searches for monopoles in rock ores are less frequent than the ones conducted for monopoles in flight. Due to the great momentum of the heavier monopoles, they have a high penetrability of matter. It has been estimated that GUMs with \(\beta\sim 10^{- 3}\) can penetrate the \emph{entire} Earth. It has been shown, however, that the magnetic binding forces between a monopole and an atom or a molecule with a large magnetic moment, like magnetite iron ore, could overcome the Earth's gravitational attraction of slowly moving monopoles {[}186,187,188{]}. Hence, it is conceivable that over the millennia, GUMs may have become trapped in the Earth's crust. One group has reported searching for magnetic monopoles in schist, ferromanganese nodules, iron ores, and meteorites {[}189{]}. They used a superconducting induction coil connected to a superconducting quantum interference device. A total of 331 kilograms of matter were tested, including 112 kilograms of meteorites, i.e rocks of extraterrestrial origin. Again, no monopoles were found. An overall ratio of monopoles to nucleons in the samples was calculated to be less than \(1.2\times10^{- 29}\) with a 90\% confidence level. The results of the search so far, as the figures show, are quite disappointing.

\section*{1.11 Magnetic Monopoles in a Quantized Theory}

It will be noted that mostly we have been and are going to be working within the framework of classical field theory. Still, quantum deductions are being made. There is no contradiction. According to earlier research, it has been shown that many quantum conclusions may be reached from purely classical considerations, as is adequately reviewed in {[}190{]}. For instance, we can talk about the classical stability of a field and deduce conclusions about the stability of its particles \emph{after} quantization. Thus the necessity of quantization does not display itself until we come to the point (which we will not in this work) of actually requiring such figures as scattering cross \par\clearpage 
\fontsize{13.2}{22.8}\selectfont\setlength{\parskip}{6pt}\setlength{\abovedisplayskip}{11pt}\setlength{\belowdisplayskip}{11pt}\setlength{\abovedisplayshortskip}{5pt}\setlength{\belowdisplayshortskip}{5pt}
\noindent sections and the like. Let me, however, insert a note about the place of magnetic monopoles in today's quantum theory.

The quantum field theory of electrodynamics incorporating Dirac magnetic monopoles (i.e the quantized version of the Dirac-Maxwell theory) has been dubbed QEMD (quantum electromagnetodynamics) in {[}191{]}, which also gives a most exhaustive review of the problem of quantizing Dirac monopoles, including deriving Feynman rules and the renormalization of the theory. It has been proposed that, within an approximation, QEMD is the effective theory for 't~Hooft-Polyakov monopoles {[}192{]}. The theory was founded by Cabibbo and Ferrari {[}20{]}, Schwinger {[}193{]}, and Zwanziger {[}194{]}. Other formulations were later introduced, for example; the one potential formulation {[}195,196{]}, the path-dependent formulation {[}197{]}, and the string formulation {[}198,199{]}. Recently, the so-called order-disorder method was devised in {[}200{]}. An interesting property of quantized Dirac monopole fields is its ability to induce pair production of electrically charged scalar particles. Path integral calculations of such a situation indicated that a magnetic charge \emph{g} creates pairs with charge \emph{e}, orbital angular momentum \(l < eg - 1/2\) and azimuthal component \emph{m}~=~0 {[}201{]}. Updates on pair production rates were reported in {[}202{]}, for both point-like and composite monopoles. The latest QEMD was very recently formulated in {[}203{]}. Some of these methods were found to be mathematically equivalent, but others stand independent, like Cabibbo's. With no experimental data to guide us, it is yet to be seen how magnetic monopoles can be convincingly incorporated in quantum field theory.

\setlength{\parskip}{0pt}
\setlength{\parskip}{0pt}
\clearpage\endgroup\pagestyle{thesis}
\chapterdivider{2}{The Spherical Ansatz}
\setcounter{page}{47}
\begingroup
\pagestyle{chapterone}
\dimen0=\oddsidemargin\oddsidemargin=\evensidemargin\evensidemargin=\dimen0
\addtolength{\footskip}{20pt}
\raggedbottom
\makeatletter
\renewcommand\section{\@startsection{section}{1}{0pt}{11pt}{8pt}{\normalfont\bfseries\fontsize{16.5}{20}\selectfont}}
\makeatother
\setlength{\parindent}{22pt}
\setlength{\parskip}{6pt}
\fontsize{12.5}{21}\selectfont\bfseries
\setlength{\abovedisplayskip}{15pt}
\setlength{\belowdisplayskip}{15pt}
\setlength{\abovedisplayshortskip}{12pt}
\setlength{\belowdisplayshortskip}{12pt}
\fancypagestyle{openinglocal}{\fancyhf{}\fancyfoot[C]{\fontsize{9}{11}\selectfont\bfseries\thepage}\renewcommand{\headrulewidth}{0pt}\renewcommand{\footrulewidth}{0pt}}
\renewcommand{\runningchapter}{Chapter Two : The Spherical Ansatz}
\thispagestyle{openinglocal}
\vspace*{403pt}
{\noindent\fontsize{21}{25}\selectfont\mdseries Chapter 2\par}
\vspace{15pt}
{\noindent\fontsize{20}{24}\selectfont\bfseries\itshape The Spherical Ansatz\par}
\vspace{33pt}

\section*{2.1 Introduction}
Let us now begin introducing the main subject of this thesis. I am going to review the basic formulae upon which we are going to formulate our problem. This chapter starts with a presentation of the spherical ansatz solution of the Yang-Mills equations. The main equations of motion are presented in their different forms. Then the Hamiltonian formulation and the discretization of which are developed.
\clearpage
\fontsize{12.5}{21}\selectfont\bfseries
\fontsize{12.5}{21.5}\selectfont\bfseries\setlength{\parskip}{6pt}\setlength{\abovedisplayskip}{15pt}\setlength{\belowdisplayskip}{15pt}\setlength{\abovedisplayshortskip}{12pt}\setlength{\belowdisplayshortskip}{12pt}
\section*{2.2 The Spherical Ansatz}
In non-Abelian gauge theories coupled to fermions, gauge field configurations with a non-trivial topological charge can cause explicit violation of chirality and baryon number conservation in QCD, and lepton number conservation in the electroweak theory [204,205,206,207,208]. The traditional approach to understanding these effects uses semi-classical barrier penetration where the tunneling solutions are Euclidean instantons [209]. For example, in the electroweak theory the barrier is in the order of 10 TeV; the energy of the sphaleron [210,211], and at energies much below this, fermion number violation is exponentially suppressed. We are now going to review the solutions in the so-called spherical ansatz, originally proposed in [212,213]. An important discussion can be found in [214]. It is based entirely in Minkowski space, and represents the passage of the field configuration \emph{above} the barrier, i.e we are dealing with classically allowed processes.

Let us begin by defining the action for pure $SU(2)$ gauge theory:
\begin{equation}\tag{2.1}
S=-\frac12\int d^4x\,\mathit{tr}\!\left(F_{\mu\nu}F^{\mu\nu}\right),
\end{equation}
where
\begin{equation}\tag{2.2}
F_{\mu\nu}=F_{\mu\nu}^a\frac{\sigma^a}{2}
=\partial_\mu A_\nu-\partial_\nu A_\mu-ig[A_\mu,A_\nu],
\end{equation}
and
\begin{equation}\tag{2.3}
A_\mu=A_\mu^a\left(\frac{\sigma^a}{2}\right),
\end{equation}
$\sigma^a$ being the Pauli matrices. We are using the metric $\eta_{\mu\nu}=\mathit{diag}(-1,+1,+1,+1)$.

The spherical ansatz may be defined as:
\begin{equation}\tag{2.4-a}
A_0(\mathbf{x},t)=\frac1{2g}a_0(r,t)\,\boldsymbol\sigma\cdot\hat{\mathbf{x}}
\end{equation}
\begin{equation}\tag{2.4-b}
A_i(\mathbf{x},t)=\frac1{2g}\left[a_1(r,t)e_i^3+\frac{\alpha(r,t)}r e_i^1+\frac{1+\beta(r,t)}r e_i^2\right],
\end{equation}
where the matrix-valued functions $e_i^k$ are:
\clearpage
\fontsize{13.1}{22.4}\selectfont\bfseries\setlength{\parskip}{8pt}\setlength{\abovedisplayskip}{17pt}\setlength{\belowdisplayskip}{17pt}\setlength{\abovedisplayshortskip}{14pt}\setlength{\belowdisplayshortskip}{14pt}\vspace*{-32pt}
\begin{equation}\tag{2.5}
\begin{aligned}
e_i^1&=\sigma_i-\boldsymbol\sigma\cdot\hat{\mathbf{x}}\,\hat x_i,\\
e_i^2&=i\left[\boldsymbol\sigma\cdot\hat{\mathbf{x}}\,\sigma_i-\hat x_i\right]
=\varepsilon_{ijk}\hat x_j\sigma_k,\\
e_i^3&=\boldsymbol\sigma\cdot\hat{\mathbf{x}}\,\hat x_i,
\end{aligned}
\end{equation}
and $\hat{\mathbf{x}}$ is a unit vector in the radial direction. It will be noted that (2.4) can be interpreted as a magnetic monopole in the limiting case $a_0=a_1=\alpha=\beta=0$. Comparing this form of the potential with that of (1.61), we realize that we are, as expected, dealing with a GNO magnetic monopole.

By substituting the spherical ansatz in the action (2.1) and taking into consideration spherical symmetry, we get
\begin{equation}\tag{2.6}
S=\frac{4\pi}{g^2}\int dt\int_0^\infty dr\left[-\frac14r^2 f_{\mu\nu}f^{\mu\nu}-(D_\mu\chi)^*D^\mu\chi-\frac1{2r^2}(|\chi|^2-1)^2\right]
\end{equation}
where the (1+1) field strength tensor is defined as $f_{\mu\nu}=\partial_\mu a_\nu-\partial_\nu a_\mu$, the covariant indices range from 0 to 1, representing $t$ and $r$ respectively. Also, a (1+1) scalar field $\chi=\alpha+i\beta$, along with its covariant derivative $D_\mu\chi=(\partial_\mu-ia_\mu)\chi$, was introduced. It is the absolute value of this very same scalar field that we will use in plotting the solutions later on. The metric becomes $\eta_{\mu\nu}=\mathit{diag}(-1,+1)$. Now, regularity at $r=0$ dictates that the sum of the coefficients of the $\boldsymbol\sigma\cdot\hat{\mathbf{x}}$ terms in (2.4) vanishes. This results in:
\begin{equation}\tag{2.7}
a_1(r=0,t)=\operatorname{Re}\left(\frac{\partial\chi}{\partial r}\right)_{r=0}.
\end{equation}
Using the Euler-Lagrange equations to deduce the field equations from the `reduced' action (2.6), we find that they are
\begin{equation}\tag{2.8-a}
-\partial^\mu(r^2 f_{\mu\nu})=i\left[(D_\nu\chi)^*\chi-\chi^*(D_\nu\chi)\right]
\end{equation}
\begin{equation}\tag{2.8-b}
\left[-D^2+\frac1{r^2}(|\chi|^2-1)\right]\chi=0.
\end{equation}
\clearpage
\fontsize{13.1}{22.5}\selectfont\bfseries\setlength{\parskip}{7pt}\setlength{\abovedisplayskip}{18pt}\setlength{\belowdisplayskip}{18pt}\setlength{\abovedisplayshortskip}{15pt}\setlength{\belowdisplayshortskip}{15pt}
These are the coupled partial differential equations that need to be solved in order to reach a space-time solution in the fields.

Now, let us give alternate forms of the field equations. Supposing we write the complex scalar field $\chi$ in polar form
\begin{equation}\tag{2.9}
\chi=-i\rho\exp[i\varphi(r,t)],
\end{equation}
where $\rho$ and $\varphi$ are real scalar fields. The field equations take the new form
\begin{equation}\tag{2.10-a}
\partial^\mu(r^2f_{\mu\nu})+2\rho^2(\partial_\nu\varphi-a_\nu)=0
\end{equation}
\begin{equation}\tag{2.10-b}
\partial^\mu\partial_\mu\rho-\rho(\partial^\mu\varphi-a^\mu)(\partial_\mu\varphi-a_\mu)-\frac1{r^2}\rho(\rho^2-1)=0
\end{equation}
\begin{equation}\tag{2.10-c}
\partial^\mu\big[\rho^2(\partial_\mu\varphi-a_\mu)\big]=0.
\end{equation}
Defining a new field $\psi$ by
\begin{equation}\tag{2.11}
r^2f_{\mu\nu}=-2\varepsilon_{\mu\nu}\psi
\end{equation}
gives, for $a_\nu$:
\begin{equation}\tag{2.12}
\varepsilon^{\mu\nu}\partial_\mu a_\nu=\frac{2}{r^2}\psi,
\end{equation}
resulting in the field equations
\begin{equation}\tag{2.13-a}
-\partial_t^2\rho+\partial_r^2\rho-\frac1{\rho^3}(\partial_t\psi)^2+\frac1{\rho^3}(\partial_r\psi)^2-\frac1{r^2}\rho(\rho^2-1)=0
\end{equation}
\begin{equation}\tag{2.13-b}
-\partial_t\left[\frac{\partial_t\psi}{\rho^2}\right]+\partial_r\left[\frac{\partial_r\psi}{\rho^2}\right]-\frac{2\psi}{r^2}=0.
\end{equation}
Now, using the effective action (2.6), and in terms of the fields $\rho$ and $\psi$ defined by (2.9, 11), the total energy is found to be
\clearpage
\fontsize{13.1}{22}\selectfont\bfseries\setlength{\parskip}{7pt}\setlength{\abovedisplayskip}{19pt}\setlength{\belowdisplayskip}{19pt}\setlength{\abovedisplayshortskip}{16pt}\setlength{\belowdisplayshortskip}{16pt}\vspace*{-12pt}
{\fontsize{11.5}{14}\selectfont
\begin{equation}\tag{2.14}
\mathcal E=\frac{8\pi}{g^2}\int_0^\infty dr\left[\frac12(\partial_t\rho)^2+\frac12(\partial_r\rho)^2+\frac1{2\rho^2}(\partial_t\psi)^2+\frac1{2\rho^2}(\partial_r\psi)^2+\frac{\psi^2}{r^2}+\frac{(\rho^2-1)^2}{4r^2}\right]
\end{equation}
}
which restricts the forms of the field variables as $r\to0$ at
\begin{equation}\tag{2.15}
\begin{aligned}
\rho&=1+O\big(r^{1/2+\lambda}\big)\\
\psi&=O\big(r^{1/2+\gamma}\big)
\end{aligned}\qquad\text{for }\lambda,\gamma>0
\end{equation}
in order to get finite energy solutions to (2.13).

Now, consider the solution as existing on the surface of the hyperboloid $z_0^2-z_1^2-z_2^2=-1$ such that
\begin{equation}\tag{2.16-a}
z_0=-\tan w=\frac{1-r^2+t^2}{2r}
\end{equation}
\begin{equation}\tag{2.16-b}
z_1=\frac{\sin\tau}{\cos w}=\frac tr
\end{equation}
\begin{equation}\tag{2.16-c}
z_2=\frac{\cos\tau}{\cos w}=\frac{1+r^2-t^2}{2r}
\end{equation}
where $|\tau|\leq\pi$ and $|w|<\pi/2$ [214]. For a fixed $t$, $\tau$ varies from zero to infinity, $w$ varies from $-\pi/2$ to $+\pi/2$. The field equations become
\begin{equation}\tag{2.17-a}
-\partial_\tau^2\rho+\partial_w^2\rho-\frac1{\rho^3}(\partial_\tau\psi)^2+\frac1{\rho^3}(\partial_w\psi)^2-\frac{\rho(\rho^2-1)}{\cos^2 w}=0
\end{equation}
\begin{equation}\tag{2.17-b}
-\partial_\tau\left[\frac{\partial_\tau\psi}{\rho^2}\right]+\partial_w\left[\frac{\partial_w\psi}{\rho^2}\right]-\frac{2\psi}{\cos^2 w}=0.
\end{equation}
If we assume that there are finite energy solutions that are independent of $\tau$, then the equations finally reduce to
\clearpage
\fontsize{13.0}{21.5}\selectfont\bfseries\setlength{\parskip}{7pt}\setlength{\abovedisplayskip}{16pt}\setlength{\belowdisplayskip}{16pt}\setlength{\abovedisplayshortskip}{13pt}\setlength{\belowdisplayshortskip}{13pt}\vspace*{-12pt}
\begin{equation}\tag{2.18a}
\frac{d^2\rho}{dw^2}+\frac1{\rho^3}\left[\frac{d\psi}{dw}\right]^2-\frac{\rho(\rho^2-1)}{\cos^2w}=0
\end{equation}
\begin{equation}\tag{2.18-b}
\frac d{dw}\left[\frac1{\rho^2}\frac{d\psi}{dw}\right]-\frac{2\psi}{\cos^2w}=0,
\end{equation}
requiring, for finite energy solutions, the following asymptotic form of the field variables for $w=-\pi/2+\varepsilon$, with $0<\varepsilon\ll1$:
\begin{equation}\tag{2.19}
\begin{aligned}
\rho&=1+O(\varepsilon^2)=1+O(r^2),\\
\psi&=O(\varepsilon^2)=O(r^2).
\end{aligned}
\end{equation}
Later, I will return to this particular form of solution with much more to say.

\section*{2.3 Hamiltonian Formulation}
The field equations (2.8) were derived from the action (2.6) using the Euler-Lagrange equations. Now we are going to define the problem in Hamilton's canonical formulation, as was done in [215]. The authors were working in the electroweak model, having an action similar to (2.1) with additional terms for the Higgs field. The following differs from their formulation only in the fact that I have removed all the terms containing the Higgs field.

The conjugate momenta of the fields $\chi$ and $a_1$ are defined as follows:
\begin{equation}\tag{2.20}
E=\frac1{4\pi}\frac{\partial\mathcal L}{\partial\dot a_1}=r^2(\partial_0a_1-\partial_1a_0)
\end{equation}
\begin{equation}\tag{2.21}
p=\frac1{4\pi}\frac{\partial\mathcal L}{\partial\dot\chi^*}=D_0\chi,
\end{equation}
where, of course, $\mathcal L$ is the Lagrangian density function for the action (2.6), i.e its integrand. Physically; $a_1$ may be interpreted as the electric potential, and $E$ as the electric field multiplied by $r^2$.
\clearpage
\fontsize{13.1}{22}\selectfont\bfseries\setlength{\parskip}{7pt}\setlength{\abovedisplayskip}{16pt}\setlength{\belowdisplayskip}{16pt}\setlength{\abovedisplayshortskip}{13pt}\setlength{\belowdisplayshortskip}{13pt}
The Hamiltonian density is hence found to be
\begingroup\fontsize{13.0}{19.5}\selectfont
\begin{equation}\tag{2.22}
\mathcal H=4\pi\left[\frac{E^2}{2r^2}+|p|^2+|D_r\chi|^2+\frac{(|\chi|^2-1)^2}{2r^2}-a_0\left[-\partial_rE+i(p^*\chi-\chi^*p)\right]\right].
\end{equation}
\endgroup
Variation with respect to $a_0$ gives the Gaussian constraint:
\begin{equation}\tag{2.23}
\partial_rE=i(p^*\chi-\chi^*p).
\end{equation}
In the temporal gauge ($A_0=a_0=0$), equations (2.20) and (2.21) become
\begin{equation}\tag{2.24}
E(r)=r^2\partial_0a_1
\end{equation}
\begin{equation}\tag{2.25}
p(r)=\partial_0\chi.
\end{equation}
The evolution of these variables is generated by the given Hamiltonian (2.22). Equation (2.23) expresses the invariance of the system under time independent local gauge transformations and is going to be imposed as a constraint on the initial configuration. It is conserved by the equations of motion at any later moment in time.

\section*{2.4 Discretization of the System}
The only spatial coordinate is the radial dimension $r$. The lattice can thus be imagined as a straight line in $r$. I will present the discretization scheme of the authors of [215] as they proposed it, and in the next chapter I will present the scheme I have personally used.

The space is divided into $N$ subintervals or links, each of length $\Delta r$. Thus the total length of the lattice is $L=N\Delta r$. The position vector of each node has a length $r_j=j\Delta r$, where $j=0\ldots N$. The potential $a_1$ is identified on the links between the nodes, thus we will assume the position vector of the links as that which gives the location of their mid-points; $r_{j+1/2}=(j+1/2)\Delta r$. The variables will be designated as follows:
\clearpage
\fontsize{12.5}{21.5}\selectfont\bfseries\setlength{\parskip}{8pt}\setlength{\abovedisplayskip}{20pt}\setlength{\belowdisplayskip}{20pt}\setlength{\abovedisplayshortskip}{17pt}\setlength{\belowdisplayshortskip}{17pt}\vspace*{-9pt}
\begin{align}
 a_0&=a_{0,j}(t) &j&=1\cdots N-1 \tag{2.26-a}\\[8pt]
 a_1&=a_j(t) &j&=0\cdots N-1 \tag{2.26-b}\\[8pt]
 \chi&=\chi_j(t) &j&=1\cdots N-1 \tag{2.26-c}\\[8pt]
 E&=E_j(t) &j&=0\cdots N-1 \tag{2.26-d}\\[8pt]
 p&=p_j(t) &j&=1\cdots N-1. \tag{2.26-e}
\end{align}
Now, the continuum covariant spatial derivatives are replaced by covariant finite differences;
\begin{equation}\tag{2.27}
D_r\chi=\frac{\exp[-ia_j\Delta r]\chi_{j+1}-\chi_j}{\Delta r}
\qquad j=0\cdots N-1,
\end{equation}
and can be thought of as being defined on the links themselves. The discretized Lagrangian takes the form
{\fontsize{11.0}{15}\selectfont
\begin{equation}\tag{2.28}
\begin{aligned}
\mathcal L={}&4\pi\sum_{j=0}^{N-1}\left\{\frac{r_{j+1/2}^2}{2}\left(\partial_0a_j-\frac{a_{0,j+1}-a_{0,j}}{\Delta r}\right)^2
-\frac{|\exp(-ia_j\Delta r)\chi_{j+1}-\chi_j|^2}{\Delta r^2}\right\}\Delta r\\[5pt]
&+4\pi\sum_{j=1}^{N-1}\left\{|(\partial_0-ia_{0,j})\chi_j|^2-\frac1{2r_j^2}(|\chi_j|^2-1)^2\right\}\Delta r,
\end{aligned}
\end{equation}
}
and the conjugate momenta become
\begin{equation}\tag{2.29}
E_j=\frac1{4\pi\Delta r}\frac{\partial\mathcal L}{\partial(\partial_0a_j)}
=r_{j+1/2}^2\left(\partial_0a_j-\frac{a_{0,j+1}-a_{0,j}}{\Delta r}\right)\quad j=0\cdots N-1
\end{equation}
\begin{equation}\tag{2.30}
p_j=\frac1{4\pi\Delta r}\frac{\partial\mathcal L}{\partial(\partial_0\chi_j^*)}
=\partial_0\chi_j-ia_{0,j}\chi_j\quad j=0\cdots N.
\end{equation}
Finally the Hamiltonian on the lattice is
\clearpage
\fontsize{13.1}{23}\selectfont\bfseries\setlength{\parskip}{8pt}\setlength{\abovedisplayskip}{23pt}\setlength{\belowdisplayskip}{23pt}\setlength{\abovedisplayshortskip}{20pt}\setlength{\belowdisplayshortskip}{20pt}\vspace*{-12pt}
{\fontsize{11.3}{15}\selectfont
\begin{equation}\tag{2.31}
\begin{aligned}
\mathcal H={}&4\pi\sum_{j=0}^{N-1}\left\{\frac{E_j^2}{2r_{j+1/2}^2}+\frac{|\exp(-ia_j\Delta r)\chi_{j+1}-\chi_j|^2}{\Delta r^2}\right\}\Delta r\\[4pt]
&+4\pi\sum_{j=1}^{N-1}\left\{|p_j|^2+\frac1{2r_j^2}(|\chi_j|^2-1)^2 \right.\\
&\left.\hspace{25mm}+a_{0,j}\left[-\frac{E_j-E_{j-1}}{\Delta r}+i(p_j^*\chi_j-\chi_j^*p_j)\right]\right\}\Delta r,
\end{aligned}
\end{equation}
}
from which, the Gauss constraint (2.23) becomes,
\begin{equation}\tag{2.32}
\frac{E_j-E_{j-1}}{\Delta r}=i(p_j^*\chi_j-\chi_j^*p_j)
\qquad j=1\cdots N-1.
\end{equation}
Hamilton's canonical equations on the lattice follow directly from (2.31) as
\begin{equation}\tag{2.33-a}
\frac{da_j}{dt}=\frac{E_j}{r_{j+1/2}^2}\qquad j=0\cdots N-1,
\end{equation}
\begin{equation}\tag{2.33-b}
\frac{d\chi_j}{dt}=p_j\qquad j=1\cdots N-1,
\end{equation}
{\fontsize{11.3}{15}\selectfont
\begin{equation}\tag{2.33-c}
\frac{dE_j}{dt}=i\frac{\chi_{j+1}^*\exp(ia_j\Delta r)\chi_j-\chi_j^*\exp(-ia_j\Delta r)\chi_{j+1}}{\Delta r}
\quad j=0\cdots N-1,
\end{equation}
\begin{equation}\tag{2.33-d}
\begin{aligned}
\frac{dp_j}{dt}={}&\frac{\exp(-a_j\Delta r)\chi_{j+1}-\chi_j}{\Delta r^2}+\frac{\exp(a_{j-1}\Delta r)\chi_{j-1}-\chi_j}{\Delta r^2}\\
&-\frac1{r_j^2}\chi_j(|\chi_j|^2-1)\qquad j=1\cdots N-1.
\end{aligned}
\end{equation}
}
The source [215] goes on to describe its numerical integration method, initial configurations and then discusses its problem. We will stop here, since that was all we needed to know in order to formulate our own particular problem.
\par\clearpage\endgroup

\chapterdivider{3}{Formulation}
\setcounter{page}{59}
\begingroup
\pagestyle{chapterone}
\dimen0=\oddsidemargin\oddsidemargin=\evensidemargin\evensidemargin=\dimen0
\addtolength{\footskip}{20pt}
\raggedbottom
\makeatletter
\renewcommand\section{\@startsection{section}{1}{0pt}{11pt}{8pt}{\normalfont\bfseries\fontsize{16.5}{20}\selectfont}}
\makeatother
\setlength{\parindent}{22pt}
\setlength{\parskip}{6pt}
\fontsize{12.5}{21}\selectfont\bfseries
\setlength{\abovedisplayskip}{15pt}
\setlength{\belowdisplayskip}{15pt}
\setlength{\abovedisplayshortskip}{12pt}
\setlength{\belowdisplayshortskip}{12pt}
\fancypagestyle{openinglocal}{\fancyhf{}\fancyfoot[C]{\fontsize{9}{11}\selectfont\bfseries\thepage}\renewcommand{\headrulewidth}{0pt}\renewcommand{\footrulewidth}{0pt}}
\renewcommand{\runningchapter}{Chapter Three : Formulation}
\thispagestyle{openinglocal}
\vspace*{429pt}
{\noindent\fontsize{21}{25}\selectfont\mdseries Chapter 3\par}
\vspace{15pt}
{\noindent\fontsize{20}{24}\selectfont\bfseries\itshape Formulation\par}
\vspace{45pt}


\section*{3.1 Introduction}

In this chapter, we will define the problem, and then begin its formulation. All the work done here is original, and relates directly to the results displayed in chapter four and the final conclusion.
\clearpage
\fontsize{13.3}{23.4}\selectfont\bfseries\setlength{\parskip}{9pt}\setlength{\abovedisplayskip}{18pt}\setlength{\belowdisplayskip}{18pt}\setlength{\abovedisplayshortskip}{15pt}\setlength{\belowdisplayshortskip}{15pt}
\section*{3.2 The Importance of the Spherical Ansatz}

As mentioned in section 2.2, the solutions of the Yang-Mills equations in the spherical ansatz (2.4) can have a monopole/dyon interpretation in the limiting case $a_0=a_1=\alpha=\beta=0$, representing monopole behavior in the far field region. A note must be inserted here as to the importance of this particular representation. The spherical ansatz is dependent on all of the three polar co-ordinates $r$, $\theta$ and $\varphi$; equations (2.5). It is, however, spherically symmetric in the sense that it is rotationally invariant. In other words, if we consider the total angular momentum operator \textbf{J} of the system as being the sum of the three operators \textbf{L}, \textbf{S}, and \textbf{T}, representing the orbital, spin, and isospin angular momenta respectively, then this operator commutes with the fields, which is equivalent to saying that the total angular momentum vanishes; $j=0$. In fact, it has been shown that all $j>0$ fields are stable [69], and that the spherical ansatz is \emph{the most general expression} that represents $j=0$ fields. Thus the conclusions we are aiming for are general enough to cover \emph{all} rotationally invariant GNO magnetic monopoles in non-Abelian theories.

\section*{3.3 The Monopole's Classical Stability}

Let us go back to equations (2.8) and study the classical stability of their solutions in a way reminiscent of the calculations performed in section 1.7. If we assume a pure magnetic monopole field, i.e no electric field, then we may put $f_{\mu\nu}=a_\mu=0$. We are interested in equation (2.8-b), the equation of motion of the field $\chi$. Its classical stability signifies the stability of the monopole solution. What we are going to do is expand the equation and linearize around the zero values of $\alpha$ and $\beta$. The equation, again, is
\begin{equation}\tag{2.8-b}
\left[-D^2+\frac{1}{r^2}(|\chi|^2-1)\right]\chi=0,
\end{equation}
resulting in
\par\clearpage 
\fontsize{13.1}{22}\selectfont\bfseries\setlength{\parskip}{7pt}\setlength{\abovedisplayskip}{20pt}\setlength{\belowdisplayskip}{20pt}\setlength{\abovedisplayshortskip}{17pt}\setlength{\belowdisplayshortskip}{17pt}\vspace*{-33pt}
\begin{equation}\tag{3.1}
-D^2\chi+\frac{1}{r^2}(\chi^*\chi)\chi-\frac{1}{r^2}\chi=0.
\end{equation}

The covariant Laplacian, after eliminating the electric field becomes
\begin{equation}\tag{3.2}
-D^\mu D_\mu\chi=-\partial^\mu\partial_\mu\chi
=-\partial^\mu\partial_\mu\alpha-i\partial^\mu\partial_\mu\beta.
\end{equation}
Then
\begin{equation}\tag{3.3-a}
|\chi|^2=\chi^*\chi=(\alpha-i\beta)(\alpha+i\beta)=\alpha^2+\beta^2
\end{equation}
\begin{equation}\tag{3.3-b}
|\chi|^2\chi=(\chi^*\chi)\chi=(\alpha^2+\beta^2)(\alpha+i\beta).
\end{equation}
Ignoring the quadratic terms results in the vanishing of the second term in equation (3.1), which becomes
\begin{equation}\tag{3.4}
\left(-\partial^\mu\partial_\mu-\frac{1}{r^2}\right)\chi=0,
\end{equation}
which can be written as a Shr\"odinger type equation;
\begin{equation}\tag{3.5}
\hat H\chi=\left(-\frac{d^2}{dr^2}-\frac1{r^2}\right)\chi
=-\frac{d^2}{dt^2}\chi.
\end{equation}
The operator $\hat H$ has \emph{conformal symmetry}: Apply $\hat H$ on a function $\psi(r)$ with eigenvalues $\Lambda$ as follows:
\begin{equation}\tag{3.6}
\hat H\psi(r)=\left(-\partial_r^2-\frac1{r^2}\right)\psi(r)=\Lambda\psi.
\end{equation}
Now, if we first make the replacement $r\rightarrow\gamma r'$, then apply $\hat H$, we get, instead of (3.6):
\begin{equation}\tag{3.7}
\hat H\psi(\gamma r')=\left(-\frac1{\gamma^2}\partial_{r'}^2
-\frac1{\gamma^2}\frac1{r'^2}\right)\psi(\gamma r')=\Lambda\psi(\gamma r')
\end{equation}
\par\clearpage 
\fontsize{13.2}{23}\selectfont\bfseries\setlength{\parskip}{10pt}\setlength{\abovedisplayskip}{19pt}\setlength{\belowdisplayskip}{19pt}\setlength{\abovedisplayshortskip}{16pt}\setlength{\belowdisplayshortskip}{16pt}\vspace*{-12pt}
\begin{equation}\tag{3.8}
=\left(-\partial_{r'}^2-\frac1{r^2}\right)\psi(\gamma r)
=\gamma^2\Lambda\psi(\gamma r).
\end{equation}
Now, since $\gamma$ is arbitrary, the eigenvalues of $\hat H$ scan \emph{all} the real number spectrum \emph{including} the negative values which means that the solution is unstable under small perturbations [11,190].

Another way is to calculate the expectation value of $\hat H$;
\begin{equation}\tag{3.9}
\langle\hat H\rangle=\int_0^\infty\!\left(\chi^*\hat H\chi\right)\,dr,
\end{equation}
for certain choices of functions, and with the knowledge that if the expectation value results in negative values for at least \emph{one} function, then the instability proof is concluded. Let us choose
\begin{equation}\tag{3.10}
\chi=r\exp(-r/m),
\end{equation}
where $m$ is a positive real number, the expectation value is
\begin{equation}\tag{3.11}
\langle\hat H\rangle=\int_0^\infty\!dr\,r\exp(-r/m)
\left(-\partial_r^2-\frac1{r^2}\right)\bigl[r\exp(-r/m)\bigr],
\end{equation}
resulting, after straightforward calculations, into
\begin{equation}\tag{3.12}
\langle\hat H\rangle=-\frac m4.
\end{equation}
Thus, $\hat H$ has at least one negative eigenvalue, i.e instability.

\section*{3.4 Talking Stability}

So, we have established the classical instability of magnetic monopole solutions in the spherical ansatz. What does it mean? How does an unstable monopole develop \par\clearpage 
\fontsize{13.2}{23}\selectfont\bfseries\setlength{\parskip}{9pt}\setlength{\abovedisplayskip}{20pt}\setlength{\belowdisplayskip}{20pt}\setlength{\abovedisplayshortskip}{17pt}\setlength{\belowdisplayshortskip}{17pt}
\noindent with time? As touched upon briefly in chapter 1, the literature assumes two ways for the instability to manifest itself. The first is the decay of the monopole by emitting non-Abelian radiation, or gluons. The second is the breaking up of the monopole into smaller monopoles with smaller values of charge and so on until stability is reached. Which, if any, of these alternatives is the correct one? One way to find out is to solve the equations of motion and trace the time evolution of the solutions; in other words, find out, non-perturbatively, what happens to the monopole with the passage of time. For this purpose, we will adapt the discrete equations described in section 2.4.

\section*{3.5 The Lattice}

In adopting the methods of chapter 2, I have made a few changes that were dictated upon me by considerations of the particular compiler used in programming the problem. For this purpose I have employed the use of the Microsoft FORTRAN~32 Visual Workbench Version 1, operating under Microsoft Windows version 3.11 for Workgroups. The results were stored in sequential files, then were read by Excel version 6 and Matlab version 4, using routines specifically designed to display the outputs in two and three dimensional plots.

The lattice has been subdivided into $N-1$ links connecting $N$ nodes. The first node, labeled 1, is the point of origin. The last node, labeled $N$, represents spatial infinity. The interval width is $\Delta r$. Thus the length of the lattice is
\begin{equation}\tag{3.13}
L=(N-1)\Delta r.
\end{equation}
The field variables are:
\begin{equation}\tag{3.14-a}
a_j=a_{1,j}\qquad j=1\cdots N-1
\end{equation}
\begin{equation}\tag{3.14-b}
\chi_j\qquad j=2\cdots N-1
\end{equation}
\par\clearpage 
\fontsize{12.5}{21}\selectfont\bfseries\setlength{\parskip}{5pt}\setlength{\abovedisplayskip}{15pt}\setlength{\belowdisplayskip}{15pt}\setlength{\abovedisplayshortskip}{12pt}\setlength{\belowdisplayshortskip}{12pt}
with conjugate momenta:
\begin{equation}\tag{3.14-c}
\hspace*{-22pt}E_j\hspace{4em}j=1\cdots N-1\hspace*{22pt}
\end{equation}
\begin{equation}\tag{3.14-d}
\hspace*{-22pt}p_j\hspace{4em}j=2\cdots N-1.\hspace*{22pt}
\end{equation}
The boundary conditions imposed are
\begin{equation}\tag{3.15}
\hspace*{-22pt}\chi_1=-i\qquad\qquad\chi_N=0,\hspace*{22pt}
\end{equation}
and introducing
\begin{equation}\tag{3.16}
\hspace*{-22pt}\rho=|\chi|\hspace*{22pt}
\end{equation}
gives
\begin{equation}\tag{3.17}
\hspace*{-22pt}\rho_1=1\qquad\qquad\rho_N=0.\hspace*{22pt}
\end{equation}
The condition $\chi_N=0$ is necessary in order for the initial state to behave as a magnetic monopole in the far field region, as can be inferred by referring to equations (2.4).

The position vector of each node is defined to be $r_j=(j-1)\Delta r$, and for the links it is $r_{j-1/2}=(j-1/2)\Delta r$.

The discretized canonical equations are hence:
\begin{equation}\tag{3.18-a}
\hspace*{-16pt}\dot a_j=\frac{da_j}{dt}=\frac{E_j}{r_{j-1/2}^{2}}
\hspace{4em}j=1\cdots N-1\hspace*{16pt}
\end{equation}
\begin{equation}\tag{3.18-b}
\hspace*{-16pt}\dot\chi_j=\frac{d\chi_j}{dt}=p_j\hspace{4em}j=2\cdots N-1\hspace*{16pt}
\end{equation}
\begin{equation}\tag{3.18-c}
\hspace*{-16pt}\dot E_j=\frac{dE_j}{dt}=\frac2{\Delta r}\operatorname{Im}
\!\left(\chi_j^*e^{-ia_j\Delta r}\chi_{j+1}\right)
\hspace{4em}j=1\cdots N-1\hspace*{16pt}
\end{equation}
\begin{equation}\tag{3.18-d}
\begin{aligned}[b]
\dot p_j=\frac{dp_j}{dt}&=\frac{e^{-ia_j\Delta r}\chi_{j+1}
+e^{ia_{j-1}\Delta r}\chi_{j-1}-2\chi_j}{\Delta r^2}
-\frac1{r_j^2}\chi_j(|\chi_j|^2-1),\\
&\hspace{10em} j=2\cdots N-1.
\end{aligned}
\end{equation}
\par\clearpage 
\fontsize{13.1}{22.5}\selectfont\bfseries\setlength{\parskip}{9pt}\setlength{\abovedisplayskip}{18pt}\setlength{\belowdisplayskip}{18pt}\setlength{\abovedisplayshortskip}{15pt}\setlength{\belowdisplayshortskip}{15pt}
Now, an algorithm is needed for solving equations (3.18). I have used the Euler equations:
\begin{equation}\tag{3.19}
\begin{aligned}
\left.\begin{aligned}
a_j'&=a_j+\Delta t\,\frac{da_j}{dt}\\
E_j'&=E_j+\Delta t\,\frac{dE_j}{dt}
\end{aligned}\right\}&\quad j=1\cdots N-1\\[6pt]
\left.\begin{aligned}
\chi_j'&=\chi_j+\Delta t\,\frac{d\chi_j}{dt}\\
p_j'&=p_j+\Delta t\,\frac{dp_j}{dt}
\end{aligned}\right\}&\quad j=2\cdots N-1,
\end{aligned}
\end{equation}
with the understanding that the primed variables denote the values at the next time node, and $\Delta t$ is the increment in time. Using (3.19) results in an error of the order of $(\Delta r^2)$. Different values for the space and time intervals were tried until a satisfactory error margin was reached.

Now, it is possible to use equations (3.18-b) and (3.18-d) to define a magnetic monopole solution without an electric charge. In which case, the phase in $\chi$ is taken to be a constant, such that we are able to put zero values of the field $a$ in the equations. In order to consider a dyon, equations (3.18-a) and (3.18-c) are added. We need not, however, introduce initial values for the electric field, because it will develop itself from $\chi$'s initial configuration as described below.

Working from the disctretized Gaussian Law (2.32), we get
\begin{equation}\tag{3.20}
E_j=E_{j-1}+2\Delta r\operatorname{Im}(\chi_j^*p_j),
\end{equation}
defining the values of $E$ at time $t=0$. The Gauss condition, as mentioned in chapter 2, is trusted to remain valid at all subsequent times. Initially, however, the value of $E_1$ is required. Discretizing equation (2.7) results in:
\begin{equation}\tag{3.21}
E_1=\left(\frac{\Delta r}{2}\right)^2
\operatorname{Re}\!\left[\frac{d}{dt}\left(\frac{\chi_2-\chi_1}{\Delta r}\right)\right]
=\frac{\Delta r}{4}\operatorname{Re}(p_1),
\end{equation}
\par\clearpage 
\fontsize{13.0}{22}\selectfont\bfseries\setlength{\parskip}{7pt}\setlength{\abovedisplayskip}{16pt}\setlength{\belowdisplayskip}{16pt}\setlength{\abovedisplayshortskip}{13pt}\setlength{\belowdisplayshortskip}{13pt}
\noindent then we have to have a value for $p_1$ first. The initial values of $p$ are calculated as an isorotation of $\chi$ as follows:
\begin{equation}\tag{3.22}
p_j=-i\omega\chi_j,
\end{equation}
whereas the function $\omega$ is defined such that $\omega\xrightarrow{r=0}0$ and $\omega\xrightarrow{r=\infty}\mathit{const}$. Hence everything rests on the initial values of $\chi$ and $\omega$, which we will now discuss.

\section*{3.6 The Initial State of the System}

Defining the initial configuration of the system is arbitrary, as long as the boundary conditions are satisfied. Thus, in my computer run, three different initial states were used.

1) The first form of initial states is defined as follows:
\begin{equation}\tag{3.23-a}
\chi_j=-i\frac{\alpha^2}{\alpha^2+r_j^2}
\end{equation}
\begin{equation}\tag{3.23-b}
\omega_j=f\frac{r_j^2}{\beta^2+r_j^2}
\end{equation}
where $\alpha$, $\beta$, and $f$ are parameters that control the shape of the solution. This is the form which we are going to use in most of the plots by varying the different parameters and studying the effects. It is the most general form of the three.

2) The second form proposed is:
\begin{equation}\tag{3.24-a}
\chi_j=-i\frac{\mu r_j}{\sinh(\mu r_j)}
\end{equation}
\begin{equation}\tag{3.24-b}
\omega_j=\frac1{r_j}\left[\frac{\mu r_j}{\tanh(\mu r_j)}-1\right],
\end{equation}
where $\mu$ is a shape-controlling parameter. This form is the exact Euclidean dyon solution established in equations (1.55, 56).

\par\clearpage 
\fontsize{13.3}{23}\selectfont\bfseries\setlength{\parskip}{9pt}\setlength{\abovedisplayskip}{21pt}\setlength{\belowdisplayskip}{21pt}\setlength{\abovedisplayshortskip}{18pt}\setlength{\belowdisplayshortskip}{18pt}
3) Finally, the third and final form is the solution of [214] described in section 2.2. It is dependent on the two parameters $w$ and $\tau$ defined by equations (2.16). The form we are going to use is initially $w$-dependent only. A question which we will attempt to answer is whether these solutions are stable under $\tau$-dependent perturbations.

In order to incorporate this solution in our program we will restrict ourselves to pure monopoles, and, using (2.16) with the field equations, it may be shown that the initial configuration, which is only dependent on $w$, is a solution of the ordinary differential equation
\begin{equation}\tag{3.25}
\frac{d^2\chi}{dr^2}+\frac{2r}{1+r^2}\frac{d\chi}{dr}
+\frac{\chi(1-|\chi|^2)}{r^2}=0
\end{equation}
with
\begin{equation}\tag{3.26}
p(r,t=0)=\left.\frac{\partial}{\partial t}\chi(r,t)\right|_{t=0}=0.
\end{equation}
The discretization was attained using a finite difference formulation of (3.25) as follows
\begin{equation}\tag{3.27}
\frac{\chi_{j+1}-2\chi_j-\chi_{j-1}}{\Delta r^2}
+\frac{2r_j}{(1+r_j^2)\Delta r}(\chi_{j+1}-\chi_j)
+\frac{\chi_j}{r_j^2}(1-\chi_j^2)=0;
\end{equation}
\begin{equation}\tag{3.28}
\chi_{j+1}=\Delta r^2\!\left[\frac{2r_j}{(1+r_j^2)\Delta r}
(\chi_j-\chi_{j+1})+\frac{\chi_j}{r_j^2}(\chi_j^2-1)\right]
+2\chi_j+\chi_{j-1},
\end{equation}
where $\chi$, in equations (3.25-28), is understood to be the initial value, i.e at time $t=0$.

The behavior of the initial field near $r=0$ is given by
\begin{equation}\tag{3.29}
\left.\chi(r\approx0)\right|_{t=0}=-i(1-\lambda r^2)+O(r^4),
\end{equation}
\par\clearpage 
\fontsize{12.8}{22.0}\selectfont\bfseries\setlength{\parskip}{9pt}\setlength{\abovedisplayskip}{18pt}\setlength{\belowdisplayskip}{18pt}\setlength{\abovedisplayshortskip}{15pt}\setlength{\belowdisplayshortskip}{15pt}
\noindent where $\lambda$ is found by imposing the condition that the value of the field is zero at radial infinity, with vanishing slope, and the higher order terms are ignored. Now, in order to avoid singularity complications, take
\begin{equation}\tag{3.30}
\chi(r\approx\varepsilon)=-i(1-\lambda\varepsilon^2),
\end{equation}
where $\varepsilon$ is a very small number. Consequently;
\begin{equation}\tag{3.31}
\left.\frac{\partial}{\partial r}\chi(r,t)\right|_{t=0}=-2\lambda\varepsilon.
\end{equation}
\vspace{16pt}
After finding the solution to (3.28) with the above conditions, it is fed in the program instead of (3.23) and (3.24) and the results are observed. A perturbation is added and its consequences are recorded. It is important to keep in mind that the solution of [214] in its present form is dependent only on $w$, adding a perturbation results in forcing it to depend on $\tau$ also.

\section*{3.7 Adding a Perturbation}

The last thing that should be considered is that we need to add a small perturbation to the monopole solution in order to study its stability. A perturbation function can be any function with an appropriate shape. In order to preserve finitness and continuity, the function is chosen as a `resonance-like' form. It has a distinct start at a certain value of $r$, so that we would be able to define the perturbation far enough from the core to simulate the far field region. The following function was the choice used for a \emph{static} perturbation
\begin{equation}\tag{3.32}
\textit{perturbation}=\begin{cases}
0 & r\le r_0\\[3pt]
a e^{-4c^2}(r-r_0)^2e^{-\frac{(r-r_0)}{c}} & r>r_0
\end{cases}
\end{equation}
where $r_0$ is the point of start of the perturbation, $a$ is its amplitude, and $c$ is a parameter that controls the width of the perturbation. Then at the initial state we make the replacement $\chi\longrightarrow\chi+\textit{perturbation}$.

\clearpage
\fontsize{13.1}{22}\selectfont\bfseries\setlength{\parskip}{6pt}\setlength{\abovedisplayskip}{13pt}\setlength{\belowdisplayskip}{13pt}\setlength{\abovedisplayshortskip}{10pt}\setlength{\belowdisplayshortskip}{10pt}
In order to get a time-dependent perturbation; $p$, at the initial state, is defined:
\begin{equation}\tag{3.33}
p_j=k\times\textit{perturbation},
\end{equation}
where $k$ is constant. The definition (3.33) results in a perturbation that increases in height in the first few seconds after its initial appearance in the path of the monopole (which is taken to be at $t=0$).

\par\clearpage\endgroup

\setlength{\parskip}{0pt}\fontsize{16}{20}\selectfont

\chapterdivider{4}{Time Evolution of the\\ Monopole}
\pagestyle{latechapter}
\setcounter{page}{73}
\clearpage\renewcommand{\runningchapter}{Chapter Four : Time Evolution of the Monopole}
\thispagestyle{latefront}\vspace*{470pt}
{\noindent\fontsize{18}{22}\selectfont Chapter 4\par}
\vspace{22pt}
{\noindent\fontsize{17}{21}\selectfont\itshape Time Evolution of the Monopole\par}
\vspace{33pt}
\setlength{\parskip}{5pt}\fontsize{12.5}{18}\selectfont\bfseries
\makeatletter
\renewcommand\section{\@startsection{section}{1}{0pt}{11pt}{4pt}{\normalfont\bfseries\fontsize{16.5}{20}\selectfont}}
\renewcommand\subsection{\@startsection{subsection}{2}{0pt}{10pt}{4pt}{\normalfont\bfseries\fontsize{15.5}{19}\selectfont}}
\makeatother

\section*{4.1 Introduction}

Now it is time for the results. In this chapter, the parameter variation is described first, then the plots of the programs written to simulate the equations of chapter 3 are displayed in both two and three dimensional formats.
\clearpage
\setlength{\parskip}{8pt}\fontsize{14}{20}\selectfont\bfseries
\section*{4.2 The Parameters}

The equations of the last chapter contain different parameters that need to be determined. The first thing to be defined is the lattice itself. The interval width and time increment are taken to be:

\begin{equation}\tag{4.1}
\Delta r = 0.1
\end{equation}

\begin{equation}\tag{4.2}
\Delta t = 0.0005,
\end{equation}

\noindent kept the same for all runs. Now, two values for the length of the lattice \emph{L} were used. For the first two initial states, it was 50, in 501 nodes. For the solution of {[}214{]}, it was 400, in 4001 nodes. This was done because in the last case, an important condition was to have zero slope at radial infinity, thus the plot is calculated at full lattice lengths, but its time evolution is only allowed to go for a short distance, in order to better simulate infinity.

\vspace{24pt}\noindent Now, exact monopole solutions of a pure Yang-Mills theory are necessarily of the infinite energy point type, while our initial configurations are not static solutions of the field equations. Thus, trying different shapes of the initial states reduces this element of arbitrariness. This is done by varying the values of \(\alpha\), \(\beta\), \(f\), and \(\mu\). The perturbation parameters \emph{a}, \(r_{0}\), \emph{c}, and \emph{k} are also assigned different values.

\vspace{24pt}\noindent For the solution of [214], \(\varepsilon\) should be as small and as near zero as possible, for which, the algorithm simulating equation (3.28) is run iteratively with varying values of \(\lambda\) until the field approaches zero value and zero slope at the last node (radial infinity). The value of the field at the last node \(\chi_N\) will never actually be zero, not in a numerical computer run. It was observed that it changes its value in small increments, thus at a certain value of \(\varepsilon\) and \(\lambda\), it is equal to, say, a value \(x\), the next change in \(\lambda\) results in \(\chi_N\) dropping to \(- x\). Zero is never really attained.

\clearpage\noindent For \(\varepsilon\), I have chosen the value \(\varepsilon=0.001\). Then, a check on the value of \(\chi_N\) and its slope after each increment in \(\lambda\) was incorporated in the program. Allowing \(\chi_N\) to drop below a value of 0.001, the slope of the last two nodes (radial infinity) was found to have a value of \(-0.00042321\). This was considered close enough to zero to be efficient. The value of \(\lambda\) was then found to be \(\lambda=0.51778\). With these results, values of the scalar field \(\chi\) are now ready to be fed in the main program as the initial state of the monopole representing the solution of {[}214{]}.

\vspace{14pt}\noindent Now, in section 2.3, it was claimed that equation (2.23), Gauss' Law, will remain valid at all times. This claim was repeated with its discretized form (3.20). In order to validate this numerically, I have incorporated in the program a check on the difference between the right and left hand sides of equation (3.20), for all times. The value of this difference was of the order of \(10^{-5}\) at its highest. Close enough to zero for this numerical computation. Thus the claim of the validity of Gauss' Law is confirmed.

\vspace{12pt}
\section*{4.3 The Plots}

Let us now study the plots, each in turn. This section is divided into several subsections, each dedicated to a group of plots. I will attempt an exhaustive analysis of each figure in turn.

\vspace{12pt}
\subsection*{4.3.1 A Pure Magnetic Monopole}

The first three figures; 4.1 through 4.3, show the time evolution of a pure magnetic monopole having the initial configuration

\begin{equation}\tag{3.23-a}
\chi_j=-i\frac{\alpha^2}{\alpha^2+r_j^2}.
\end{equation}

The scalar field \(\rho\) starts with the given general form at \emph{t}~=~0, then its boundary starts to move in the radial direction at the speed of light, whilst keeping its form mostly intact. It will be noticed that a peak appears at the top of the curve. It grows in size in the first few seconds and then retains its form.

\clearpage\noindent Figure 4.1 shows the scalar field with the parameter \(\alpha=1\). Close comparison with figures 4.2 (\(\alpha=0.5\)) and 4.3 (\(\alpha=5\)), will convince the reader that the only effect \(\alpha\) has on the solution is the widening or narrowing of the initial core. Later evolution of the field retains that original form.

\clearpage\setcounter{page}{78}
\scannedplate{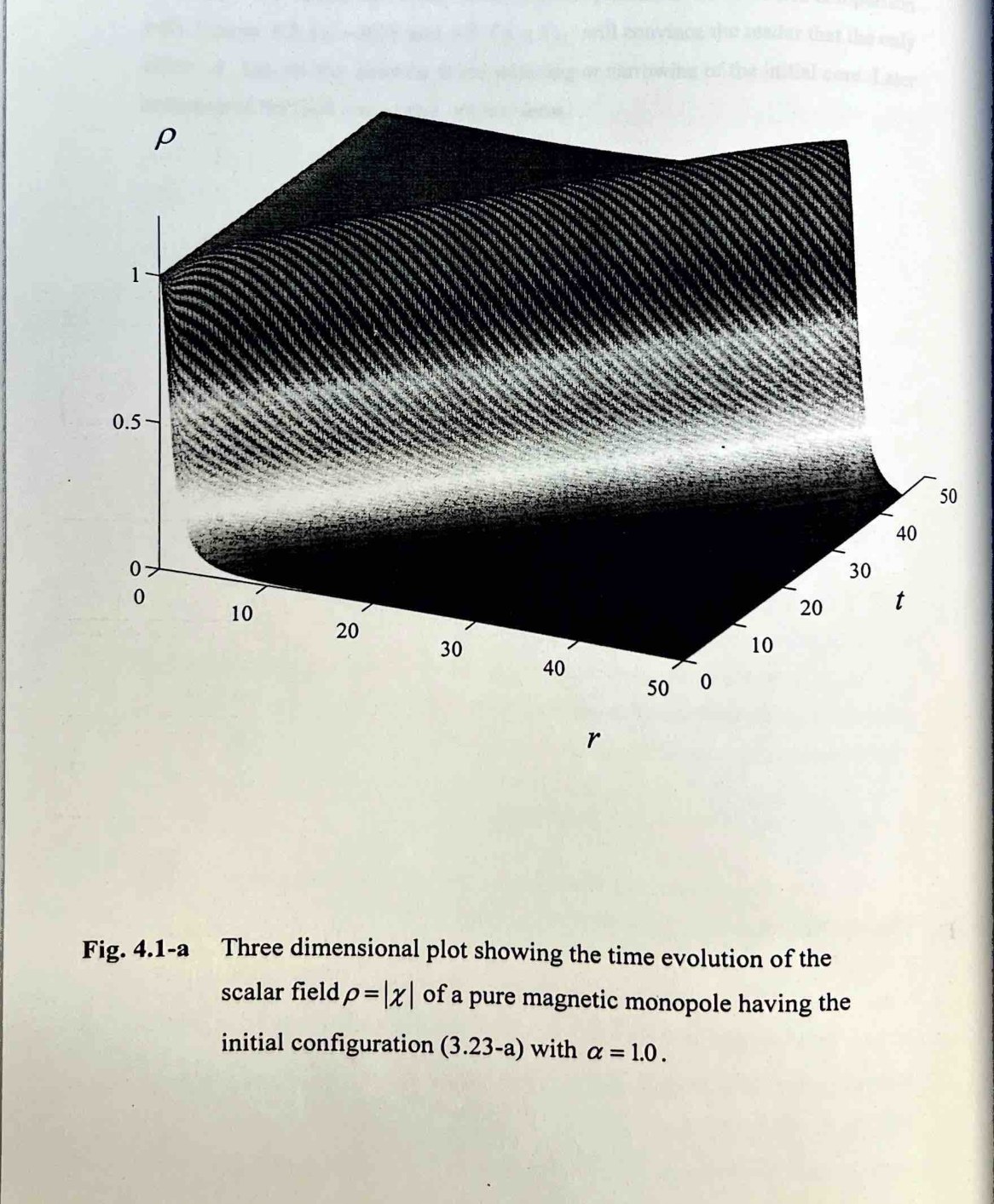}
\scannedplate{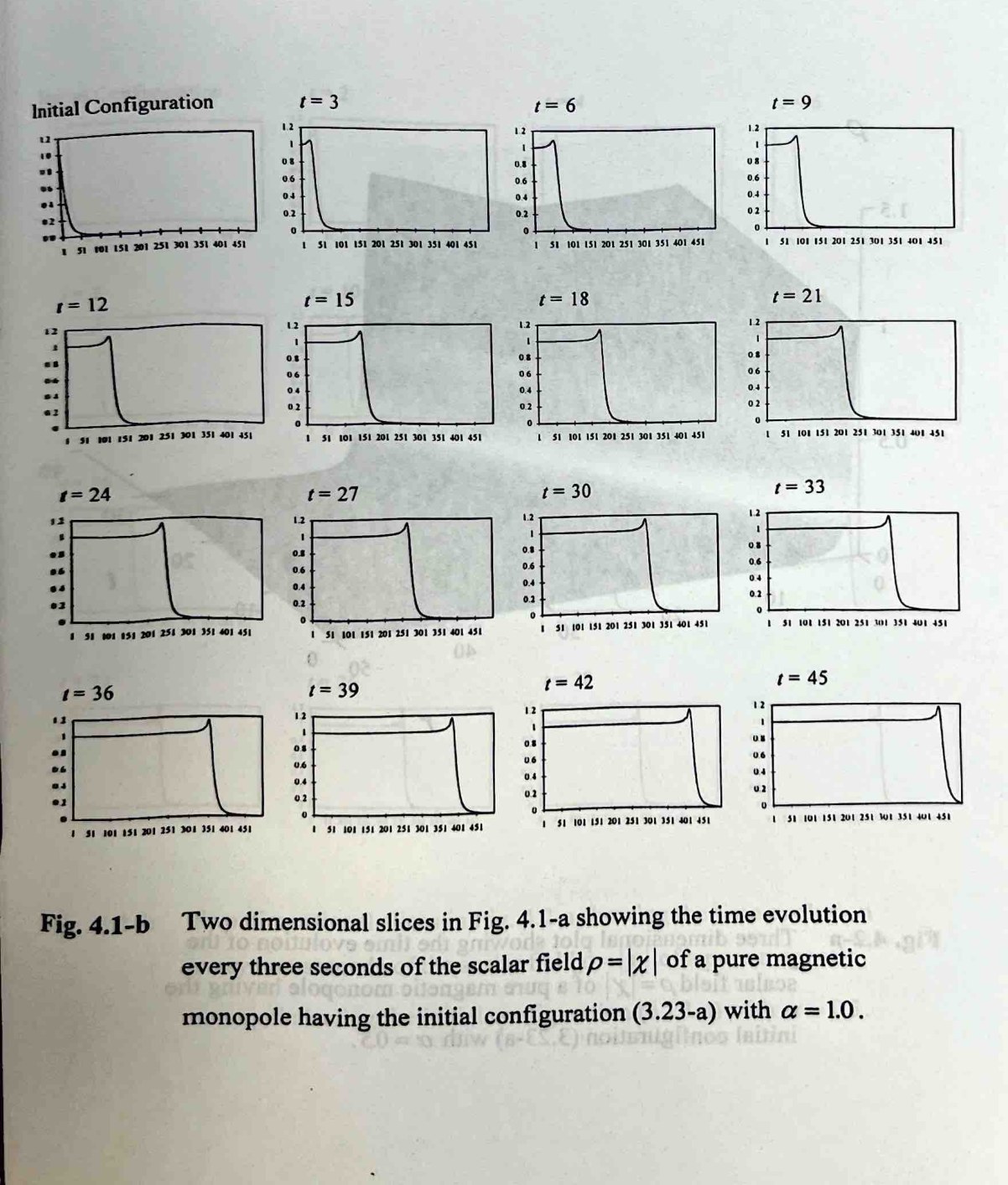}
\scannedplate{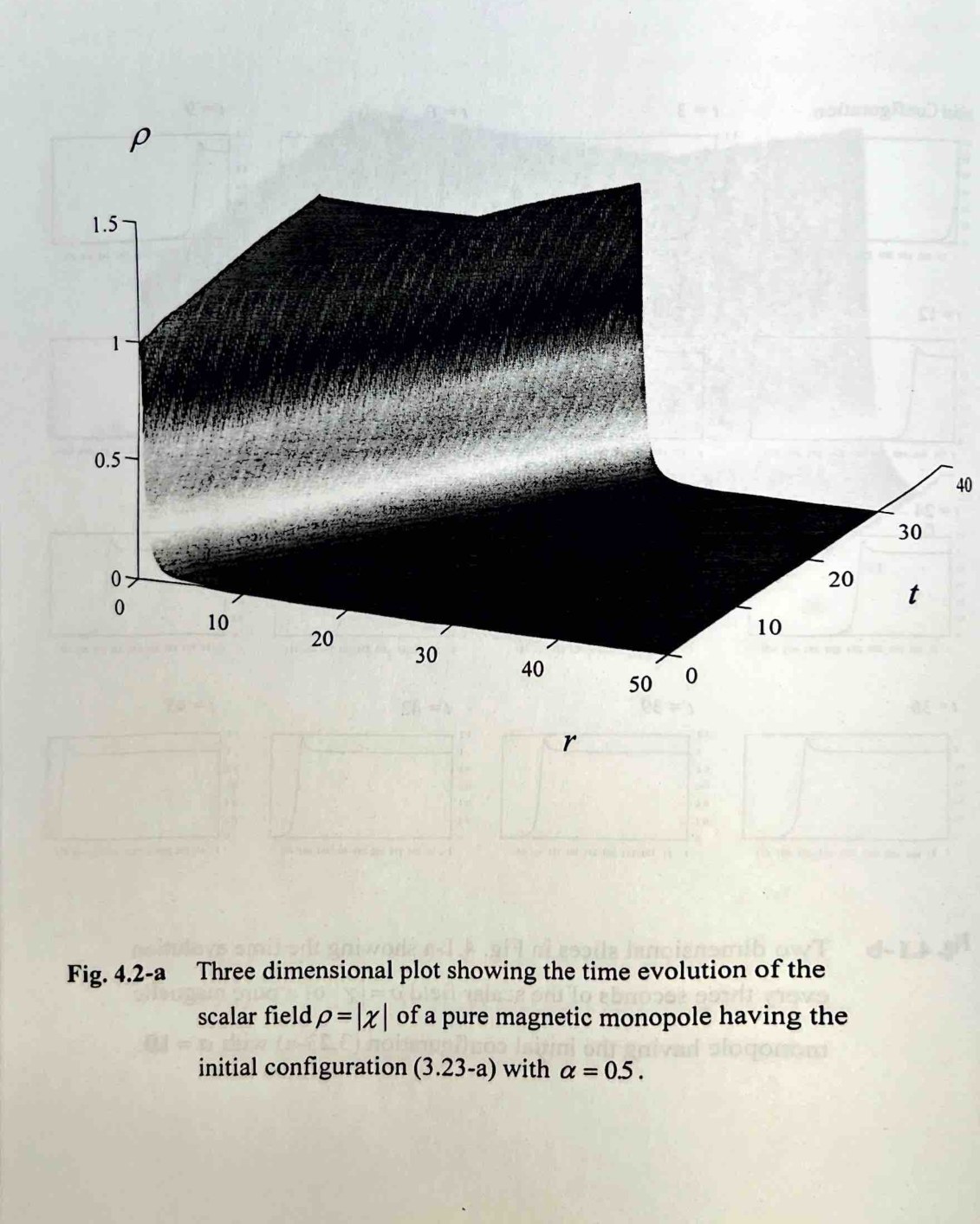}
\scannedplate{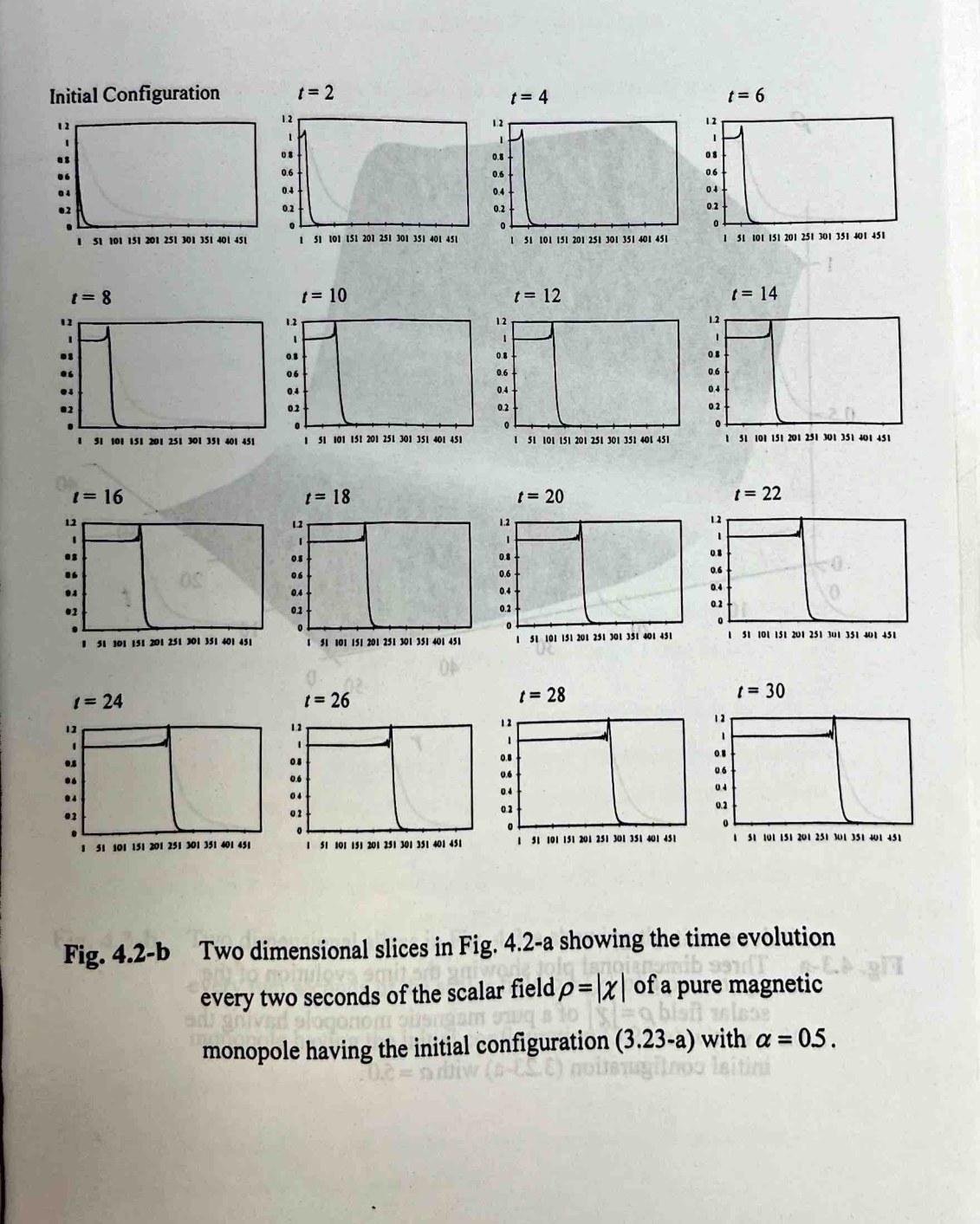}
\scannedplate{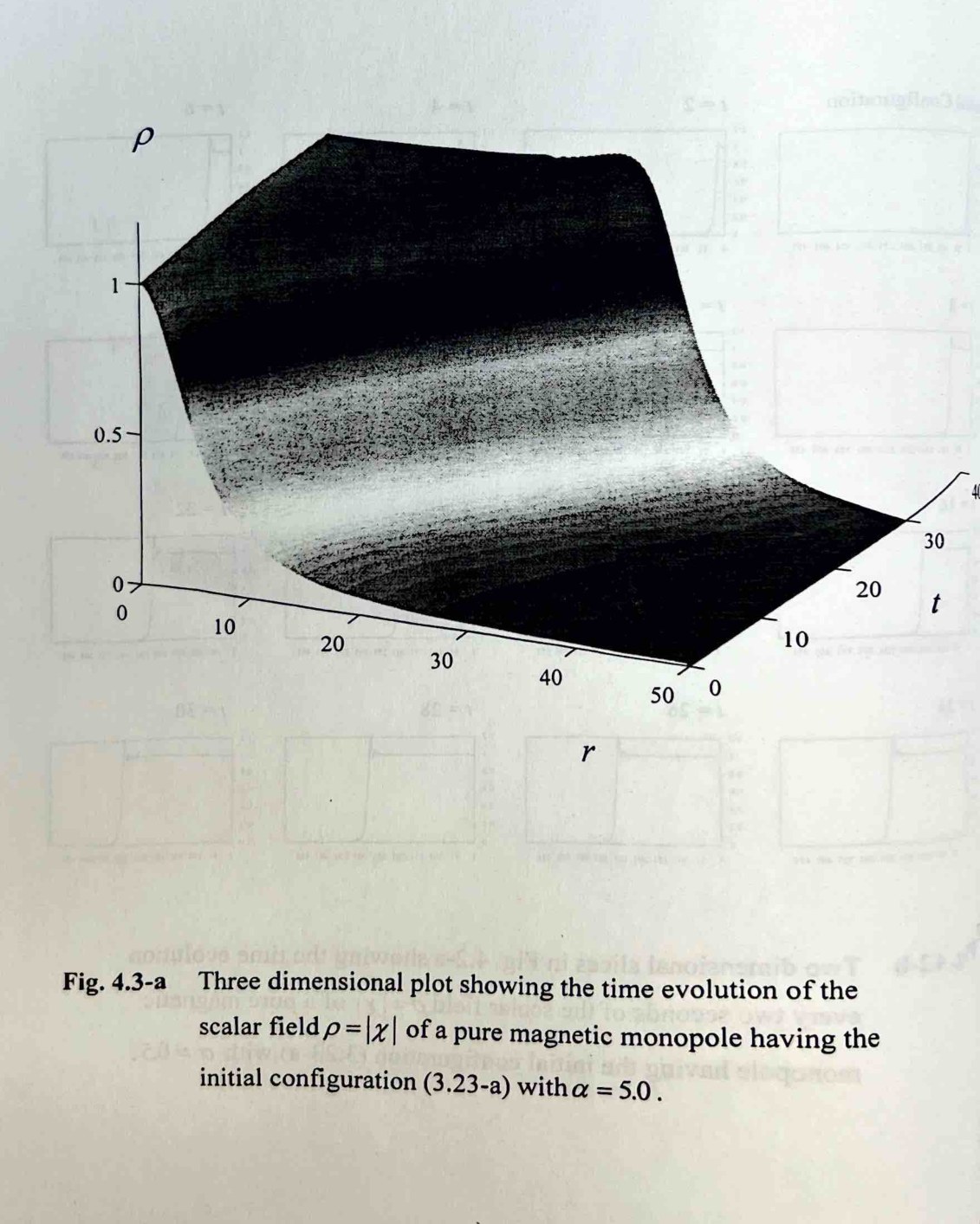}
\scannedplate{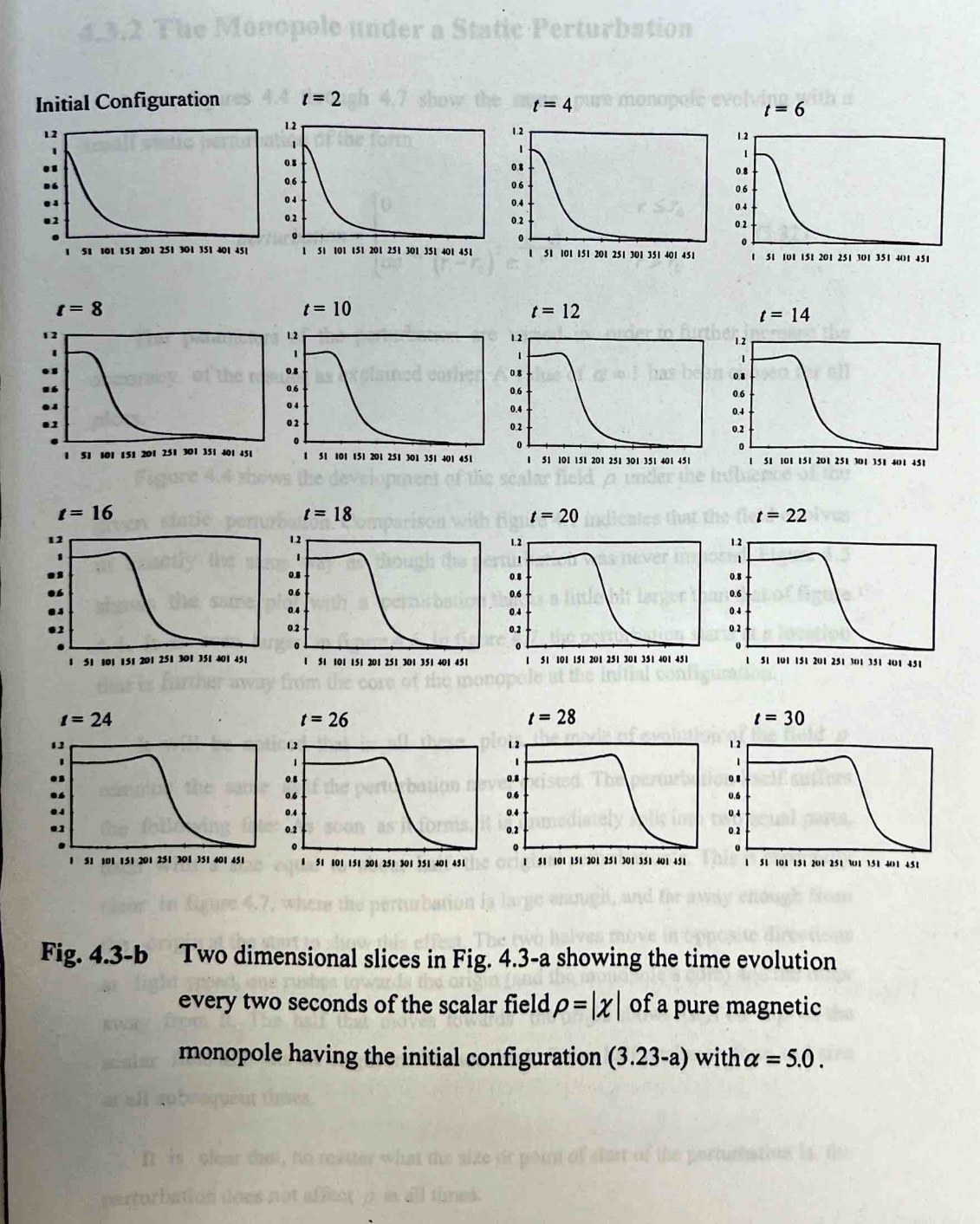}
\setcounter{page}{85}
\subsection*{4.3.2 The Monopole under a Static Perturbation}

Now, figures 4.4 through 4.7 show the same pure monopole evolving with a small static perturbation of the form

\begin{equation}\tag{3.32}
\textit{perturbation}=\begin{cases}
0 & r\le r_0\\[3pt]
a e^{-4c^2}(r-r_0)^2 e^{-\frac{(r-r_0)}{c}} & r>r_0
\end{cases}.
\end{equation}

\vspace{13pt}\noindent The parameters of the perturbation are varied in order to further increase the accuracy of the results, as explained earlier. A value of \(\alpha=1\) has been chosen for all plots.

\vspace{13pt}\noindent Figure 4.4 shows the development of the scalar field \(\rho\) under the influence of the given static perturbation. Comparison with figure 4.1 indicates that the field evolves in exactly the same way as though the perturbation was never imposed. Figure 4.5 shows the same plot with a perturbation that is a little bit larger than that of figure 4.4. It is even larger in figure 4.6. In figure 4.7, the perturbation starts at a location that is further away from the core of the monopole at the initial configuration.

\vspace{13pt}\noindent It will be noticed that in all these plots, the mode of evolution of the field \(\rho\) remains the same as if the perturbation never existed. The perturbation itself suffers the following fate: As soon as it forms, it is immediately split into two equal parts, each with a size equal to about half the original perturbation's. This is especially clear in figure 4.7, where the perturbation is large enough, and far away enough from the origin at the start to show this effect. The two halves move in opposite directions at light speed, one rushes towards the origin (and the monopole's core) and the other away from it. The half that moves towards the origin shows itself on `top' of the scalar field as it hits the origin and bounces back. Either half retains its form and size at all subsequent times.

\vspace{13pt}\noindent It is clear that, no matter what the size or point of start of the perturbation is, the perturbation does not affect \(\rho\) at all times.

\scannedplate{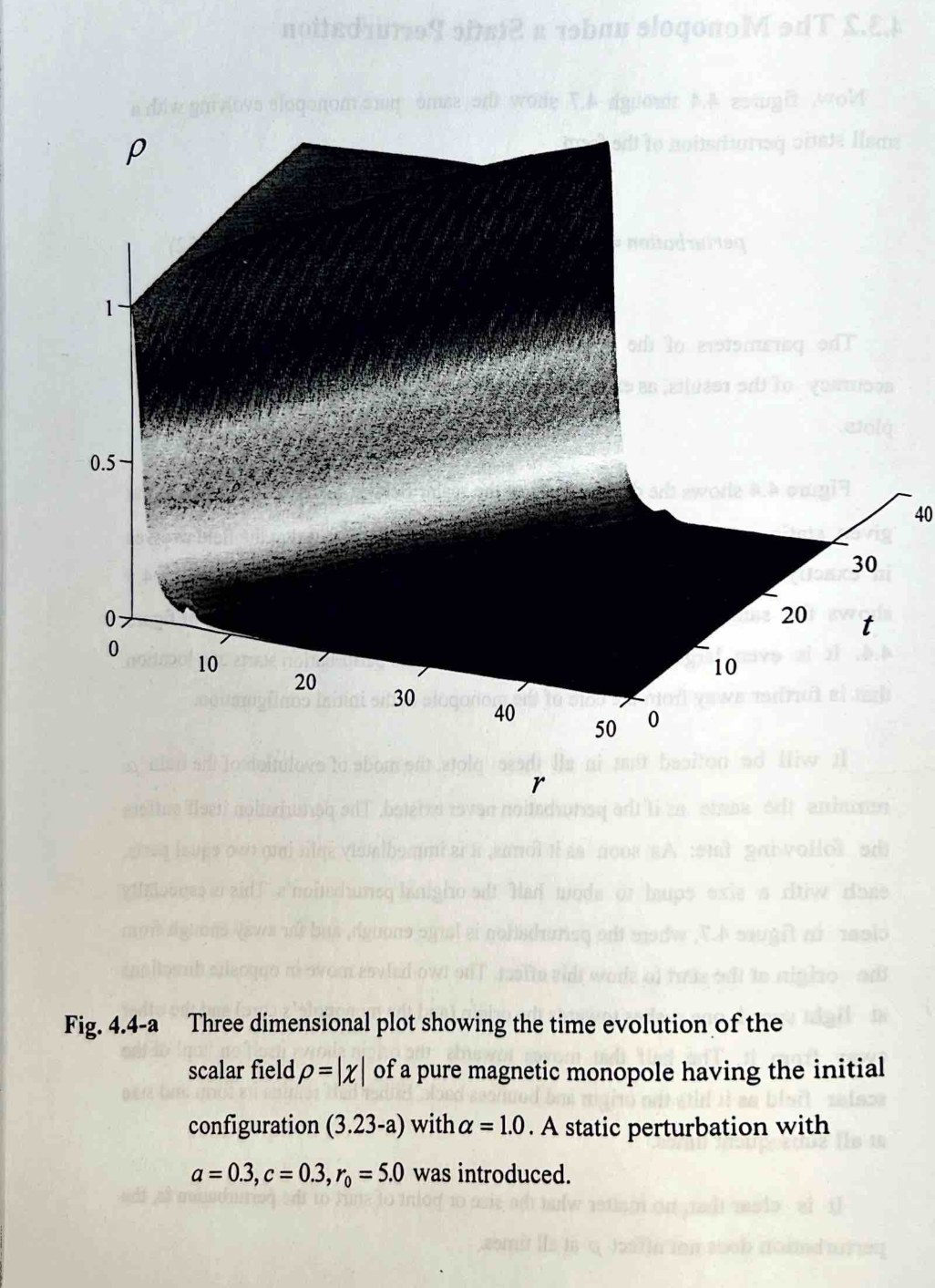}
\scannedplate{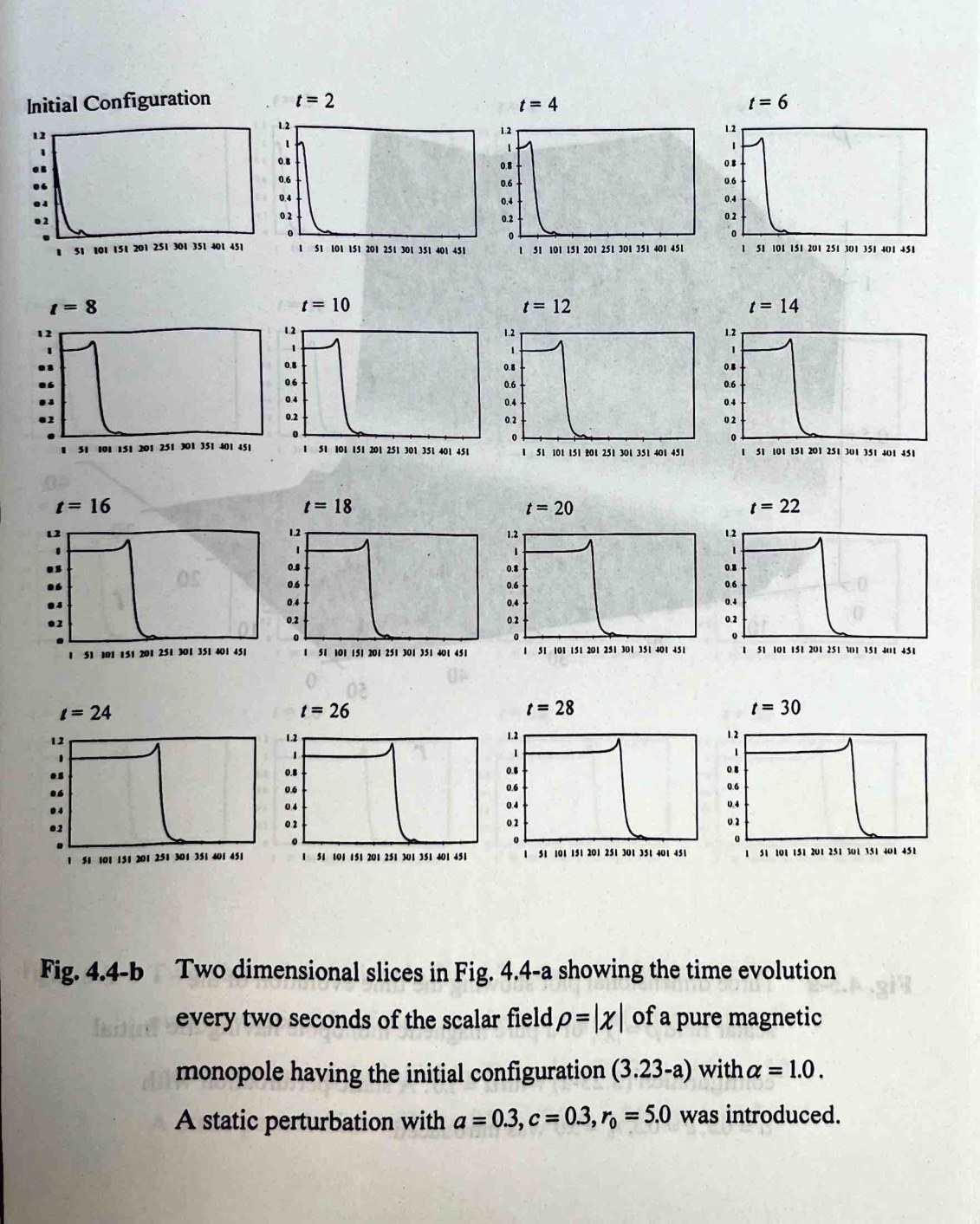}
\scannedplate{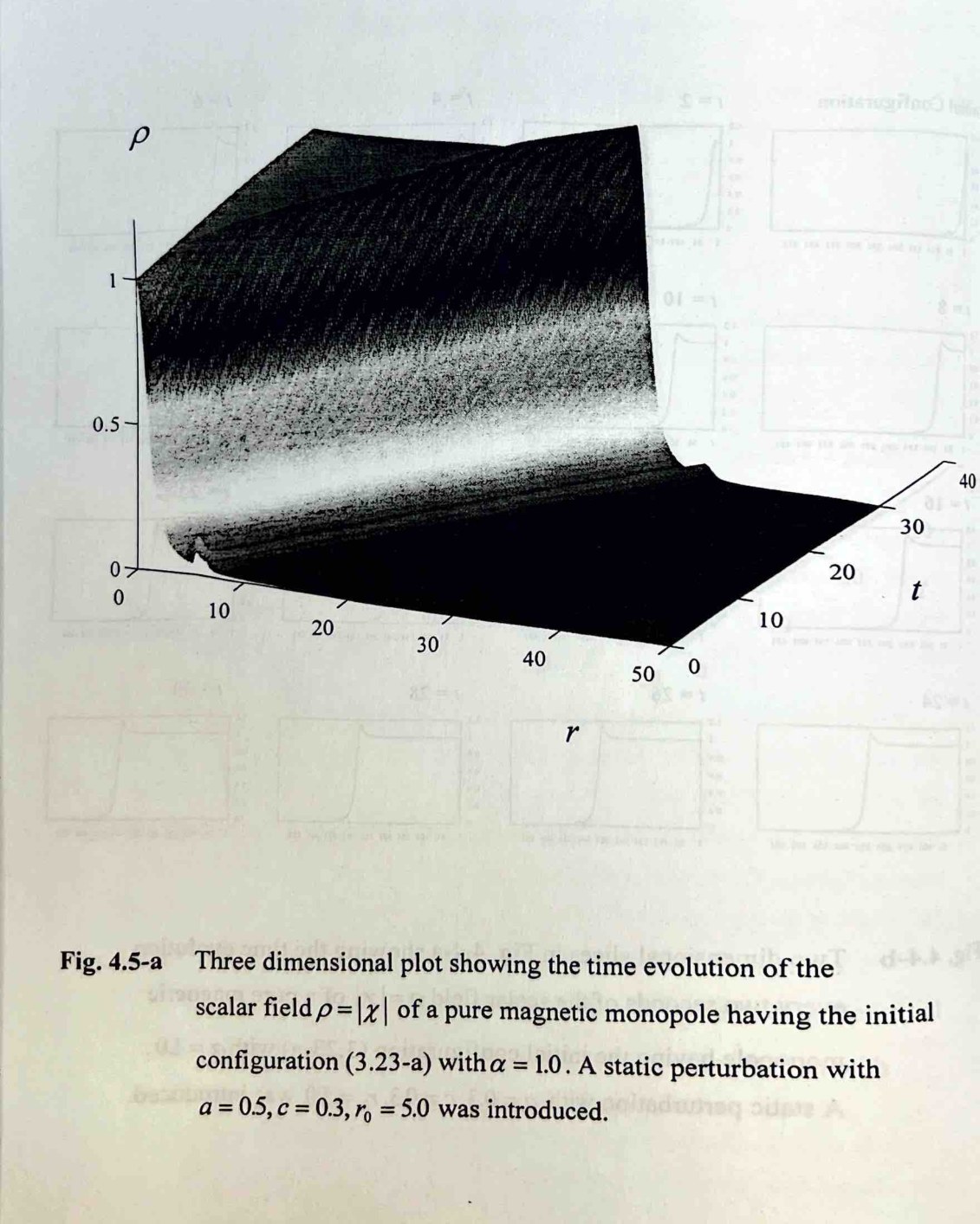}
\scannedplate{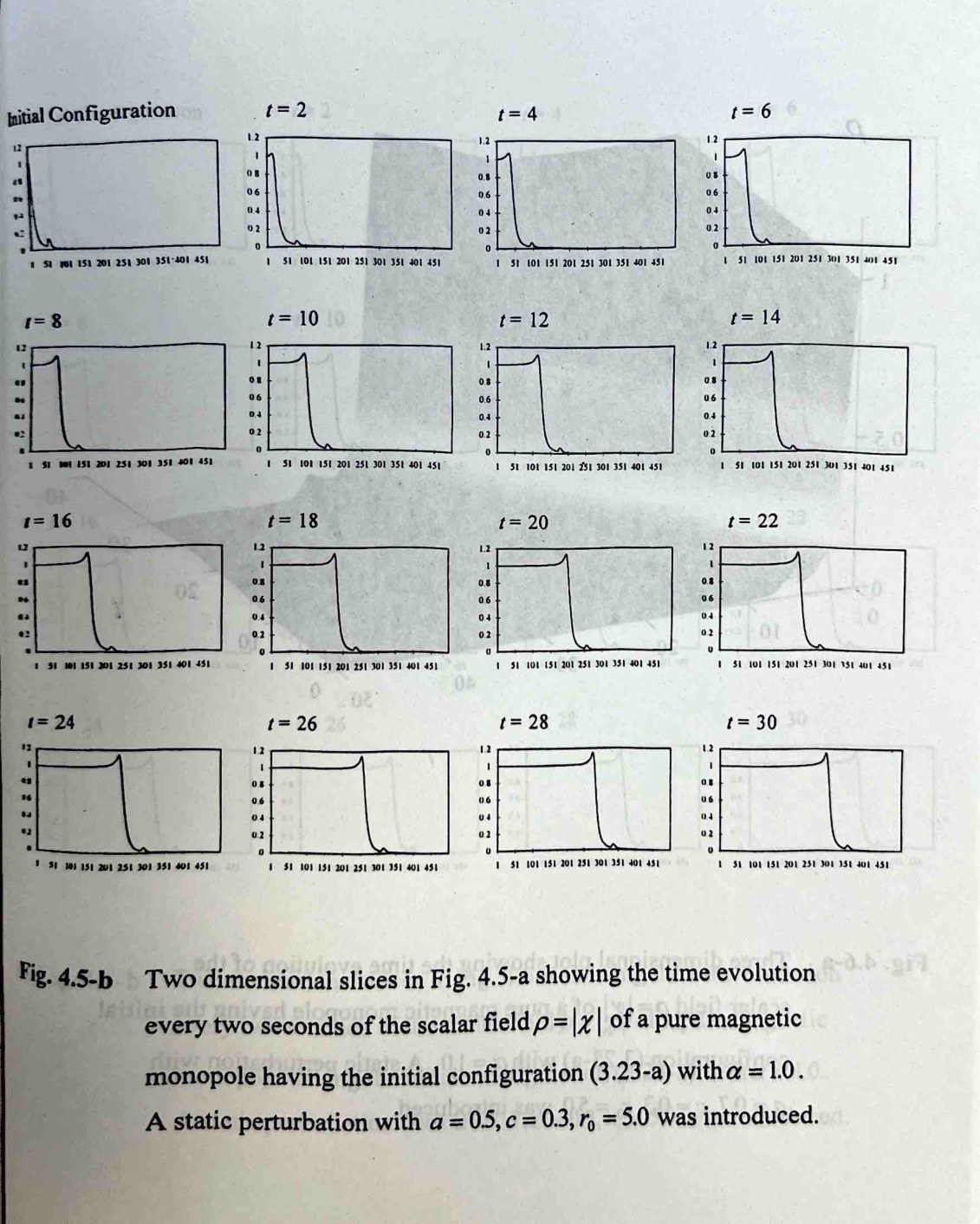}
\scannedplate{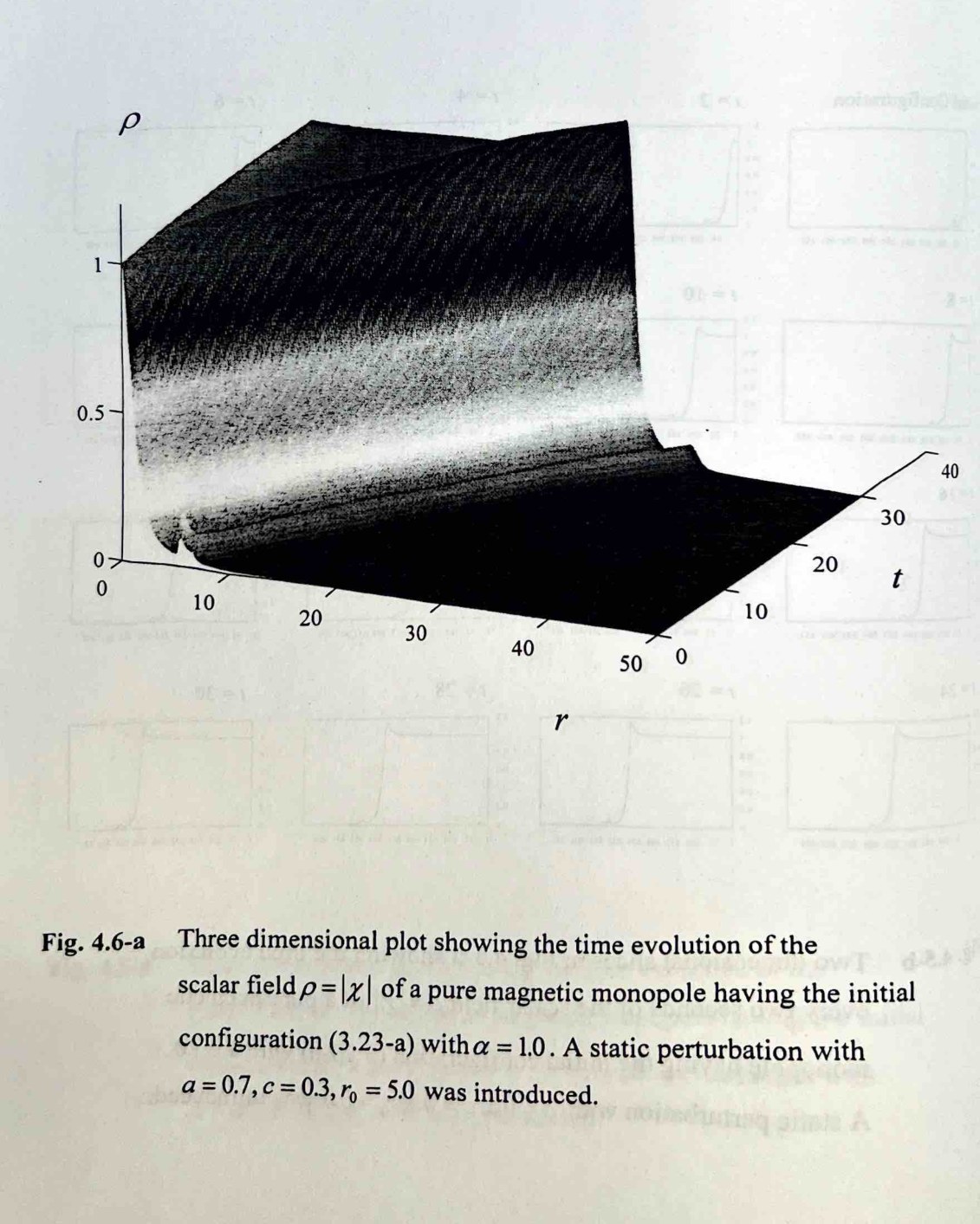}
\scannedplate{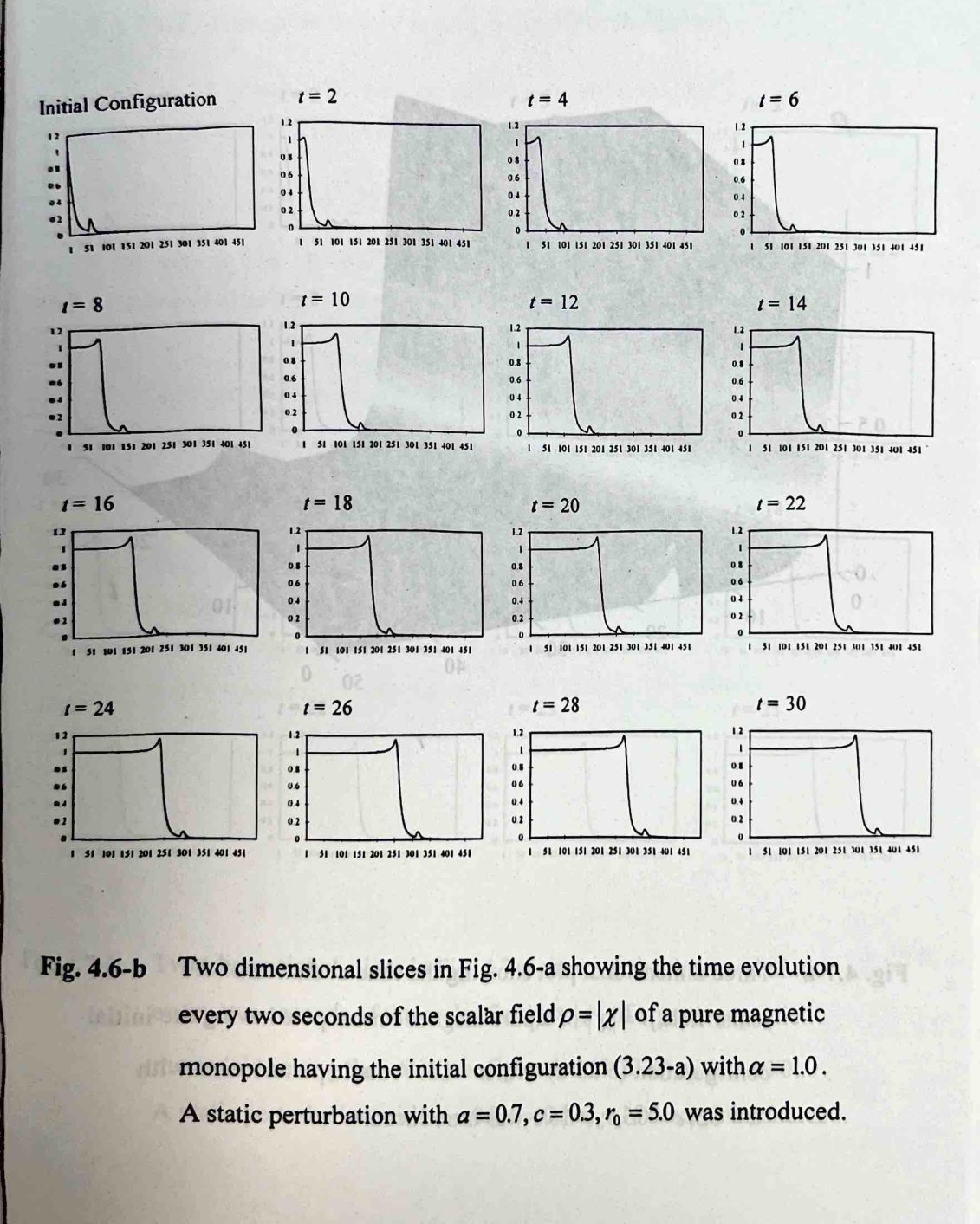}
\scannedplate{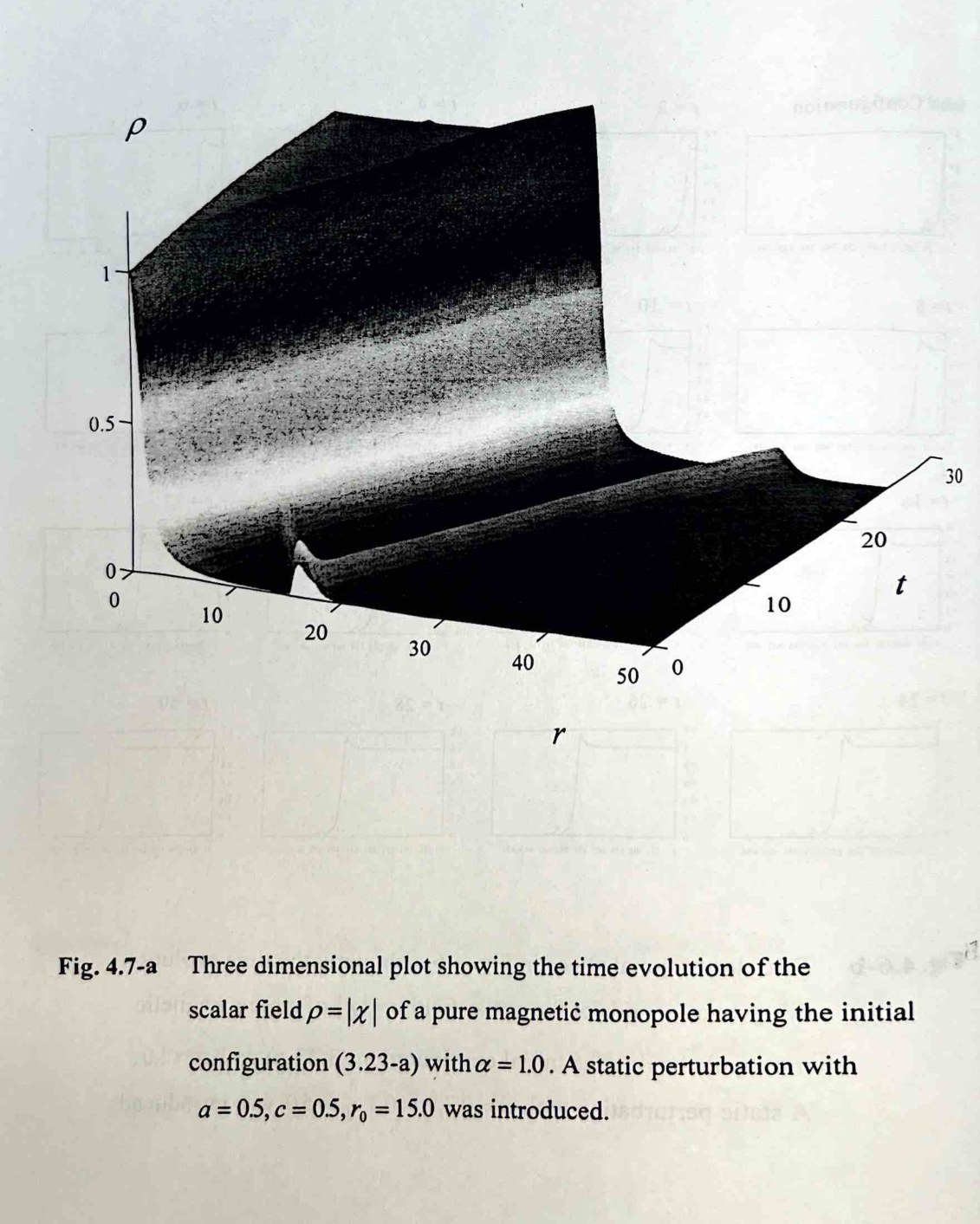}
\scannedplate{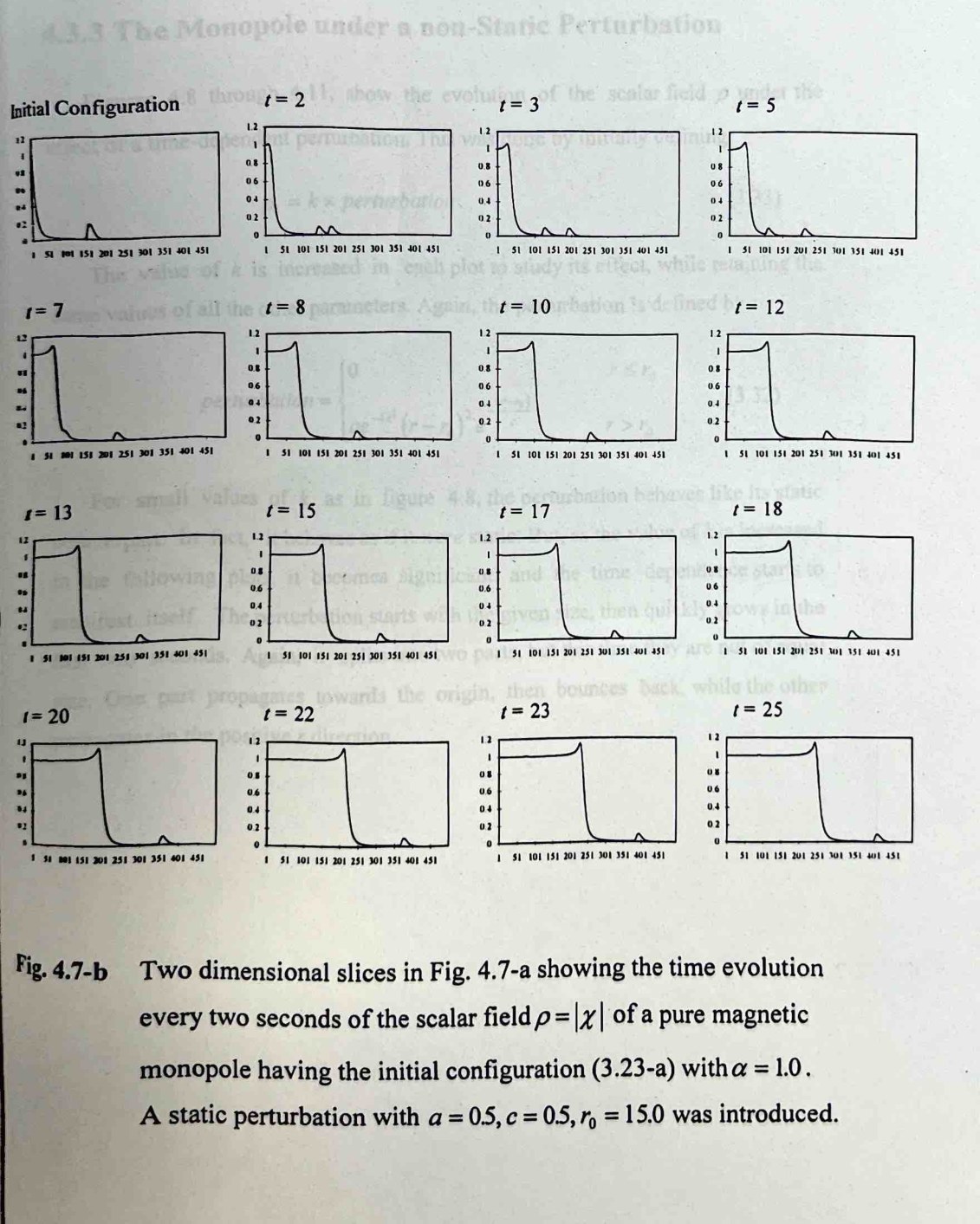}
\setcounter{page}{95}
\subsection*{4.3.3 The Monopole under a non-Static Perturbation}

Figures 4.8 through 4.11, show the evolution of the scalar field \(\rho\) under the effect of a time-dependent perturbation. This was done by initially defining:

\begin{equation}\tag{3.33}
p_j=k\times\textit{perturbation}.
\end{equation}

The value of \emph{k} is increased in each plot to study its effect, while retaining the same values of all the other parameters. Again, the perturbation is defined by

\begin{equation}\tag{3.32}
\textit{perturbation}=\begin{cases}
0 & r\le r_0\\[3pt]
a e^{-4c^2}(r-r_0)^2 e^{-\frac{(r-r_0)}{c}} & r>r_0
\end{cases}.
\end{equation}

For small values of \emph{k}, as in figure 4.8, the perturbation behaves like its static counterpart. In fact, it behaves as if it \emph{were} static. But, as the value of \emph{k} is increased in the following plots, it becomes significant, and the time dependence starts to manifest itself. The perturbation starts with the given size, then quickly grows in the first two seconds. Again, it splits into two parts, but this time they are not of equal size. One part propagates towards the origin, then bounces back, while the other propagates in the positive \emph{r} direction.

\scannedplate{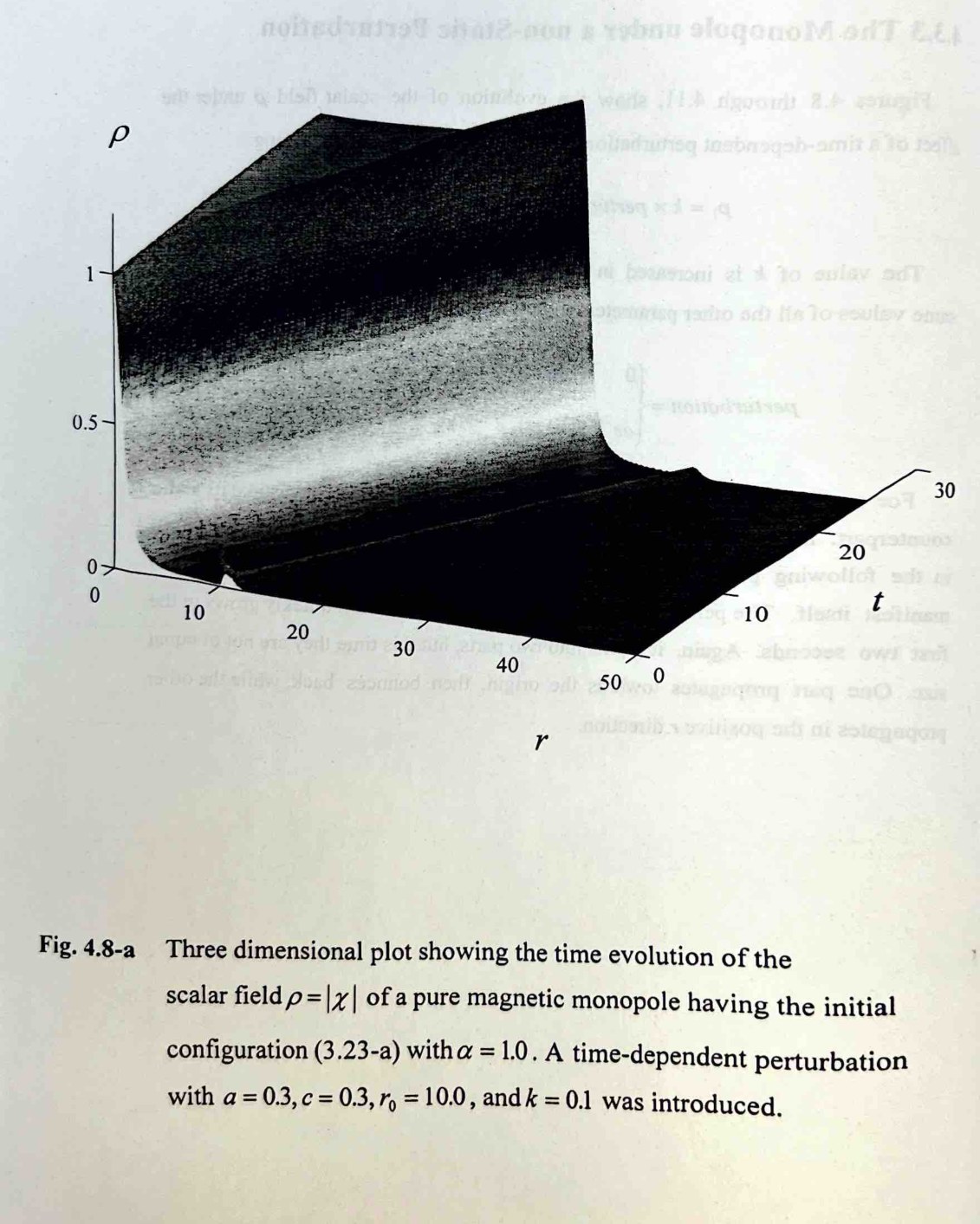}
\scannedplate{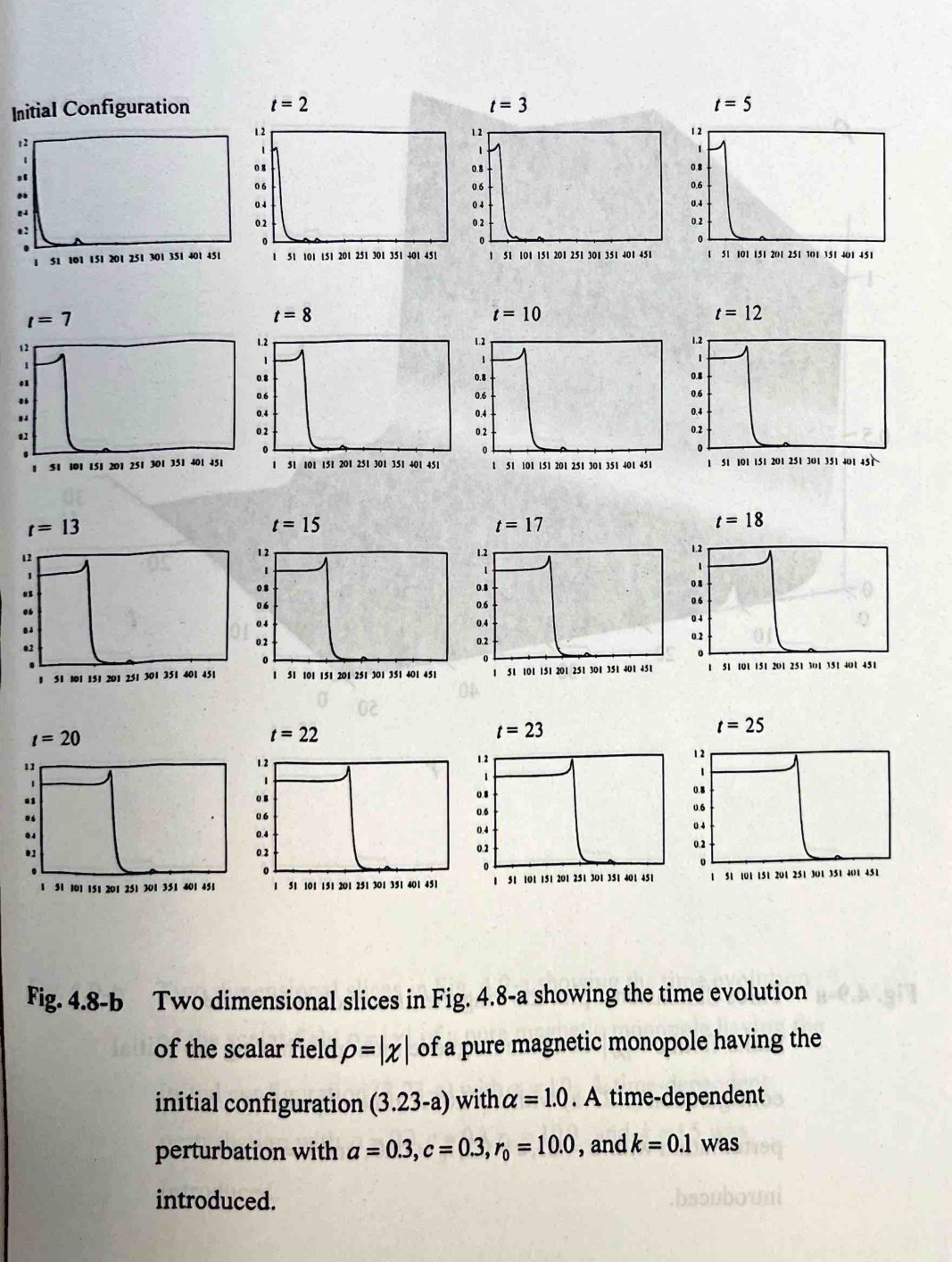}
\scannedplate{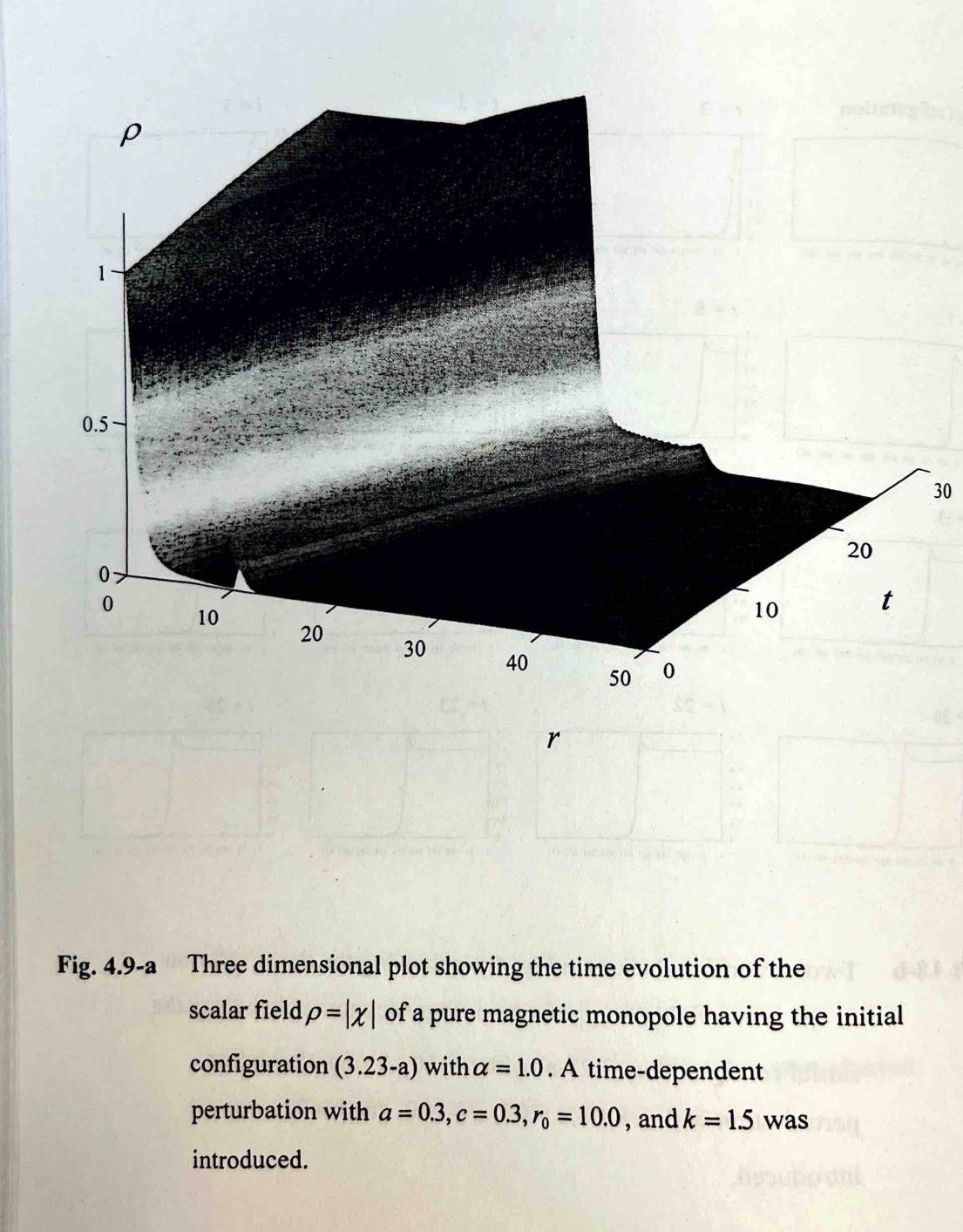}
\scannedplate{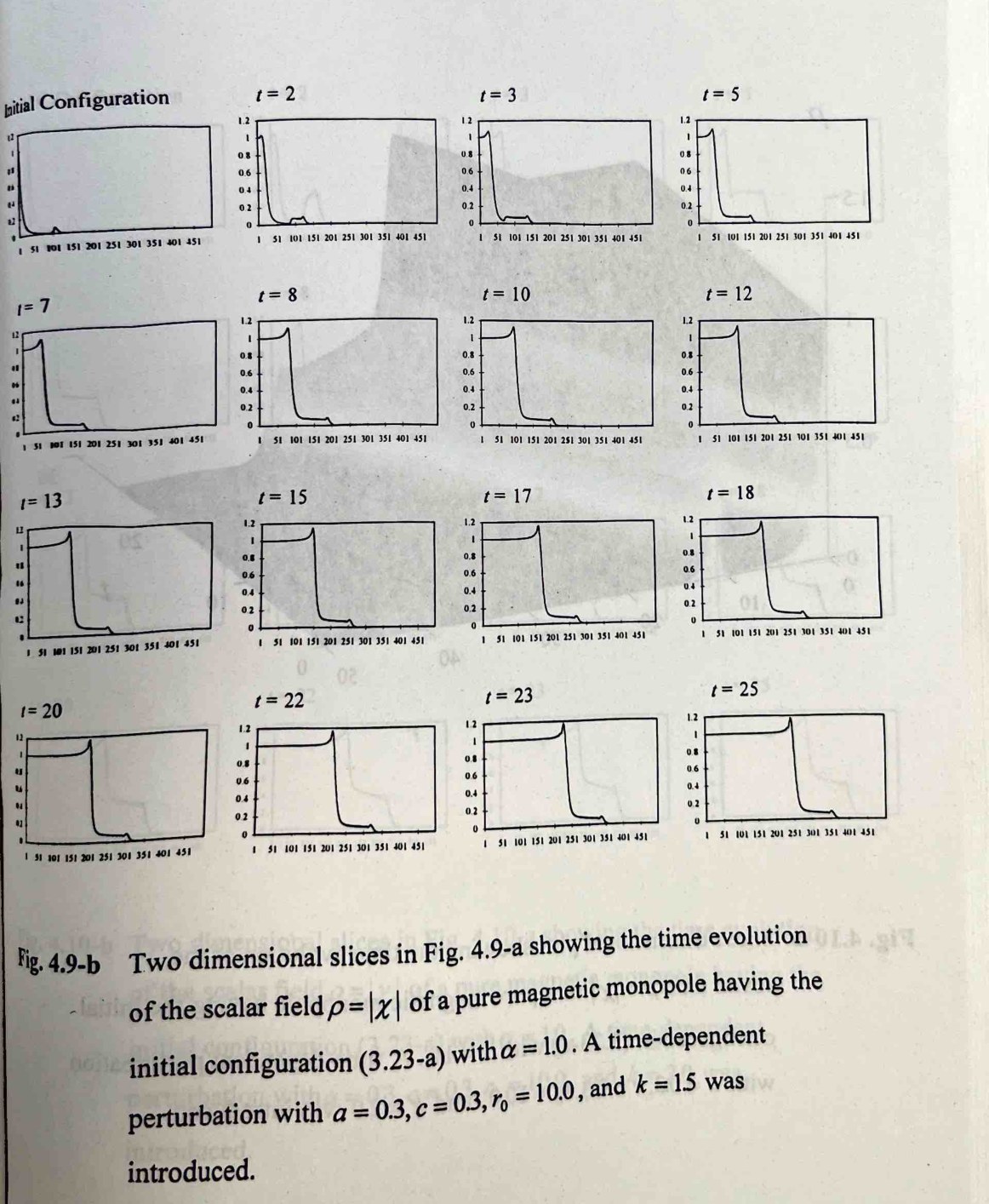}
\scannedplate{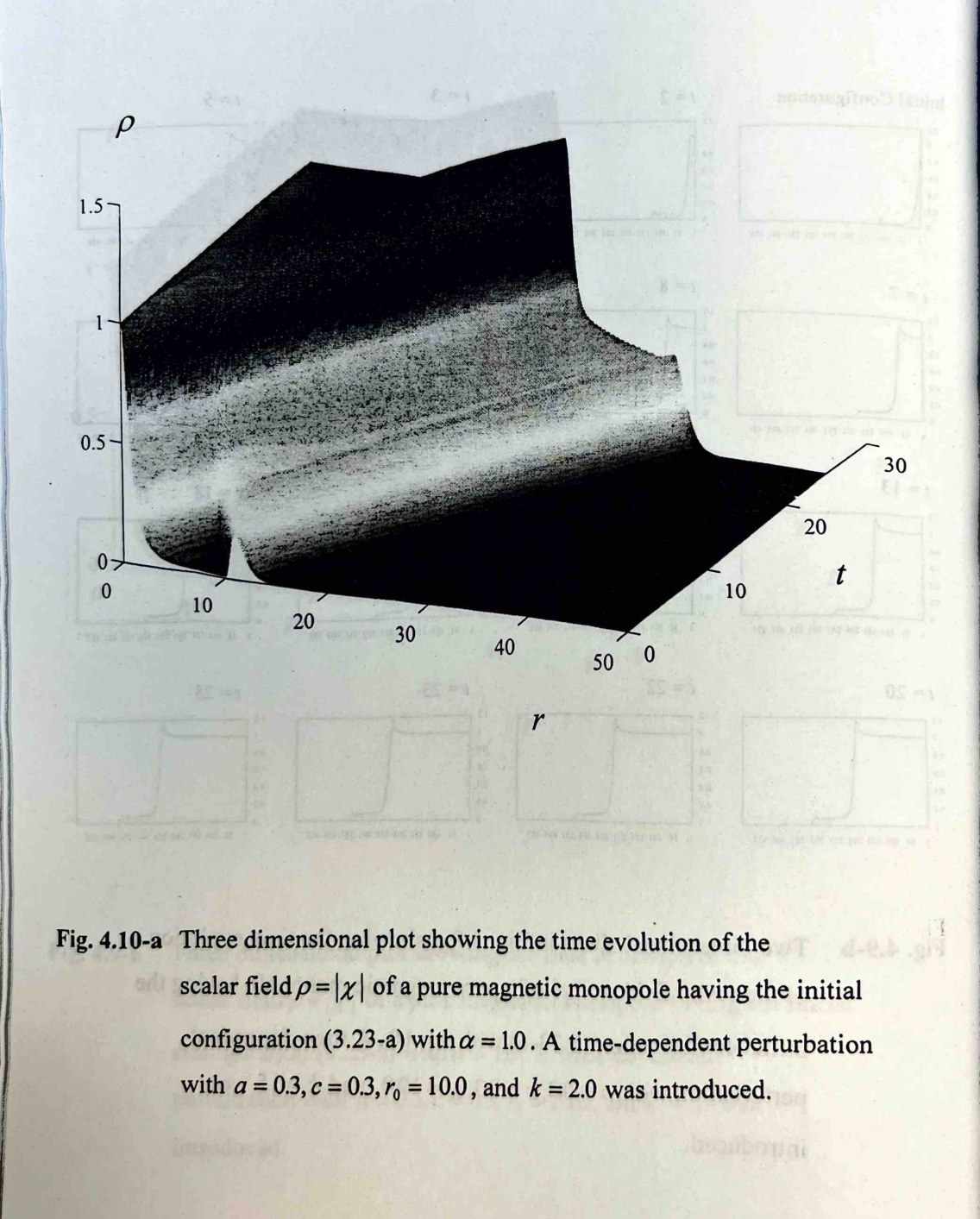}
\scannedplate{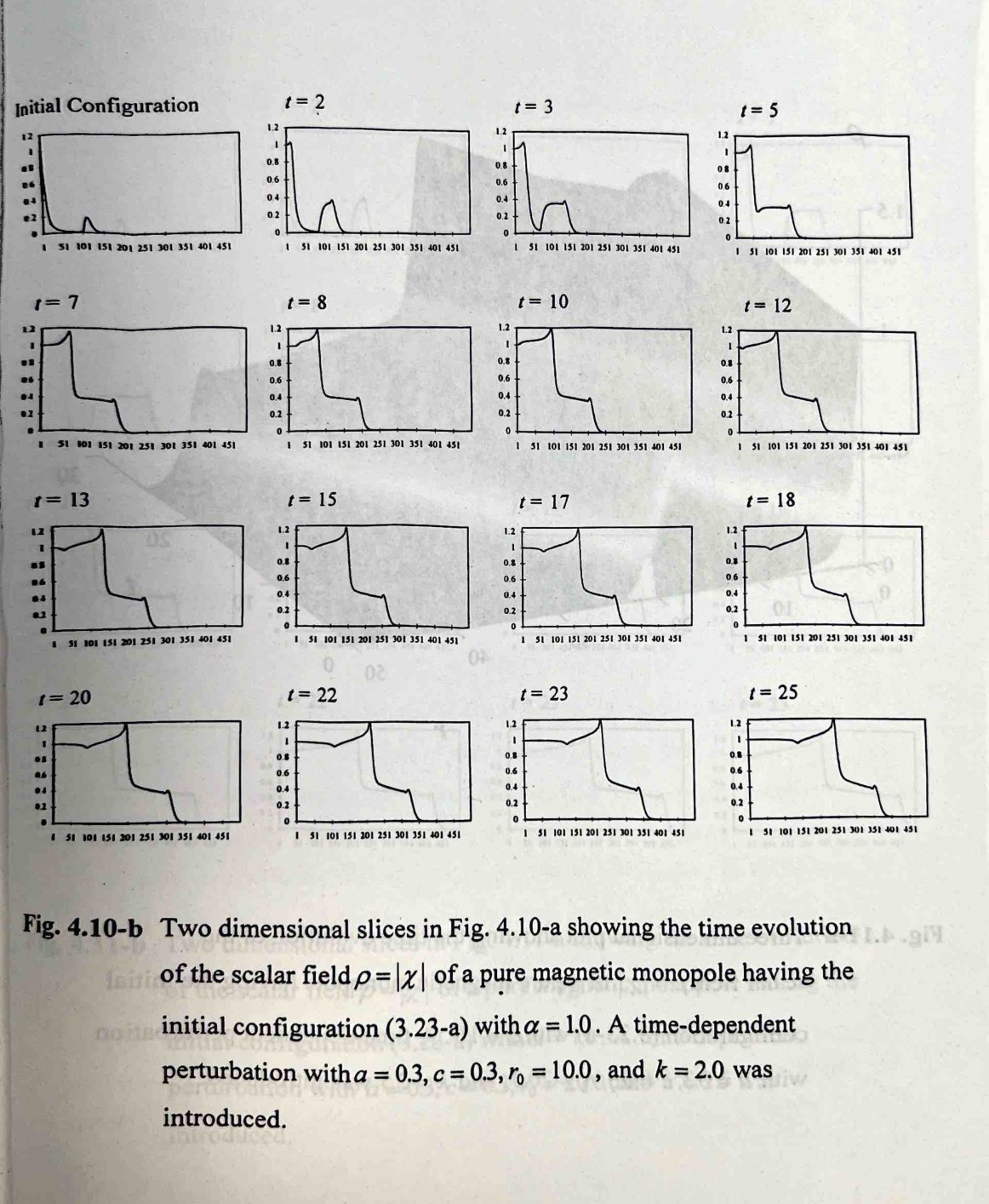}
\scannedplate{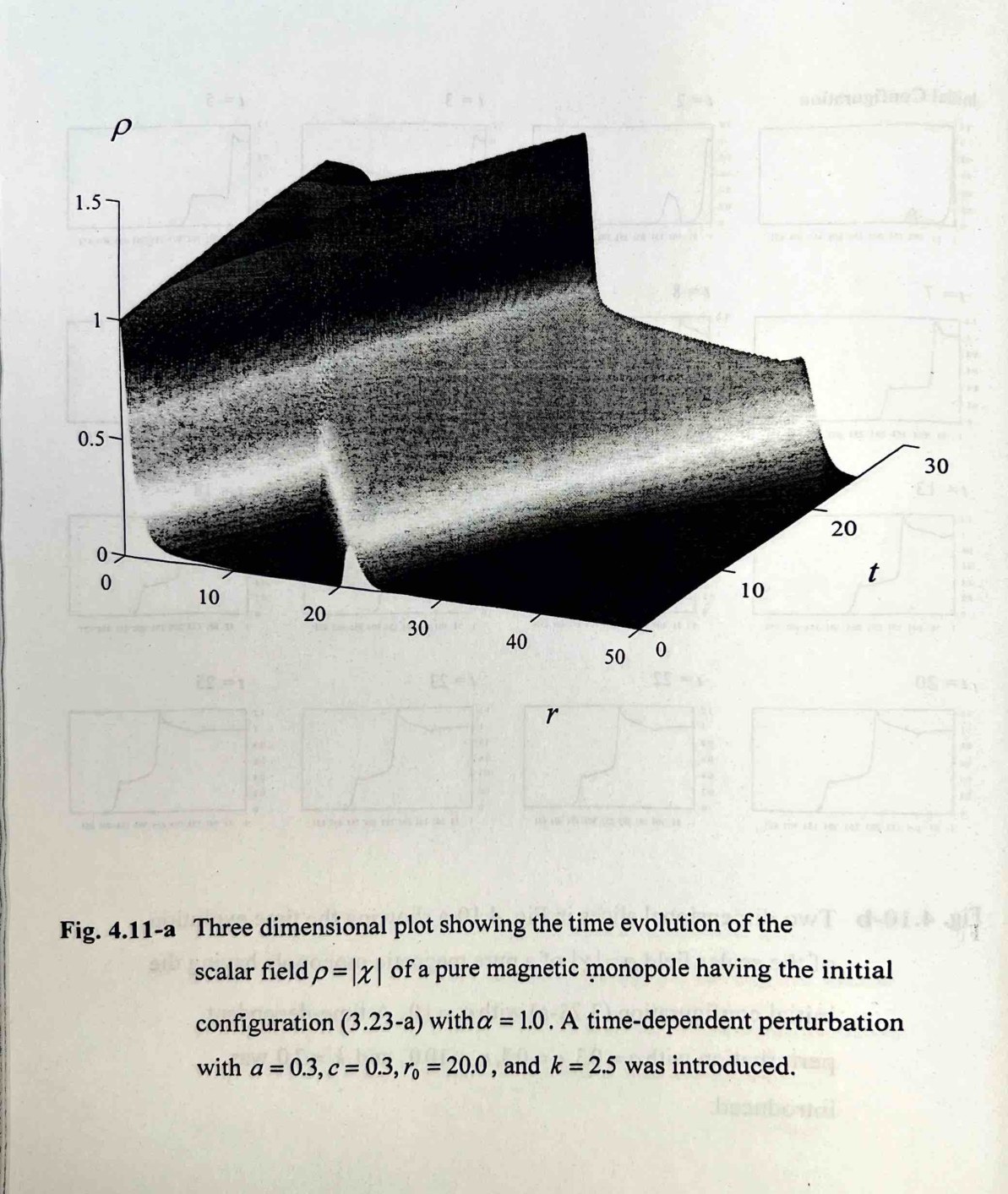}
\scannedplate{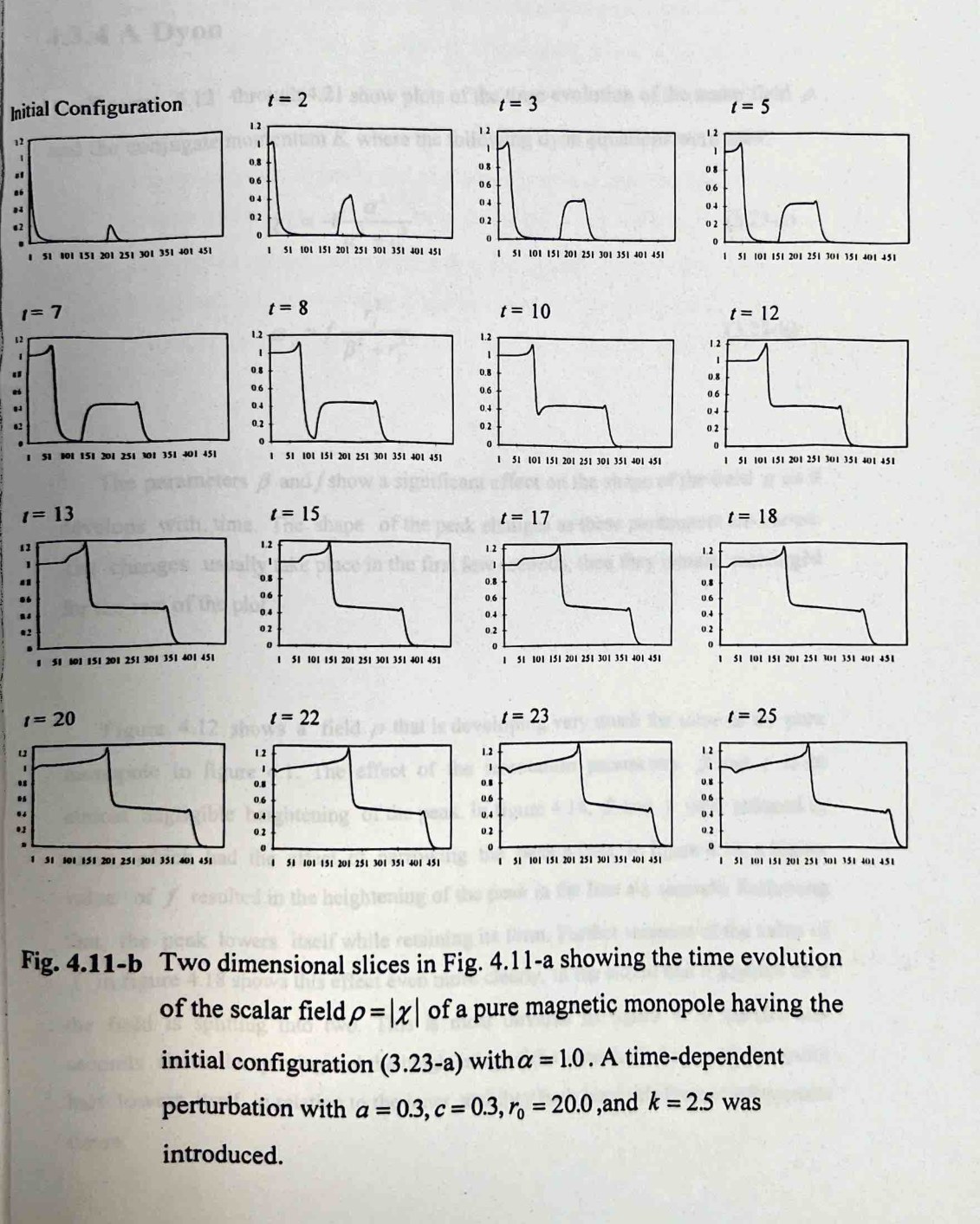}
\setcounter{page}{105}
\subsection*{4.3.4 A Dyon}

Figures 4.12 through 4.21 show plots of the time evolution of the scalar field \(\rho\) and the conjugate momentum \emph{E}, where the following dyon equations were used:

\begin{equation}\tag{3.23-a}
\chi_j=-i\frac{\alpha^2}{\alpha^2+r_j^2}
\end{equation}

\begin{equation}\tag{3.23-b}
\omega_j=f\frac{r_j^2}{\beta^2+r_j^2}.
\end{equation}

\vspace{22pt}
The parameters \(\beta\) and \emph{f} show a significant effect on the shape of the field \(\rho\) as it develops with time. The shape of the peak changes as these parameters are varied. The changes usually take place in the first few seconds, then they remain unchanged for the rest of the plot.

\vspace{24pt}
Figure 4.12 shows a field \(\rho\) that is developing very much the same as the pure monopole in figure 4.1. The effect of the isorotation parameters \(\beta\) and \(f\) is an almost negligible heightening of the peak. In figure 4.14, \(\beta\) and \(f\) were reduced in value, which had the effect of narrowing the peak a little. In figure 4.16, a higher value of \(f\) resulted in the heightening of the peak in the first six seconds. Following that, the peak lowers itself while retaining its form. Further increase of the value of \(f\) in figure 4.18 shows this effect even more clearly, to the extent that it appears as if the field is splitting into two. This is most obvious in figure 4.20; the first few seconds show the splitting and the heightening of the outer half. At \(t\sim10\), the outer half lowers itself in relation to the inner, and they both keep this form at subsequent times.

\clearpage\noindent The plots of the conjugate momentum \emph{E} show the effect of the parameters \(\beta\) and \(f\). In figure 4.13, an inverted peak begins to form at \(t > 0\). The peak's height oscillates until it reaches a stable height at \(t\sim14\), then keeps that form for all later times. The lowering of the values of \(\beta\) and \(f\) in figure 4.15 shows the emergence of the peak from the positive side. It grows gradually in height until it reaches a constant value at \(t\sim26\). Increasing the value of \(f\) results in the same effect with an increasing value of the peak's height. In figure 4.17, the peak reaches stable height that is higher than that of figure 4.15. An even higher peak is reached in figure 4.19. And finally, the highest peak can be seen in figure 4.21, with a small splitting effect at the top.

\clearpage\setcounter{page}{108}
\scannedplate{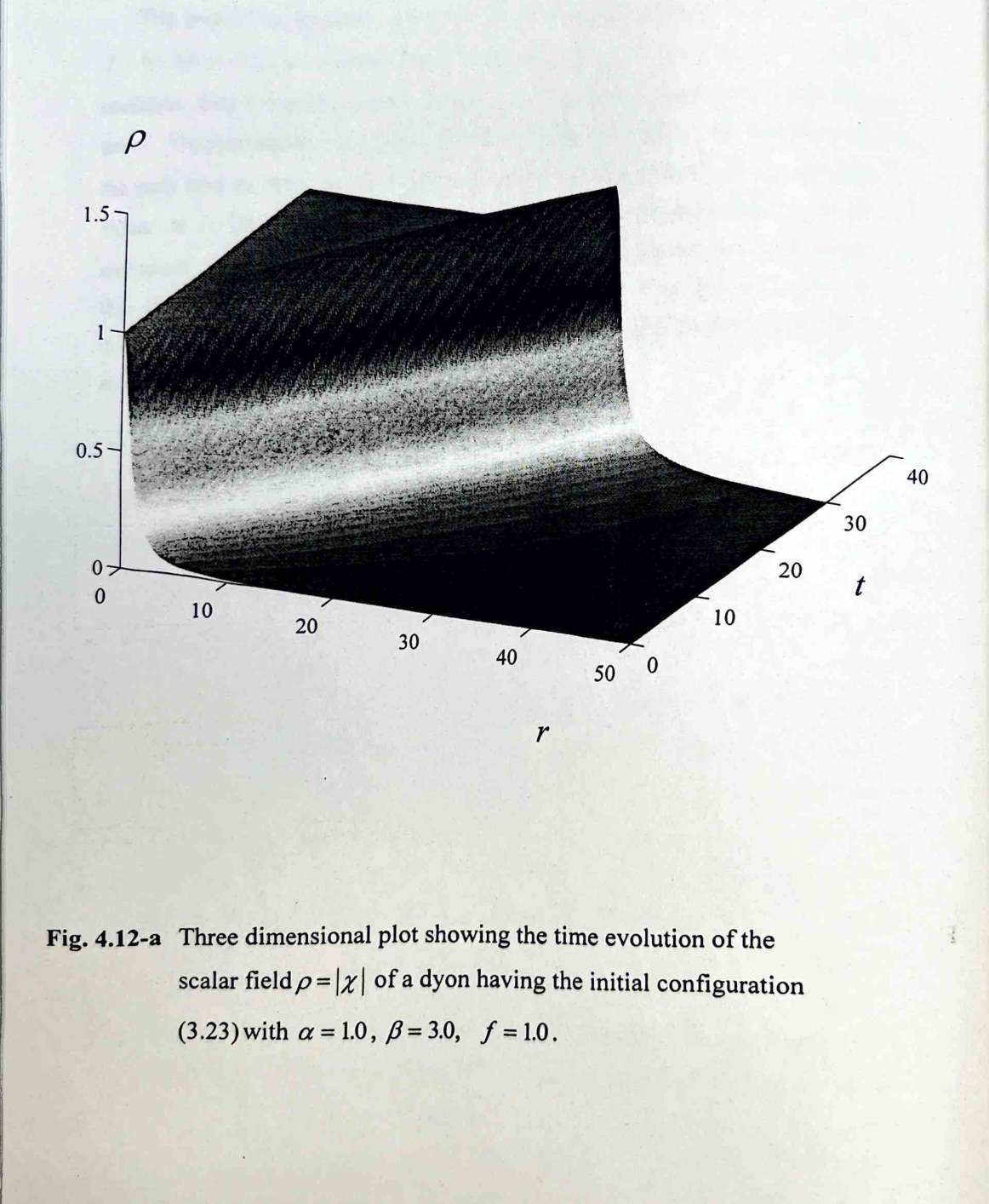}
\scannedplate{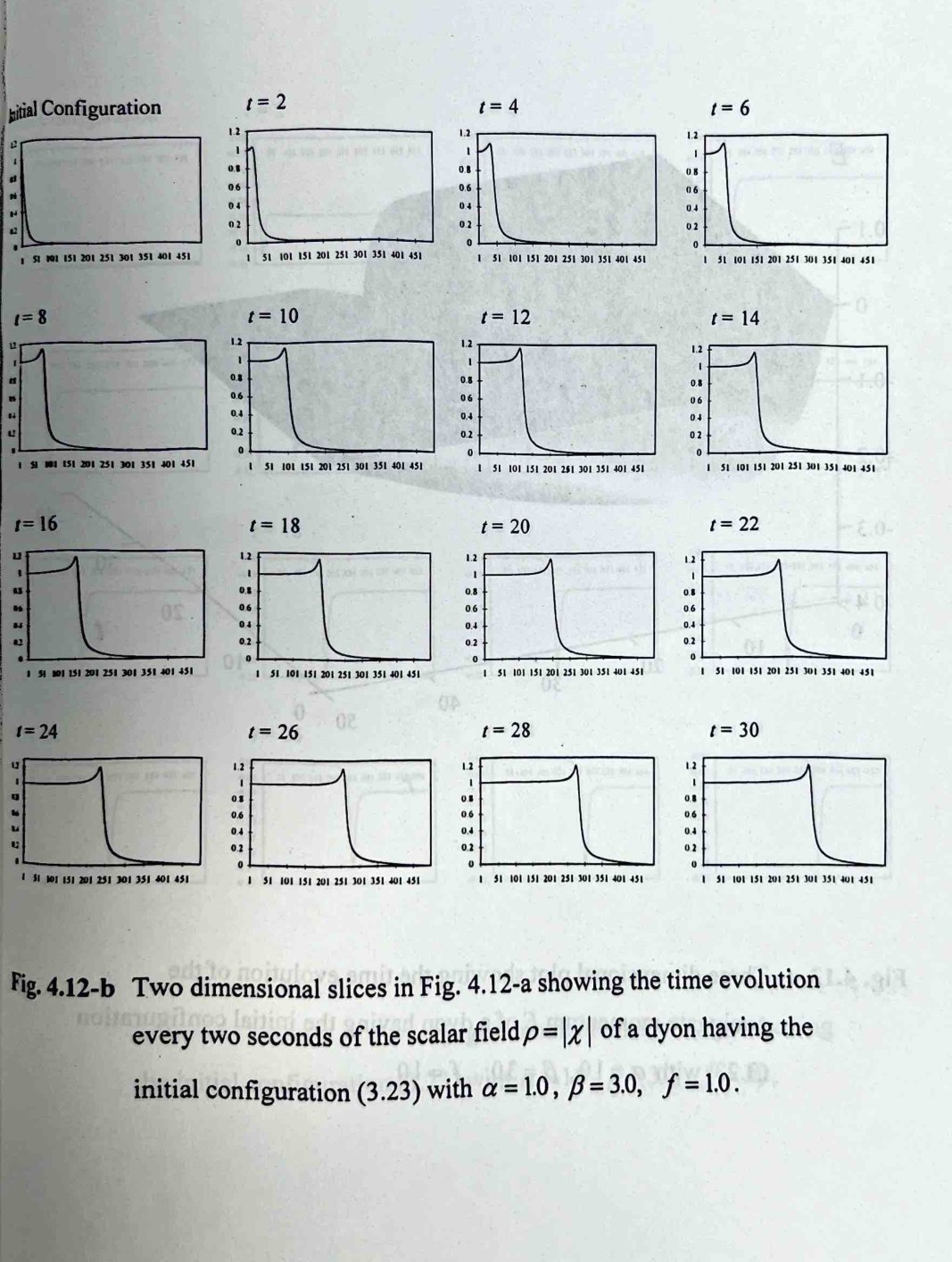}
\scannedplate{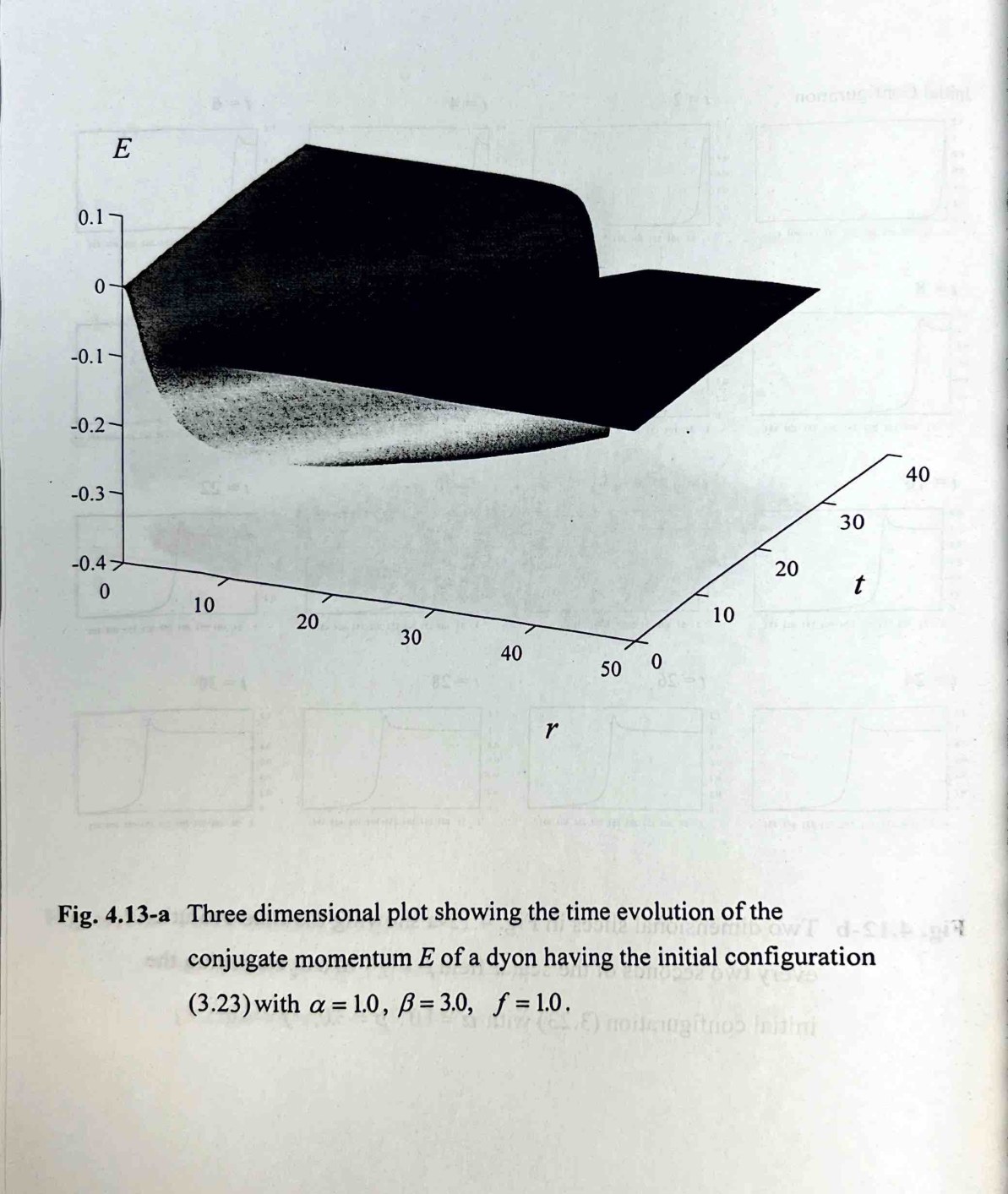}
\scannedplate{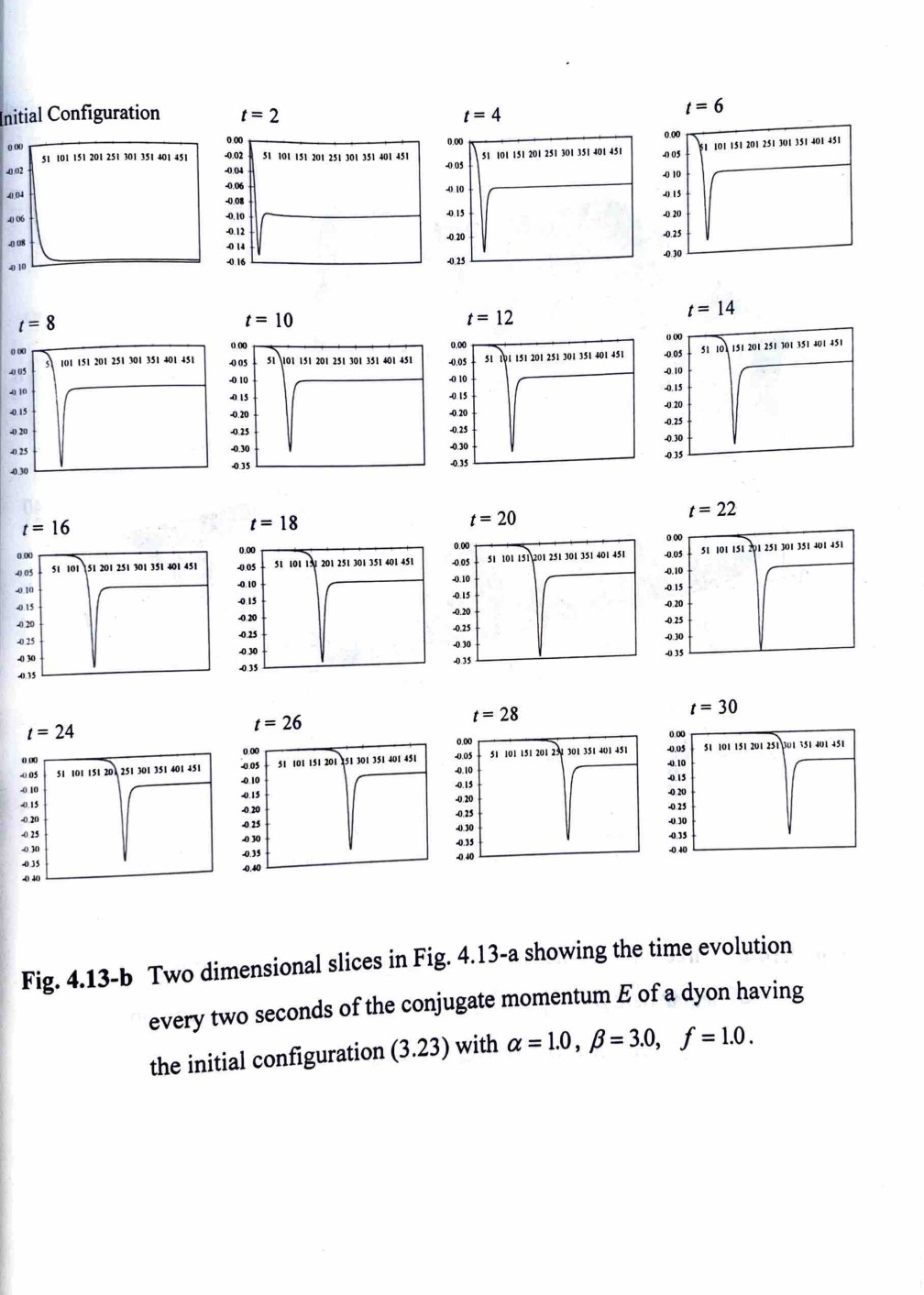}
\scannedplate{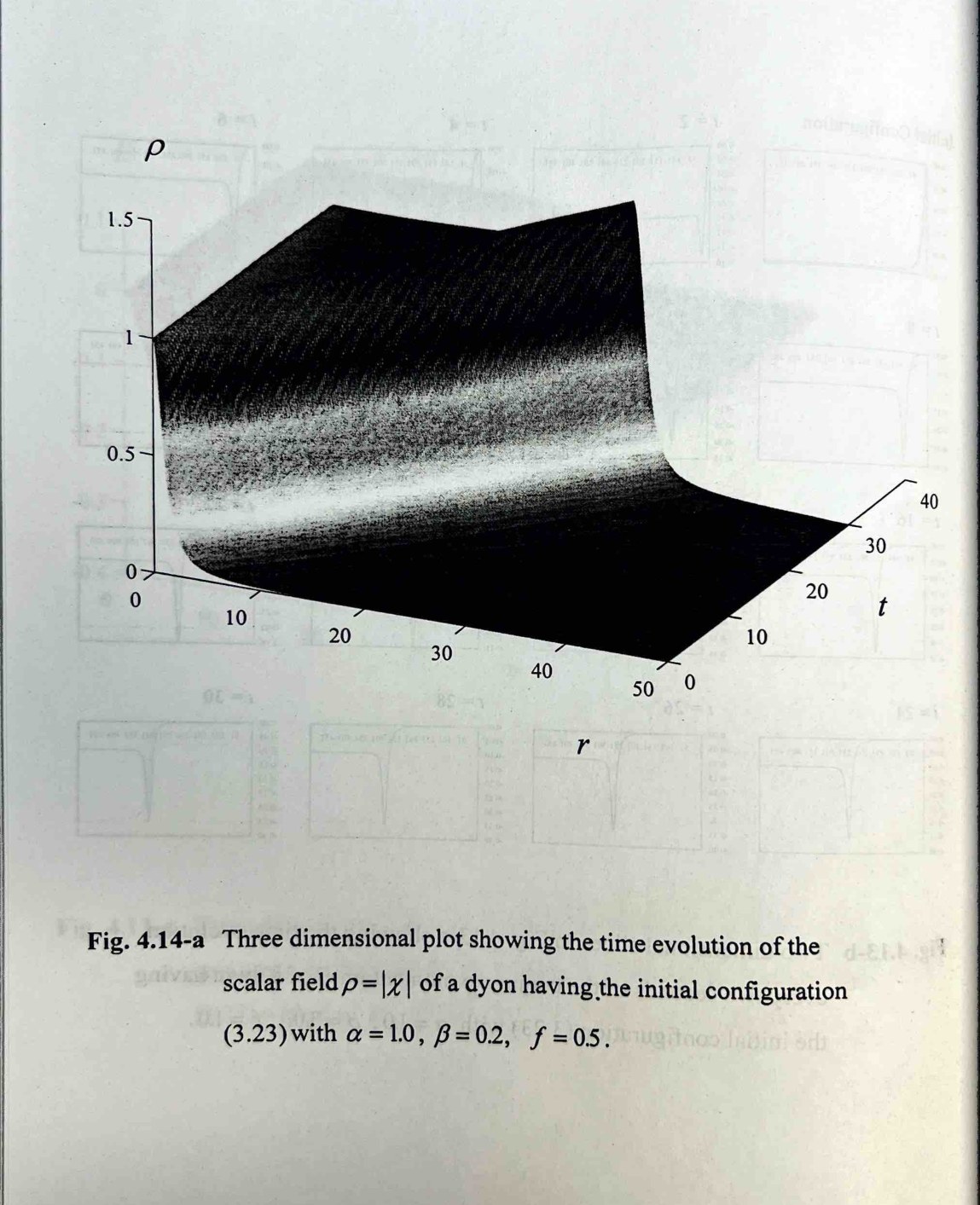}
\scannedplate{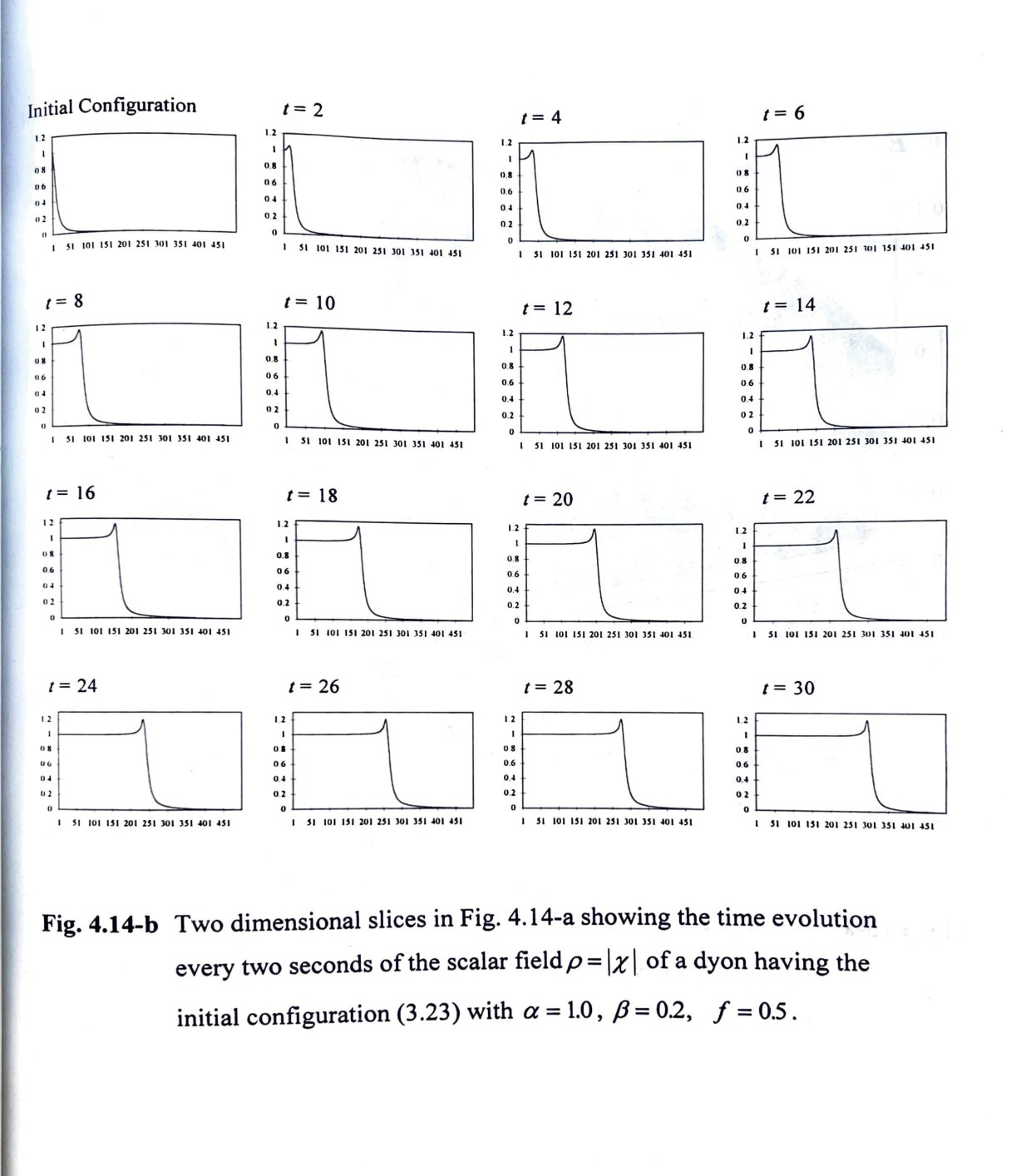}
\scannedplate{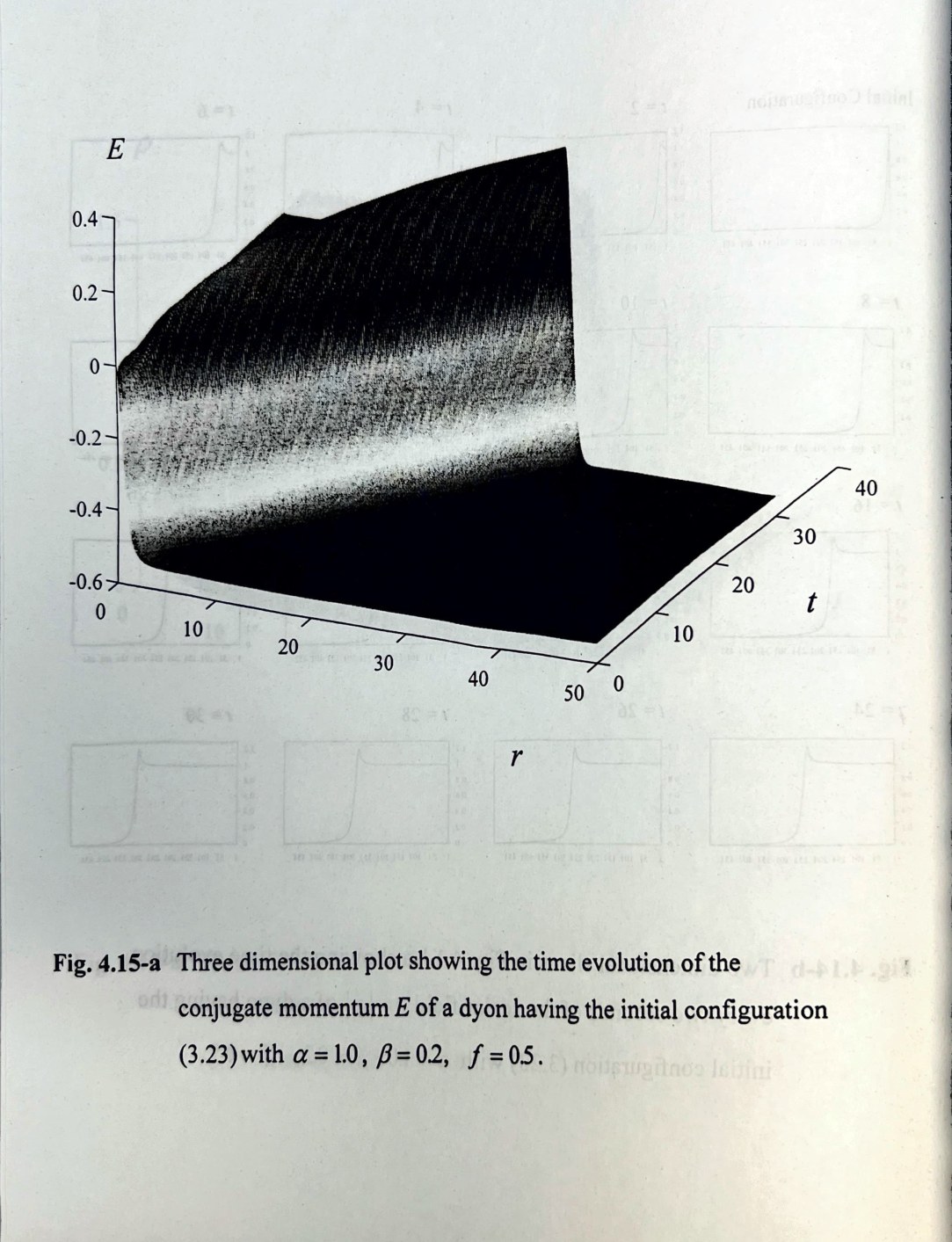}
\scannedplate{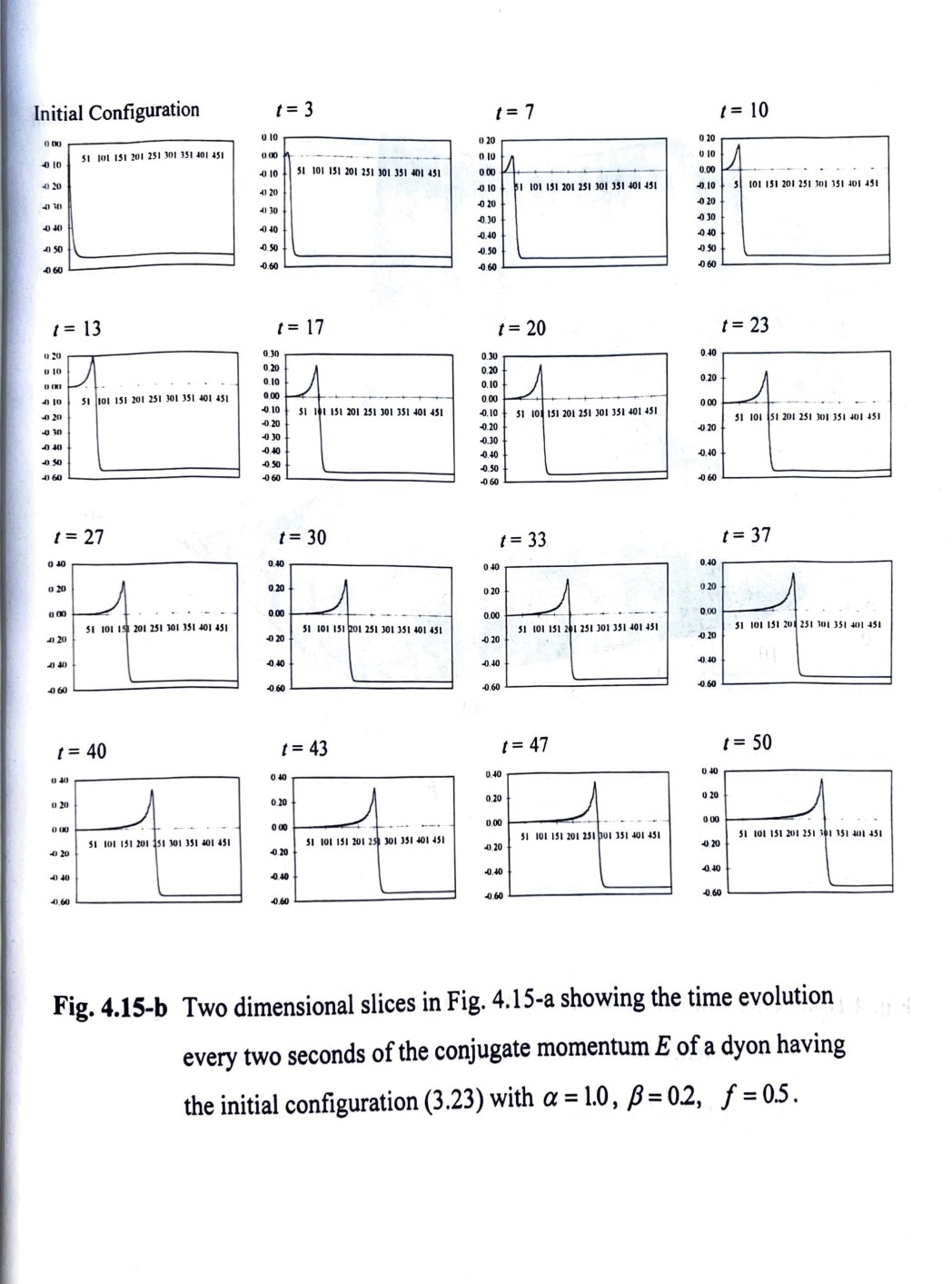}
\scannedplate{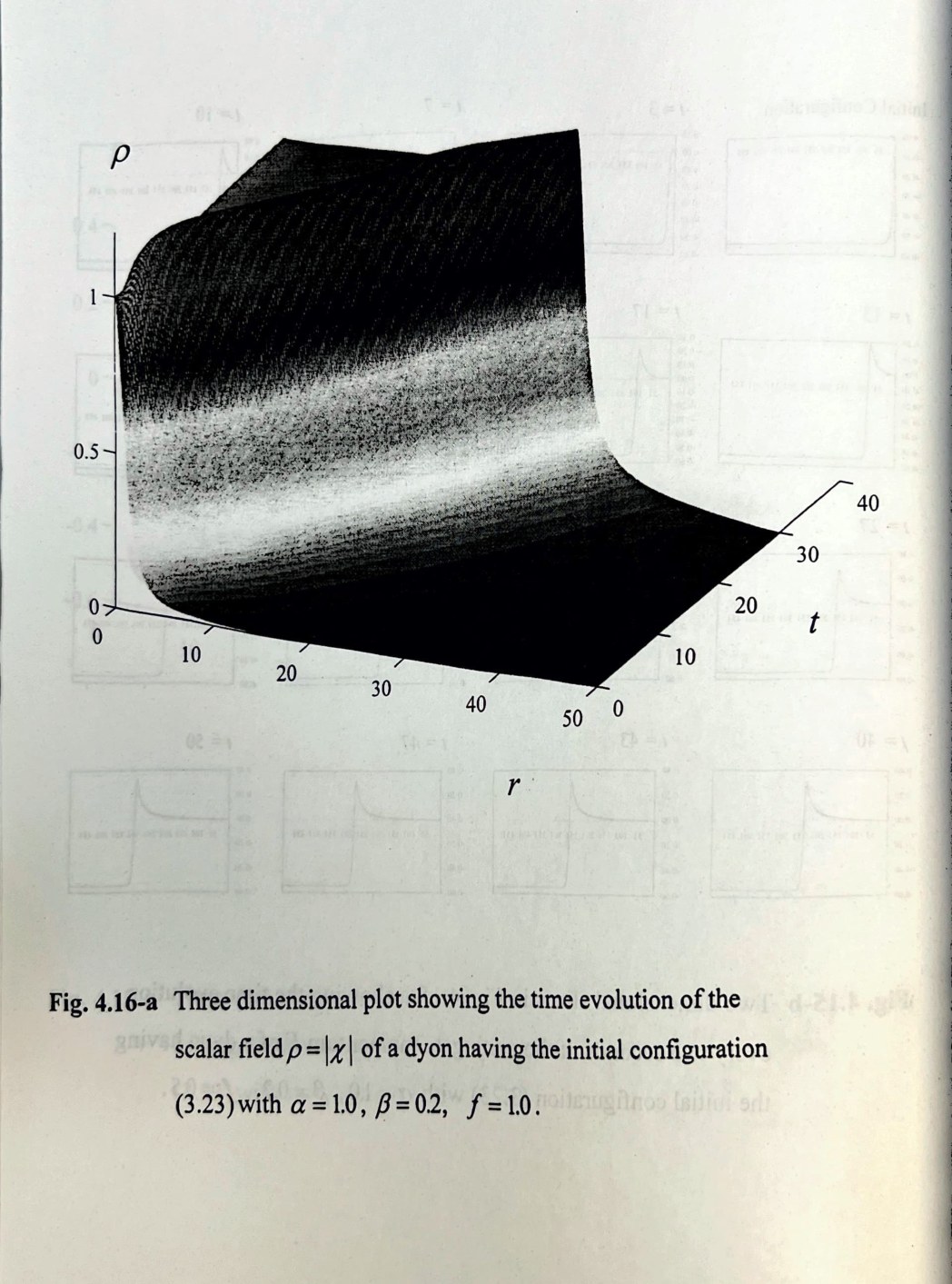}
\scannedplate{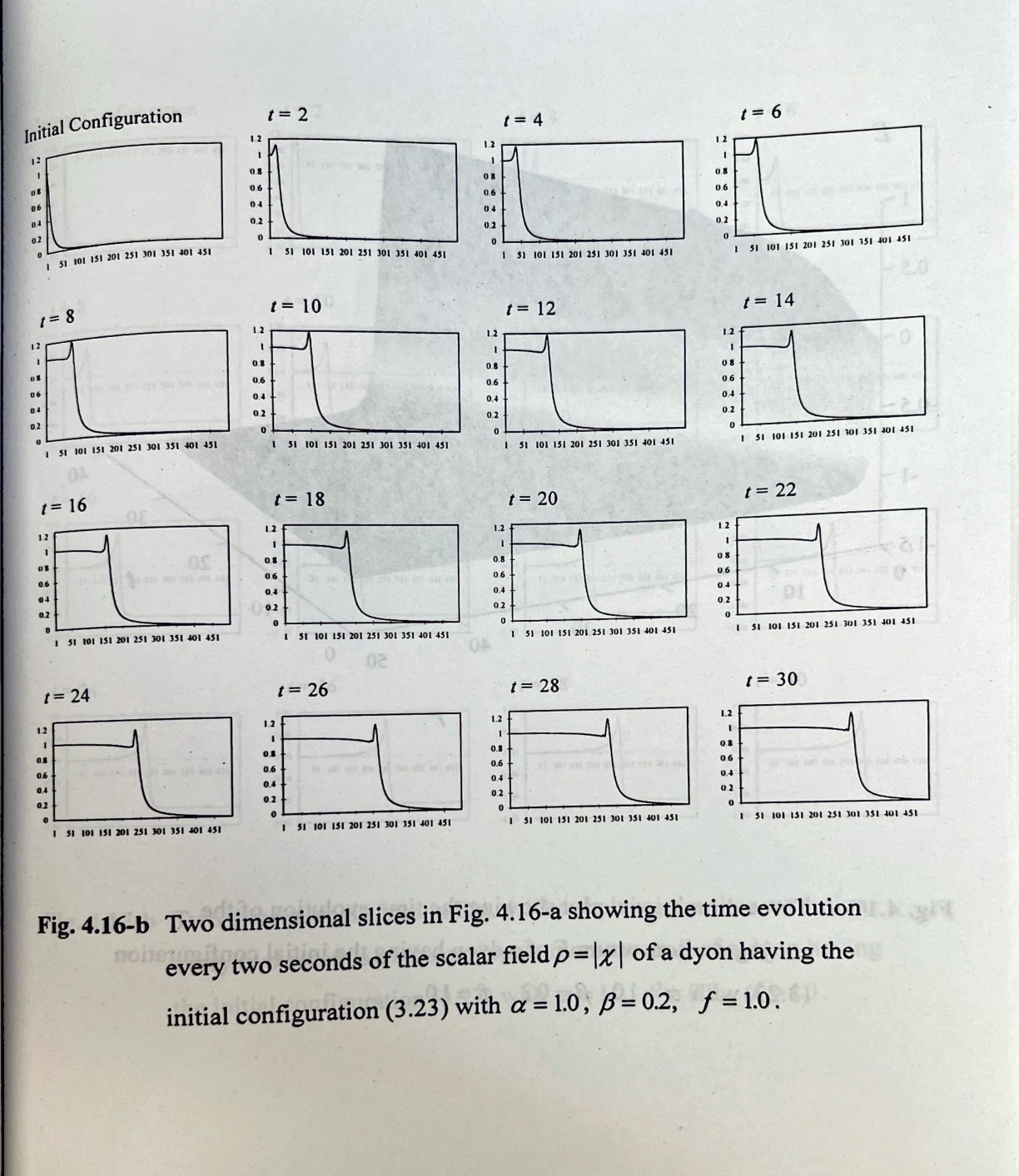}
\scannedplate{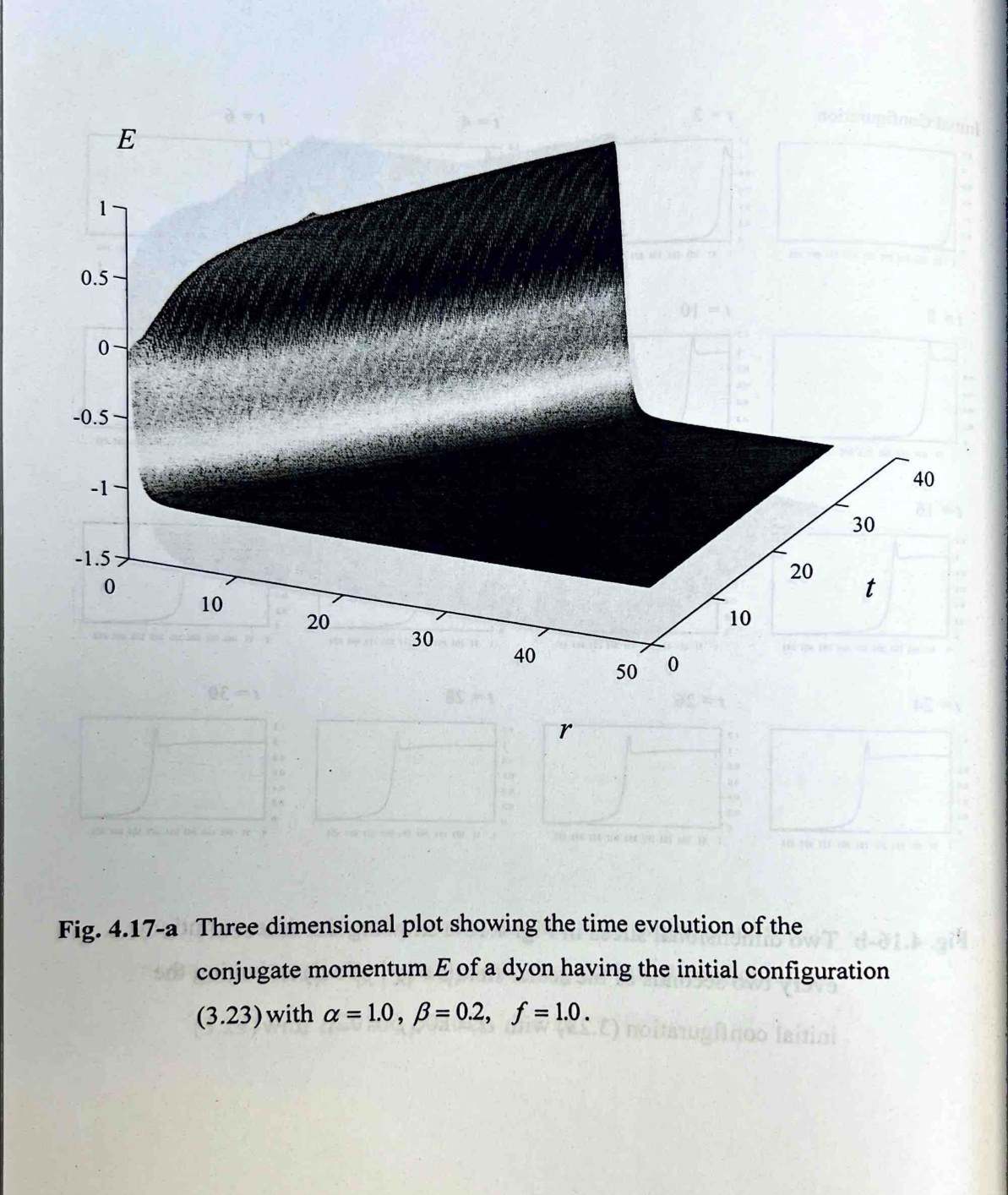}
\scannedplate{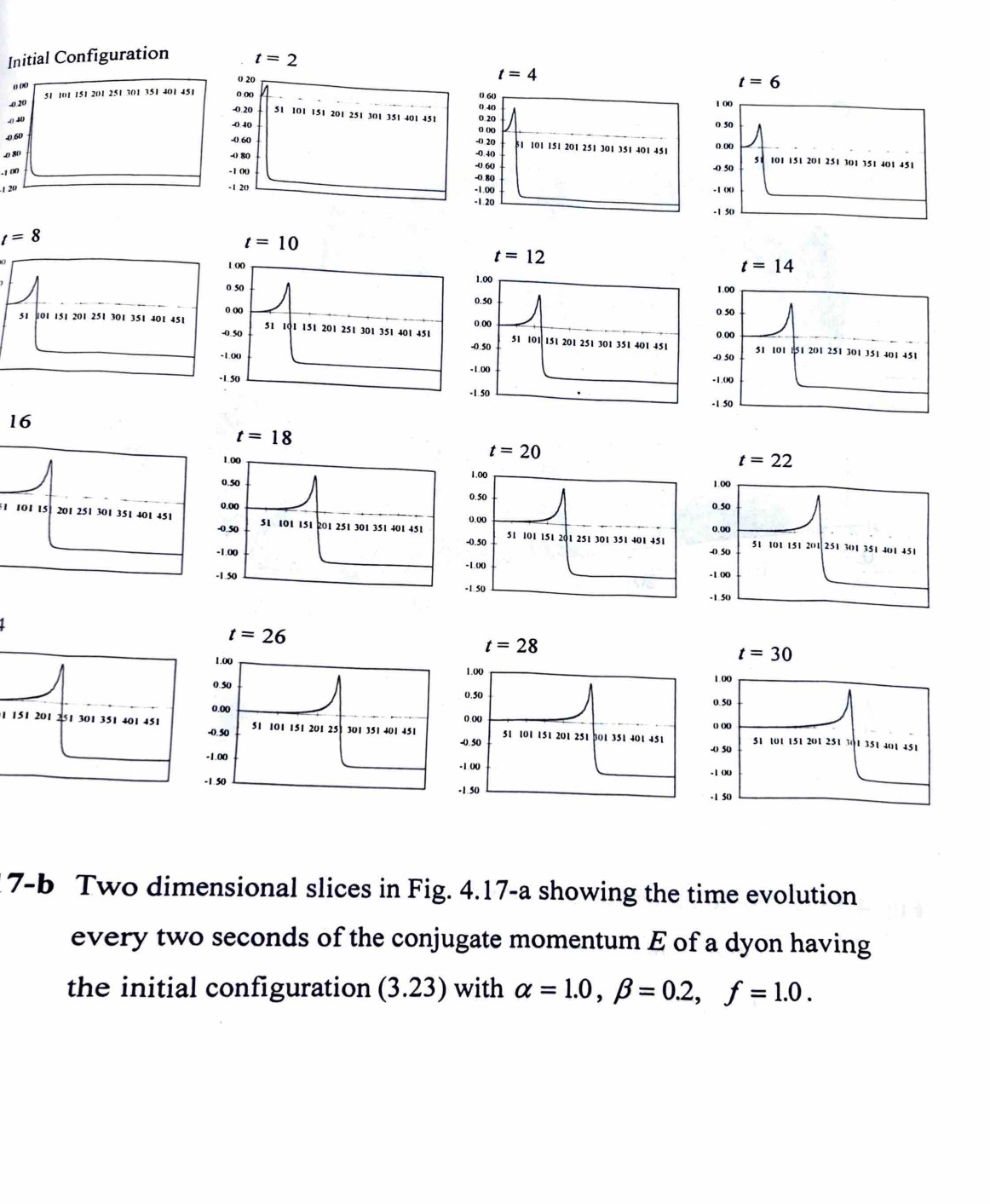}
\scannedplate{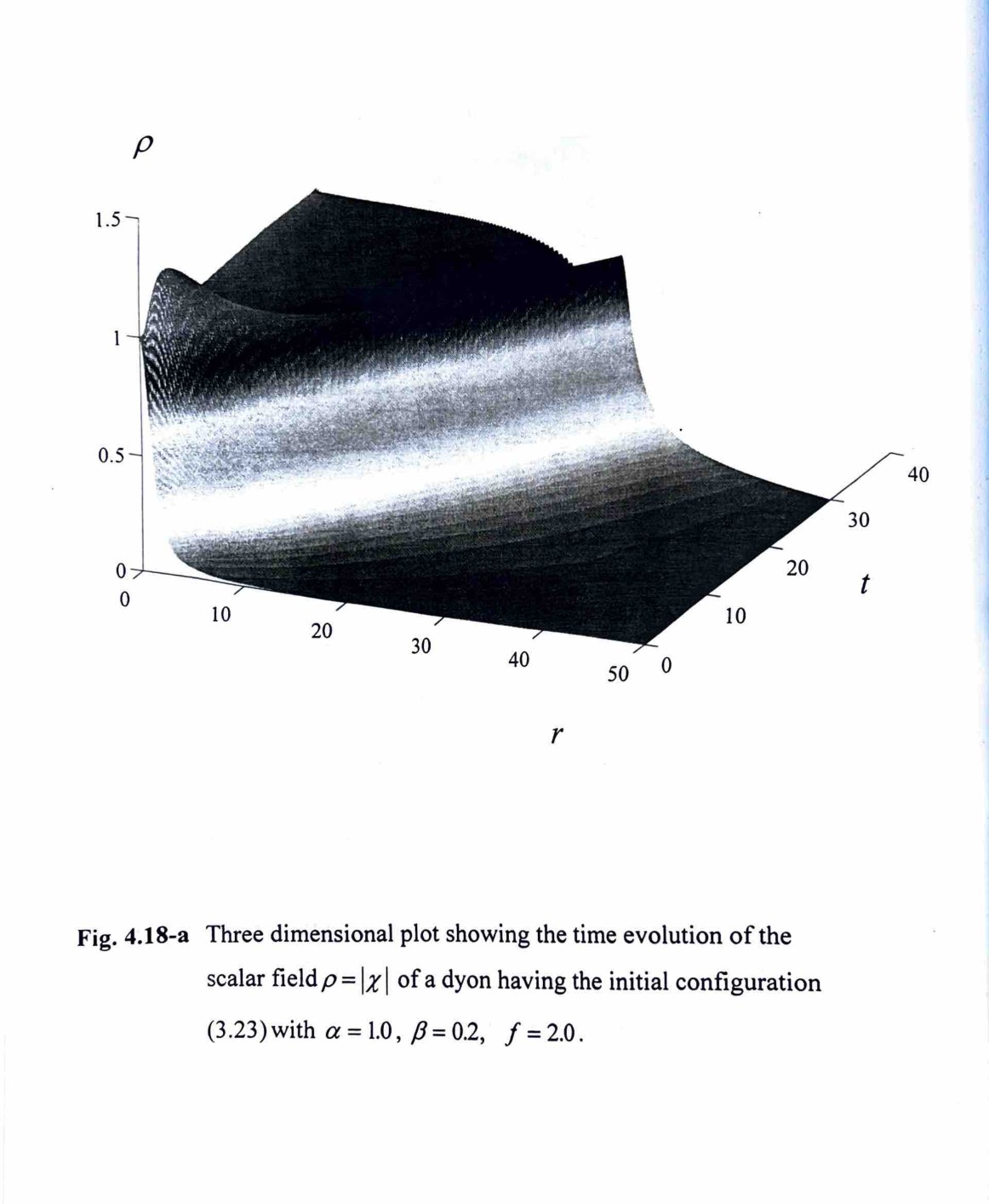}
\scannedplate{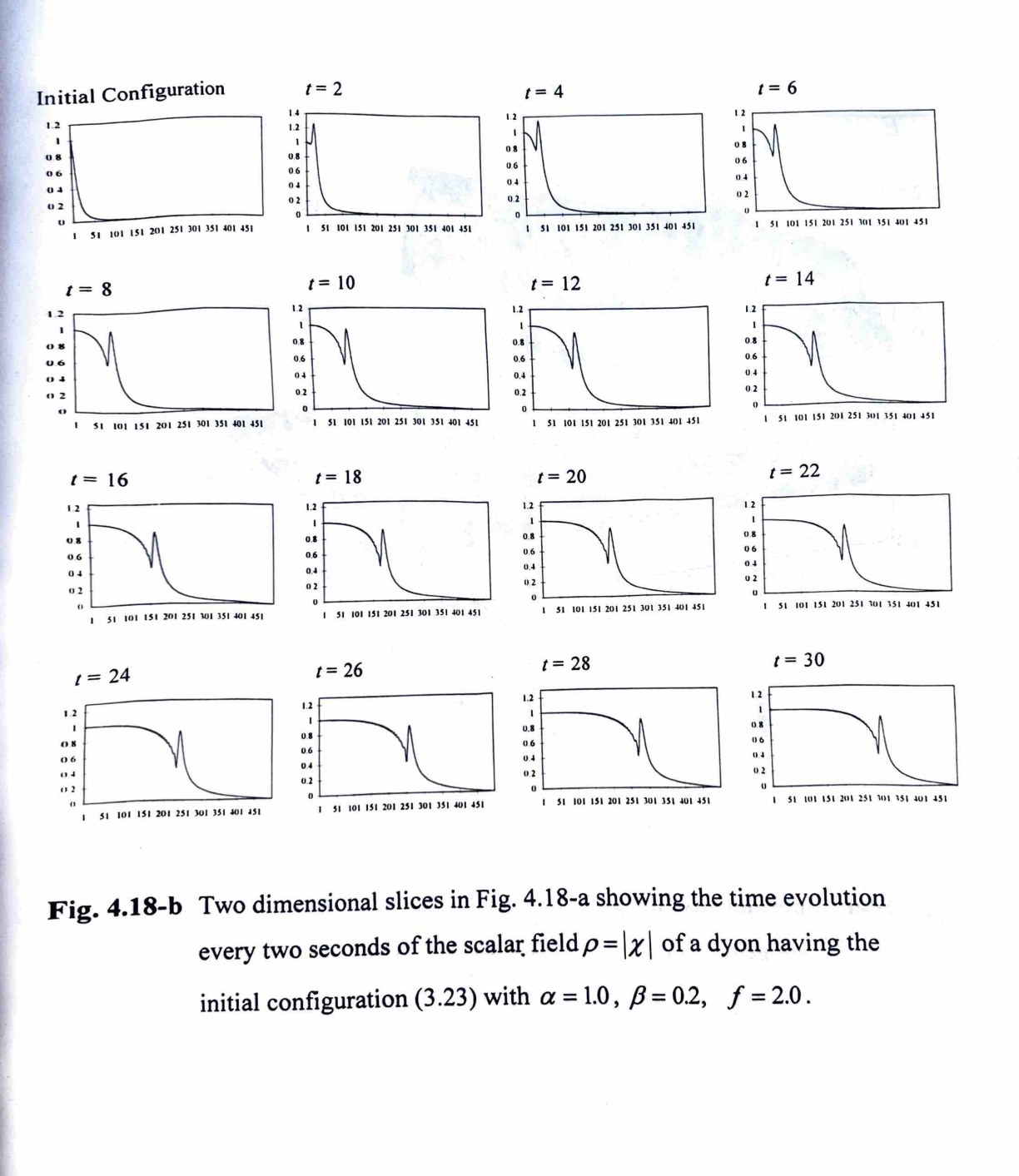}
\scannedplate{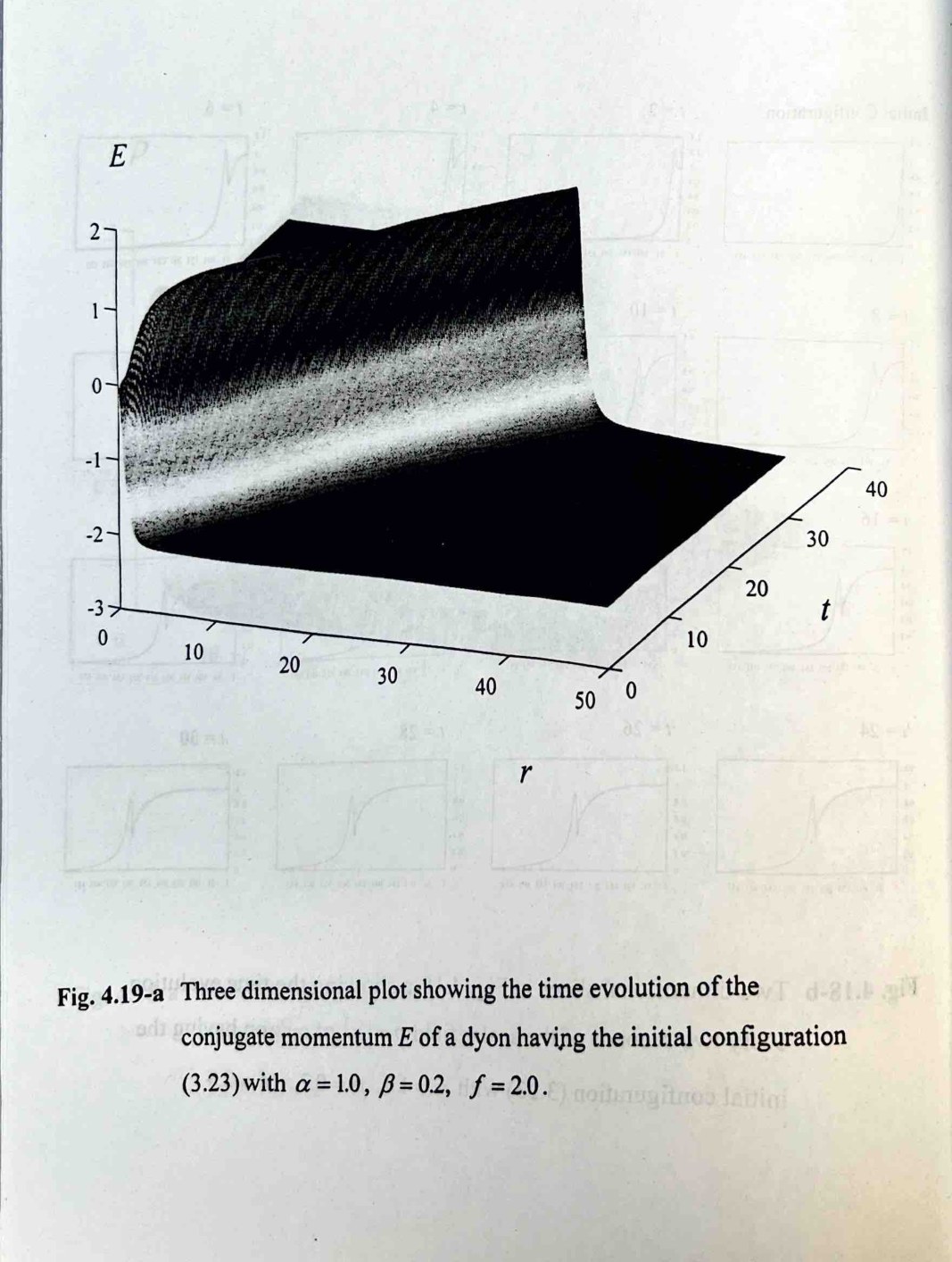}
\scannedplate{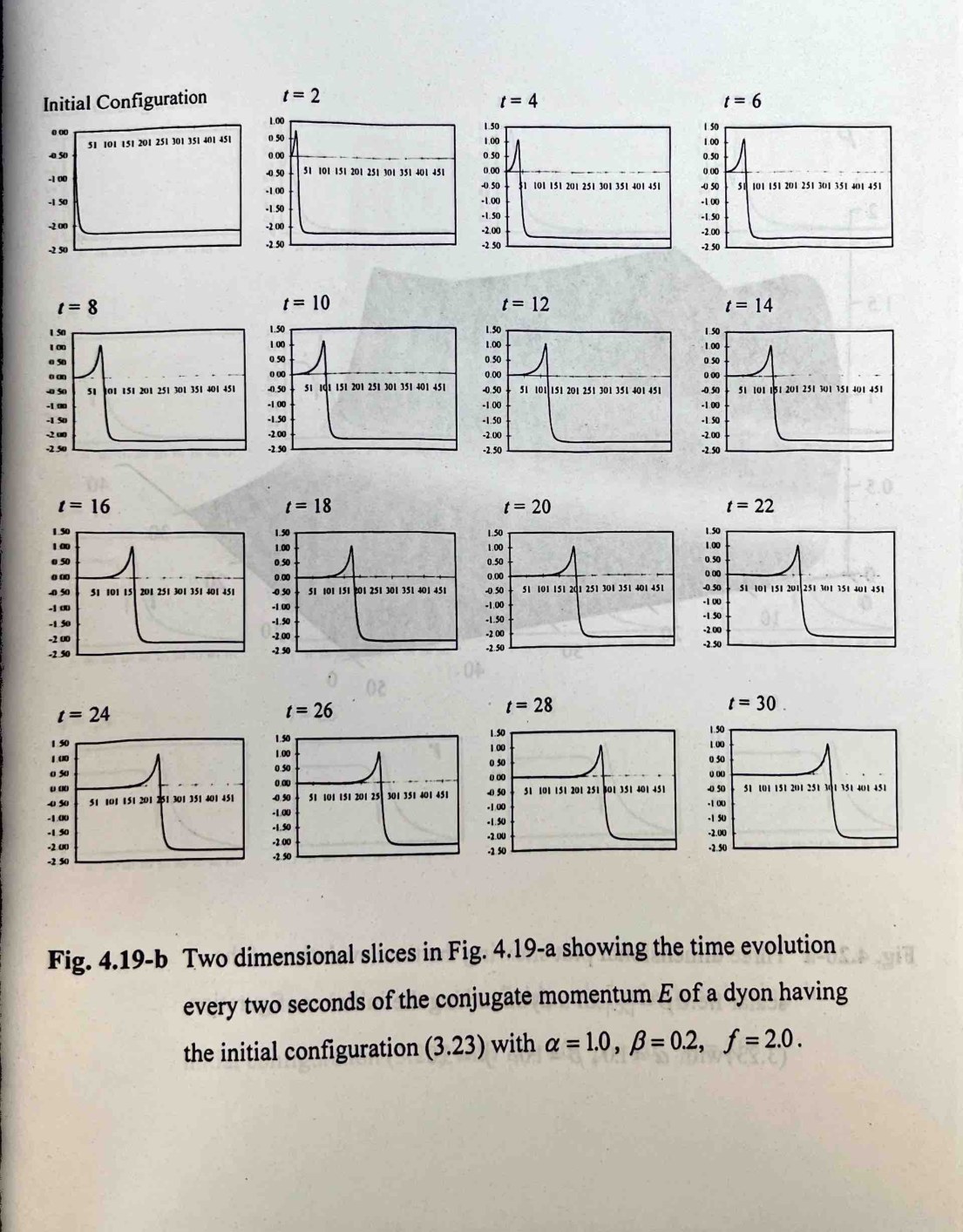}
\scannedplate{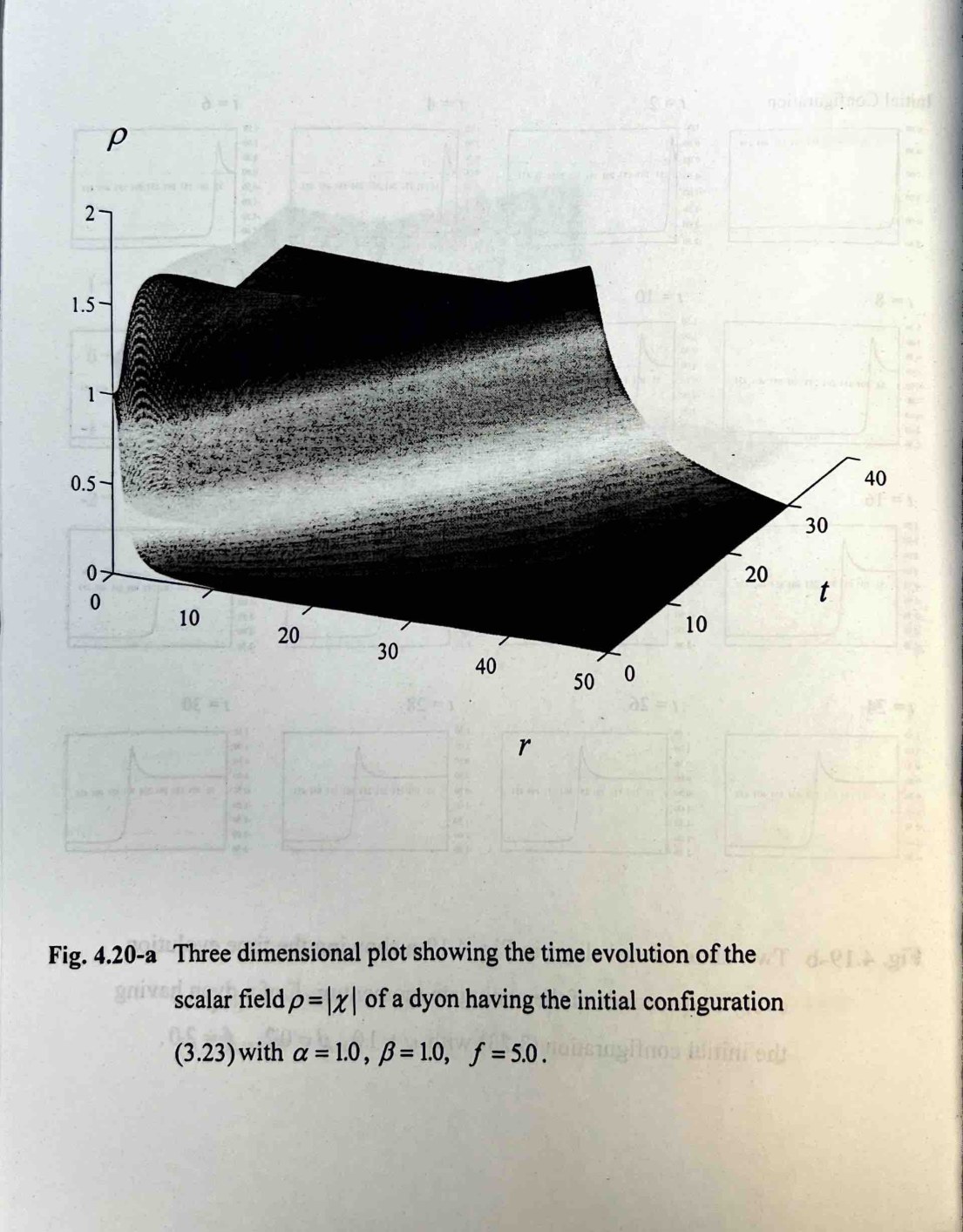}
\scannedplate{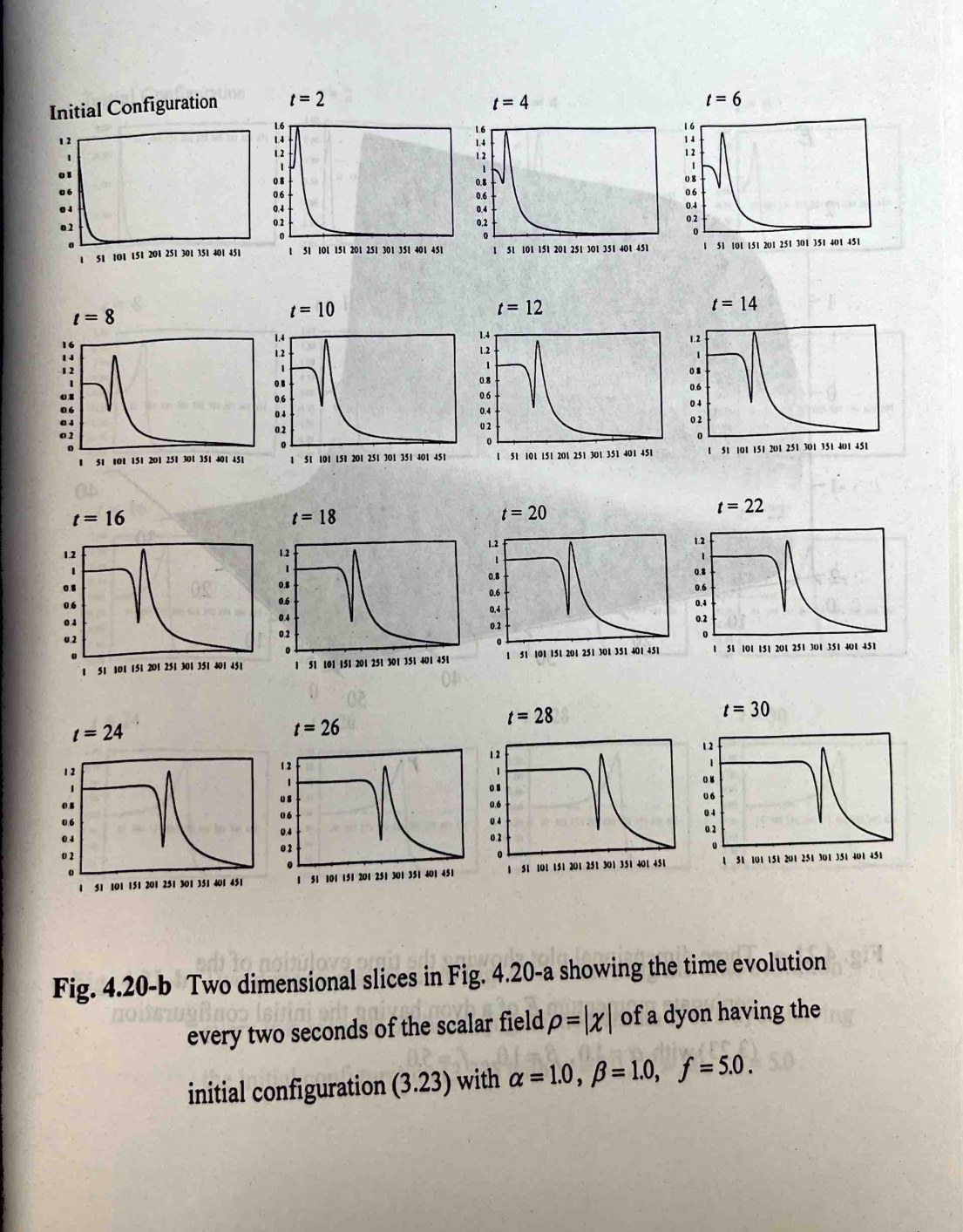}
\scannedplate{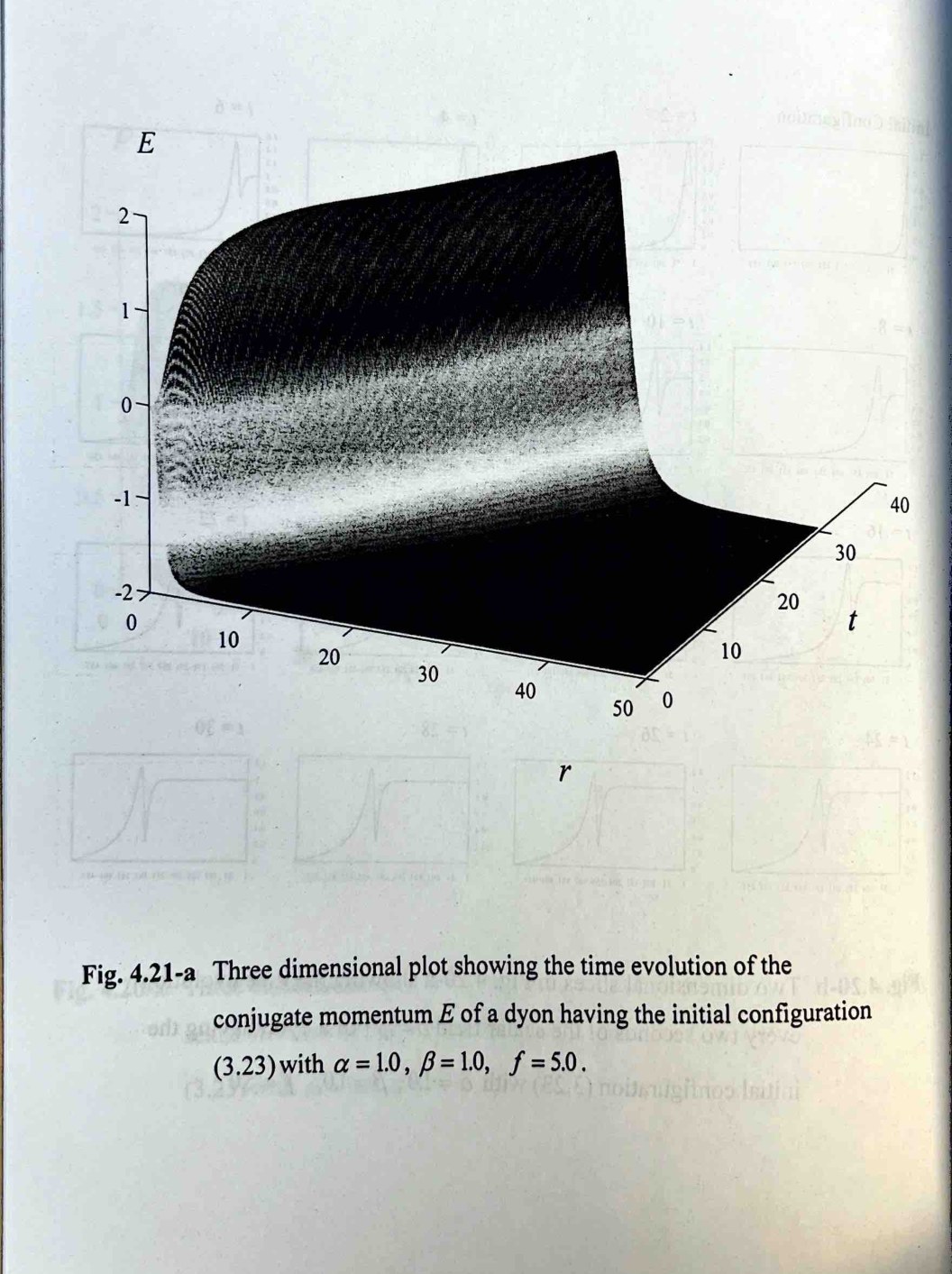}
\scannedplate{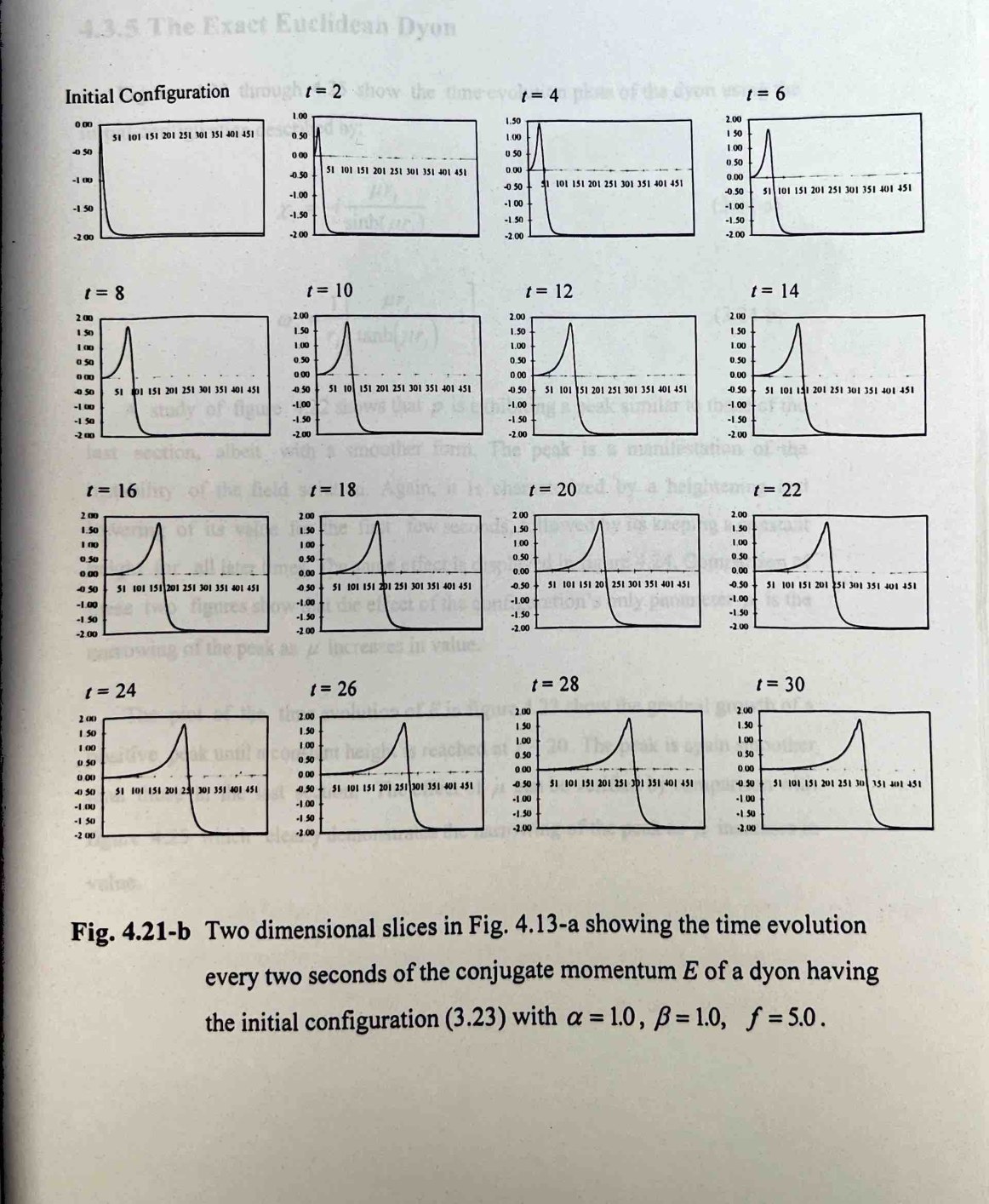}
\setcounter{page}{129}
\begingroup\fontsize{14}{22}\selectfont\setlength{\parskip}{12pt}

\subsection*{4.3.5 The Exact Euclidean Dyon}

Figures 4.22 through 4.25 show the time evolution plots of the dyon using the initial configuration described by:

\begin{equation}\tag{3.24-a}
\chi_j=-i\frac{\mu r_j}{\sinh(\mu r_j)}
\end{equation}

\begin{equation}\tag{3.24-b}
\omega_j=\frac1{r_j}\left[\frac{\mu r_j}{\tanh(\mu r_j)}-1\right].
\end{equation}

\vspace{18pt}
A study of figure 4.22 shows that \(\rho\) is exhibiting a peak similar to those of the last section, albeit with a smoother form. The peak is a manifestation of the instability of the field solution. Again, it is characterized by a heightening and lowering of its value for the first few seconds, followed by its keeping a constant height for all later times. The same effect is displayed in figure 4.24. Comparison of these two figures show that the effect of the configuration's only parameter \(\mu\) is the narrowing of the peak as \(\mu\) increases in value.

\vspace{16pt}
The plot of the time evolution of \emph{E} in figure 4.23 show the gradual growth of a positive peak until a constant height is reached at \(t\sim20\). The peak is again smoother than those in the last section. The effect of \(\mu\) can be verified by comparison with figure 4.25 which clearly demonstrates the narrowing of the peak as \(\mu\) increases in value.

\par\clearpage\endgroup
\scannedplate{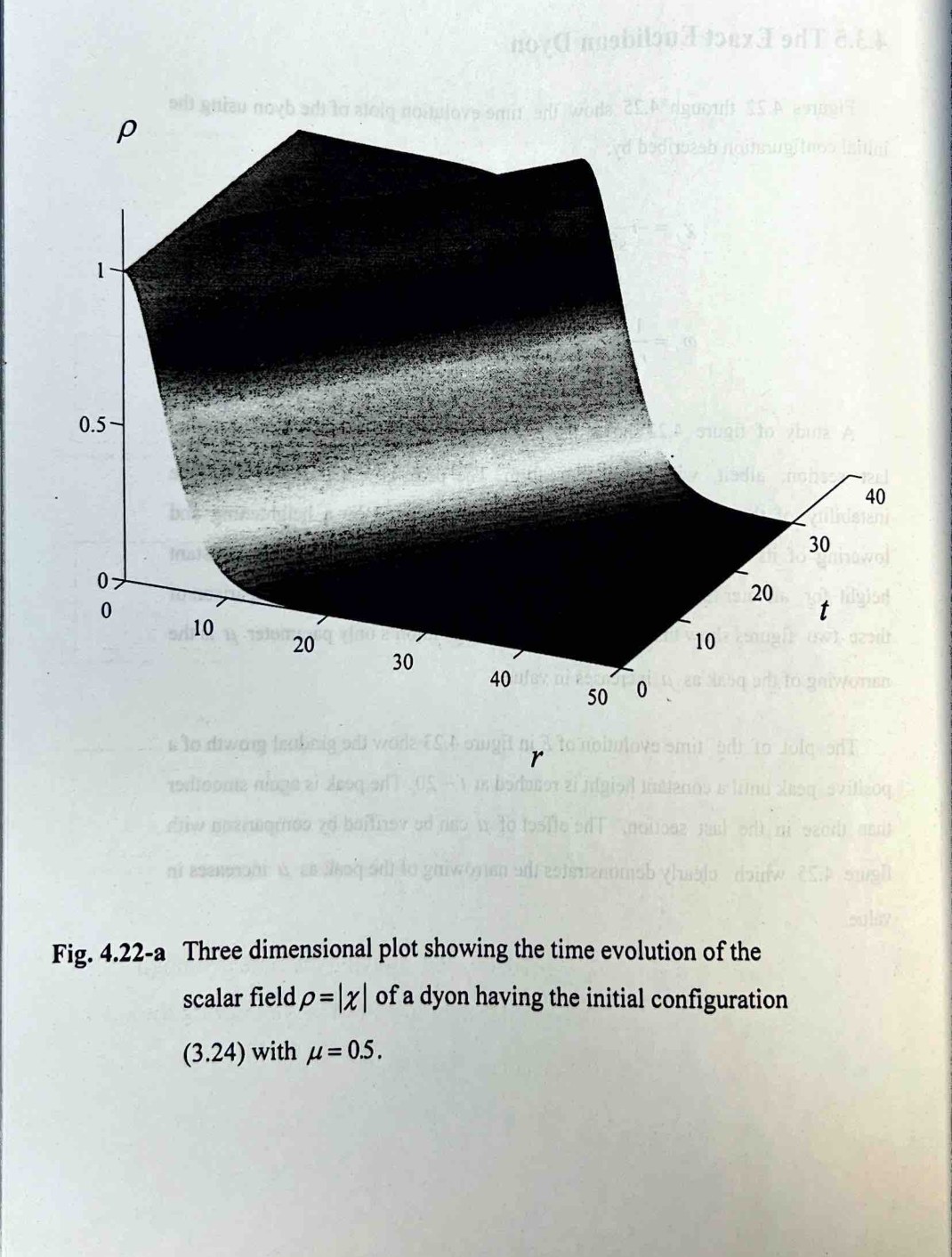}
\scannedplate{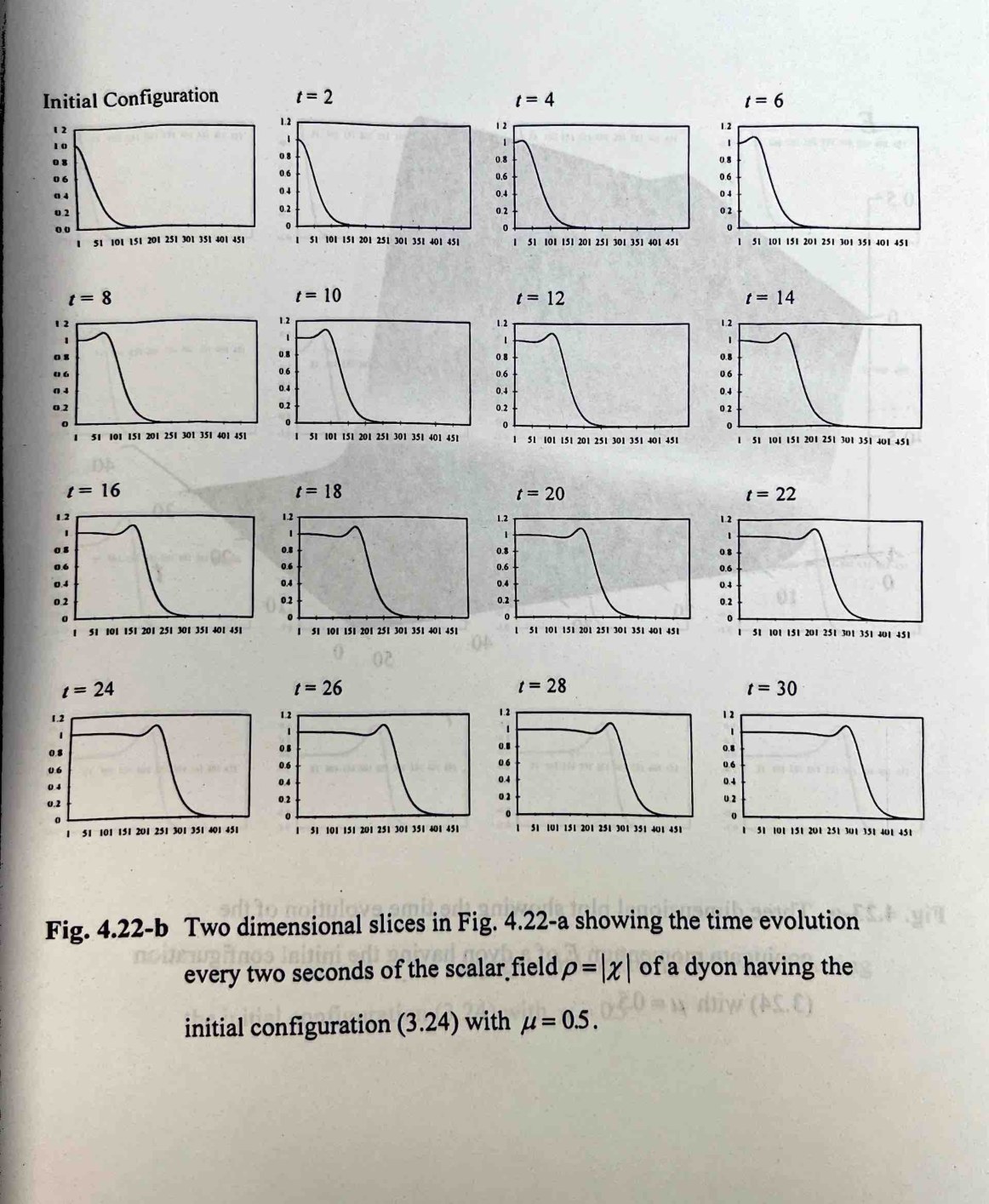}
\scannedplate{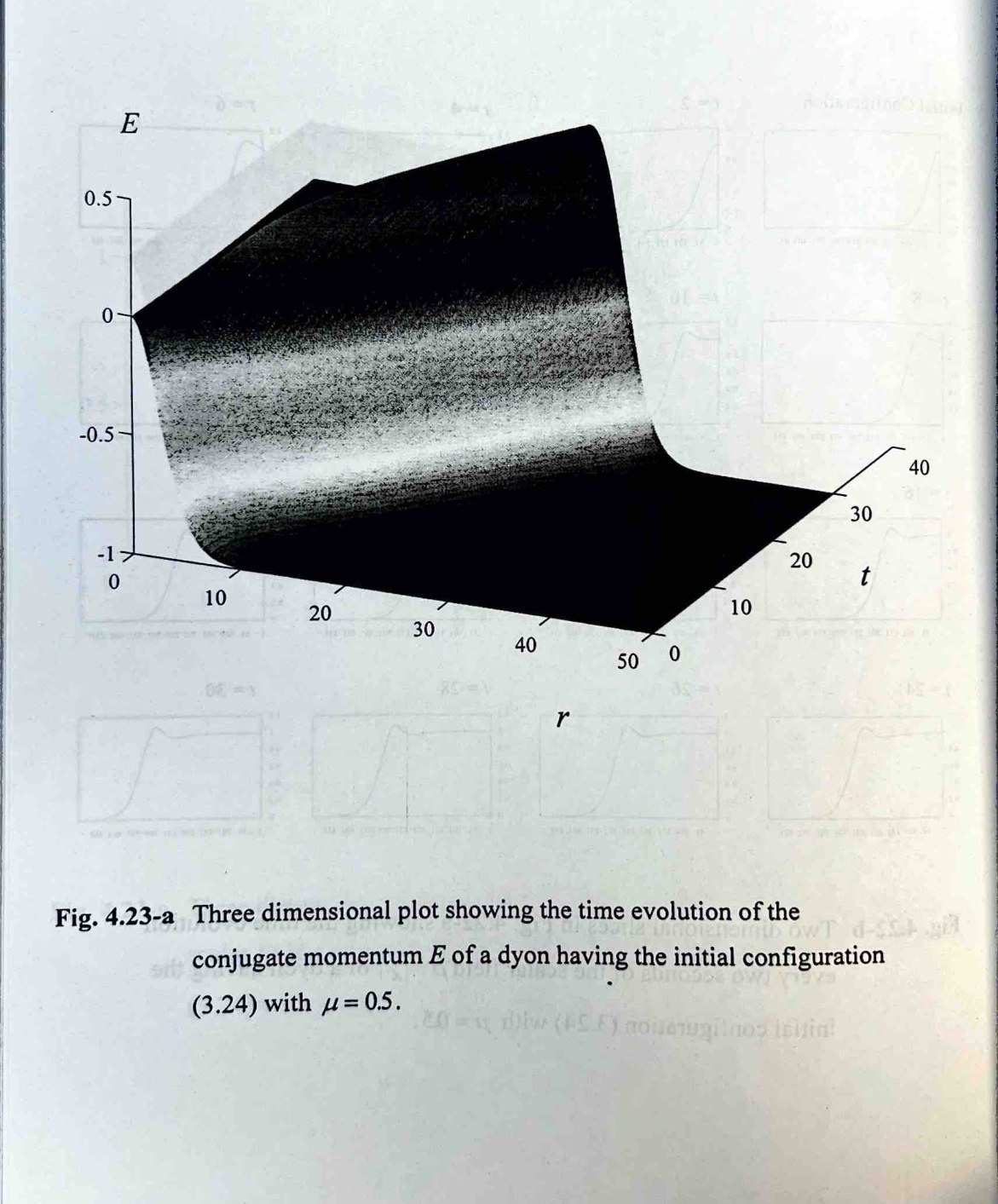}
\scannedplate{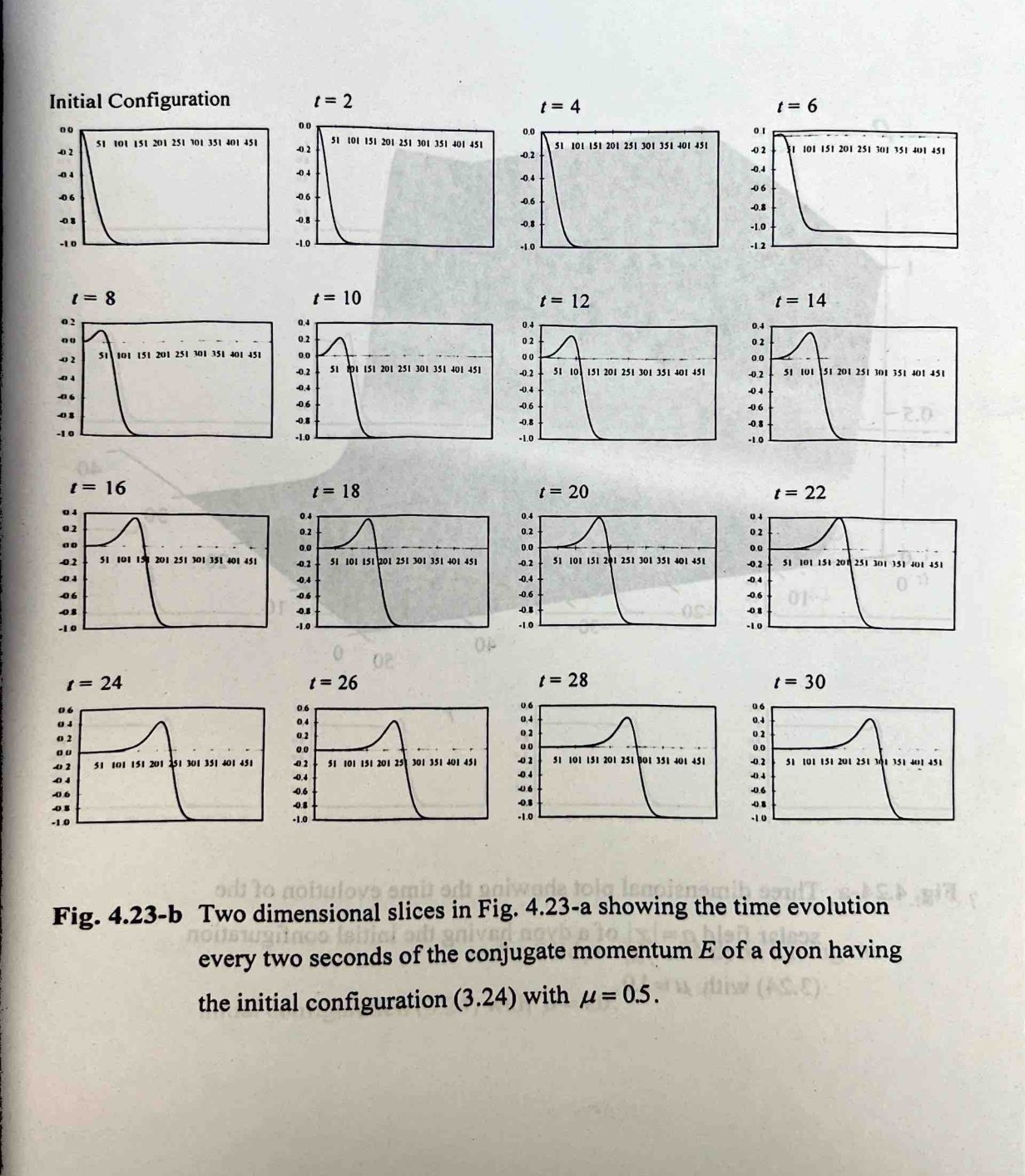}
\scannedplate{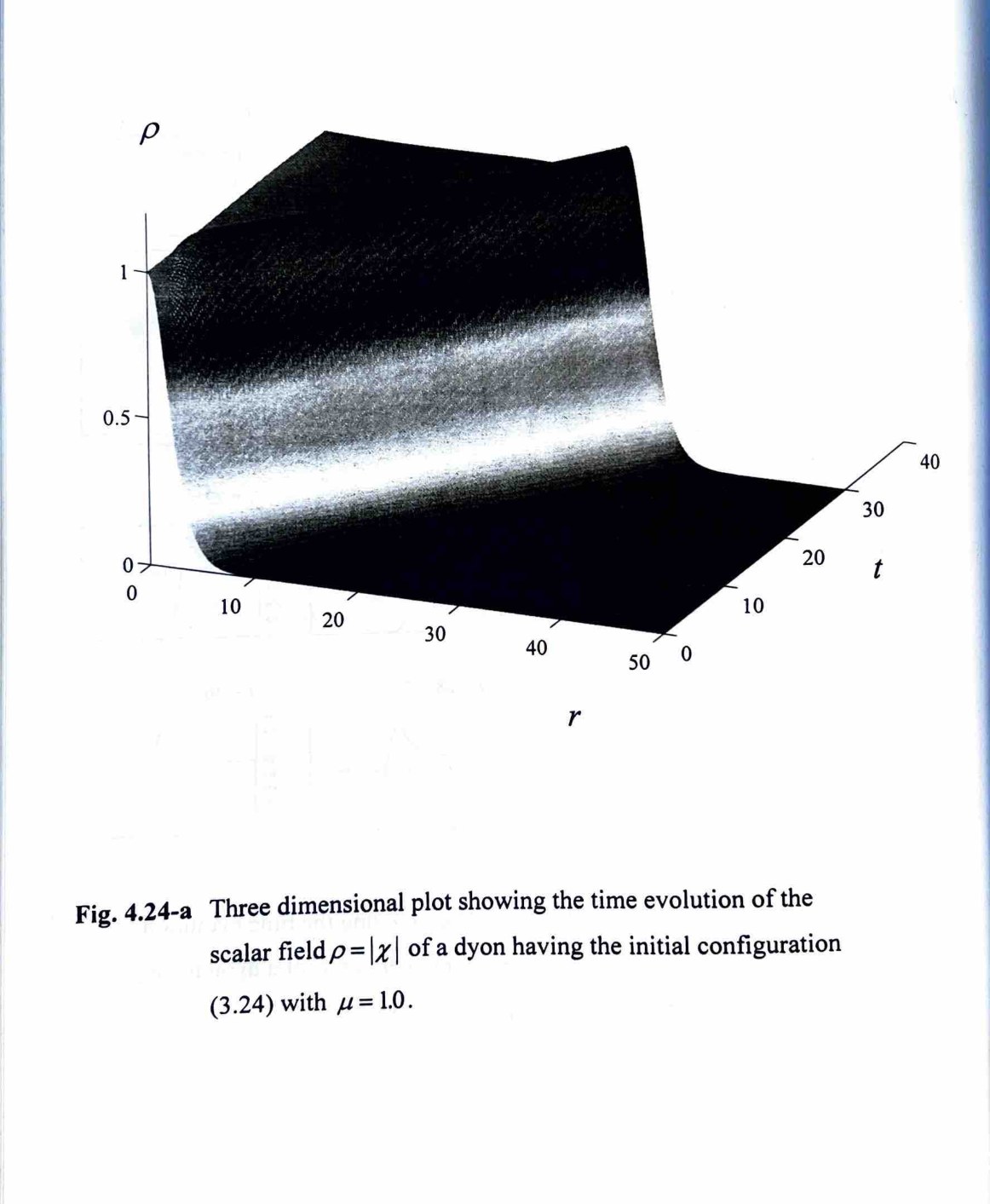}
\scannedplate{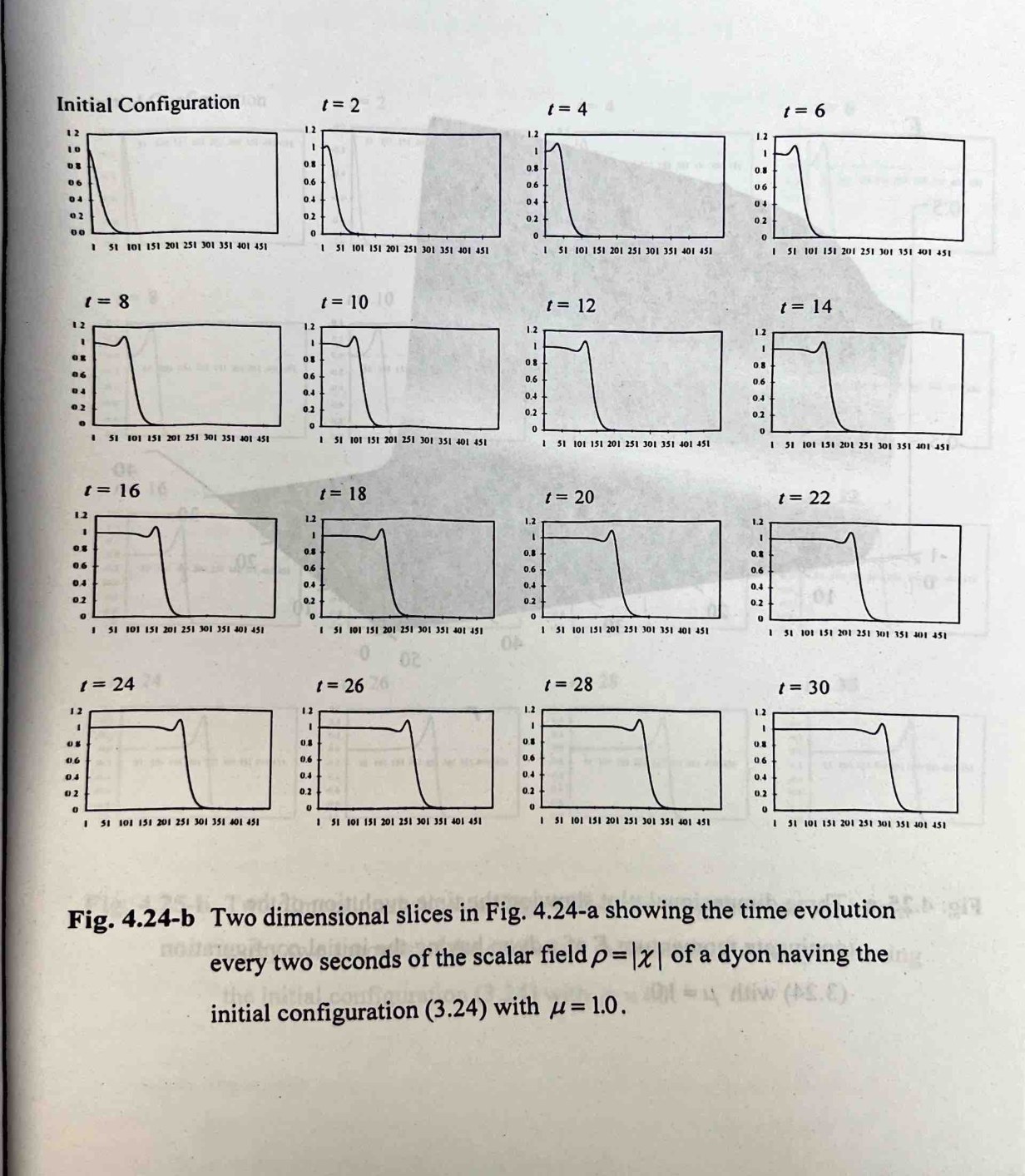}
\scannedplate{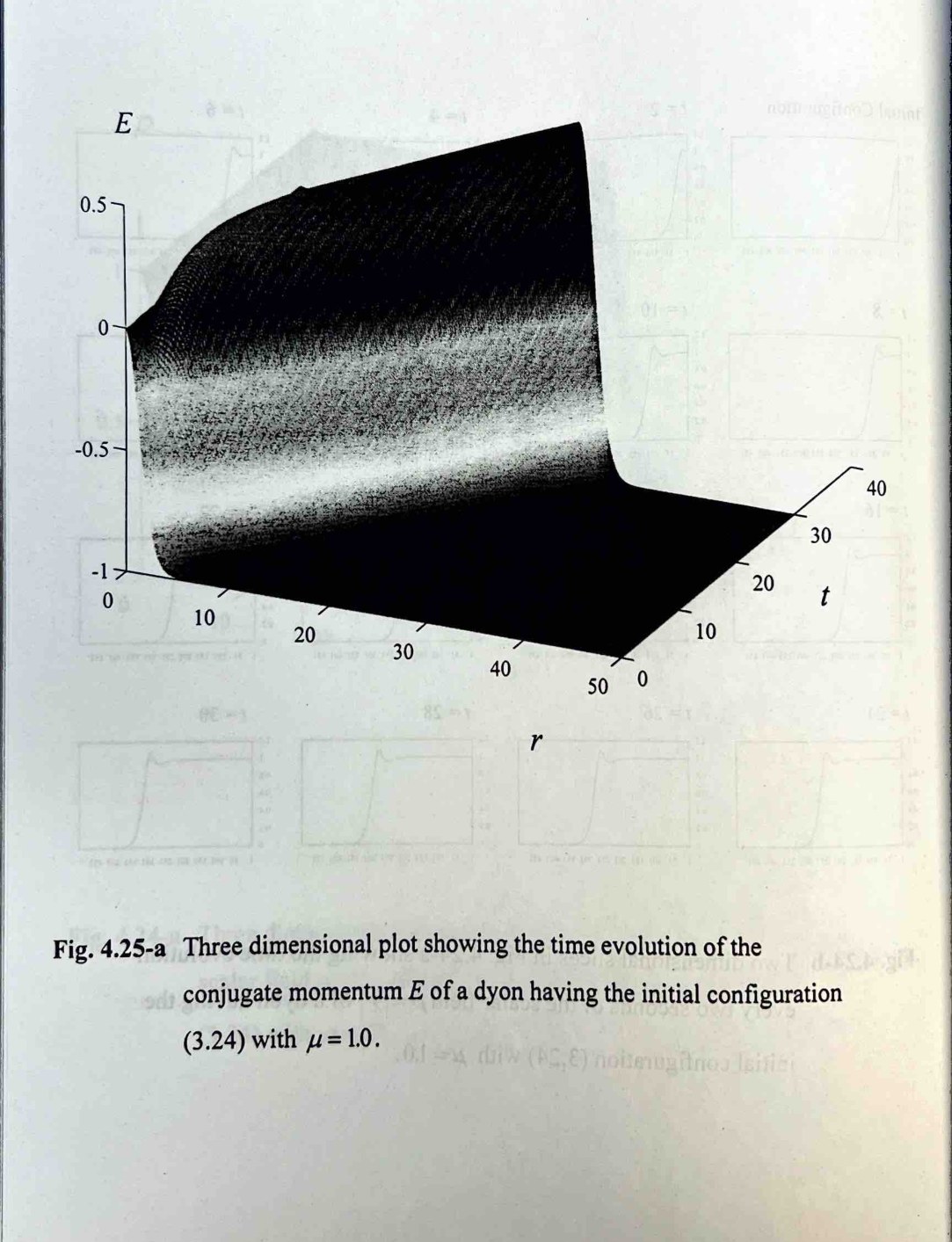}
\scannedplate{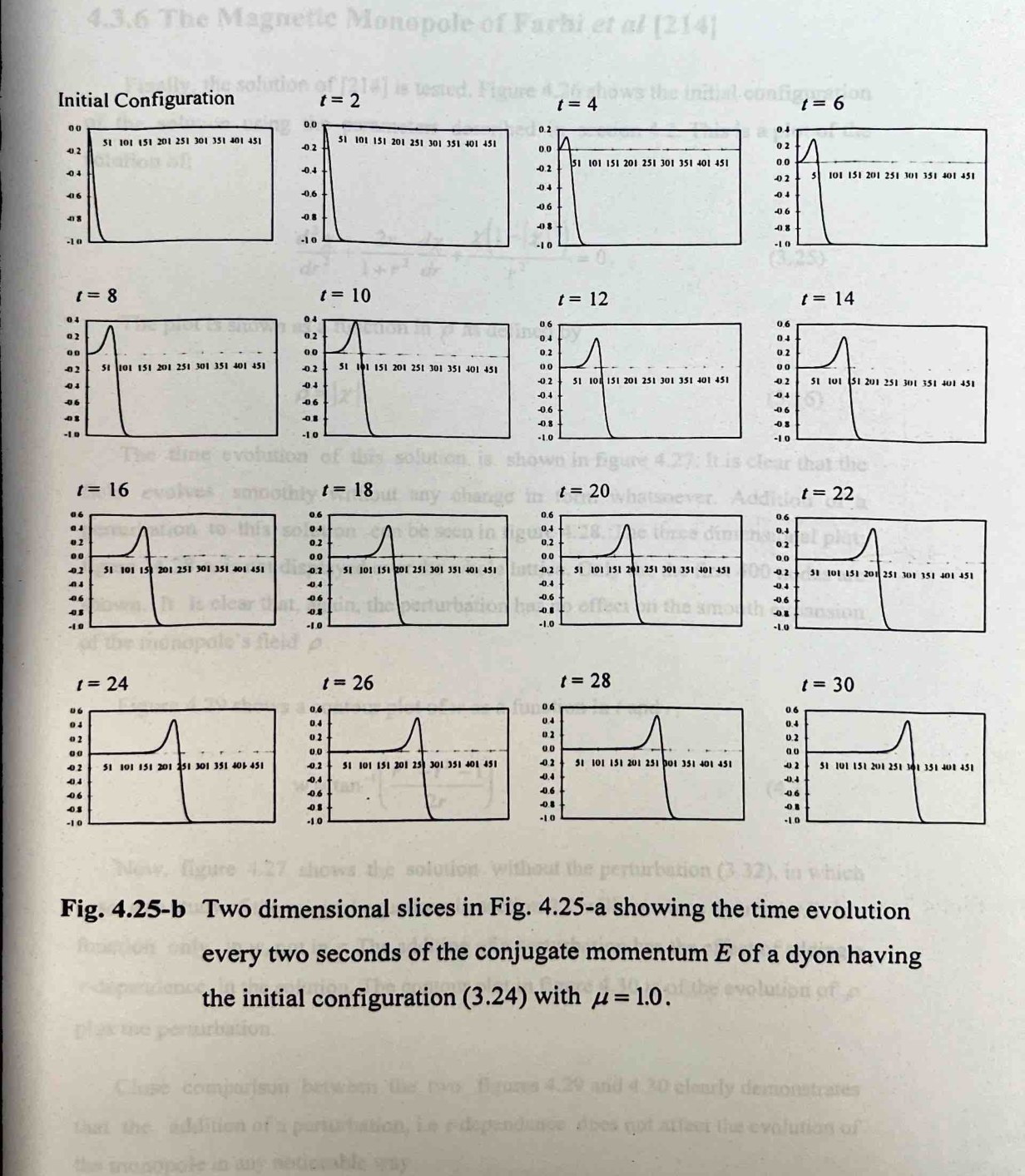}
\setcounter{page}{139}
\begingroup\fontsize{14}{20.5}\selectfont\setlength{\parskip}{10pt}

\subsection*{4.3.6 The Magnetic Monopole of Farhi \emph{et al} {[}214{]}}

Finally, the solution of {[}214{]} is tested. Figure 4.26 shows the initial configuration of the solution using the parameters described in section 4.2. This is a plot of the solution of:

\begin{equation}\tag{3.25}
\frac{d^2\chi}{dr^2}+\frac{2r}{1+r^2}\frac{d\chi}{dr}+\frac{\chi(1-|\chi|^2)}{r^2}=0.
\end{equation}

The plot is shown as a function in \(\rho\) as defined by

\begin{equation}\tag{3.16}
\rho=|\chi|.
\end{equation}

The time evolution of this solution is shown in figure 4.27. It is clear that the field evolves smoothly without any change in form whatsoever. Addition of a perturbation to this solution can be seen in figure 4.28. The three dimensional plot; figure 4.28-a, is not displayed over the whole lattice. Only the the first 400 nodes are shown. It is clear that, again, the perturbation has no effect on the smooth expansion of the monopole's field \(\rho\).

Figure 4.29 shows a contour plot of \emph{w} as a function in \emph{t} and \emph{r};

\begin{equation}\tag{4.3}
w=\tan^{-1}\left(\frac{r^2-t^2-1}{2r}\right).
\end{equation}

Now, figure 4.27 shows the solution without the perturbation (3.32), in which case, as a study of the original equations in section 2.2 will convince the reader, it is a function only in \emph{w}, not in \emph{\ensuremath{\tau}}. The addition of a perturbation has the effect of adding a \emph{\ensuremath{\tau}}-dependence in the solution. The contour plot in figure 4.30 is of the evolution of \(\rho\) plus the perturbation.

Close comparison between the two figures 4.29 and 4.30 clearly demonstrates that the addition of a perturbation, i.e \emph{\ensuremath{\tau}}-dependence, does not affect the evolution of the monopole in any noticeable way.

\par\clearpage\endgroup
\clearpage\setcounter{page}{141}
\scannedplate{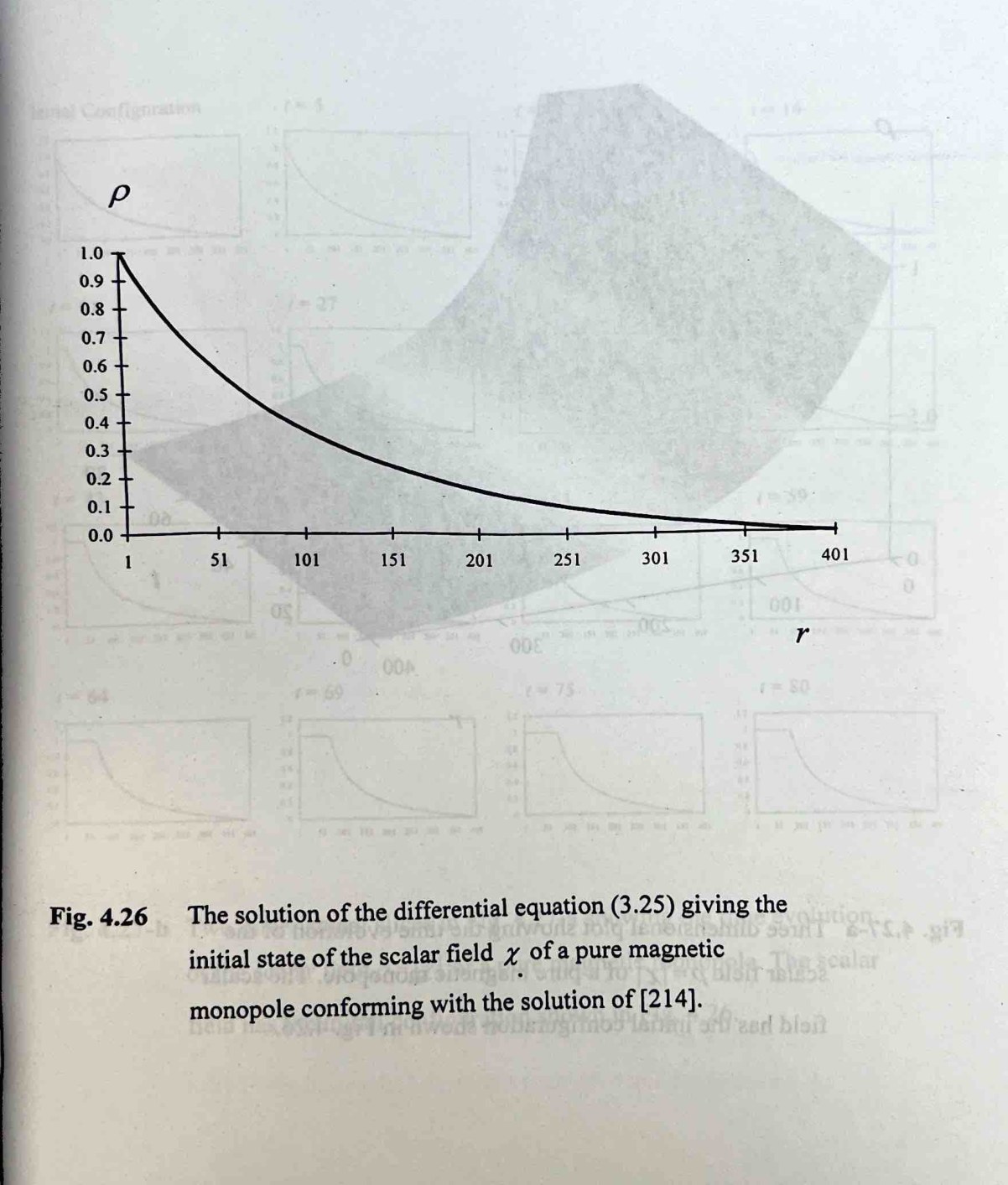}
\scannedplate{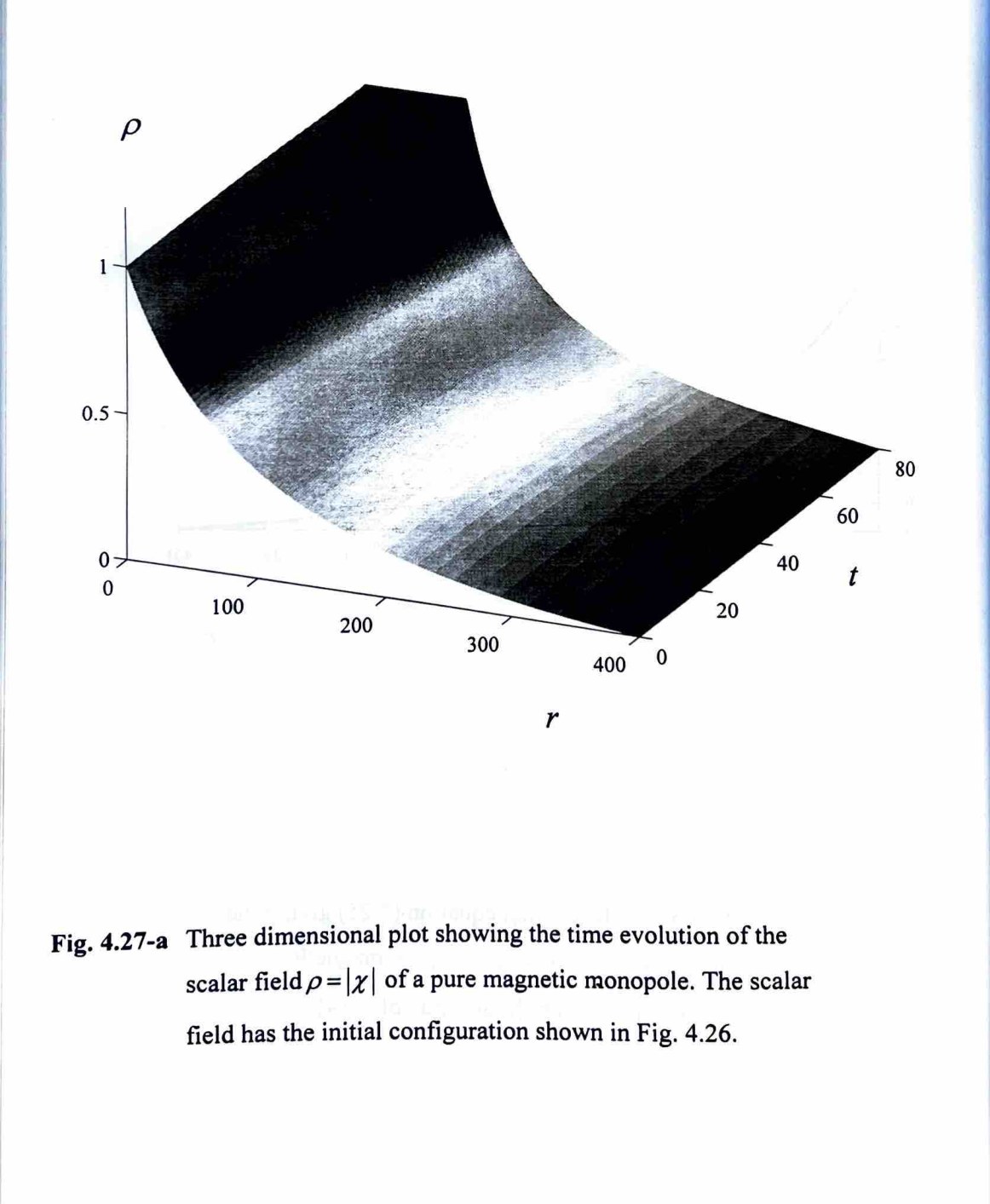}
\scannedplate{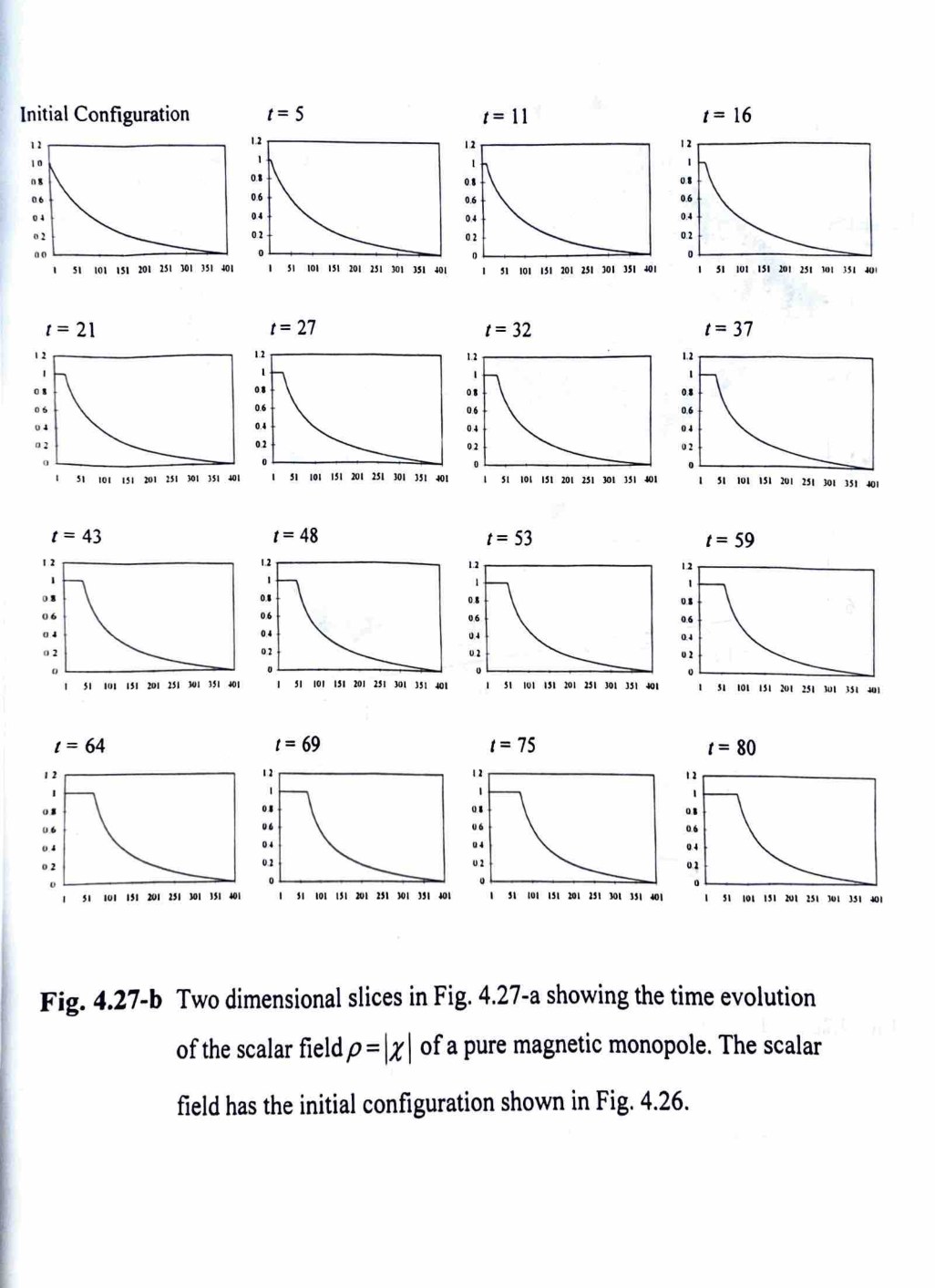}
\scannedplate{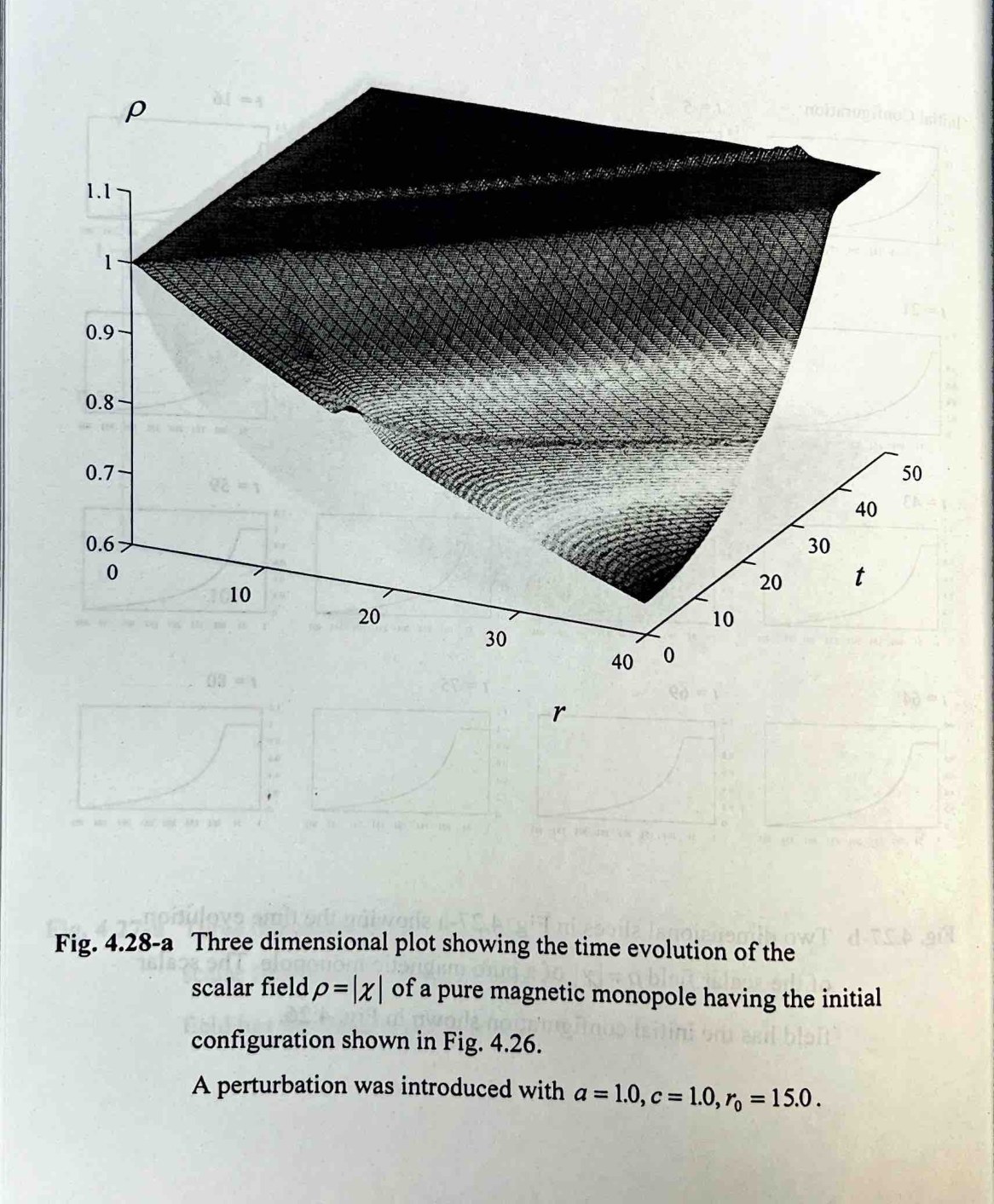}
\scannedplate{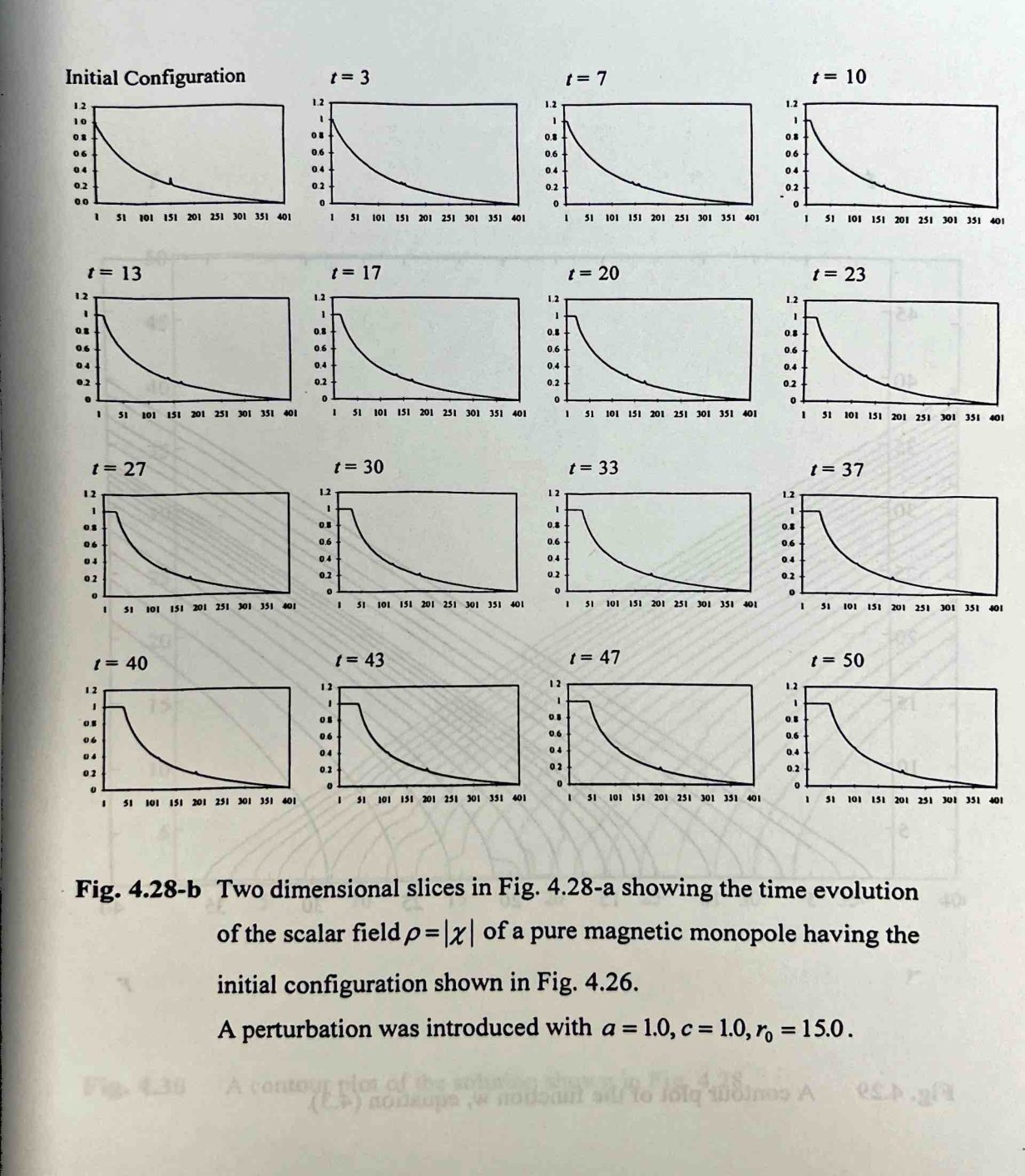}
\scannedplate{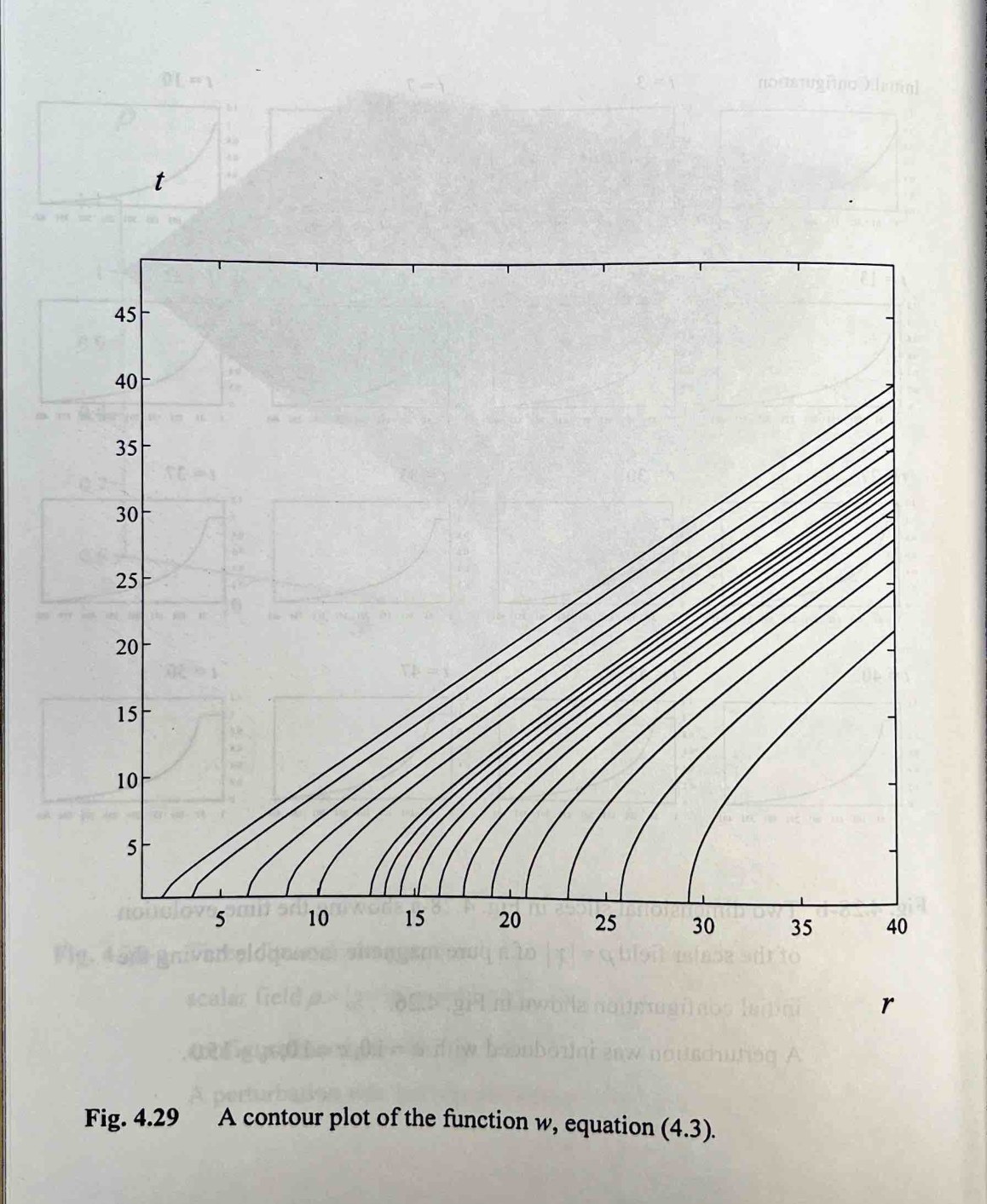}
\scannedplate{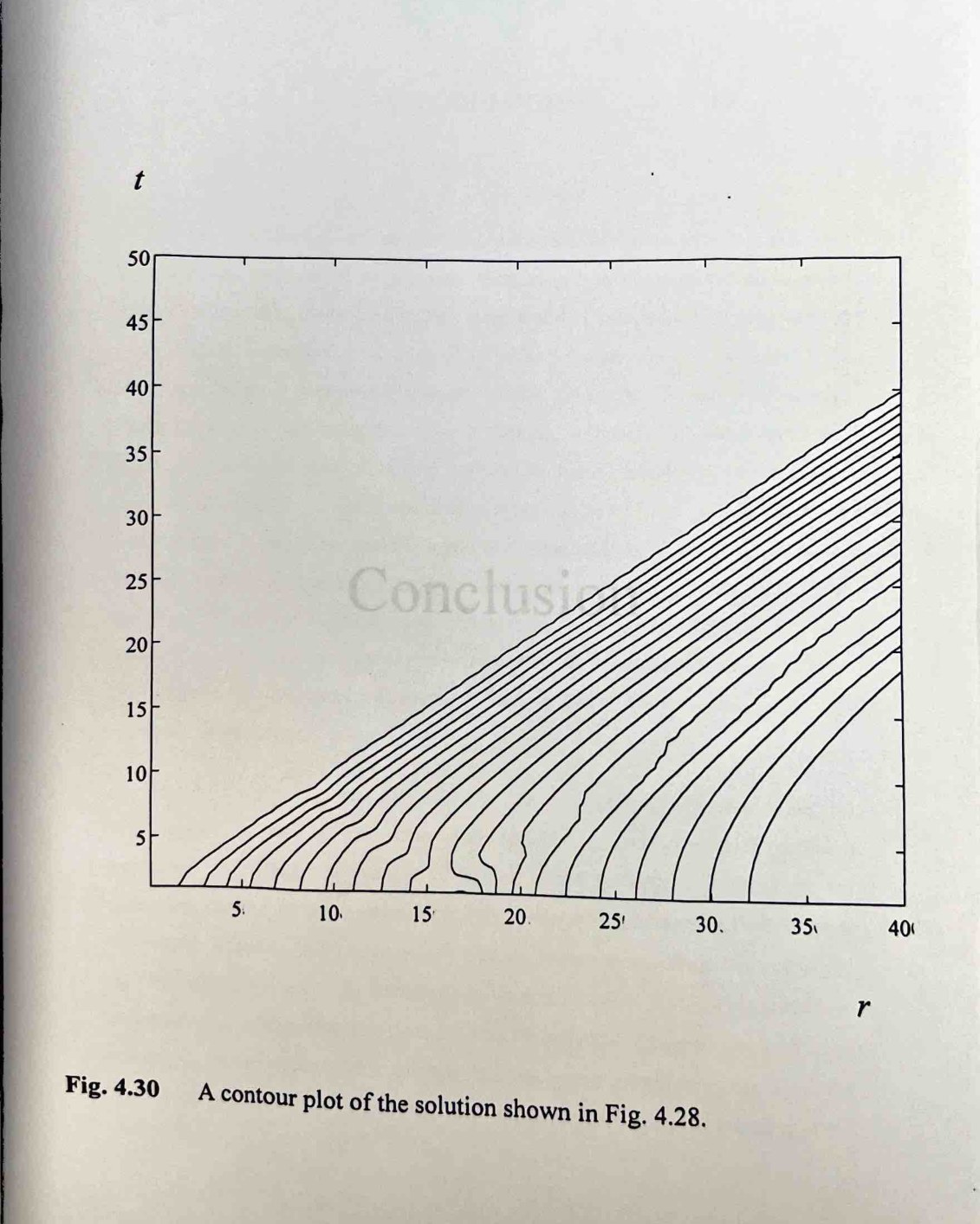}

\setlength{\parskip}{0pt}\fontsize{16}{20}\selectfont
\clearpage
\thispagestyle{empty}
\vspace*{301pt}
\begin{center}\fontsize{36}{42}\selectfont\mdseries Conclusion\end{center}
\clearpage
\renewcommand{\runningchapter}{Conclusion}
\setcounter{page}{151}
\thispagestyle{latefront}
\vspace*{36pt}
\begin{center}\fontsize{23}{28}\selectfont\mdseries Conclusion\end{center}
\vspace{33pt}
\fontsize{13.5}{22}\selectfont\bfseries\setlength{\parskip}{12pt}

Let me now discuss the implications of the plots in chapter four. It is clear that the dynamical variables of an unstable monopole/dyon start with any given initial form, then expand in the radial direction in the speed of light, whilst keeping its form intact, with the exception, sometimes, of a peak at the outer region of the scalar field. It does \emph{not} radiate. It does \emph{not} collapse into smaller monopoles. Rather, what happens is that as soon as the monopole/dyon is formed, a `bubble' of vacuum is formed inside it. This bubble starts to expand, carrying the fields' energy on its surface. If an observer is originally situated outside the monopole, he will `see' a monopole/dyon at the origin. Lines of magnetic flux will be emanating from it. Then, he will notice that the field is approaching him, i.e the monopole is expanding. At a certain point, the observer will be engulfed inside the monopole, at which stage the field will vanish. The observer has become inside the bubble, where he will remain forever. The addition of static and time dependent perturbations of any form does not change this mode of evolution.

Thus this work is concluded: unstable non-Abelian magnetic monopoles and dyons evolve in time by expanding in the speed of light whilst retaining rotational invariance. A bubble of vacuum is formed inside in order to account for the increasing volume of the monopole, and the fields' boundaries retain their forms as the bubble expands. If the monopole/dyon begins its existence at the point of origin, then it will go on expanding forever. If, on the other hand, it starts its existence with its `surface' at infinity, then it will shrink with the speed of light until it hits the point of origin, then bounces back towards infinity, never to return again. Thus the monopole/dyon can be described as a hollow, shrinking/expanding field configuration.

\clearpage
\renewcommand{\runningchapter}{References}
\clearpage
\thispagestyle{empty}
\vspace*{294pt}
\begin{center}\fontsize{36}{42}\selectfont\mdseries References\end{center}
\clearpage
\renewcommand{\runningchapter}{References}
\setcounter{page}{155}
\pagestyle{latechapter}
\begingroup
\dimen0=\oddsidemargin\oddsidemargin=\evensidemargin\evensidemargin=\dimen0
\setlength{\parskip}{0pt}\setlength{\tabcolsep}{0pt}
\setlength{\parindent}{0pt}
\fontfamily{phv}\fontsize{10.4}{12.1}\selectfont\mdseries\renewcommand{\arraystretch}{1.0}
\vspace*{16pt}\noindent{\fontfamily{ptm}\fontsize{18}{22}\selectfont\bfseries References}\par\vspace{28pt}
\noindent\vbox to 0pt{\hbox{\begin{tabular}{@{}p{39pt}p{118pt}p{307pt}@{}}
{[}1{]} & P. Dirac & \emph{Proceedings of the Royal Society}, \textbf{A133}, 60 (1931) \\
{[}2{]} & P. Dirac & \emph{Phy. Rev.}, \textbf{74}, 817 (1948) \\
{[}3{]} & D. Fryberger & \emph{IEEE Trans. Mag.}, \textbf{21}(2), 84 (1985) \\
{[}4{]} & O. Heaviside & \emph{Electromagnetic Theory}, Chelsea Publishing Co. (1893) \\
{[}5{]} & H. Poincaré & \emph{Compt. Rend.}, \textbf{123}, 530 (1896) \\
{[}6{]} & L. Ryder & \emph{Quantum Field Theory}, Cambridge University Press(1996) \\
{[}7{]} & R. Brandt & \emph{Phys. Rev. Lett.}, \textbf{40}, 147 (1978) \\
 & F. Neri &  \\
 & D. Zwanziger &  \\
{[}8{]} & R. Brandt  & \emph{Phys. Rev.}, \textbf{D19}, 1153 (1979) \\
 & F. Neri &  \\
 & D. Zwanziger &  \\
{[}9{]} & B. Zumino & \emph{Strong and Weak Interactions}, \\
 &  & Present Problems Erice Lectures (1966) \\
{[}10{]} & R. Brandt & \emph{Phys. Rev.}, \textbf{D15}, 1175 (1977) \\
 & J. Primack &  \\
{[}11{]} & S. Coleman & \emph{The Magnetic Monopole Fifty Years Later}, \\
 &  & Cambridge, Mass., 02138 (1981) \\
{[}12{]} & Y. Aharonov & \emph{Phys. Rev.}, \textbf{115}, 484 (1959) \\
 & D. Bohm &  \\
{[}13{]} & J. Schwinger & \emph{Science}, \textbf{165}, 757 (1969) \\
{[}14{]} & J. Pati & \emph{Phys. Rev.}, \textbf{B98}, 40 (1981) \\
{[}15{]} & J. Pati & \emph{Nucl. Phys.}, \textbf{B185}, 416 (1981) \\
 & A. Salam &  \\
 & J. Strathdee &  \\
{[}16{]} & M. Saha & \emph{Indian Jour. Phys.}, \textbf{10}, 145 (1936) \\
{[}17{]} & M. Saha & \emph{Phys. Rev.}, \textbf{75}, 1968 (1949) \\
{[}18{]} & G. Rainich & \emph{Trans. Am. Math. Soc.}, \textbf{27}, 106 (1925) \\
{[}19{]} & T. Wu & \emph{Phys. Rev.}, \textbf{D12}, 3845 (1975) \\
 & C. Yang &  \\
{[}20{]} & N. Cabibbo & \emph{Nuovo Cim.}, \textbf{23}, 1147 (1962) \\
 & E. Ferrari &  \\
{[}21{]} & M. Han & \emph{Nuovo Cim.}, \textbf{A2}, 544 (1971) \\
 & L. Biedenharn &  \\
{[}22{]} & D. Rosenbaum & \emph{Phys. Rev.}, \textbf{147}, 891 (1966) \\
{[}23{]} & F.Rohrlich & \emph{Phys. Rev.}, \textbf{150}, 1104 (1966) \\
{[}24{]} & J. Godfrey & \emph{Nuovo Cim.}, \textbf{A71}, 134 (1982) \\
{[}25{]} & J. Godfrey & \emph{Nuovo Cim.}, \textbf{A71}(1), 134 (1982) \\
{[}26{]} & G. Poulis & \emph{Z. Phys.}, \textbf{C67}(1), 181 (1995) \\
 & P. Mulders &  \\
{[}27{]} & V. Kovalevich & \emph{CERN Preprints}, \textbf{hep-th/9601133} (1995) \\
{[}28{]} & J. Heras & \emph{Am. Jour. Phys.}, \textbf{62}(6), 525 (1994) \\
{[}29{]} & P. Rossi & \emph{Phys. Rep.}, \textbf{86}(6), 317 (1982) \\
{[}30{]} & R. Jackiw & \emph{Ann. Phys.}, \textbf{129}, 183 (1980) \\
{[}31{]} & E. Weinberg & \emph{Phys. Rev.}, \textbf{D49}(2), 1086 (1994) \\
{[}32{]} & A. Goldhaber & \emph{Phys. Rev. Lett.}, \textbf{36}, 1122 (1976) \\
{[}33{]} & M. Davis & \emph{Nucl. Phys.}, \textbf{B325}(1), 125 (1989) \\
{[}34{]} & D. Fryberger & \emph{Had. Jour.}, \textbf{4}, 1844 (1981) \\
{[}35{]} & G. 't Hooft & \emph{Nucl. Phys.}, \textbf{B79}, 276 (1974) \\
{[}36{]} & A. Polyakov & \emph{JETP Letters}, \textbf{20}, 194 (1974) \\
{[}37{]} & A. Polyakov & \emph{Sov. Phys. JETP}, \textbf{41}, 988 (1976) \\
\end{tabular}}\vss}\par
\clearpage
\fontfamily{phv}\fontsize{10.4}{12.1}\selectfont\mdseries\renewcommand{\arraystretch}{1.0}
\vspace*{-23pt}
\noindent\vbox to 0pt{\hbox{\begin{tabular}{@{}p{39pt}p{118pt}p{307pt}@{}}
{[}38{]} & J. Arafune & \emph{Jour. Math. Phys.}, \textbf{16}, 433 (1975) \\
 & P. Freund &  \\
 & C. Goebel &  \\
{[}39{]} & Y. Cho & \emph{Phys. Lett.}, \textbf{B115}(2), 125 (1982) \\
{[}40{]} & M. Abbott & \emph{Phys. Lett.}, \textbf{B116}(4), 259 (1982) \\
{[}41{]} & E. B. Bogomol'nyi & \emph{Sov. Jour. Phys.}, \textbf{24}, 449 (1976) \\
{[}42{]} & M. K. Prasad & \emph{Phys. Rev. Lett.}, \textbf{35}, 760 (1975) \\
 & C. M. Sommerfield &  \\
{[}43{]} & M. K. Prasad & \emph{Phys. Rev. Lett.}, \textbf{46}(13), 806 (1981) \\
{[}44{]} & D. Bak & \emph{Nucl. Phys.}, \textbf{B424}(1), 124 (1994) \\
 & C. Lee &  \\
{[}45{]} & M. A. Lohe & \emph{Phys. Lett.}, \textbf{B70}, 325 (1977) \\
{[}46{]} & N. S. Manton & \emph{Nucl. Phys.}, \textbf{B135}, 108 (1981) \\
{[}47{]} & P. Rossi & \emph{Nucl. Phys.}, \textbf{B149}, 170 (1979) \\
{[}48{]} & G. 't Hooft & \emph{Unpublished} \\
{[}49{]} & R. Jackiw & \emph{Phys. Rev.}, \textbf{D15}, 1642 (1977) \\
 & C. Nohl &  \\
 & C. Rebbi &  \\
{[}50{]} & P. Rossi & \emph{Nucl. Phys.}, \textbf{B149}, 170 (1979) \\
{[}51{]} & G. Landi & \emph{Phys. Lett.}, \textbf{B201}(1), 101 (1988) \\
 & G. Marmo &  \\
{[}52{]} & A. Kronfeld & \emph{Nucl. Phys.}, \textbf{B293}(2), 461 (1987) \\
{[}53{]} & V. Bornyakov & \emph{Phys. Lett.}, \textbf{B384}(1-4), 190 (1996) \\
 & G. Scierholz &  \\
{[}54{]} & P. Goddard & \emph{Nucl. Phys.}, \textbf{B125}, 1 (1977) \\
 & J. Nuyts &  \\
 & D. Olive &  \\
{[}55{]} & E. Lubkin & \emph{Ann. Phys.}, \textbf{23}, 233 (1963) \\
{[}56{]} & M. l'Yi & \emph{Phys. Rev.}, \textbf{D25}(12), 3308 (1982) \\
{[}57{]} & S. Tsou & \emph{Proc. Guangzhou Conf. Theor. Part. Phys.}, \textbf{2}, 937 (1980) \\
{[}58{]} & D. Finkelstein & \emph{Ann. Phys.}, \textbf{6}, 230 (1959) \\
 & C. Misner &  \\
{[}59{]} & D. Finkelstein & \emph{Jour. Math. Phys.}, \textbf{7}, 1218 (1966) \\
{[}60{]} & H. Tze & \emph{Phys. Rev.}, \textbf{D4}, 1006 (1976) \\
 & Z. Ezawa &  \\
{[}61{]} & V. Khoze & \emph{Phys. Lett.}, \textbf{B328}, 387 (1994) \\
{[}62{]} & A. Polyakov & \emph{Phys. Lett.}, \textbf{59B}, 82 (1975) \\
{[}63{]} & A. Belavin & \emph{Phys. Lett.}, \textbf{59B}, 85 (1975) \\
{[}64{]} & F. Wilczek & \emph{Phys. Rev. Lett.}, \textbf{40}, 279 (1978) \\
{[}65{]} & C. Callan & \emph{AIP Conf. Proc.}, \textbf{116}, 45 (1984) \\
{[}66{]} & Z. Zhang & \emph{Phys. Lett.}, \textbf{B322}(4), 374 (1994) \\
{[}67{]} & Z. Zhang & \emph{Phys. Lett.}, \textbf{B322}(4), 382 (1994) \\
{[}68{]} & Z. Zhang & \emph{Phys. Lett.}, \textbf{B326}(3-4), 329 (1994) \\
{[}69{]} & R. Brandt & \emph{Nucl. Phys.}, \textbf{B161}, 253 (1979) \\
 & F. Neri &  \\
{[}70{]} & S. Fitzsimmons & \emph{Phys. Rev.}, \textbf{D36}(8), 2571 (1987) \\
{[}71{]} & T. Hollowood & \emph{CERN preprints}, \textbf{hep-th/9611106} (1995) \\
{[}72{]} & M. Lebrun & \emph{Nuovo Cim.}, \textbf{A102}(3), 925 (1989) \\
{[}73{]} & V. Terantonyan & \emph{Mod. Phys. Lett.}, \textbf{A10}(34), 2633 (1995) \\
 & A. Neressian &  \\
{[}74{]} & V. Terantonyan & \emph{CERN preprints}, \textbf{hep-th/9601093 }(1995) \\
{[}75{]} & W. Zeleny & \emph{Jour. Phys.}, \textbf{59}, 412 (1991) \\
{[}76{]} & D. Allen Jr. & \emph{Had. Jour.}, \textbf{14}(2), 169 (1991) \\
{[}77{]} & M. Hirata & \emph{Phys. Lett.}, \textbf{B112}, 458 (1982) \\
{[}78{]} & H. Harmuth & \emph{IEEE Trans. Electro. Comp.}, \textbf{28}, 250 (1986) \\
{[}79{]} & P. Hillion & \emph{IEEE Trans. Electro. Comp.}, \textbf{33}, 144 (1991) \\
{[}80{]} & T. Barrett & \emph{IEEE Trans. Electro. Comp.}, \textbf{30}(3), 419 (1988) \\
{[}81{]} & G. Lochak & \emph{Ann. Fond. Louis de Broglie}, \textbf{20}(1), 111 (1995) \\
\end{tabular}}\vss}\par
\clearpage
\fontfamily{phv}\fontsize{10.4}{12.1}\selectfont\mdseries\renewcommand{\arraystretch}{1.0}
\vspace*{-23pt}
\noindent\vbox to 0pt{\hbox{\begin{tabular}{@{}p{39pt}p{118pt}p{307pt}@{}}
{[}82{]} & A. Ignatiev & \emph{Phys. Rev.}, \textbf{D53}(2), 984 (1996) \\
 & G. Joshi &  \\
{[}83{]} & S. Khlebnikov & \emph{Phys. Rev.}, \textbf{B50}(10), 6954 (1994) \\
{[}84{]} & T. Das & \emph{Phys. Rev. Lett.}, \textbf{72}(16), 2524 (1994) \\
{[}85{]} & A. Barut & \emph{Phys. Scr.}, \textbf{49}(5), 513 (1994) \\
 & M. Knyazev &  \\
{[}86{]} & A. Barut & \emph{Mod. Phys. Lett.}, \textbf{A8}(36), 3443 (1993) \\
{[}87{]} & Q. Yongchang & \emph{Acta Phys. Sinica}, \textbf{42}(4), 544 (1993) \\
{[}88{]} & H. Pan & \emph{Jour. Phys. Math. \& Gen.}, \textbf{27}(14), 4995 (1994) \\
 & Z. Zhao &  \\
{[}89{]} & Y. Yurov & \emph{Radioelektronika}, \textbf{35}(1), 4 (1992) \\
{[}90{]} & V. Villalba & \emph{Jour. Math. Phys.} , \textbf{36}(7), 3332 (1995) \\
{[}91{]} & V. Villalba & \emph{Phys. Lett.}, \textbf{A193}(3), 218 (1994) \\
{[}92{]} & B. Rajput & \emph{Nuovo Cim.}, \textbf{B111}(3), 275 (1996) \\
 & V. Pandey &  \\
{[}93{]} & C. Kocher & \emph{Am. Jour. Phys.}, \textbf{61}, 875 (1993) \\
{[}94{]} & C. Kocher & \emph{Am. Jour. Phys.}, \textbf{61}, 879 (1993) \\
{[}95{]} & P. Crea & \emph{Nuovo Cim.}, \textbf{A106}(10), 1361 (1993) \\
{[}96{]} & G. Schierholz & \emph{Confinement 95, Int. RCNP Workshop on Color} \\
 &  & \emph{Confinement in Hadrons}, 96 (1995) \\
{[}97{]} & K. Yee & \emph{Proc. Ninth Lake Louise Winter Inst.}, 393 (1995) \\
{[}98{]} & B. Martemyanov & \emph{JETP Lett.}, \textbf{62}(9), 695 (1995) \\
{[}99{]} & D. Atkers & \emph{Int. Jour. Theor. Phys.}, \textbf{33}(7), 1523 (1994) \\
{[}100{]} & J. Smit & \emph{Nucl. Phys.}, \textbf{B422}(1-2), 349 (1994) \\
 & A. Vandersijs &  \\
{[}101{]} & J. Smit & \emph{Int. Jour. Mod. Phys.}, \textbf{C5}(2), 347 (1994) \\
 & A. Vandersijs &  \\
{[}102{]} & M. Mack & \emph{Nucl. Phys.}, \textbf{B205}(2), 141 (1982) \\
{[}103{]} & M. Stump & \emph{Phys. Rev.}, \textbf{38}(10), 3248 (1988) \\
{[}104{]} & M. Morris & \emph{Phys. Rev.}, \textbf{D23}(2), 556 (1981) \\
{[}105{]} & M. Krasnikov & \emph{Report}, NBI-HE-81-42, 11pp (1981) \\
{[}106{]} & S. Weinberg & \emph{Phys. Rev. Lett.}, \textbf{19}, 1264 (1967), \\
{[}107{]} & A. Salam & \emph{Proc. Eighth Nobel Symposium} (1968) \\
{[}108{]} & T. Wu & \emph{Proc. Guangzhou Conf. Theor. Part. Phys.}, \textbf{2}, 1200 (1980) \\
{[}109{]} & Y. Cho & \emph{CERN preprints}, \textbf{hep-th/960128 }(1995) \\
 & D. Maison &  \\
{[}110{]} & T. Vachaspati & \emph{Nucl. Phys.}, \textbf{B439}(1-2), 79 (1995) \\
{[}111{]} & A. Smilga & \emph{Yad. Fiz.}, \textbf{47}(4), 1084 (1988) \\
{[}112{]} & M. Goodband & \emph{CERN preprints}, \textbf{hep-th/9612123} (1995) \\
{[}113{]} & M. Samiullah & \emph{Int. Jour. Theor. Phys.}, \textbf{27}(11), 1355 (1988) \\
{[}114{]} & J. Kunz & \emph{Phys. Lett.}, \textbf{B196}(4), 513 (1987) \\
 & D. Masak &  \\
{[}115{]} & P. Skala & \emph{Nucl. Phy.}, \textbf{B}(Suppl.\textbf{49}), 301 (1996) \\
 & M. Faber &  \\
 & M. Zach. &  \\
{[}116{]} & M. Rana & \emph{Pramana}, \textbf{31}(6), 469 (1988) \\
{[}117{]} & A. Gonzalezarroyo & \emph{Nucl. Phys.}, \textbf{B460}(3), 429 (1996) \\
 & Y. Simonov &  \\
{[}118{]} & H. Toki & \emph{Nucl. Phys.}, \textbf{A577}(1-2), 353 (1994) \\
{[}119{]} & Y. Simonov & \emph{CERN preprints}, \textbf{hep-th/9509404 }(1995) \\
{[}120{]} & A. Maia & \emph{Mod. Phys. Lett.}, \textbf{A9}(1), 81 (1994) \\
 & W. Rodrigues &  \\
{[}121{]} & Y. Simonov & \emph{Yad. Fiz.}, \textbf{50}(1), 213 (1989) \\
{[}122{]} & G. Segal & \emph{Com. Math. Phys.}, \textbf{177}(3), 775 (1996) \\
 & A. Selby &  \\
{[}123{]} & J. Frohlich & \emph{Com. Math. Phys.}, \textbf{181}(2), 447 (1996) \\
 & M. Leupp &  \\
 & U. Studer &  \\
{[}124{]} & S. Grossman & \emph{Phys. Lett.}, \textbf{B214}(2), 223 (1988) \\
\end{tabular}}\vss}\par
\clearpage
\fontfamily{phv}\fontsize{10.4}{12.1}\selectfont\mdseries\renewcommand{\arraystretch}{1.0}
\vspace*{-23pt}
\noindent\vbox to 0pt{\hbox{\begin{tabular}{@{}p{39pt}p{118pt}p{307pt}@{}}
{[}125{]} & W. Chen & \emph{Jour. Phys.}, \textbf{20}(6), 891 (1994) \\
 & Z. Zhu &  \\
{[}126{]} & K. Lee & \emph{Phys. Rev. Lett.}, \textbf{73}(9), 1203 (1994) \\
 & E. Weinberg &  \\
{[}127{]} & C. Lee & \emph{Phys. Lett.}, \textbf{B348}(1-2), 100 (1995) \\
 & P. Yi &  \\
{[}128{]} & C. Lee & \emph{Phys. Lett.}, \textbf{B352}(1-2), 99 (1995) \\
 & P. Yi &  \\
{[}129{]} & J. Le Guillou & \emph{CERN preprints}, \textbf{hep-th/9603102} (1995) \\
 & F. Schaposnik &  \\
{[}130{]} & R. Parwani & \emph{CERN preprints}, \textbf{hep-th/9605163} (1995) \\
 & H. Singh &  \\
{[}131{]} & A. Protogenov & \emph{Physica}, \textbf{162}(64), 791 (1989) \\
{[}132{]} & H. Georgi & \emph{Phys. Rev. Lett.}, \textbf{32}, 438 (1974) \\
 & S. Glashow &  \\
{[}133{]} & M. Kijowski & \emph{Nucl. Phys.} , \textbf{B325}(1), 211 (1989) \\
{[}134{]} & V. Bornyakov & \emph{Z. Phys.}, \textbf{C42}(4), 633 (1989) \\
{[}135{]} & E. Marino & \emph{Phys. Rev.}, \textbf{D49}(2), 1093 (1994) \\
{[}136{]} & M. Kawabe & \emph{Jour. Phys.}, \textbf{A26}(2), 1131 (1993) \\
{[}137{]} & J. Gauntlet & \emph{Nucl. Phys.}, \textbf{B409}(2), 363 (1993) \\
{[}138{]} & A. Sen & \emph{Phys. Lett.}, \textbf{B329}(2-3), 217 (1994) \\
{[}139{]} & M. Itoh & \emph{Jour. Math. Phys.}, \textbf{36}(2), 742 (1995) \\
{[}140{]} & C. Johnson & \emph{Phys. Rev.}, \textbf{D52}(4), 2294 (1995) \\
 & R. Myers &  \\
{[}141{]} & K. Intriligator & \emph{Nucl. Phys.}, \textbf{B444}(1-2), 125 (1995) \\
 & N. Seiberg &  \\
{[}142{]} & J. Gauntlett & \emph{Nucl. Phys.}, \textbf{B463}(2-3), 287 (1996) \\
 & J. Harvey  &  \\
{[}143{]} & S. Sethi & \emph{Nucl. Phy.}, \textbf{B457}(3), 484 (1995) \\
{[}144{]} & J. Gauntlett & \emph{Nucl. Phys.}, \textbf{B472}(1-2), 194 (1996) \\
 & D. Lowe &  \\
{[}145{]} & C. Lassig & \emph{CERN preprints}, \textbf{hep-th/9604201} (1995) \\
 & G. Joshi &  \\
{[}146{]} & P. Pistilli & \emph{Ist. Naz. Fis. Nucl. Lecce}, Report \textbf{INFN/AE-91/13} (1991) \\
{[}147{]} & J. Preskill & \emph{Phys. Rev. Lett.}, \textbf{43}, 1365 (1979) \\
{[}148{]} & Q. Peng & \emph{European Space Agency (Special Publication)}, \textbf{239}, 127 (1985) \\
{[}149{]} & Q. Peng & \emph{European Space Agency (Special Publication)}, \textbf{239}, 129 (1985) \\
{[}150{]} & V. Shchigolev & \emph{Sov. Phys. Jour.}, \textbf{27}(8), 684 (1984) \\
{[}151{]} & A. Chamorro & \emph{Pramana Jour. Phys.}, \textbf{45}(2), 181 (1995) \\
 & K. Virbhadra &  \\
{[}152{]} & I. Pris & \emph{Dok. Akad. Nauk. Bel.}, \textbf{39}(2), 42 (1995) \\
{[}153{]} & N. Viet & \emph{Phys. Rev.}, \textbf{51}(4), 1664 (1995) \\
 & K. Wali &  \\
{[}154{]} & B. Gibbons & \emph{CERN preprints}, \textbf{hep-th/9506131 }(1995) \\
{[}155{]} & N. Sakai & \emph{Phys. Rev.}, \textbf{D54}(2), 1548 (1996) \\
{[}156{]} & J. Jing & \emph{Nuovo Cim.}, \textbf{B110}(2), 207 (1995) \\
 & Y. Wang &  \\
{[}157{]} & J. Jing & \emph{Nuovo Cim.}, \textbf{B109}(9), 917 (1994) \\
 & H. Yu &  \\
{[}158{]} & K. Virbhadra & \emph{Phys. Lett.}, \textbf{B340}(4), 265 (1994) \\
 & J. Parikh &  \\
{[}159{]} & M. Perry & \emph{AIP Conf. Proc.}, \textbf{116}, 121 (1984) \\
{[}160{]} & E. Amaldi & \emph{Old and New Problems in Elementary Particles}, \\
 &  & Academic Press, New York and London (1968)] \\
{[}161{]} & Anonymous & \emph{IBM Tech. Disc. Bull.}, \textbf{28}(6), 2381 (1985) \\
{[}162{]} & L. Alvarez & \emph{Lawrence Radiation Laboratory Physics Note 470}, \\
 &  & unpublished (1963) \\
{[}163{]} & P. Eberhard & \emph{Lawrence Radiation Laboratory Physics Note 506}, \\
 &  & unpublished (1964) \\
\end{tabular}}\vss}\par
\clearpage
\fontfamily{phv}\fontsize{10.4}{12.1}\selectfont\mdseries\renewcommand{\arraystretch}{1.0}
\vspace*{-23pt}
\noindent\vbox to 0pt{\hbox{\begin{tabular}{@{}p{39pt}p{118pt}p{307pt}@{}}
{[}164{]} & L. Tassie & \emph{Nuovo Cim.}, \textbf{38}, 1935 (1965) \\
{[}165{]} & K. Ogura & \emph{Nucl. Tr. Rad. Meas.}, \textbf{16}(2-3), 107 (1989) \\
 & S. Orito &  \\
{[}166{]} & R. Becker-Szendy & \emph{Nucl. Inst. \& Math. Phys. Res.}, \textbf{A324}(1-2), 363 (1993) \\
 & R. Bionta &  \\
{[}167{]} & T. Kajita & \emph{Jour. Phys. Soc. Jap.}, \textbf{54}(11), 4065 (1985) \\
{[}168{]} & S. Ahlen & \emph{Nucl. Inst. \& Math. Phys. Res.}, \textbf{A324}(1-2), 337 (1993) \\
 & M. Ambrosio &  \\
{[}169{]} & K. Narihara & \emph{Jap. Jour. App. Phys.}, \textbf{A31}(9), 2898 (1992) \\
{[}170{]} & T. Doke Bionta & \emph{Nucl. Inst. \& Math. Phys. Res.}, \textbf{B34}(1), 81 (1988) \\
{[}171{]} & F. Kajino & \emph{Nucl. Inst. \& Math. Phys. Res.}, \textbf{A228}(2-3), 278 (1985) \\
{[}172{]} & Y. Sun & \emph{IEEE Trans. Mag.}, \textbf{21}(6), 2173 (1985) \\
{[}173{]} & K. Wang & \emph{IEEE Trans. Mag.}, \textbf{26}(2), 356 (1990) \\
 & Z. Jiang &  \\
{[}174{]} & X. Mu & \emph{Jour.} \emph{Nanjing Aero. Inst.}, \textbf{7}(1), 82 (1990) \\
 & Z. You &  \\
{[}175{]} & Z. You & \emph{IEEE Trans. Mag.}, \textbf{24}(1), 59 (1988) \\
{[}176{]} & B. Cabrera & \emph{Phys. Rev. Lett.}, \textbf{48},1378 (1982) \\
{[}177{]} & B. Cabrera & \emph{IEEE Trans. Mag.}, \textbf{25}(2), 1208 (1989) \\
 & M. Huber &  \\
{[}178{]} & D. Bol & \emph{Proc. Seventeenth Int. Conf. Low Temp. Phys.}, LT-17 (1984) \\
{[}179{]} & S. Ahlen & \emph{Phys. Rev. Lett.}, \textbf{72}(5), 608 (1994) \\
{[}180{]} & E. Parker & \emph{Space Sci. Rev.}, \textbf{9}, 651 (1969) \\
{[}181{]} & R. Thorn & \emph{Phys. Rev.}, \textbf{D46},4846, (1992) \\
{[}182{]} & K. Kinoshita & \emph{KEK Proc.}, 92 (1992) \\
{[}183{]} & M. Pinfold & \emph{Phys. Lett.}, \textbf{B316}(2-3), 407 (1993) \\
{[}184{]} & T. Dobbins & \emph{Nuovo Cim.}, \textbf{A106}(10), 1295 (1993) \\
{[}185{]} & R. Becker-Szendy & \emph{Phys. Rev.}, \textbf{D49}(5), 2169 (1994) \\
{[}186{]} & D. Sivers & \emph{Phys. Rev.}, \textbf{D2}, 2048 (1970) \\
{[}187{]} & Y. Kazama & \emph{Phys. Rev.}, \textbf{D15}, 2300 (1977) \\
 & C. Yang  &  \\
{[}188{]} & J. Makino & \emph{Prog. Theor. Phys.}, \textbf{69}, 1042 (1983) \\
{[}189{]} & H. Jeon & \emph{Phys. Rev. Lett.}, \textbf{75}(8), 1443 (1995) \\
 & M. Longo &  \\
{[}190{]} & R. Jackiw & \emph{Rev. Mod. Phys.}, \textbf{49}, 681 (1977) \\
{[}191{]} & M. Blagojevic & \emph{Phys. Rep.}, \textbf{157}(4-5), 233 (1988) \\
 & P. Senjanovic &  \\
{[}192{]} & K. Bardakci & \emph{Phys. Rev.}, \textbf{D18}, 2849 (1978) \\
 & S. Samuel &  \\
{[}193{]} & J. Schwinger & \emph{Phys. Rev.}, \textbf{144}, 1087 (1966) \\
{[}194{]} & D. Zwanziger & \emph{Phys. Rev.}, \textbf{D3}, 880 (1971) \\
{[}195{]} & M. Blagojevic & \emph{Phys. Lett.}, \textbf{B79}, 75 (1978) \\
 & D. Nesic &  \\
 & P. Senjanovic  &  \\
{[}196{]} & M. Blagojevic & \emph{Nucl. Phys.}, \textbf{B161}, 112 (1979) \\
 & P. Senjanovic &  \\
{[}197{]} & S. Mandelstam & \emph{Ann. Phys.}, \textbf{1}, 19 (1962) \\
{[}198{]} & W. Deans & \emph{Nucl. Phys.}, \textbf{B164}, 509 (1980) \\
{[}199{]} & W. Deans & \emph{Nucl. Phys.}, \textbf{B197}, 307 (1982) \\
{[}200{]} & E. Marino & \emph{Phys. Rev.}, \textbf{D39}(12), 3690 (1989) \\
{[}201{]} & I. Duru & \emph{Jour. Phys. Math. \& Gen.}, \textbf{A28}(20), 5883 (1995) \\
{[}202{]} & T. Dobbins & \emph{Nuovo Cim.}, \textbf{A106}(10), 1295 (1993) \\
 & L. Roberts &  \\
{[}203{]} & J. Guilarte & \emph{Phys. Lett.}, \textbf{B366}(1,2,3,4), 174 (1996) \\
{[}204{]} & S. Adler & \emph{Phys. Rev.}, \textbf{177}, 2426 (1969) \\
{[}205{]} & J. Bell & \emph{Nuovo Cim.}, \textbf{51}, 47 (1969) \\
 & R. Jackiw &  \\
{[}206{]} & W. Bardeeen & \emph{Phys. Rev.}, \textbf{184}, 1848 (1969) \\
{[}207{]} & G. 't Hooft & \emph{Phys. Rev.}, \textbf{D14}, 3432 (1976) \\
\end{tabular}}\vss}\par
\clearpage
\fontfamily{phv}\fontsize{10.4}{12.1}\selectfont\mdseries\renewcommand{\arraystretch}{1.0}
\vspace*{-23pt}
\noindent\vbox to 0pt{\hbox{\begin{tabular}{@{}p{39pt}p{118pt}p{307pt}@{}}
{[}208{]} & G. 't Hooft & \emph{Phys. Rev.}, \textbf{18}, 2199 (1978) \\
{[}209{]} & A. Belavin & \emph{Phys. Lett.}, \textbf{B59}, 85 (1975) \\
 & A. Polyakov &  \\
 & A. Schwarz &  \\
{[}210{]} & N. Manton & \emph{Phys. Rev.}, \textbf{D28}, 2019 (1983) \\
{[}211{]} & F. Klinkhamer & \emph{Phys. Rev.}, \textbf{30}, 2212 (1984) \\
 & N. Manton &  \\
{[}212{]} & E. Witten & \emph{Phys. Rev. Lett.}, \textbf{38}, 121 (1977) \\
{[}213{]} & B. Ratra & \emph{Phys. Lett.}, \textbf{B205}, 57 (1988) \\
 & L. Yaffe &  \\
{[}214{]} & E. Farhi & \emph{Phys. Rev.}, \textbf{D47}(12), 5551 (1993) \\
 & V. Khoze &  \\
 & R. Singleton &  \\
{[}215{]} & C. Rebbi & \emph{Boston University preprints}, \textbf{hep-ph/9601260} (1995) \\
 & R. Singleton &  \\
{[}216{]} & M. Mori & \emph{Sci. Tech. Aerosp. Rep.}, \textbf{30}(2) (1992) \\
{[}217{]} & M. Hirata & \emph{Uscusen Kenkyu}, \textbf{26}(2), 3 (1982) \\
{[}218{]} & V. Strazhev & \emph{Fiz. Elem. Chastits At. Yadra.}, \textbf{4}, 187 (1973) \\
 & L. Tomil'chik &  \\
{[}219{]} & P. Goddard & \emph{Rep. Prog. Phys.}, \textbf{41}, 1357 (1978) \\
 & D. Olive &  \\
{[}220{]} & A. Actor & \emph{Rev. Mod. Phys.}, \textbf{51}, 461 (1979) \\
{[}221{]} & S. Coleman & \emph{The Unity of the Fundamental Interactions}, \\
 &  & Erice Lectures, (1982) \\
{[}222{]} & J. Preskill & \emph{Ann. Rev. Nucl. Part. Sci.}, \textbf{34}, 461 (1984) \\
{[}223{]} & R. Hovis & \emph{Scientific American}, \textbf{268}, 104 (1993) \\
 & R. Corby &  \\
{[}224{]} & G. Taubes & \emph{Discover}, \textbf{12}, 48 (1991) \\
{[}225{]} & H. Anthony & \emph{Science}, \textbf{240}, 1163 (1988) \\
 & J. Merlin &  \\
{[}226{]} & R. Romer & \emph{Am. Jour. Phys.}, \textbf{61}(12), 1065 (1993) \\
{[}227{]} & A. Raspini & \emph{Am. Jour. Phys.}, \textbf{62}(5), 393 (1994) - comment on [226] \\
{[}228{]} & M. Chown & \emph{New Science}, \textbf{144}(12), 19 (1994) \\
{[}229{]} & M. Chown & \emph{New Science}, \textbf{147}(23), 20 (1995) \\
\end{tabular}}\vss}\par
\clearpage\endgroup

\archivalpage{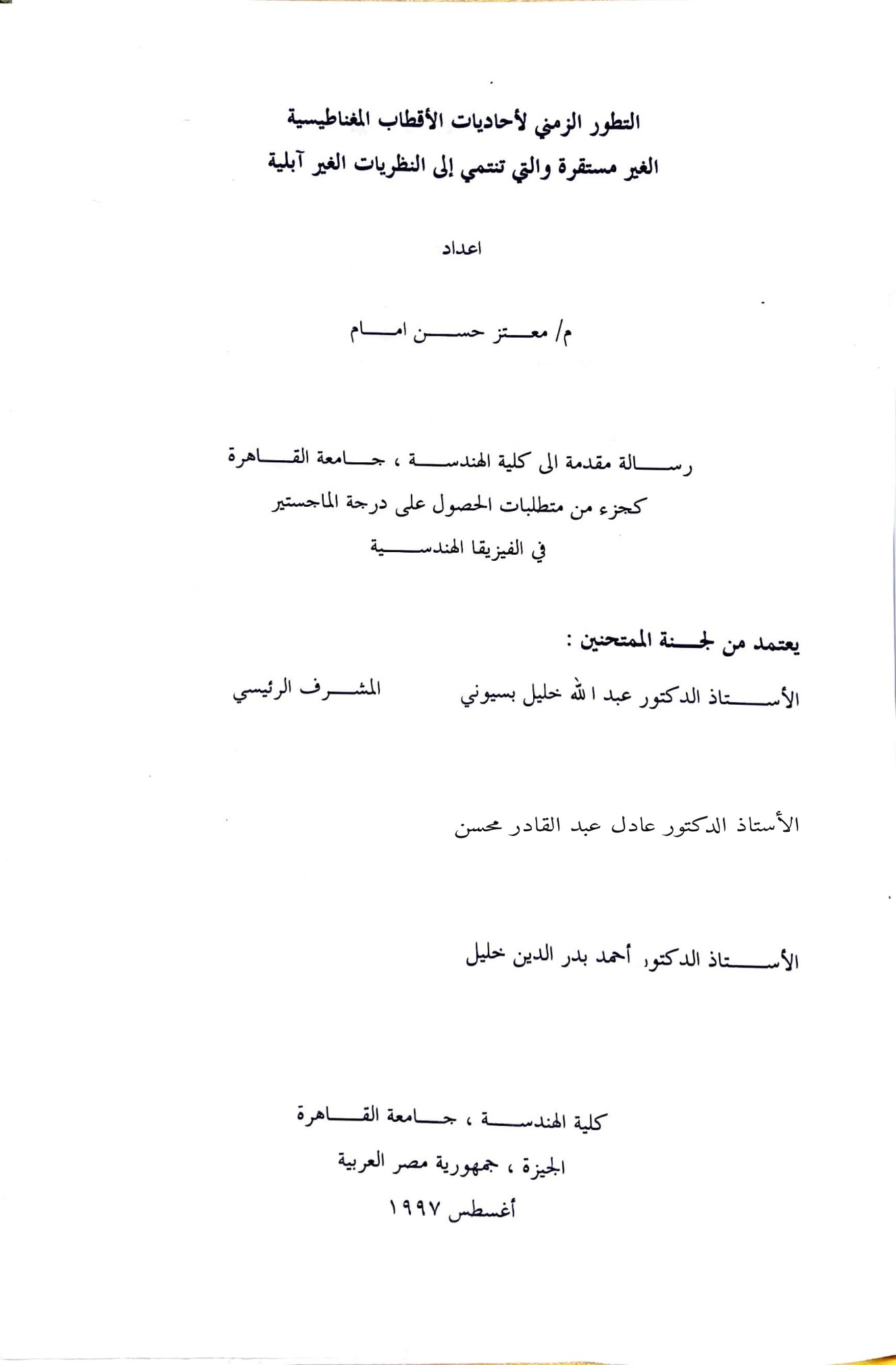}
\archivalpage{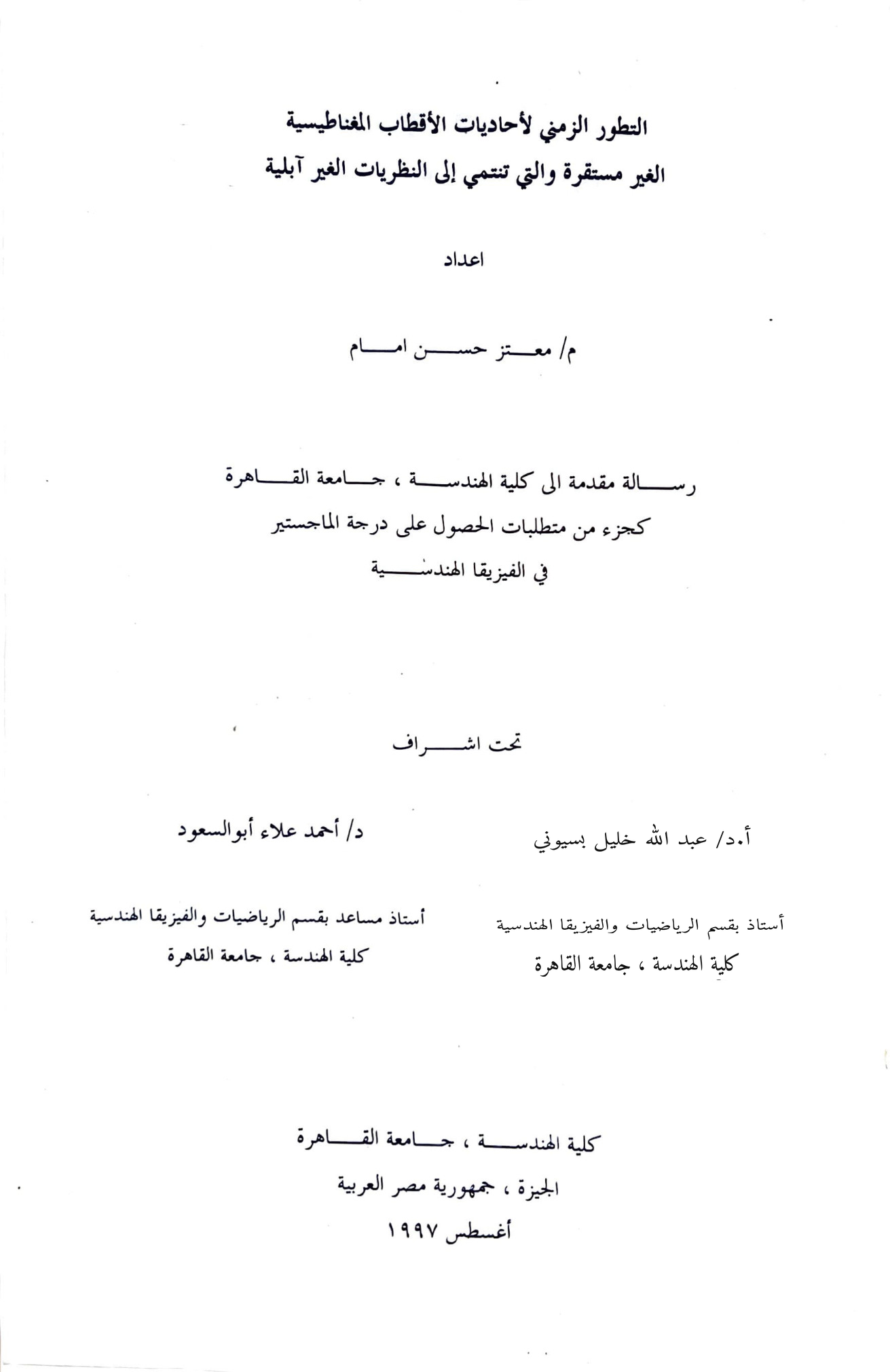}
\coverpage{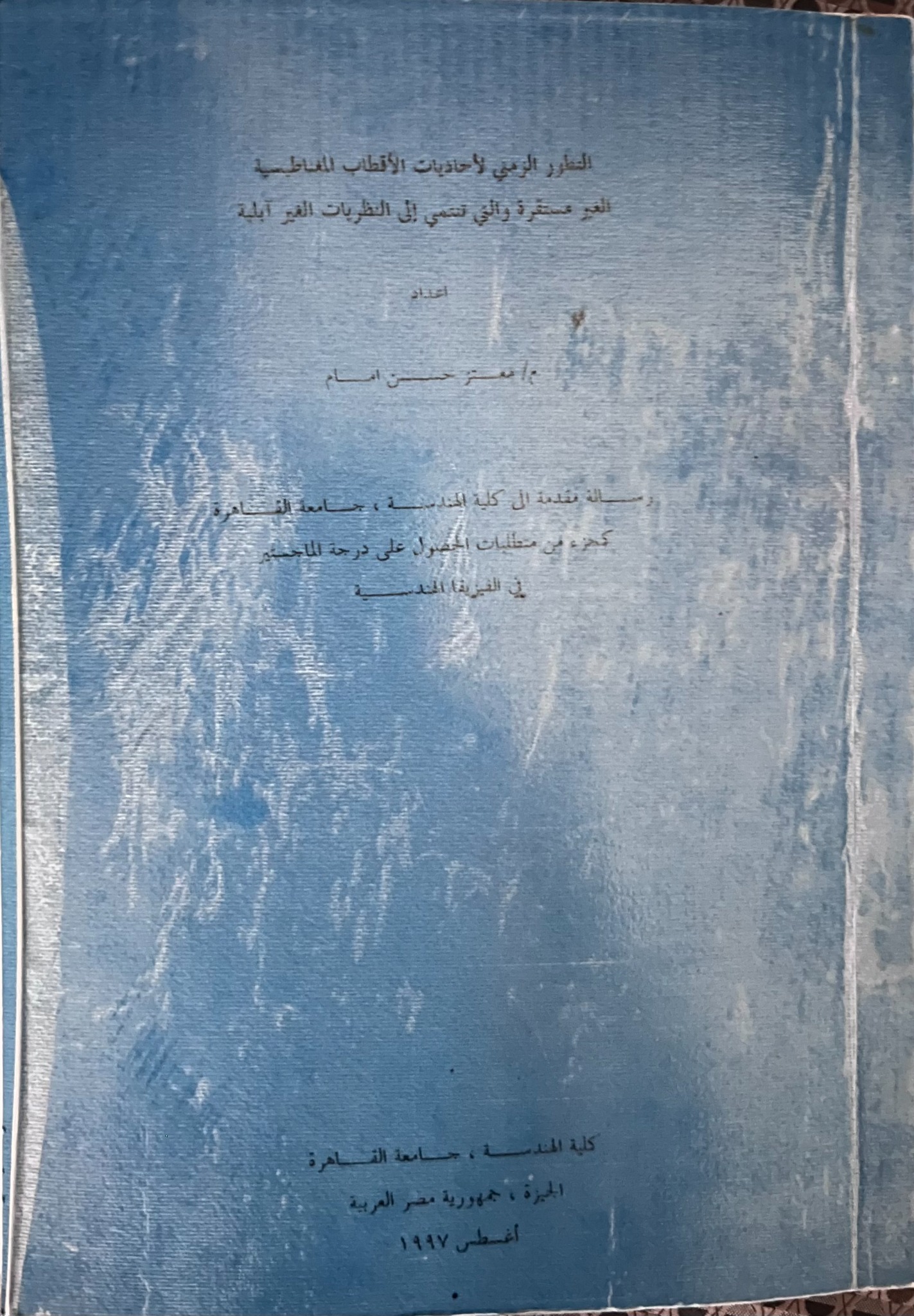}
\end{document}